\documentclass[11pt,a4paper]{article}
\pdfoutput=1
\usepackage[T1]{fontenc}
\usepackage[utf8]{inputenc}
\usepackage[top=2.5cm,bottom=2.5cm,left=2.5cm,right=2.5cm]{geometry}
\usepackage{lmodern,amsmath,amssymb,amsfonts,mathrsfs,amsthm,mathtools}
\usepackage{graphicx,xcolor,booktabs,array,longtable,tabularx,ragged2e,microtype,flafter}
\usepackage[colorlinks=true]{hyperref}
\usepackage{caption,orcidlink,cite,enumitem,etoolbox,placeins}
\usepackage{tikz}
\usetikzlibrary{arrows.meta,positioning,calc,decorations.pathreplacing,backgrounds,fit,patterns}
\definecolor{linkteal}{HTML}{176C68}
\definecolor{citepurple}{HTML}{79445F}
\definecolor{geomSupport}{HTML}{0072B2}
\definecolor{geomCurve}{HTML}{009E73}
\definecolor{geomNode}{HTML}{D55E00}
\definecolor{geomState}{HTML}{AA3377}
\hypersetup{linkcolor=linkteal,urlcolor=linkteal,citecolor=citepurple,
 pdftitle={M-theory localization with singular sectors. Part I: Sphere partition functions and Type IIA expansions},
 pdfauthor={Seyed Morteza Hosseini}}
\numberwithin{equation}{section}
\DeclareMathOperator{\Tr}{Tr}

\DeclareMathOperator{\Ai}{Ai}

\DeclareMathOperator{\Ind}{Ind}

\newcommand{\ii}{\mathrm i}
\newcommand{\e}{\mathrm e}
\newcommand{\rd}{\mathrm d}

\newcommand{\U}{\mathrm U}
\newcommand{\SU}{\mathrm{SU}}
\newcommand{\cA}{\mathcal A}
\newcommand{\cB}{\mathcal B}
\newcommand{\cC}{\mathcal C}

\newcommand{\cO}{\mathcal O}

\theoremstyle{plain}

\theoremstyle{remark}

\allowdisplaybreaks[2]
\usepackage[nameinlink,noabbrev]{cleveref}

\title{\vspace{-1.2cm}\bfseries M-theory localization with singular sectors\\[.6em]
\large Part I: Sphere partition functions and Type IIA expansions}
\author{Seyed Morteza Hosseini\,\orcidlink{0000-0001-8205-400X}%
\thanks{\href{mailto:morteza.hosseini@qmul.ac.uk}{\texttt{morteza.hosseini@qmul.ac.uk}}}\\[.5em]
\small Centre for Theoretical Physics, Department of Physics and Astronomy,\\
\small Queen Mary University of London, London E1 4NS, United Kingdom}
\date{\today}
\begin{document}
\hypersetup{pageanchor=false}
\maketitle
\thispagestyle{empty}
\begin{abstract}
We calculate perturbative sphere partition functions of M2-brane theories using the proposed relative localization of M-theory. The rank-independent Airy coefficient $\mathcal A$ receives contributions from gauge fields and wrapped-M2 hypermultiplets localized at singularities of the internal geometry. Combining exact geometric character identities with proposed fluctuation complexes for these states, we obtain finite multiple-sine expressions for $\mathcal A$ with absolute normalization and dependence on squashing and geometric sources. We find agreement with microscopic Airy proposals and independent numerical Fredholm calculations on the tested source families. At large quotient or flavor order, the same partition functions yield the complete algebraic strong-coupling free energy at arbitrary genus in Type IIA string theory. We express the higher-genus coefficients of the reduced determinant as equivariant characteristic integrals dressed by Ramond--Ramond flux and evaluate them also for the non-toric reduction of $V^{5,2}$. In flavored limits, the localized states contribute to the planar free energy at generic sources, and the genus coefficients sum over worldsheet boundary number in the presence of D6-branes.
\end{abstract}
\clearpage
\setcounter{page}{1}
\hypersetup{pageanchor=true}
\noindent\rule{\textwidth}{.6pt}\par\vspace{-.5cm}
\begingroup\hypersetup{linktoc=page}\fontsize{9}{10.5}\selectfont
\makeatletter
\patchcmd{\l@section}{1.0em \@plus\p@}{.6em \@plus\p@}{}{}
\makeatother
\tableofcontents
\endgroup
\vspace{.2cm}\noindent\rule{\textwidth}{.6pt}\par

\section{Introduction}
\label{sec:introduction}

The sphere partition function of an M2-brane theory tests the quantum
degrees of freedom of its gravitational dual.
For $N$ branes at a Calabi--Yau fourfold cone, the near-horizon description
relates the brane theory to M-theory on an asymptotically
$\mathrm{AdS}_4$ spacetime with a seven-dimensional internal link
\cite{Maldacena:1997re}. The equality of partition functions
\cite{Witten:1998qj} may be written schematically as
\begin{equation}
 Z_N(S_b^3;\boldsymbol\Delta)
 =\int_{\substack{N_{\rm Page}=N\\ S_b^3,\,\boldsymbol\Delta}}
       \mathcal D\Phi\,\e^{-I_{\rm M}^{\rm ren}[\Phi]} \,.
 \label{eq:intro-path-integral}
\end{equation}
The boundary data specify the sphere squashing $b$ and supersymmetric
sources $\boldsymbol\Delta$, and the integer $N$ is the M2-brane Page
charge in a fixed discrete-flux sector. The right-hand side denotes the
renormalized bulk path integral in the fixed-charge ensemble. Determining
which fields belong in the measure is part of the problem. A wrapped
M2-brane has BPS mass proportional
to the area of its holomorphic curve and can become massless when the
curve contracts \cite{Witten:1996qb}. At the singularity, its fluctuations
must therefore be included in the perturbative partition function.
Depending on the exceptional geometry, these states complete a
non-abelian gauge multiplet or supply localized matter.

Supersymmetric localization gives an independent definition of the
left-hand side of \eqref{eq:intro-path-integral} as a finite-dimensional
matrix integral \cite{Kapustin:2009kz}. Allowing trial R-charges
\cite{Jafferis:2010un} and sphere squashing \cite{Hama:2011ea} turns it
into a function of sources that can probe the bulk spectrum. At leading
order, the $N^{3/2}$ free energy measures the internal volume
\cite{Herzog:2010hf}, including its dependence on trial R-charges in
$\mathcal N=2$ examples \cite{Jafferis:2011zi}. Much finer information
is contained in the perturbative answer. In ABJM theory
\cite{Aharony:2008ug}, the large-$N$ series at fixed Chern--Simons level
$k$ resums into an Airy function up to a rank-independent factor
\cite{Fuji:2011km}. The Fermi-gas formulation explains this structure
through a cubic grand potential and relates its finite constant to the
one-particle spectrum \cite{Marino:2011eh}. The relative
M-theory localization prescription used below predicts the same form
for the sphere partition functions considered here,
\begin{equation}
 Z_N^{\rm pert}
 =\e^{\cA}\cC^{-1/3}
   \Ai\!\left[\cC^{-1/3}(N-\cB)\right] \,.
 \label{eq:intro-Airy}
\end{equation}
Here ``perturbative'' retains all algebraic orders at large $N$ and
fixed quotient or flavor number. The coefficient $\cC$ determines the
leading free energy, and $\cB$ shifts the charge entering the saddle.
The finite factor $\e^{\cA}$ is sensitive to the spectrum after these
two coefficients have been fixed. Its normalization and source
dependence make it possible to distinguish different assignments of
localized states to the same singular geometry.

Different circle actions on the same covering cone give a direct way
to examine this dependence. ABJM and ADHM arise from the flat cone
$\mathbb C^4$, while the two $V^{5,2}$ models arise from a quadric
fourfold. In each pair, the first circle acts freely on the link and
the second fixes a complex surface in the cone. At matched quotient
order and geometric sources the equivariant volumes, and hence $\cC$, agree.
For nontrivial quotients, the curvature and supported spectrum
distinguish the partition functions. A bulk calculation of $\cB$ and
$\cA$ must therefore keep track of the singular locus and the modes
that appear when its exceptional curves contract. We compute these
contributions within the proposed relative localization of M-theory.

The localization framework makes the charge dependence particularly
simple by first working at fixed potential. An off-shell calculation
in four-dimensional gauged supergravity produced an Airy integral from
the renormalized action, with its finite normalization undetermined
\cite{Dabholkar:2014wpa}. In eleven dimensions, the conjugate potential
is a chemical potential $\mu$ specified by the boundary holonomy of
the three-form, and changing ensemble gives the partition function at
fixed Page charge
\cite{Gautason:2025plx}. With the flat transform measure supported by
the boundary and ghost-zero-mode analysis of \cite{Bobev:2026gir}, the
perturbative prescription takes the form
\begin{equation}
 Z_N^{\rm pert}
 =\int_{\Gamma_{\rm Ai}}\frac{\rd\mu}{2\pi\ii}\,
   \exp\!\left[\frac{\cC}{3}\mu^3+(\cB-N)\mu+\cA\right] \,.
 \label{eq:intro-ensemble}
\end{equation}
The contour $\Gamma_{\rm Ai}$ is the Airy contour. Thus the action in
the potential ensemble determines the cubic and linear terms, while
the finite determinant survives the transform as $\e^{\cA}$.

Relative equivariant localization expresses the action in terms of
fixed-set data. It uses an auxiliary twelve-dimensional filling $W$
of the eleven-dimensional spacetime to represent the Chern--Simons
couplings \cite{Witten:1996md}. The two-derivative action on a closed
spacetime admits a relative
equivariant representative on this filling
\cite{BenettiGenolini:2026cdw}. Its proposed extension to the AdS
boundary problem and higher derivatives relates the cubic term to the
Chern--Simons interaction and the linear term to the $X_8$ curvature
coupling \cite{BenettiGenolini:2026cyc}. Equivariant-volume methods
provide a related description of the rank-dependent coefficients
\cite{Cassia:2025jkr}. In the prescription used here, fixed-set
characteristic integrals give $\cC$ and the characteristic part of
$\cB$. Isolated-orbifold Page-charge corrections must be added, as in
ABJM \cite{Bergman:2009zh} and the free quadric quotient
\cite[Section~7.2]{Hosseini:2026kyx}. Resolving an extended singularity
also changes the curvature integral, with a contribution that retains
the normal bundle of its support.

The fluctuation prescription uses a relative complex on the same filling,
whose equivariant Dolbeault index is twisted by the virtual class
$TW-T^*W$ \cite{BenettiGenolini:2026kjy}. Write $H(t)$ for its signed
character and $\mathscr D[H]=\zeta_H'(0)$ for the zeta-regularized
logarithmic determinant. The prescription identifies $\cA$ with
$\mathscr D[H]$. This is an assignment of unpaired physical fluctuations
to a geometrically computable index. Once the relative class and its
boundary conditions have been chosen, cyclic projection and spectral
regularization give finite combinations of multiple sines.
For a hypersurface, the intrinsic tangent class includes the subtraction
of the equation's normal line. The index needs this tangent insertion
in addition to the coordinate-ring Hilbert series. The covering
quadric character and its free projection were
obtained in this way in \cite[Section~6]{BenettiGenolini:2026kjy}.

The relative complex, higher-derivative boundary completion and
transform measure supply the physical inputs to the localization
proposal. We keep the finite Barnes normalization
throughout. The microscopic measures, neutral multiplets and contact
phases likewise fix the sphere observable before any asymptotic
comparison is made. ABJM provides an established absolute benchmark
\cite{BenettiGenolini:2026kjy}. A direct eleven-dimensional spectral
calculation recovers its round-sphere constant when the usual
Kaluza--Klein modes are supplemented by three-form fluctuations built
from square-integrable harmonic two-forms on Euclidean $\mathrm{AdS}_4$
\cite{Kurlyand:2026cyz}.

The singular examples expose the distinction between resolving the
geometry and completing its spectrum. For a transverse $A_{f-1}$
surface singularity, let $H_{\rm inv}$ be the invariant covering
character and $H_{\rm res}$ the character summed over resolution charts.
Here $f$ is the positive integer cyclic order, identified with the flavor
number in the corresponding theories. The exceptional curves give the
exact identity
\begin{equation}
 H_{\rm res}-H_{\rm inv}=(f-1)H_F\,,
 \qquad
 H_F=\Ind_F^{\rm rel}
       [\bar\partial_F\otimes(\cO_F-K_F)] \,.
 \label{eq:intro-Cartan}
\end{equation}
The support $F$ includes the external complex two-plane and has complex
dimension four. Here $\cO_F$ is its structure sheaf and $K_F$ its
equivariant canonical line, or invertible dualizing sheaf when $F$ is
singular. The index uses the inherited relative boundary conditions.
Equation~\eqref{eq:intro-Cartan} counts the $f-1$ Cartan modes already
present on the resolution. The curves also support wrapped M2-branes
whose charges form the roots of $\mathfrak{su}(f)$
\cite{Anderson:2006pb}. Assigning the same relative complex to every
adjoint generator gives
\begin{equation}
 H_{\rm enh}=H_{\rm inv}+(f^2-1)H_F
            =H_{\rm res}+f(f-1)H_F \,.
 \label{eq:intro-enhancement}
\end{equation}
The Cartan identity and this physical completion were developed for
the flavored quadric in \cite[Section~7.4]{Hosseini:2026kyx}.
The completion uses trivial adjoint holonomy and vanishing independent
localized masses. Its round ADHM specialization reproduces the proposed
microscopic constant \cite{Hatsuda:2014vsa}, as already found in
\cite[Appendix~E.4]{Hosseini:2026kyx}. A direct bulk spectral calculation
at that point also supports the adjoint multiplicity
\cite[Appendix~H]{Kurlyand:2026cyz}.

We establish the intrinsic form of these identities and evaluate their
source-dependent determinants when the support itself is singular or
has a nontrivial normal bundle. ADHM has smooth support $\mathbb C^2$.
The support in $V^{5,2}$ Model~II is $\mathbb C^2/\mathbb Z_2$, and
its crepant partial resolution retains ordinary double points. In the
$Q^{1,1,1}$ quotient, two nontrivially embedded supports instead admit
a smooth crepant fourfold resolution. Their curvature and character
calculations require both the intrinsic tangent data and the normal
bundles.

The conifold supplies localized matter in place of gauge enhancement.
In conifold $\times\mathbb C_z$, a primitive wrapped M2-brane on the
exceptional rational curve and its charge conjugate form one
hypermultiplet \cite{Witten:1996qb}. The particle propagates along the
additional complex line. Including the external two-plane, its relative
support is $\mathscr F=\mathbb C^2_{\rm ext}\times\mathbb C_z$.
The resolved and intrinsic virtual characters satisfy
\begin{equation}
 H_{\rm res}-H_{\rm vir}
 =\Ind_{\mathscr F}^{\rm rel}
       (\cO_{\mathscr F}+K_{\mathscr F}) \,.
 \label{eq:intro-conifold-geometry}
\end{equation}
The plus sign follows from Serre duality on a support of complex
dimension three. We assign the hypermultiplet the relative class
$-2K_{\mathscr F}^{1/2}$, so that geometry and matter together give
\begin{equation}
 \cO_{\mathscr F}-2K_{\mathscr F}^{1/2}+K_{\mathscr F} \,.
 \label{eq:intro-conifold-class}
\end{equation}
The square root specifies the spin and R-symmetry lift. Its weight and
the two reflected towers are motivated by the five-dimensional matter
determinant \cite{Imamura:2012efi} on a supersymmetric cap
\cite{Hama:2014iea}. Matching this determinant to the relative boundary
problem is an additional physical assumption. The geometric identity
\eqref{eq:intro-conifold-geometry} itself does not determine that
assignment.

These constructions give finite, absolutely normalized expressions for
$\cA$ at general squashing on the permitted geometric source families.
The gauge sectors have the mass and holonomy restrictions stated above,
and the conifold sources obey the relative-source constraint
\eqref{con:relative-source}. The dictionaries in the model sections
identify these families inside the larger space of microscopic
chemical potentials. On suitable subfamilies, the sphere matrix
integrals admit exact reductions to normalized Fredholm determinants.
They permit two kinds of comparison. Analytic spectral expressions can
be compared directly with the geometric answer, while evaluation of the
exact operators gives evidence independent of a proposed formula for
the finite constant.

For ADHM, two distinct source specializations reduce the completed
geometric character to combinations of the normalized ABJM character.
One is a correlated mass and Fayet--Iliopoulos family on which exact
squashing \cite{Minahan:2021pfv} and normalization identities
\cite{Thull:2022lif} give a deformed hyperbolic Fermi gas. The resulting
constant agrees with the spectral expression proposed in
\cite{Nosaka:2015iiw}. The other tunes the adjoint mass and gives a
squashing-dependent constant in agreement with the Airy proposal of
\cite{Bobev:2025ltz}. Its microscopic operator has an exact
circular-quiver description at odd integer $b^2>1$
\cite[Section~V.B]{Kubo:2025dot}. The geometric factorization holds for
continuous $b>1$ and agrees with the continuation proposed there.
Section~\ref{flat:QFT} gives the two source dictionaries and
comparisons. These agreements retain the conjectural WKB resummations
in the microscopic finite constants.

The two $V^{5,2}$ models provide complementary tests of this analytic
input. We obtain exact normalized microscopic operators at $b^2=2$
on the two-parameter families \eqref{v52:source-dictionary}. Their
geometric constants agree with the deformed-gas expressions of
\cite{Nosaka:2015iiw}. Numerical Fredholm calculations evaluate the same
normalized observables without assuming those expressions for $\cA$.
They test the free quotient and, in the fixed-locus model, distinguish
the enhanced determinant from the invariant and resolved alternatives.

The role of the sources is especially clear in $Q^{1,1,1}$. Independent
round-sphere quantum curves agree with $\cC,\cB$ at symmetric sources
for arbitrary $f$ \cite[footnote~21]{Hristov:2026zjh}, and on a
two-parameter source family at $f=1$ \cite[Eq.~(3.66)]{Hristov:2026zjh}.
The supported character, however, vanishes at symmetric sources, so
agreement there cannot distinguish the proposed spectra. We choose a
deformation that activates this contribution. The resulting normalized
numerical Fredholm calculation supports the enhanced value of $\cA$ over the
invariant and resolved alternatives. For the conifold, the round
quantum curve likewise tests the resolved curvature coefficients
\cite{Hristov:2026zjh}. A separate finite-squashing numerical comparison
supports the wrapped-hypermultiplet factor, including the half-canonical
shift, on the equal-flavor family with zero common topological source.

The localized contribution has a further consequence when the M-theory
circle becomes small. In the flavored theories, the circle decomposition
of the invariant character already contains one supported copy.
Adding the $f^2-1$ copies in \eqref{eq:intro-enhancement} gives a term
of order $f^2$ in $\cA$. It is independent of $N$ in the M-theory
limit, but enters the planar free energy when $N$ and $f$ grow at fixed
$N/f$. Reduction of a circle with a codimension-four fixed locus
produces D6-branes \cite{Benini:2009qs}. At fixed ratio of flavor number
to rank, their multiplicities compensate the extra powers of the string
coupling associated with worldsheet boundaries. The genus coefficients
therefore sum over boundary number.

The algebraic genus expansion follows by retaining the circle data before
taking the large-order limit. A finite cyclic projection can be written
as a sum of residues for the parent circle. At each charged-coordinate pole,
one direction disappears from both the tangent denominator and the
tangent--cotangent numerator. The remaining weights describe a reduced
threefold, while the position of the pole retains the equivariant lift
of the primitive circle line. Both are needed. For example, the two
ADHM chambers have the same affine tangent geometry but different
circle-line lifts. The exact ABJM decomposition and its large-order
determinant expansion were derived in
\cite[Section~4]{BenettiGenolini:2026kjy}. We carry out this construction
for the five variable-order families, including their supported sectors
and finite normalization. The conifold example has no variable-order
limit in the present analysis.

Write $\mathfrak k=k$ for the two free quotients and $\mathfrak k=f$
for the three flavored theories. At fixed squashing and geometric
sources in a regular reduction chamber, the determinant has the expansion
\begin{equation}
 \cA\sim\alpha_0\mathfrak k^2-\ell_A\log\mathfrak k
       +\alpha_1+\sum_{g\ge2}\alpha_g\mathfrak k^{2-2g} \,.
 \label{eq:intro-large-order}
\end{equation}
Taking $N,\mathfrak k\to\infty$ at fixed
$\lambda=N/\mathfrak k$ and expanding the Airy function gives the
complete algebraic strong-coupling free energy at every genus. The
determinant contributes $-\alpha_g$ to the coefficient $F_g$ of
$\mathfrak k^{2-2g}$ in $-\log Z_N^{\rm pert}$.
The shifted charge, Gaussian normalization and Airy fluctuations supply
its remaining terms, with $+\ell_A\log\mathfrak k$ kept separately.
Worldsheet exponential corrections are not determined by the
perturbative Airy function. For the flavored quadric, $\alpha_0$
determines analytically the planar constant previously extracted
numerically \cite{Geukens:2024zmt}. At genus one, the round ADHM result
reproduces the algebraic answer of the exact elliptic solution,
including its additive normalization \cite{Grassi:2014vwa}.

The higher-genus determinant coefficients have an intrinsic geometric
description. Let $Y=\mu_M^{-1}(\zeta_M)/\U(1)_M$ be a reduced
threefold chamber at a regular moment-map level. These noncompact
chambers are distinct from the compact internal Type IIA geometry.
The primitive circle defines a line bundle $L_M$ on $Y$, and the
order-$\mathfrak k$ quotient gives $L_M^{\otimes\mathfrak k}$ carrying
the Ramond--Ramond two-form flux. Its equivariant class retains the
circle lift found by the residues. With $T$ the retained torus, define
$\varrho=-2c_1^T(L_M)/c_1^T(TY)$. The supersymmetric canonical
linearization fixes $c_1^T(TY)=-Q$, with $Q=b+b^{-1}$, although the
canonical line is holomorphically trivial. We construct rational characteristic
insertions $\mathscr P_{g,n}(TY)$ of complex degree three and obtain
\begin{equation}
 \boxed{\begin{aligned}
 \alpha_g={}&2^{2g-2}\Gamma(2g-2)\zeta(2g-2)Q^{2-2g}
       \sum_{n=0}^{g}Q^{2n}
       \sum_Y\int_Y^T
         \varrho^{2-2g}\mathscr P_{g,n}(TY)\,,
       \qquad g\ge2 \,.
 \end{aligned}}
 \label{eq:intro-characteristic}
\end{equation}
Here $\int_Y^T$ denotes equivariant integration, and the sum includes
the chambers selected by the circle residues. The finite formula
\eqref{iia:Pclass} determines every insertion. Equivariant integration
also includes the limits in which isolated fixed points coalesce into
compact fixed curves. In the free $V^{5,2}$ quotient, the reduced
threefold is non-toric. Starting from
its geometry and RR flux \cite{Martelli:2009ga}, we determine the
equivariant circle line in the nonlinear charts and evaluate
\eqref{eq:intro-characteristic} at arbitrary genus.

At each genus the characteristic expression has a finite grading in
$Q^2$, with normalized tangent roots and RR weights held fixed. Its
lowest formal grade contains the universal Hodge factor of constant
maps \cite{Faber:1998gsw}, with the RR-weighted insertion
$\varrho^{2-2g}c_3^T(\Lambda^2TY)$, where
$c_3^T(\Lambda^2TY)=c_1^Tc_2^T-c_3^T$. This is distinct from the
Euler insertion in related equivariant constant-map constructions
\cite{Cassia:2025aus}. An M-theory sum over BPS particles gives the
same Hodge factor in protected Type IIA couplings
\cite{Gopakumar:1998ii}. The ABJM relation and finite grading were
established in \cite[Appendix~C]{BenettiGenolini:2026kjy}. Our
construction determines the intrinsic insertion at every grade and
evaluates it for the five families. The round-sphere answer combines
all grades. The characteristic insertion and its RR dependence
are fixed by the same spectrum that determines the M-theory
sphere constant.

The general localization and circle-reduction arguments are developed
in Sections~\ref{sec:localization} and~\ref{sec:IIA}. The model
calculations begin with the flat cone, where ABJM fixes the normalization
and ADHM gives a first singular-sector application. The quadric models
introduce a singular support and a non-toric circle
reduction, while $Q^{1,1,1}$ tests nontrivial normal bundles. The
conifold then tests the wrapped matter assignment. The appendices supply
the geometric constructions and
spectral calculations needed to follow these comparisons in detail.

\section{Sphere localization and singular spectra}
\label{sec:localization}

The perturbative sphere partition function separates two kinds of
geometric information. Equivariant characteristic integrals determine
its dependence on the M2-brane charge. A relative fluctuation determinant
determines the remaining constant and is sensitive to degrees of
freedom supported on singular strata. We use the relative localization
construction of \cite{BenettiGenolini:2026cyc,BenettiGenolini:2026kjy},
with the localized sectors specified below. Throughout, the Page charge,
boundary trivialization of the $C$-field and flat connection refer to
one fixed sector.

\subsection{Sources and microscopic normalization}
\label{sec:conventions}

On the unit-radius sphere, $b>0$ is the squashing parameter and
$Q=b+b^{-1}$. A chiral field with trial R-charge $R_a$ and real
mass $m_a$ has dimensionless chemical potential
$\Delta_a=R_a-2\ii m_a/Q$. For each superpotential monomial
$\mathcal O$, supersymmetry requires
\begin{equation}
 \sum_{a\in\mathcal O}\Delta_a=2\,,
 \label{eq:superpotential-convention}
\end{equation}
with multiplicities included. Its angular chemical potential is
$\pi\Delta_a$. This conversion also fixes our comparison with
the angular conventions in \cite{Hosseini:2026plr,Hosseini:2026kyx}.

The chiral determinant of gauge weight $\varpi$, evaluated on
the real Cartan scalar $\sigma$, is
\begin{equation}
 s_b\!\left(\frac{\ii Q}{2}(1-\Delta_a)-\varpi(\sigma)\right)\,.
 \label{eq:chiral}
\end{equation}
We use the reflection-normalized double sine of
\cite{Hama:2011ea},
\begin{equation}
 s_b(z)=\prod_{m,n\ge0}^{\zeta}
 \frac{mb+nb^{-1}+Q/2-\ii z}{mb+nb^{-1}+Q/2+\ii z}\,,
 \qquad s_b(0)=1\,,\qquad s_b(z)s_b(-z)=1\,.
 \label{eq:double-sine}
\end{equation}
The product is zeta regularized and its logarithm is continued
from $z=0$. The shift relations are
\begin{equation}
 \frac{s_b(z+\ii\omega/2)}{s_b(z-\ii\omega/2)}
 =\frac1{2\cosh(\pi\omega z)}\,,\qquad
 \omega\in\{b,b^{-1}\}\,.
 \label{eq:double-sine-shift}
\end{equation}
In the strip $|\operatorname{Im}z|<Q/2$,
\begin{equation}
 \log s_b(z)=\frac1\ii\int_0^\infty\frac{\rd t}{t}
 \left[\frac{\sin(2zt)}{2\sinh(bt)\sinh(t/b)}-\frac zt\right]\,.
 \label{eq:double-sine-integral}
\end{equation}
Every representation weight is retained, including the zero
weights of adjoint chiral multiplets.

For $\prod_v\U(N_v)_{k_v}$ the integration measure and classical
factor are
\begin{equation}
 \frac{\prod_{v,i}\rd\sigma_{v,i}}{\prod_vN_v!}
 \exp\!\bigg(\ii\pi\sum_{v,i}k_v\sigma_{v,i}^2+
                  2\pi\ii\sum_{v,i}\zeta_v\sigma_{v,i}\bigg)\,,
 \label{eq:measure}
\end{equation}
and the vector determinant is
\begin{equation}
 \prod_v\prod_{i<j}4\sinh(\pi b\sigma_{v,ij})
 \sinh(\pi b^{-1}\sigma_{v,ij})\,,
 \label{eq:vector}
\end{equation}
where $\sigma_{v,ij}=\sigma_{v,i}-\sigma_{v,j}$.
The Fayet--Iliopoulos parameters $\zeta_v$ encode topological
sources through $\zeta_v=\ii Q\Delta_{T,v}/2$.
Complexifying $\Delta_{T,v}$ allows for a real FI parameter.
We set optional background Chern--Simons counterterms to zero
relative to \eqref{eq:double-sine}, retaining regulator terms
required by the parity anomaly \cite{Closset:2012vp}.
This fixes the contact phases in all microscopic comparisons.

Our source families are induced by rotations of the Calabi--Yau
cone, including the geometric topological symmetries. For $f$
fundamental pairs we write
$\Delta_{q_a}=\Delta_q+\nu_a$,
$\Delta_{\widetilde q_a}=\Delta_{\widetilde q}-\nu_a$,
with $\sum_a\nu_a=0$, and set $\nu_a=0$.
The restriction is imposed separately in the two flavor families
of $Q^{1,1,1}$. The remaining geometric sources and permitted
FI parameters are retained. The conifold model also obeys the
relative-source constraint \eqref{con:relative-source}.
Real chambers free of spectral poles provide the initial
definition. We continue the integration contour along with the sources.

\subsection{The equivariant action and Page charge}
\label{sec:relative-action}

Let $X$ be the Calabi--Yau fourfold cone over a Sasaki--Einstein
space $Y_7$, normalized by $\operatorname{Ric}(Y_7)=6g_{Y_7}$.
The holomorphic four-form has R-charge two. In the geometric
Reeb normalization it has charge four \cite[Eq.~(3.13)]{Martelli:2006yb},
so Reeb weights are twice the R-charges. Near a sphere fixed point
the auxiliary twelve-dimensional filling $W$ has an external
complex two-plane and four internal tangent weights,
\begin{equation}
 \boldsymbol w_a=(b,b^{-1},v_{a,1},v_{a,2},v_{a,3},v_{a,4})\,,
 \qquad \sum_{I=1}^4v_{a,I}=-Q\,.
 \label{eq:six-weights}
\end{equation}
Here $a$ labels the internal fixed point, and a coordinate of geometric
R-charge $d$ has weight $-Qd/2$. The total weight is zero.
Geometric coordinate charges and charges of elementary quiver
fields will be related explicitly in each model.

The equivariant extension $\Phi^G$ of the four-form flux enters
the relative anomaly polynomial
\begin{equation}
 \Phi^{\rm anom}=\frac{\ii}{6}(\Phi^G)^3+
       \ii(2\pi\ell_p)^6\Phi^G\Phi^{X_8}\,,
 \qquad X_8=\frac{p_1^2-4p_2}{192}\,,
 \label{eq:anomaly}
\end{equation}
where $\ell_p$ is the Planck length, $p_j$ are integral-normalized
Pontryagin forms, and $\Phi^{X_8}$ is the equivariant extension of
$X_8$. The bulk and boundary terms of the two-derivative action
combine into a relative equivariant integral
\cite{BenettiGenolini:2026cyc}. We adopt its extension to the
curvature term in the form proposed in
\cite{BenettiGenolini:2026kjy},
\begin{equation}
 I_{\rm loc}=\frac1{(2\pi)^8\ell_p^9}
 \int_{\mathscr F}\frac{\Phi^{\rm anom}}{e_K(N\mathscr F)}\,.
 \label{eq:relative-action}
\end{equation}
The fixed set is $\mathscr F$, $K$ generates the equivariant
action, and $e_K(N\mathscr F)$ is its normal Euler class.
The higher-derivative completion and its relative boundary terms
are part of this physical prescription.

We work in the common-flux sector
$\mu=\ii(\Phi^G)_0|_a/\ell_p^3$, holding exceptional-cycle fluxes
and torsion fixed. This continuous relative flux is conjugate
to the integer Page charge $N$, identified with the microscopic
rank. Compact fluxes instead obey \cite{Witten:1996md}
\begin{equation}
 \left[\frac{G_4}{(2\pi\ell_p)^3}\right]-\frac{p_1}{4}
       \in H^4(\,\cdot\,,\mathbb Z) \, .
 \label{eq:compact-flux}
\end{equation}
Curvature shifts enter the coefficient of
$\mu$, while the charge conjugate to $\mu$ remains the integer $N$.

Write $e_j(\boldsymbol v_a)$ for the degree-$j$ elementary
symmetric polynomial in the four internal weights, with $e_0=1$.
The fixed-point contribution to \eqref{eq:relative-action} is
\begin{equation}
 I_a=-\frac{\mu^3}{24\pi^2e_4}
 +\frac{\mu}{192e_4}
 \left[\left(\sum_\alpha w_{a,\alpha}^2\right)^2
       -4\sum_{\alpha<\beta}w_{a,\alpha}^2w_{a,\beta}^2\right]\,.
 \label{eq:action-fixed-point}
\end{equation}
In particular, the Euler class contributes
$(2\pi)^{-6}\prod_\alpha w_{a,\alpha}$.
For total first Chern class zero,
$p_1=-2c_2$ and $p_2=c_2^2+2c_4$, so that
$p_1^2-4p_2=-8c_4$. Splitting the two external directions gives
\begin{equation}
 c_4(\boldsymbol w_a)=e_4+Qe_3+e_2\,.
 \label{eq:chern-splitting}
\end{equation}
Define
\begin{equation}
 I_j=\sum_a\frac{e_j(\boldsymbol v_a)}{e_4(\boldsymbol v_a)}\,.
 \label{eq:characteristic-integrals}
\end{equation}
Orbifold factors belong to the integration measure in this sum.
For a fixed component of positive dimension the summand is its
characteristic integral divided by the normal Euler class.
For a local complete intersection, the same notation uses
the intrinsic virtual Chern classes and the Gysin integration
measure. If its internal ambient weights are $v_i$ and
its equation weights are $v_A$, these are
\begin{equation}
 c(T_X^{\rm vir})=\frac{\prod_i(1+v_i)}{\prod_A(1+v_A)}\,,
 \qquad e_{\rm Gysin}=\frac{\prod_i v_i}{\prod_Av_A}\,,
 \qquad I_j=\sum_a\frac{c_j(T_X^{\rm vir})|_a}
                              {e_{{\rm Gysin},a}}\,.
 \label{eq:virtual-characteristic-integrals}
\end{equation}
The Gysin Euler factor is not generally the virtual class
$c_4$ at a singular point. This distinction will be
essential for the quadric.
Since the grand potential contains $-I_{\rm loc}$, its cubic and
linear coefficients are
\begin{equation}
 \boxed{\displaystyle
 \cC=\frac{I_0}{8\pi^2}\,,\qquad
 \cB_{\rm char}=\frac{I_4+QI_3+I_2}{24}\,.}
 \label{eq:CB-characteristic}
\end{equation}
An isolated orbifold charge absent from the selected tangent
class must be added to $\cB_{\rm char}$. We include it for ABJM
and the free quadric quotient. Curvature supported on a resolved
extended singularity is already included in the integral.

\subsection{The determinant and the fixed-charge transform}
\label{sec:determinant}\label{sec:fixed-charge}

The one-loop input is the relative Dolbeault index
\cite{BenettiGenolini:2026kjy}
\begin{equation}
 H(t)=\Ind^{\rm rel}_{2\pi tK}
       [\bar\partial\otimes(TW-T^*W)]\,.
 \label{eq:relative-character}
\end{equation}
At a smooth point, cancellation of the Todd numerators against
the Euler class gives
\begin{equation}
 h(\boldsymbol w;t)=
 \frac{\sum_{\alpha=1}^{6}(\e^{tw_\alpha}-\e^{-tw_\alpha})}
      {\prod_{\alpha=1}^{6}(1-\e^{-tw_\alpha})}\,.
 \label{eq:smooth-character}
\end{equation}
For a finite group $\Gamma$, let $\chi_\alpha(g)$ be its
coordinate-function character and $q_\alpha=\e^{-tw_\alpha}$.
Acting on the numerator as well as the denominator, the
projection gives
\begin{equation}
 H_{\rm inv}(t)=\frac1{|\Gamma|}\sum_{g\in\Gamma}
 \frac{\sum_\alpha[
       \chi_\alpha(g)^{-1}q_\alpha^{-1}-\chi_\alpha(g)q_\alpha]}
      {\prod_\alpha[1-\chi_\alpha(g)q_\alpha]}\,.
 \label{eq:molien}
\end{equation}
The determinant is fixed by
\begin{equation}
 \mathscr D[H]=\zeta_H'(0)\,,\qquad
 \zeta_H(s)=\frac1{\Gamma(s)}
       \int_0^\infty t^{s-1}H(t)\,\rd t\,,
 \qquad \cA=\mathscr D[H]\,.
 \label{eq:determinant-functional}
\end{equation}
Here $\Gamma(s)$ is the Euler gamma function. The rational
character is combined and polarized into decaying spectral
terms before meromorphic continuation to $s=0$. Thus
$H=\sum_{\lambda\ne0}d_\lambda\e^{-t\lambda}$ contributes
$\prod_{\lambda\ne0}\lambda^{-d_\lambda}$, with no extra
square root. Zero eigenvalues are omitted before continuation.
The sphere sector adopts the relative determinant prescription
and zero-mode measure of \cite{BenettiGenolini:2026kjy}, with no
additional unpaired boundary determinant. Its realization as a
physical boundary problem remains an input.

Since the sum of the six weights vanishes, the tangent--cotangent
numerator starts at order $t^3$, and inversion of
the weights makes the character odd. Pairing inverse group
elements preserves this property. The supported characters
below have the same parity. Consequently
\begin{equation}
 H(t)=h_{-3}t^{-3}+h_{-1}t^{-1}+O(t)\,,\qquad \zeta_H(0)=0\,.
 \label{eq:heat-expansion}
\end{equation}
A convergent integral with the finite normalization manifest is
\begin{align}
 \mathscr D[H]={}&
 \int_0^T\frac{\rd t}{t}
       \left(H(t)-\frac{h_{-3}}{t^3}-\frac{h_{-1}}t\right)
 +\int_T^\infty\frac{H(t)}t\,\rd t
 -\frac{h_{-3}}{3T^3}-\frac{h_{-1}}T\,.
 \label{eq:subtracted-determinant}
\end{align}
The last two terms are the analytically continued integrals of
the subtractions. Their endpoint derivatives cancel those of
the first two terms, for every $T>0$. A positive common
rescaling by $r$ obeys
\begin{equation}
 \zeta_{H(r\,\cdot)}(s)=r^{-s}\zeta_H(s)\,,\qquad
 \mathscr D[H(r\,\cdot)]
       =\mathscr D[H]-\zeta_H(0)\log r\,.
 \label{geom:scale-invariance}
\end{equation}
The complete sphere constant is scale invariant. Individual
reduced kernels need not be, and their scale logarithms will
contribute to the genus-one normalization.

We normalize the Barnes functions by
\begin{align}
 \zeta_r(s,z\mid\boldsymbol\Omega)
   &=\sum_{\boldsymbol n\ge0}
                (z+\boldsymbol n\cdot\boldsymbol\Omega)^{-s}\,,
 &G_r(z\mid\boldsymbol\Omega)
   &=\left.\partial_s\zeta_r(s,z\mid\boldsymbol\Omega)\right|_{s=0}\,,
 \label{eq:Barnes}\\
 \log S_r(z\mid\boldsymbol\Omega)
   &=(-1)^rG_r(|\boldsymbol\Omega|-z\mid\boldsymbol\Omega)
                       -G_r(z\mid\boldsymbol\Omega)\,.
 \label{eq:multiple-sine}
\end{align}
We initially take $\Omega_j>0$, $\operatorname{Re}s>r$ and $z>0$,
and write $|\boldsymbol\Omega|=\sum_j\Omega_j$. The sine logarithm is
defined for $0<z<|\boldsymbol\Omega|$ and continued as the
displayed Barnes difference \cite{Narukawa:2003ltf}.
No independent polynomial or phase is added. Negative periods
are polarized by
$(1-\e^{wt})^{-1}=-\e^{-wt}(1-\e^{-wt})^{-1}$ before
continuation. Spectral zeros are removed at the level of the
combined character, with the finite limit taken afterwards.

For a cyclic projection of order $\kappa$, suppose the positive
oscillator periods $a_j$ have integer charges $\gamma_j$, and
the numerator $\e^{-zt}$ has charge $\ell$. Set
$L_j=\kappa/\gcd(\kappa,\gamma_j)$, including $L_j=1$ for
a neutral direction. Then
\begin{equation}
 \frac1\kappa\sum_{\omega^\kappa=1}
 \frac{\omega^\ell\e^{-zt}}
      {\prod_j(1-\omega^{\gamma_j}\e^{-a_jt})}
 =
 \sum_{\substack{0\le v_j<L_j\\
       \ell+\sum_j\gamma_jv_j\equiv0\ ({\rm mod}\ \kappa)}}
 \frac{\e^{-(z+\sum_jv_ja_j)t}}
      {\prod_j(1-\e^{-L_ja_jt})}\,.
 \label{eq:finite-projection}
\end{equation}
Indeed, write every oscillator occupation as $L_jm_j+v_j$.
The group average imposes the displayed congruence, and the
$m_j$ sums give the new periods. This proves the normalization
of the finite sum. Reflection then pairs its towers through
\begin{equation}
 \mathscr D\!\left[
 \frac{\e^{-zt}-(-1)^r\e^{-(|\boldsymbol\Omega|-z)t}}
      {\prod_j(1-\e^{-\Omega_jt})}\right]
       =-\log S_r(z\mid\boldsymbol\Omega)\,.
 \label{eq:finite-sine-pair}
\end{equation}
The multiple-sine formulas in the model sections follow by
these two identities, with their congruences and reflected
arguments stated explicitly.

The grand potential and its fixed-charge transform are
\begin{equation}
 J^{\rm pert}(\mu)=\frac{\cC}{3}\mu^3+\cB\mu+\cA\,,\qquad
 Z_N^{\rm pert}=\int_{\Gamma_{\rm Ai}}\frac{\rd\mu}{2\pi\ii}
                 \e^{J^{\rm pert}(\mu)-N\mu}\,.
 \label{eq:fixed-charge}
\end{equation}
The Airy contour runs from $\arg(\cC^{1/3}\mu)=-\pi/3$
to $\pi/3$ through the decaying saddle, with the positive
cube root when $\cC>0$. Changing variable to
$t=\cC^{1/3}\mu$ gives
\begin{equation}
 \boxed{\displaystyle
 Z_N^{\rm pert}=\e^{\cA}\cC^{-1/3}
          \Ai\!\left[\cC^{-1/3}(N-\cB)\right]\,.}
 \label{eq:Airy}
\end{equation}
The normalized measure, absence of a quadratic term, and
charge independence of the determinant are part of the
prescription. In a microscopic spectral realization, the
localization integral with the measure \eqref{eq:measure}
and contact terms of Section~\ref{sec:conventions} fixes each
$Z_N$. We use $Z_0=1$ and
$\Xi(\e^\mu)=\sum_{N\ge0}\e^{N\mu}Z_N$.
A regrading $Z_N\mapsto\e^{aN+c}Z_N$ gives
\begin{equation}
 J^{\rm pert}(\mu)\mapsto J^{\rm pert}(\mu+a)+c
 =\frac{\cC}{3}\mu^3+\cC a\mu^2
   +(\cB+\cC a^2)\mu+\cA+\cB a+\frac{\cC a^3}{3}+c\,.
 \label{eq:normalization-change}
\end{equation}
We keep this normalization fixed when matching spectral
curves and matrix integrals.

\subsection{Resolved geometry and localized degrees of freedom}
\label{sec:ADE}\label{sec:localized-sectors}

Two singularity types enter our examples. A transverse
$A_{f-1}$ surface singularity carries the root states of
an enhanced gauge algebra. A conifold threefold singularity
carries a primitive wrapped-M2 hypermultiplet. Their distinct
exceptional normal bundles, and the dimensions of the
supports on which the resulting fields propagate, determine
different index structures.

The invariant covering class must first be distinguished
from the intrinsic tangent class. For a complete intersection
with coordinate-function characters $x_i$ and equation
characters $y_A$, the Koszul and cotangent resolutions give
\begin{equation}
 H_{\rm vir}=
 \frac{\prod_A(1-y_A)}
 {(1-q_1)(1-q_2)\prod_i(1-x_i)}
 \left[\sum_{j=1}^2(q_j^{-1}-q_j)
 +\sum_i(x_i^{-1}-x_i)-\sum_A(y_A^{-1}-y_A)\right]\,,
 \label{eq:LCI}
\end{equation}
where $q_1=\e^{-bt}$ and $q_2=\e^{-t/b}$.
The normal-line subtraction in the numerator is essential, since
the Hilbert series alone does not determine the tangent
index. The same virtual tangent class determines the
curvature integral in \eqref{eq:CB-characteristic}.

\subsubsection{Serre parity of the supported complex}
\label{geom:Serre}

Let $Z$ be a Gorenstein complete intersection of complex
dimension $d=n-c$. Its Hilbert character and dualizing
character are
\begin{equation}
 F_Z=\frac{\prod_{A=1}^c(1-y_A)}
          {\prod_{i=1}^n(1-x_i)}\,,\qquad
 \kappa_Z=\frac{\prod_i x_i}{\prod_A y_A}\,.
 \label{eq:Serre-data}
\end{equation}
An equivariantly nontrivial $\kappa_Z$ can accompany a
holomorphically trivial canonical line. Inverting the
characters in each Koszul factor proves
\begin{equation}
 F_Z(x^{-1},y^{-1})=(-1)^d\kappa_ZF_Z(x,y)\,.
 \label{geom:Serre-Hilbert}
\end{equation}
It follows, with the canonical insertion inverted at the
same time, that
\begin{equation}
 [(1-(-1)^d\kappa_Z)F_Z](x^{-1},y^{-1})
       =-[ (1-(-1)^d\kappa_Z)F_Z](x,y)\,.
 \label{eq:Serre-odd}
\end{equation}
Thus $\Ind^{\rm rel}_Z(\cO_Z-(-1)^dK_Z)$ is odd.
For a chosen equivariant square root,
\begin{equation}
 [\kappa_Z^{1/2}F_Z](x^{-1},y^{-1})
       =(-1)^d\kappa_Z^{1/2}F_Z(x,y)\,.
 \label{geom:Serre-halfcanonical}
\end{equation}
These rational identities hold on each chart and after summing
over all fixed points, with the relative boundary and
zero-mode prescription kept fixed.

An ADE support, including the external two-plane, has
complex dimension four and hence the class $\cO_F-K_F$.
For the conifold singular line the full support
$\mathscr F=\mathbb C^2_{\rm ext}\times\mathbb C_z$
has dimension three. Its geometric class is
$\cO_{\mathscr F}+K_{\mathscr F}$, and a half-canonical
odd class is possible. Serre duality fixes these parities, while
the multiplicity of a physical half-canonical sector is
additional information.

\subsubsection{The Cartan telescope and its adjoint completion}

Let $q_+,q_-$ be the transverse characters of an
$A_{f-1}$ singularity and $\eta=q_+q_-$. The charts of
its minimal resolution have
\begin{equation}
 q_{+,j}=q_+^{f-j}q_-^{-j}\,,\qquad
 q_{-,j}=q_+^{-(f-j-1)}q_-^{j+1}\,,\qquad 0\le j<f\,.
 \label{eq:ADE-charts}
\end{equation}
Each pair has product $\eta$ and satisfies $q_{-,j}=q_{+,j+1}^{-1}$.
Writing $h_0(p,q)=[(1-p)(1-q)]^{-1}$ gives the telescope
\begin{align}
 h_0(q_{+,j},q_{-,j})
 &=\frac1{1-\eta}
   \left(\frac1{1-q_{+,j}}-\frac1{1-q_{+,j+1}}\right)\,,\notag\\
 \sum_{j=0}^{f-1}h_0(q_{+,j},q_{-,j})
 &=\frac{1-\eta^f}{(1-q_+^f)(1-q_-^f)(1-\eta)}
   =\frac1f\sum_{\omega^f=1}
                 h_0(\omega q_+,\omega^{-1}q_-)\,.
 \label{eq:ADE-hilbert}
\end{align}
For the normal tangent numerator, $pq=\eta$ implies
\begin{equation}
 (p^{-1}-p+q^{-1}-q)h_0(p,q)
       =(\eta^{-1}-\eta)h_0(p,q)+1-\eta^{-1}\,.
 \label{eq:ADE-normal}
\end{equation}
The first term agrees in the resolved and invariant
descriptions by \eqref{eq:ADE-hilbert}, whereas the last term
occurs $f$ times in the resolved sum and once in the
projection. Tangential terms multiply the common Hilbert
character. Adjunction identifies $\eta^{-1}$ with
$\kappa_F$ and therefore proves
\begin{equation}
 H_{\rm res}-H_{\rm inv}=(f-1)H_F\,,\qquad
 H_F=\Ind_F^{\rm rel}
       [\bar\partial_F\otimes(\cO_F-K_F)]\,.
 \label{eq:ADE-Cartan}
\end{equation}
For a singular support $K_F$ is the invertible dualizing
sheaf and its tangent data are intrinsic virtual classes.

The same calculation controls the localized curvature.
Let $u_\pm$ be the normal weights, $s=u_++u_-$, and
$E_j$ their product on chart $j$. Denote the tangential
Euler and Pontryagin weight polynomials by
$e_F,p_{1,F},p_{2,F}$. Using
$p_1=p_{1,F}+s^2-2E_j$ and
$p_2=p_{2,F}+p_{1,F}(s^2-2E_j)+E_j^2$, one obtains
\begin{equation}
 \frac{X_8^{\rm wt}}{e_FE_j}
 =\frac{(p_{1,F}-s^2)^2-4p_{2,F}}{192e_FE_j}
       +\frac{p_{1,F}-s^2}{48e_F}\,,\qquad
 \sum_j\frac1{E_j}=\frac1{fu_+u_-}\,.
 \label{eq:ADE-curvature}
\end{equation}
The second equality follows from the leading homogeneous term of
\eqref{eq:ADE-hilbert}. The excess over $1/f$ of the
cover is consequently
$(f-f^{-1})(p_{1,F}-s^2)/(48e_F)$, including the
normal-bundle term $-s^2$. Its contribution to $\cB$
has the sign prescribed by $J=-I_{\rm loc}+\cA$.

The exceptional curves have intersection matrix minus
the $A_{f-1}$ Cartan matrix. Consecutive chains and their
opposite orientations give $f(f-1)$ roots, and wrapped
M2-branes on them supply the familiar seven-dimensional
$\mathfrak{su}(f)$ enhancement
\cite{Anderson:2006pb}. We follow the localized-complex proposal in \cite{Hosseini:2026kyx}
and assign $H_F$ to each adjoint generator. The enhanced character is then
\begin{equation}
 \boxed{\displaystyle
 H_{\rm enh}=H_{\rm inv}+(f^2-1)H_F
            =H_{\rm res}+f(f-1)H_F\,.}
 \label{eq:ADE-enhancement}
\end{equation}
This assignment uses trivial adjoint holonomy, vanishing
independent localized masses, and common relative boundary
conditions for Cartan and root states. The exact
resolution identity \eqref{eq:ADE-Cartan} fixes the
Cartan contribution. The physical adjoint completion is
tested by the sphere comparisons below.

The global resolution is a separate geometric question.
In $Q^{1,1,1}$ the transverse resolutions glue to a
smooth crepant fourfold (Appendix~\ref{geom:q111-global}). In the flavored quadric they
give a crepant partial resolution with residual ordinary
double points (Appendix~\ref{v52:geometry-appendix}).

\subsubsection{The conifold hypermultiplet}
\label{sec:conifold-sector}

The small resolution of the conifold is
$\operatorname{Tot}[\cO_{\mathbb P^1}(-1)^{\oplus2}]$.
Its exceptional curve $E\simeq\mathbb P^1$ is rigid because
$H^0(E,\cO(-1)^{\oplus2})=0$. A primitive M2-brane
wrapped on this holomorphic curve is a calibrated BPS particle,
with mass $T_{\mathrm{M2}}\operatorname{Area}(E)$ and electric
charge determined by the coupling to $C_3$. It becomes massless
at the conifold contraction \cite[Section~2.2]{Witten:1996qb}.
In the transverse Calabi--Yau threefold problem the particle
preserves four of the eight real supercharges. Quantizing the
four universal fermionic zero modes gives the four-state short
multiplet at fixed M2 charge \cite[Section~2.4]{Witten:1996qb}.
The rigidity and genus zero of $E$ leave no additional internal
deformation or one-form modes \cite[Section~4]{Gopakumar:1998jq}.
The oppositely oriented wrapping supplies the charge-conjugate
states, completing one charged five-dimensional hypermultiplet.

\begin{figure}[htbp]
\centering
\noindent\begin{tikzpicture}[x=1cm,y=1cm,
  font=\fontsize{9}{11}\selectfont,
  line cap=round,line join=round,
  gmBoundary/.style={draw=black!75,line width=.7pt},
  gmExceptional/.style={draw=gmExceptionalColour,line width=1.2pt},
  gmSection/.style={draw=black!35,densely dashed,line width=.45pt},
  gmLabel/.style={inner sep=1.5pt},
  gmSmall/.style={font=\fontsize{9}{10.5}\selectfont},
  gmLatticePoint/.style={circle,inner sep=0pt,minimum size=3.4pt,
                        draw=black!85,fill=black!85,line width=.3pt},
  gmExceptionalPoint/.style={gmLatticePoint,
                        draw=gmExceptionalColour,fill=gmExceptionalColour}]
\definecolor{gmExceptionalColour}{HTML}{009E73}
\path[use as bounding box] (0,0) rectangle (15.8,6.65);

\draw[black!16,line width=.45pt] (7.9,.24)--(7.9,6.51);
\node[font=\fontsize{9}{11}\selectfont\bfseries] at (3.85,6.39)
  {(a) $A_3$ surface: divisorial resolution};
\node[font=\fontsize{9}{11}\selectfont\bfseries] at (11.85,6.39)
  {(b) Conifold threefold: small resolution};
\node[gmSmall] at (3.85,5.89)
  {$v_i=(i-2,1)\in\mathbb Z^2$,\quad $i=0,\ldots,4$};
\node[gmSmall] at (11.85,5.89)
  {Height-one section of the threefold fan};

\coordinate (gmO) at (3.85,2.20);
\foreach \i in {0,...,4}{
  \coordinate (gmV\i) at ({1.05+1.40*\i},5.00);
}
\path[fill=black!4] (gmO)--(gmV0)--(gmV1)--cycle;
\path[fill=black!8] (gmO)--(gmV1)--(gmV2)--cycle;
\path[fill=black!4] (gmO)--(gmV2)--(gmV3)--cycle;
\path[fill=black!8] (gmO)--(gmV3)--(gmV4)--cycle;
\draw[gmSection] (.63,5.00)--(7.06,5.00);
\draw[gmBoundary] (gmV0)--(gmO)--(gmV4);
\foreach \i in {1,2,3}{\draw[gmExceptional] (gmO)--(gmV\i);}
\foreach \i in {0,4}{\node[gmLatticePoint] at (gmV\i) {};}
\foreach \i in {1,2,3}{\node[gmExceptionalPoint] at (gmV\i) {};}
\foreach \i in {0,...,4}{
  \node[gmLabel,above=5pt] at (gmV\i) {$v_{\i}$};
}
\node[gmLatticePoint,minimum size=3pt] at (gmO) {};
\node[gmLabel,below=4pt] at (gmO) {$0$};

\coordinate (gmW1) at (10.45,2.20);
\coordinate (gmW2) at (13.25,2.20);
\coordinate (gmW3) at (13.25,5.00);
\coordinate (gmW4) at (10.45,5.00);
\path[fill=black!4] (gmW1)--(gmW2)--(gmW3)--cycle;
\path[fill=black!8] (gmW1)--(gmW3)--(gmW4)--cycle;
\draw[gmBoundary] (gmW1)--(gmW2)--(gmW3)--(gmW4)--cycle;
\draw[gmExceptional] (gmW1)--(gmW3);
\foreach \i in {1,...,4}{\node[gmLatticePoint] at (gmW\i) {};}
\node[gmLabel,gmSmall,anchor=south east] at (10.43,5.12)
  {$w_4=(0,1,1)$};
\node[gmLabel,gmSmall,anchor=south west] at (13.27,5.12)
  {$w_3=(1,1,1)$};
\node[gmLabel,gmSmall,anchor=north east] at (10.43,2.08)
  {$w_1=(0,0,1)$};
\node[gmLabel,gmSmall,anchor=north west] at (13.27,2.08)
  {$w_2=(1,0,1)$};

\node[gmSmall] at (3.85,1.43)
  {$E_i=V(\mathbb R_{\geq0}v_i)\simeq\mathbb P^1$,\quad $i=1,2,3$};
\node[gmSmall] at (11.85,1.43)
  {$E=V(\langle w_1,w_3\rangle)\simeq\mathbb P^1$};
\node at (3.85,.94) {$v_{i-1}+v_{i+1}=2v_i$};
\node at (11.85,.94) {$w_2+w_4=w_1+w_3$};
\node[gmSmall] at (3.85,.43)
  {Normal line: $\mathcal O_{\mathbb P^1}(-2)$};
\node[gmSmall] at (11.85,.43)
  {Normal bundle: $\mathcal O_{\mathbb P^1}(-1)^{\oplus2}$};
\end{tikzpicture}%
\caption{Toric data of the two transverse resolutions.
(a) The $A_3$ surface fan, truncated at height one, describes a
normal slice over a smooth point of the singular support. Its three
interior rays (green) give exceptional divisors $E_i\simeq\mathbb P^1$,
with intersection matrix minus the $A_3$ Cartan matrix.
(b) The height-one section of the conifold fan is a unit square.
Its diagonal specifies two smooth three-dimensional cones and
corresponds to the compact curve $E$ in a small resolution.
Here $V(\sigma)$ denotes the toric orbit closure associated with a
cone $\sigma$. The displayed primitive relations determine the
normal bundles. Consecutive classes $E_a+\cdots+E_{b-1}$,
$1\leq a<b\leq4$, give the six positive $A_3$ roots; the
conifold has one primitive compact curve class. Coordinates in
both panels are lattice coordinates.}
\label{geom:localized-sectors}
\end{figure}
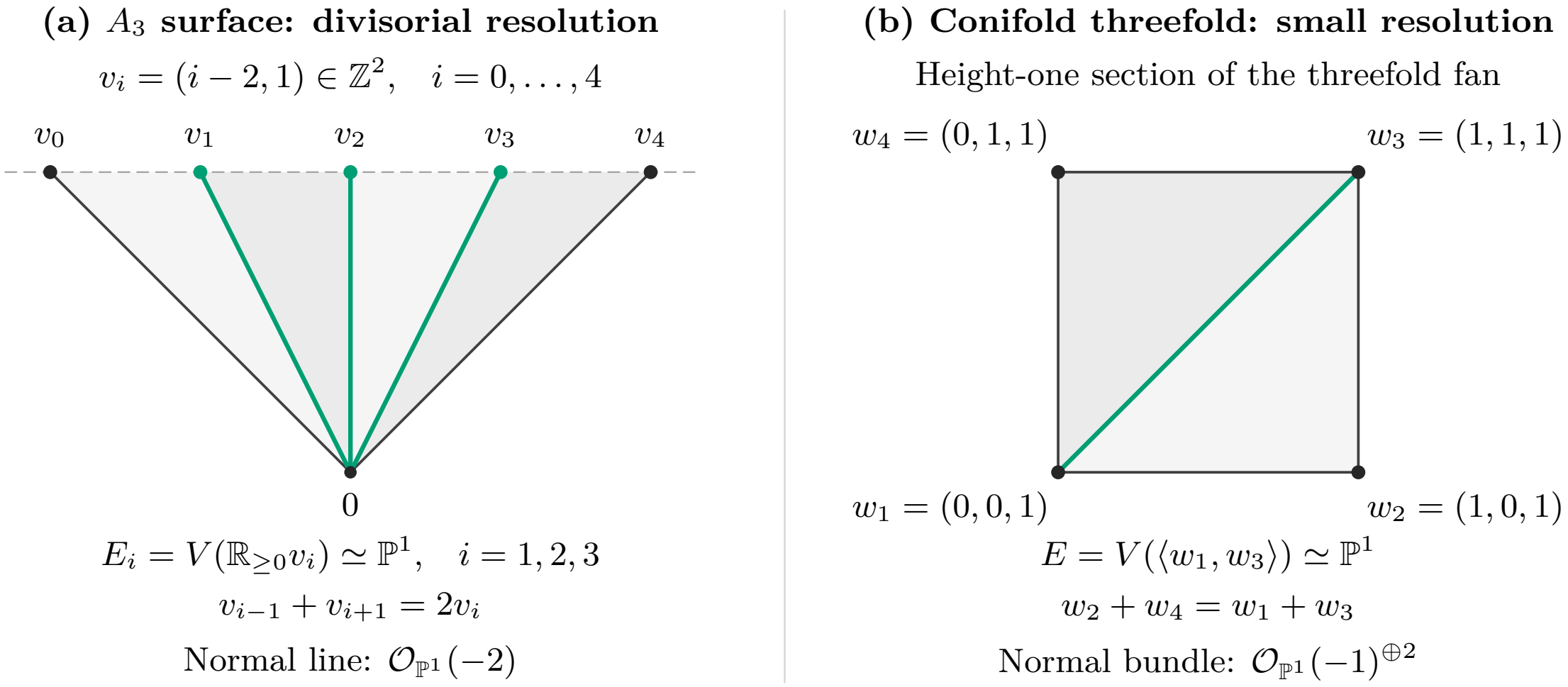

In the product with $\mathbb C_z$, the normal bundle acquires
a trivial summand. Its sections translate $E$ along the
singular line. This motion is part of the propagation of the
five-dimensional field on $\mathbb R^{1,2}\times\mathbb C_z$
in the local flat-space description. It adds no discrete
internal multiplicity. In the near-horizon geometry the field
lives on $\mathrm{AdS}_4\times S^1$, whose supersymmetric
background is considered in Section~\ref{con:constant}.
Figure~\ref{geom:localized-sectors} displays the
exceptional geometry in comparison with the ADE chain.

On the relative filling, the intrinsic and resolved characters
satisfy the exact identity
\begin{equation}
 H_{\rm res}-H_{\rm vir}
       =\Ind_{\mathscr F}^{\rm rel}
                  (\cO_{\mathscr F}+K_{\mathscr F})\,,
 \qquad \mathscr F=\mathbb C^2_{\rm ext}\times\mathbb C_z\,.
 \label{eq:conifold-geometric-class}
\end{equation}
The two-chart derivation in Appendix~\ref{con:app-character}
uses both the intrinsic normal subtraction and the
resolved tangent numerator. To include the wrapped particle,
we assign the relative matter class $-2K_{\mathscr F}^{1/2}$,
motivated by the spinorial complex of five-dimensional
hypermultiplet localization. The completed supported class is
\begin{equation}
 \cO_{\mathscr F}+K_{\mathscr F}-2K_{\mathscr F}^{1/2}\,.
 \label{eq:conifold-relative-class}
\end{equation}
The square root specifies the equivariant spin and R-symmetry
lift. Its weight, the relative sign and the factor of two follow
from matching the two reflected towers of a full matter
determinant \cite{Imamura:2012efi}, as explained in
Section~\ref{con:constant}. The supersymmetric cap underlying
this matching is described in Appendix~\ref{con:app-cap}.

The localized adjoint and hypermultiplet complexes are
physical inputs to the relative prescription. Deriving
their complete gauge-fixed eleven-dimensional realization,
including the boundary condition and zero-mode measures,
remains an open problem. The geometric identities used
to construct them are exact, and their finite-squashing
determinants admit the microscopic tests described below.
\FloatBarrier

\section{From the sphere determinant to Type IIA}
\label{sec:IIA}

The circle action that defines a cyclic quotient also organizes
the large-order expansion of its determinant. Promoting the
finite group to its parent circle removes one complex direction
from the tangent character. The residues identify a collection
of reduced threefold chambers, together with the line bundle
carrying the Ramond--Ramond flux. This gives both an efficient
calculation of the sphere genus coefficients and a geometric
interpretation of their constant terms.

For ABJM the circle reduction and its constant-map relation were
derived in \cite[Section~4 and Appendix~C]{BenettiGenolini:2026kjy}.
We use that construction in a form applicable to all five
families with a variable quotient or flavor order. We express the full
finite refinement through explicit characteristic
insertions. The model sections determine the reduced chambers,
their RR line bundles and the additional localized contributions.

\subsection{The complete perturbative genus expansion}
\label{sec:genus}

Let $\mathfrak k$ denote $k$ in the free quotients and $f$ in
the flavored theories. At fixed geometric sources, the
coefficients have the form
\begin{equation}
 \cC=\frac{C_0}{\mathfrak k}\,,\qquad
 \cB=B_0\mathfrak k+\frac{B_1}{\mathfrak k}\,,\qquad
 \cA\sim\alpha_0\mathfrak k^2-\ell_A\log\mathfrak k
            +\alpha_1+\sum_{g\ge2}\alpha_g\mathfrak k^{2-2g}\,.
 \label{iia:input}
\end{equation}
The quantities on the right depend on $b$ and the geometric
sources, but not on $\mathfrak k$. Set
$\lambda=N/\mathfrak k$ and $L=\lambda-B_0$.
We take $\mathfrak k\to\infty$ at fixed $\lambda$, in a
chamber with $C_0,L>0$, and retain the algebraic
strong-coupling expansion. Worldsheet exponential terms
can survive the fixed-$\lambda$ limit, but they are outside
this perturbative strong-coupling sector.

To keep the Airy fluctuations explicit, define
\begin{equation}
 U_m=\frac{(6m)!}{576^m(3m)!(2m)!}\,,\quad U_0=1\,,\qquad
 \chi_j=\sum_{r=1}^j\frac{(-1)^{j+r}}r
       \sum_{\substack{m_1+\cdots+m_r=j\\m_i\ge1}}
                         \prod_{i=1}^rU_{m_i}\,.
 \label{iia:chi}
\end{equation}
These finite factorial sums give the first values
$\chi_1=5/48$, $\chi_2=-5/64$ and
$\chi_3=1105/9216$. Indeed, the decaying Airy expansion
\begin{equation}
 \Ai(x)\sim\frac{\e^{-2x^{3/2}/3}}{2\sqrt\pi\,x^{1/4}}
       \sum_{m\ge0}(-1)^mU_mx^{-3m/2}
 \label{iia:Airy-series}
\end{equation}
gives \eqref{iia:chi} by the ordinary logarithmic series.
With $\varepsilon=\mathfrak k^{-2}$, substitution into
\eqref{eq:Airy} yields
\begin{align}
 F^{\rm pert}=-\log Z_N^{\rm pert}
 \sim{}&-\cA+
 \frac{2(L-B_1\varepsilon)^{3/2}}{3\sqrt{C_0}\,\varepsilon}
 +\frac14\log[C_0(L-B_1\varepsilon)]+\log(2\sqrt\pi)
 \notag\\
 &+\sum_{j\ge1}\chi_j C_0^{j/2}\varepsilon^j
                         (L-B_1\varepsilon)^{-3j/2}\,.
 \label{iia:Airy-substitution}
\end{align}
The factors of $\mathfrak k$ in the Gaussian logarithm
cancel between $\log\cC$ and $\log(N-\cB)$.
The surviving $\log\mathfrak k$ comes from the determinant.
Writing
\begin{equation}
 F^{\rm pert}\sim
   \mathfrak k^2F_0+\ell_A\log\mathfrak k+F_1
       +\sum_{g\ge2}\mathfrak k^{2-2g}F_g\,,
 \label{iia:genus-expansion}
\end{equation}
one finds
\begin{align}
 \Aboxed{F_0 &= \frac{2L^{3/2}}{3\sqrt{C_0}}-\alpha_0\,,}
 \label{iia:F0}\\
 \Aboxed{F_1 &= -\frac{B_1\sqrt L}{\sqrt{C_0}}
       -\alpha_1+\frac14\log(C_0L)+\log(2\sqrt\pi)\,.}
 \label{iia:F1}
\end{align}
At every $g\ge2$ the complete answer is
\begin{equation}
 \boxed{\begin{aligned}
 F_g={}&-\alpha_g+
 \frac{2}{3\sqrt{C_0}}\binom{3/2}{g}
                      (-B_1)^g L^{3/2-g}
 -\frac{B_1^{g-1}}{4(g-1)L^{g-1}}\\
 &+\sum_{j=1}^{g-1}\chi_j C_0^{j/2} B_1^{g-1-j}
   \frac{(3j/2)_{g-1-j}}{(g-1-j)!}\,
                      L^{1-g-j/2}\,.
 \end{aligned}}
 \label{iia:Fg}
\end{equation}
Here $(a)_m=\Gamma(a+m)/\Gamma(a)$, with $(a)_0=1$.
The shifted action supplies the binomial term in
\eqref{iia:Fg}, while the expansion of
$\log(1-B_1\varepsilon/L)$ supplies the second.
For the $j$th fluctuation we use the expansion
\begin{equation*}
 (L-B_1\varepsilon)^{-3j/2}
 =L^{-3j/2}\sum_{m\ge0}
       \frac{(3j/2)_m}{m!}
       \left(\frac{B_1\varepsilon}{L}\right)^m\,.
\end{equation*}
Selecting $m=g-1-j$ proves the last line. All genera are
therefore determined by finite sums once $\alpha_g$ is known.
The Airy resummation of the round ABJM genus expansion
\cite{Fuji:2011km,Marino:2011eh} is recovered with its
microscopic values of $C_0,B_0,B_1,\alpha_g$.

\subsection{Exact circle reduction and finite coefficients}
\label{sec:circle}

The universal reduced tangent character depends on three
signed internal weights $u,v,w$ satisfying $u+v+w=Q$:
\begin{equation}
 \Phi_{u,v,w}(t)=
 \frac{\sinh(bt)+\sinh(t/b)-\sinh(ut)-\sinh(vt)-\sinh(wt)}
 {16\sinh(bt/2)\sinh(t/2b)
                      \sinh(ut/2)\sinh(vt/2)\sinh(wt/2)}\,.
 \label{iia:Phi}
\end{equation}
Signed weights specify different localization charts.
Their rational contributions are added before
polarization or a coincident-source limit.

For clarity, the circle reduction can be seen directly in
a unit-charge projection. Let $z$ be the parent circle
fugacity and $h(z;t)$ the full tangent character. The
residue of
\begin{equation}
 \frac{\rd z}{2z}\frac{z^{\mathfrak k}+1}
                         {z^{\mathfrak k}-1}
 \label{iia:circle-residue-kernel}
\end{equation}
at each $\mathfrak k$th root of unity is $1/\mathfrak k$.
Multiplying this kernel by $h(z;t)$ and moving the contour
to the coordinate poles expresses the Molien average in terms
of reduced fixed-point characters. At a pole $z_p^{c_i}q_i=1$, with circle
charge $c_i=\pm1$, the corresponding denominator is
removed. Its tangent--cotangent numerator
$(z^{c_i}q_i)^{-1}-z^{c_i}q_i$ vanishes there, removing
the same direction from the numerator. The remaining
weights are $v_j-(c_j/c_i)v_i$. The factor
$(z_p^{\mathfrak k}+1)/(z_p^{\mathfrak k}-1)$ weighting
the residue equals $\coth(\mathfrak k\log z_p/2)$.
Possible residues at zero, infinity or fixed strata
are retained in the model-specific calculation.

For the free actions the result is
\begin{equation}
 H_{\mathfrak k}(t)=
       \frac12\sum_{p=1}^J
       \Phi_{u_p,v_p,w_p}(t)\coth(\mathfrak k h_pt/2)\,,
 \label{iia:circle}
\end{equation}
where $h_p>0$ is the positive circle spacing.
The adjoint-completed flavored characters take the form
\begin{equation}
 H_{\mathfrak k}(t)=\mathfrak k^2H_{\rm loc}(t)
       +\frac12\sum_{p=1}^J
       \Phi_{u_p,v_p,w_p}(t)\coth(\mathfrak k h_pt/2)\,.
 \label{iia:fullcircle}
\end{equation}
These are exact finite-order identities. The
$\mathfrak k^2H_{\rm loc}$ term combines the
circle-fixed residue with the localized adjoint
multiplicity, and its determinant will enter $\alpha_0$.
The full list of charts and $h_p$ is given in the
corresponding model section.

All coefficients in the expansion
$\Phi=\sum_{m\ge-1}p_m t^{2m}$ have explicit finite
Bernoulli expressions. Define the Bernoulli polynomials
by
$ze^{xz}/(e^z-1)=\sum_{n\ge0}B_n(x)z^n/n!$,
the Bernoulli numbers by $B_n=B_n(0)$, and
$d_n^{\mathrm B}=B_{2n}(1/2)/(2n)!$. Put
$\boldsymbol\Omega=(b,b^{-1},u,v,w)$ and
$\boldsymbol\sigma=(1,1,-1,-1,-1)$. Then
\begin{equation}
 p_m(u,v,w)=\frac2{uvw}
 \sum_{\substack{j+n_1+\cdots+n_5=m+1\\j,n_i\ge0}}
 \frac{\sum_{i=1}^5\sigma_i \Omega_i^{\,2j+3}}{(2j+3)!}
                  \prod_{i=1}^5 d_{n_i}^{\mathrm B}\Omega_i^{\,2n_i}\,.
 \label{iia:pcoef}
\end{equation}
To derive this, expand
$(x/2)/\sinh(x/2)=\sum_nd_n^{\mathrm B}x^{2n}$ in each of the
five denominators. The linear numerator vanishes by
$u+v+w=Q$, and the cubic and higher odd terms give the
index constraint in \eqref{iia:pcoef}. In particular,
\begin{equation}
 p_{-1}=\frac{b^3+b^{-3}-u^3-v^3-w^3}{3uvw}\,,
 \qquad p_0=-\frac1{12}\,.
 \label{iia:lowp}
\end{equation}
The source independence of $p_0$ will also follow
from the characteristic decomposition below.

Write $A_{\rm loc}=\mathscr D[H_{\rm loc}]$,
$D(u,v,w)=\mathscr D[\Phi_{u,v,w}]$ and let $\zeta$
denote the Riemann zeta function. Using the splitting
$\frac12\coth(x/2)=\frac12+(e^x-1)^{-1}$,
we find that the thermal contribution of $p_m t^{2m}$ has Mellin
transform
\begin{equation}
 p_m\,\frac{\Gamma(s+2m)}{\Gamma(s)}
              \zeta(s+2m)(\mathfrak k h)^{-s-2m}\,.
 \label{iia:Mellin}
\end{equation}
For $m=-1$, the zero of $\zeta(s-2)$ leaves
$p_{-1}\zeta'(-2)(\mathfrak k h)^2/2$.
For $m=0$, differentiation gives
$-\log(\mathfrak k h/2\pi)/24$.
For $m\ge1$, the simple zero of $1/\Gamma(s)$ gives
$p_m\Gamma(2m)\zeta(2m)(\mathfrak k h)^{-2m}$.
Including the vacuum half of each cotangent yields
\begin{equation}
 \boxed{\begin{aligned}
 \alpha_0&=A_{\rm loc}
       +\frac{\zeta'(-2)}2\sum_{p=1}^Jp_{-1}(u_p,v_p,w_p)h_p^2\,,
 &\ell_A&=\frac J{24}\,,\\
 \alpha_1&=\frac12\sum_{p=1}^JD(u_p,v_p,w_p)
       -\frac1{24}\sum_{p=1}^J\log\frac{h_p}{2\pi}\,,\\
 \alpha_g&=\Gamma(2g-2)\zeta(2g-2)
       \sum_{p=1}^Jp_{g-1}(u_p,v_p,w_p)h_p^{\,2-2g}\,,
 &&g\ge2\,.
 \end{aligned}}
 \label{iia:lowalpha}
\end{equation}
Thus the leading, logarithmic, finite and arbitrary-genus
coefficients follow from the same normalized determinant.

The finite term also has a compact Barnes form.
For $\boldsymbol\Omega=(b,b^{-1},u,v,w)$, let $n_-$
count its negative entries, and set
$s_-=-\sum_{\Omega_i<0}\Omega_i$ and
$\boldsymbol\Omega^+=(|\Omega_1|,\ldots,|\Omega_5|)$.
The exponential form of \eqref{iia:Phi} is the
sum of atoms with shifts $Q\mp\Omega_i$. Polarizing
each negative period gives
\begin{equation}
 \begin{split}
 D(u,v,w)=(-1)^{n_-}\sum_{i=1}^5\sigma_i
 \big[G_5(Q+s_--\Omega_i\mid\boldsymbol\Omega^+)
      -G_5(Q+s_-+\Omega_i\mid\boldsymbol\Omega^+)\big]\,.
 \end{split}
 \label{iia:Dpolarized}
\end{equation}
This retains the finite shifts as well as the polarization
sign. Coalescing charts have a regular combined limit,
derived in Appendix~\ref{app:coalescence}, so no Barnes
function with a zero period is required.

\subsection{Characteristic classes of the reduced geometry}
\label{sec:RR-classes}

Let $Y$ be a reduced threefold chamber and $L_M$ the
primitive line bundle associated with the M-theory
circle. The order-$\mathfrak k$ quotient makes the
physical circle bundle $L_M^{\otimes\mathfrak k}$.
In the RR convention
$[F_2/(2\pi\ell_s)]=\mathfrak k\,c_1(L_M)$,
$\ell_s$ is the string length. A constant factor of
the string coupling can equivalently be absorbed
in the RR potential. We use the dimensionless
equivariant flux class
\begin{equation}
 \varrho=-\,\frac{2c_1^T(L_M)}{c_1^T(TY)}\,.
 \label{iia:varrho}
\end{equation}
All ratios below are in localized equivariant
cohomology. Although $Y$ is holomorphically
Calabi--Yau, its chosen equivariant canonical
linearization need not be trivial.

At a reduced fixed point the tangent roots are
$\boldsymbol\xi=(-u,-v,-w)=-Q\boldsymbol x$,
where $x_1+x_2+x_3=1$. Thus $c_1^T(TY)=-Q$.
Write $c_j=c_j^T(TY)$,
$s_2=c_2/c_1^2$ and $s_3=c_3/c_1^3$. The rational
factor
\begin{equation}
 \mathfrak R(\boldsymbol x)
 =\frac{\prod_i(1-x_i)}{\prod_i x_i}
 =\frac{s_2-s_3}{s_3}
 =\frac{c_3(\Lambda^2TY)}{e_T(TY)}
 \label{iia:Rratio}
\end{equation}
uses $c_3(\Lambda^2TY)=c_1c_2-c_3$.
It is fixed by the reduced tangent--cotangent
complex rather than chosen as an Euler insertion.

The identity below separates the external weights from the
target-space information.
\begin{align}
 \Phi(t)={}&
 \frac{1}{4\sinh(bt/2)\sinh(t/2b)}
 \prod_{i=1}^3
       \frac{\sinh(Q(1-x_i)t/2)}{\sinh(Qx_it/2)}
 -\frac{\sinh(Qt/2)}
                 {4\prod_{i=1}^3\sinh(Qx_it/2)}\,.
 \label{iia:splitPhi}
\end{align}
To prove it, use
$\sinh(bt)+\sinh(t/b)
 =2\sinh(Qt/2)\cosh((b-b^{-1})t/2)$,
then eliminate $\cosh((b-b^{-1})t/2)$ with
$2\sinh(bt/2)\sinh(t/2b)$.
The remaining three-variable identity is
$\sinh(u+v+w)-\sinh u-\sinh v-\sinh w
 =4\sinh((u+v)/2)\sinh((u+w)/2)\sinh((v+w)/2)$,
applied to $ut,vt,wt$. This proves
\eqref{iia:splitPhi} with its relative subtraction.

Set $S(y)=\sinh(y/2)/(y/2)$ and define
\begin{equation}
 E_b(t)=S(bt)^{-1}S(t/b)^{-1}\,,\quad
 R(y)=\prod_i\frac{S((1-x_i)y)}{S(x_i y)}\,,\quad
 J(y)=S(y)\prod_iS(x_i y)^{-1}\,.
 \label{iia:generators}
\end{equation}
Then
\begin{equation}
 \Phi(t)=t^{-2}
 \left[\mathfrak R\,E_b(t)R(Qt)
                     -\frac{J(Qt)}{Q^2s_3}\right]\,.
 \label{iia:class-generator}
\end{equation}
The logarithm of $S(y)$ is
$\sum_{j\ge1}B_{2j}y^{2j}/[2j(2j)!]$.
Consequently the coefficients of $R(y)=\sum_\ell
R_\ell y^{2\ell}$ and $J(y)=\sum_\ell J_\ell y^{2\ell}$
are the finite partition sums
\begin{align}
 \mathfrak a_j&=\frac{B_{2j}}{2j(2j)!}
          \sum_i[(1-x_i)^{2j}-x_i^{2j}]\,,
 &\gamma_j&=\frac{B_{2j}}{2j(2j)!}
          \left(1-\sum_i x_i^{2j}\right)\,,\notag\\
 R_\ell&=\sum_{\substack{m_1,\ldots,m_\ell\ge0\\
                         \sum_jjm_j=\ell}}
               \prod_{j=1}^{\ell}\frac{\mathfrak a_j^{m_j}}{m_j!}\,,
 &J_\ell&=\sum_{\substack{m_1,\ldots,m_\ell\ge0\\
                         \sum_jjm_j=\ell}}
               \prod_{j=1}^{\ell}\frac{\gamma_j^{m_j}}{m_j!}\,,
 \quad R_0=J_0=1\,.
 \label{iia:finiteRJ}
\end{align}
For example,
\begin{equation}
 R_1=\frac1{24}\,,\quad R_2=\frac1{1920}+\frac{s_3}{240}\,,
 \qquad J_1=\frac{s_2}{12}\,,\quad
 J_2=\frac{3s_2^2-s_2+s_3}{720}\,.
 \label{iia:lowRJ}
\end{equation}
The constant term in \eqref{iia:class-generator} is
$\mathfrak R/12-J_1/s_3=-1/12$, proving
\eqref{iia:lowp}.

To retain the complete squashing dependence, write
$E_b(t)=\sum_{r\ge0}\sum_{n=0}^rE_{r,n}Q^{2n}t^{2r}$.
Its coefficients are explicitly
\begin{equation}
 \begin{split}
 E_{r,n}={}
 {\bf1}_{r\ {\rm even}}{\bf1}_{n=0}(d_{r/2}^{\mathrm B})^2
 +\sum_{\substack{0\le a\le\lfloor(r-1)/2\rfloor\\
                         v=r-2a\ge n}}
 d_a^{\mathrm B}d_{r-a}^{\mathrm B}(-1)^{v-n}
       \frac{2v}{v+n}\binom{v+n}{v-n}\,,
 \end{split}
 \label{iia:external}
\end{equation}
with $E_{r,n}=0$ outside $0\le n\le r$.
The symbol $\mathbf1$ denotes an indicator. Pairing
$a$ with $r-a$ in the product of the two centered
Bernoulli series reduces the proof to
\begin{equation}
 b^{2v}+b^{-2v}=\sum_{n=0}^v(-1)^{v-n}
       \frac{2v}{v+n}\binom{v+n}{v-n}Q^{2n}\,,
 \qquad v\ge1\,.
 \label{iia:Lucas-polynomial}
\end{equation}
This is the Lucas-polynomial identity with
$b+b^{-1}=Q$, and its recurrence follows by multiplying
the previous two powers of $b$.

Equations \eqref{iia:class-generator}--\eqref{iia:external}
give a finite formula for each refinement
\begin{equation}
 H_{g,n}(\boldsymbol x)=
 \mathfrak R(\boldsymbol x)
       \sum_{\ell=0}^nR_\ell(\boldsymbol x)E_{g-\ell,n-\ell}
       -{\bf1}_{n=g-1}\frac{J_g(\boldsymbol x)}{s_3}\,,
 \qquad 0\le n\le g\,.
 \label{iia:Hgn}
\end{equation}
The coefficient $p_{g-1}$ is
$\sum_{n=0}^gQ^{2n}H_{g,n}$. Multiplication by the
Euler class promotes this fixed-point expression
to the intrinsic characteristic insertion
\begin{equation}
 \boxed{\begin{aligned}
 \mathscr P_{g,n}(TY)={}c_3(\Lambda^2TY)
       \sum_{\ell=0}^nR_\ell(\boldsymbol\xi/c_1)
                                 E_{g-\ell,n-\ell}
 -{\bf1}_{n=g-1}c_1^3J_g(\boldsymbol\xi/c_1)\,.
 \end{aligned}}
 \label{iia:Pclass}
\end{equation}
It has complex cohomological degree three. Because its
denominators involve $c_1$ but no inverse $c_3$,
it can be integrated directly over fixed
curves as well as isolated points.

For the chambers selected by the circle reduction,
define
\begin{equation}
 \mathcal I_{g,n}
 =\sum_Y\int_Y^T
       \varrho^{2-2g}\mathscr P_{g,n}(TY)
 =\sum_p\varrho_p^{\,2-2g}H_{g,n}(\boldsymbol x_p)\,.
 \label{iia:Ichar}
\end{equation}
The last expression applies to isolated fixed
points. For a fixed curve $C$ it is replaced by
\begin{equation}
 \int_C
 \frac{\varrho^{2-2g}\mathscr P_{g,n}(TY)|_C}
      {e_T(N_{C/Y})}\,.
 \label{iia:fixedcurve}
\end{equation}
The model sections identify $\boldsymbol x_p$ and
the RR weights $\varrho_p$ directly from quotient
charts. Since $h_p=Q|\varrho_p|/2$ on a real
chamber, \eqref{iia:lowalpha} becomes
\begin{equation}
 \alpha_g=2^{2g-2}\Gamma(2g-2)\zeta(2g-2)
       Q^{2-2g}\sum_{n=0}^gQ^{2n}\mathcal I_{g,n}\,.
 \label{iia:alpha-geometric}
\end{equation}

Introduce the formal reduced genus coupling
$g_{\rm red}=4\pi\ii/(\mathfrak k Q)$ and normalize
the determinant components by
\begin{equation}
 -\sum_{g\ge2}\mathfrak k^{2-2g}\alpha_g
  =\sum_{g\ge2}g_{\rm red}^{\,2g-2}
       \sum_{n=0}^g(-1)^nQ^{2n}
                       \widehat F^{\rm red}_{g,n}\,.
 \label{iia:refinement}
\end{equation}
This formal coupling equals $2\pi\ii/\mathfrak k$
on the round sphere. It is distinct from the
spacetime dilaton. Using the identity
$\Gamma(2g-2)\zeta(2g-2)/(2\pi\ii)^{2g-2}
 =-B_{2g-2}/[4(g-1)]$ gives the normalized coefficients
\begin{equation}
 \boxed{\displaystyle
 \widehat F^{\rm red}_{g,n}
   =\frac{(-1)^nB_{2g-2}}{4(g-1)}\,\mathcal I_{g,n}\,,
 \qquad g\ge2\,,\quad0\le n\le g\,.}
 \label{iia:Fhat}
\end{equation}
This is an arbitrary-genus, finite characteristic
formula with full source dependence.

For $n=0$, the formal $Q^0$ part of $E_b(t)$ is
$t^2/[4\sin^2(t/2)]$, so
$E_{g,0}=|B_{2g}|/[2g(2g-2)!]$ for $g\ge1$, with $E_{0,0}=1$. Hence
\begin{equation}
 \boxed{\displaystyle
 \widehat F^{\rm red}_{g,0}
       =\kappa_g\,\mathcal E_g^{\rm red}\,,\qquad
 \mathcal E_g^{\rm red}
       =\sum_Y\int_Y^T
             \varrho^{2-2g}c_3(\Lambda^2TY)\,.}
 \label{iia:Ered}
\end{equation}
The universal factor is
\begin{equation}
 \kappa_g=\frac{(-1)^g|B_{2g}|\,|B_{2g-2}|}
                 {4g(2g-2)(2g-2)!}
          =\frac{(-1)^g}{2}
             \int_{\overline{\mathcal M}_g}\lambda_{g-1}^3\,.
 \label{iia:kappa}
\end{equation}
Here $\overline{\mathcal M}_g$ is the moduli stack
of stable genus-$g$ curves and $\lambda_j$ is the
$j$th Chern class of its Hodge bundle. The last
equality is the Hodge integral theorem
\cite[Theorem~4]{Faber:1998gsw}.
The target class and the RR dressing have been
derived from the reduced geometry before this
comparison. In particular, the class
$c_3(\Lambda^2TY)=c_1c_2-c_3$ differs from an
equivariant Euler insertion. This distinction is
also relevant to the constructions of
\cite{Cassia:2025aus,Cassia:2025jkr}.

The higher refinements are equally explicit. At
genus two,
\begin{equation}
 \mathscr P_{2,0}=\frac{c_1c_2-c_3}{240}\,,\qquad
 \mathscr P_{2,1}=-\frac{c_2^2}{240c_1}\,,\qquad
 \mathscr P_{2,2}=\frac{c_3(c_1c_2-c_3)}{240c_1^3}\,.
 \label{iia:P2}
\end{equation}
The grading keeps the normalized roots and RR
weights fixed while separating powers of $Q^2$.
Its $n=0$ part is not the round-sphere
specialization, since at $b=1$ all grades combine with
weights $(-1)^n4^n$. An interpretation of the
complete tower as invariants of a refined
worldsheet moduli problem requires additional
physical structure. The equivariant characteristic integrals
are fixed by \eqref{iia:Pclass}.

\subsection{Finite refinement of the full sphere free energy}
\label{sec:full-refinement}

For the two free quotients the rank data take the form
\begin{equation}
 C_0=\frac{c_*}{Q^4}\,,\qquad
 B_1=\beta+\frac{\gamma}{Q^2}\,,
 \label{iia:airy-grade-input}
\end{equation}
where $c_*,\beta,\gamma$ and $B_0$ are independent
of squashing at fixed geometric sources.
The model sections give these quantities
explicitly. Expanding each power of $B_1$ in
\eqref{iia:Fg} gives
\begin{equation}
 F_g+\alpha_g=\sum_{n=0}^g
       Q^{2n-2g+2}V_{g,n}^{\rm Airy}(L)\,,
 \label{iia:airy-grade-sum}
\end{equation}
where
\begin{equation}
 \begin{aligned}
 V_{g,n}^{\rm Airy}(L)={}&
 \frac{2(-1)^g}{3\sqrt{c_*}}
       \binom{3/2}{g}\binom gn
        \beta^n\gamma^{g-n}L^{3/2-g}\\
 &-\frac{\binom{g-1}{n}\beta^n\gamma^{g-1-n}}
                    {4(g-1)L^{g-1}}\\
 &+\sum_{j=1}^{g-1-n}\chi_j c_*^{j/2}
       \binom{g-1-j}{n}\beta^n\gamma^{g-1-j-n}
       \frac{(3j/2)_{g-1-j}}{(g-1-j)!}L^{1-g-j/2}\,.
 \end{aligned}
 \label{iia:airy-grade-V}
\end{equation}
The second line is present only for $n\le g-1$,
and an empty last sum is zero. No negative powers
of $\beta$ or $\gamma$ are evaluated at an
endpoint. In the shifted action the factor
$C_0^{-1/2}$ contributes $Q^2$, and choosing $n$
factors of $\beta$ in $B_1^g$ leaves
$Q^{2n-2g+2}$. The Gaussian term uses
$B_1^{g-1}$, and the $j$th Airy term uses
$Q^{-2j}B_1^{g-1-j}$, both giving the same
power. This proves the finite range of the
complete refinement.

If $F_{g,n}^{\rm red,full}(L)$ denotes the
coefficient of
$g_{\rm red}^{\,2g-2}(-1)^nQ^{2n}$ in the
full free energy, the result is
\begin{equation}
 \boxed{\displaystyle
 F_{g,n}^{\rm red,full}(L)=
       \widehat F_{g,n}^{\rm red}
       +\frac{(-1)^n}{(4\pi\ii)^{2g-2}}
                            V_{g,n}^{\rm Airy}(L)\,.}
 \label{iia:airy-grade-full}
\end{equation}
The first term is independent of $\lambda$, while
the second contains the shifted classical
action, Gaussian term and Airy fluctuations.
For the flavored models $B_0$ generally
depends on $Q^{-2}$, so $L=\lambda-B_0(Q)$
changes with squashing at fixed physical
$\lambda=N/f$. Their determinant still has
the finite grading \eqref{iia:refinement},
whereas the full genus function is most
naturally given by \eqref{iia:Fg}.

\subsection{Smooth circles and flavored limits}
\label{sec:IIA-meaning}

For a free circle action on the seven-dimensional
link, the Type IIA reduction with $\mathfrak k=k$
is smooth. Away from degenerations of the
geometric sources, the radius in string units
scales as $R^2/\ell_s^2\propto\sqrt\lambda$
and the dilaton as $g_s\propto\lambda^{1/4}/k$.
Large $\lambda$ controls the curvature
expansion and large $k$ controls string
loops. The Airy result determines the
complete algebraic strong-coupling part of
each genus coefficient. ABJM supplies the
independent topological-string benchmark
\cite{Drukker:2010nc,Fuji:2011km}, while the free
quadric yields a different reduced geometry
and characteristic tower.

If the parent circle has a codimension-four
fixed locus, reduction produces D6-branes
\cite{Benini:2009qs,Jafferis:2009th}.
The large-$f$ limit then also scales the
number of localized degrees of freedom.
At fixed $f/N$, a worldsheet of genus $g$
with $h$ flavor boundaries has the schematic
counting
\begin{equation}
 g_s^{\,2g-2+h}f^h
   \ \propto\ f^{\,2-2g}(fg_s)^h\,.
 \label{iia:Veneziano}
\end{equation}
The coefficient of $f^{2-2g}$ is consequently
summed over boundary sectors. The supported character in
\eqref{iia:fullcircle} contributes $f^2A_{\rm loc}$ to
the determinant at leading order in this limit,
and the characteristic tower describes the
reduced bulk part. This is the appropriate
Veneziano organization for ADHM and the
flavored quadric, while the two D6 walls
of $Q^{1,1,1}$ require their own
chamber analysis. None of these limits
identifies the full answer with a smooth
closed-string constant-map expansion.

Our formulas keep the geometric chemical
potentials fixed. A microscopic FI parameter
can scale with $f$ under the geometric source
dictionary. Holding that FI parameter fixed
instead makes the geometric source depend
on $1/f$ and mixes the displayed
coefficients. Such specializations follow
by substitution after the fixed-source
expansion, without changing its
geometric interpretation.

\section{ABJM: a free circle and its two reduced chambers}
\label{sec:flat}
\label{flat:IIA-ABJM}

The flat cone already distinguishes two mechanisms that will recur
throughout the paper. The ABJM circle acts freely on its link, whereas
the ADHM circle fixes a complex surface. Their covering
tangent--cotangent character is the same, but the quotient, the curvature
correction and the supported spectrum distinguish their sphere
partition functions. We begin with the free action, whose microscopic
solution also fixes useful normalization benchmarks.

\subsection{Sources, Page charge and the finite determinant}
\label{sec:flat-dictionary}

ABJM theory has gauge group
$\mathrm U(N)_k\times\mathrm U(N)_{-k}$, with
$k\in\mathbb Z_{>0}$, two chirals $A_1,A_2$ in
$(\boldsymbol N,\overline{\boldsymbol N})$, and two chirals
$B_1,B_2$ in the conjugate representation
\cite{Aharony:2008ug}. The quartic superpotential is proportional to
$\operatorname{Tr}(A_1B_1A_2B_2-A_1B_2A_2B_1)$.
Its geometric chemical potentials and circle charges are
\begin{equation}
 \boldsymbol d=(\Delta_{A_1},\Delta_{A_2},
                     \Delta_{B_1},\Delta_{B_2})\,,\qquad
 \sum_{I=1}^4d_I=2\,,\qquad
 \boldsymbol c=(1,1,-1,-1)\,.
 \label{flat:ABJM-dictionary}
\end{equation}
We first work at $d_I>0$ and continue the resulting functions with
the common spectral prescription of Section~\ref{sec:determinant}.
Set $a_I=Qd_I/2$. The six covering tangent weights are
$(b,b^{-1},-a_1,-a_2,-a_3,-a_4)$.
The generator of the quotient acts by
\begin{equation}
 (z_1,z_2,z_3,z_4)\longmapsto
   (\omega z_1,\omega z_2,\omega^{-1}z_3,\omega^{-1}z_4)\,,
 \qquad \omega^k=1\,.
 \label{flat:ABJM-quotient}
\end{equation}
It has no fixed point on $S^7$. We use equal ranks and zero discrete
torsion, with the integer $N$ identified with Page charge.

The FI sources are conveniently included by a change of representative.
For matrix-model FI couplings $2\pi\mathrm i\zeta_1\sum_i\sigma_i$
and $2\pi\mathrm i\zeta_2\sum_i\widetilde\sigma_i$, completing the
two Chern--Simons squares shifts
$\sigma_i$ by $-\zeta_1/k$ and
$\widetilde\sigma_i$ by $+\zeta_2/k$.
The resulting partition function and shifted bifundamental charges are
\begin{align}
 Z_N(\zeta_1,\zeta_2;\Delta)
 &=\exp\!\left[-\frac{\mathrm i\pi N}{k}
                 (\zeta_1^2-\zeta_2^2)\right]Z_N(0,0;\Delta')\,,
 \notag\\
 \Delta'_{A_j}&=\Delta_{A_j}
       +\frac{2\mathrm i(\zeta_1+\zeta_2)}{kQ}\,,
 &\Delta'_{B_j}&=\Delta_{B_j}
       -\frac{2\mathrm i(\zeta_1+\zeta_2)}{kQ}\,.
 \label{flat:FI-regrading}
\end{align}
The equality holds upon continuing the contours without crossing
chiral poles. In the formulas below, $\boldsymbol d$ can therefore
denote these effective sources, and the displayed phase restores the
canonical FI-dependent partition function. The same regrading applies
to the two-node $V^{5,2}$ theory.

The equivariant volume is $16/(kQ^4\prod_Id_I)$.
For a flat quotient of order $n$, \eqref{eq:CB-characteristic}
gives the covering curvature term
\begin{equation}
 \beta_{\mathrm{cov}}(n)=\frac1{24n}
 \left[1-2\sum_I\frac1{d_I}
       +\frac4{Q^2}\sum_{I<J}\frac1{d_Id_J}\right]\,.
 \label{flat:covering-B}
\end{equation}
Indeed, the fourth Chern class is the coefficient of $z^4$ in
$(1+Qz+z^2)\prod_I(1-a_Iz)$, and dividing by
$\prod_Ia_I$ gives the bracket in
\eqref{flat:covering-B}. The curvature-induced M2 charge at the
isolated quotient is $-(k-k^{-1})/24$
\cite{Bergman:2009zh}. Expressing the action in terms of $N$
therefore adds $(k-k^{-1})/24$ to the covering term. This gives
\begin{equation}
 \boxed{\begin{aligned}
 \cC_{\mathrm{ABJM}}&=\frac{2}{\pi^2kQ^4\prod_Id_I}\,,\\
 \cB_{\mathrm{ABJM}}&=\frac{k}{24}
   -\frac1{12k}\sum_I\frac1{d_I}
   +\frac1{6kQ^2}\sum_{I<J}\frac1{d_Id_J}\,.
 \end{aligned}}
 \label{flat:ABJM-CB}
\end{equation}
These are the general-source coefficients obtained in
\cite{BenettiGenolini:2026cyc,BenettiGenolini:2026kjy}.

For the constant, the cyclic group acts on both the tangent
denominator and its tangent--cotangent numerator. The result admits
a finite multiple-sine expression with positive periods. Define
\begin{equation}
 \boldsymbol\Omega_{\mathrm B}
   =(b,b^{-1},ka_1,ka_2,ka_3,ka_4)\,,\qquad
 \mathcal P_{\mathrm B}
   =\{(b,0),(b^{-1},0)\}
       \sqcup\{(Q+a_I,c_I):1\le I\le4\}\,.
 \label{flat:sine-data}
\end{equation}
The second entry of each pair is its cyclic charge, and the union
retains multiplicities. With the multiple-sine normalization
\eqref{eq:multiple-sine}, the complete constant is
\begin{equation}
 \boxed{\displaystyle
 \cA_{\mathrm{ABJM}}=
 -\sum_{(z,\rho)\in\mathcal P_{\mathrm B}}
  \ \sum_{\substack{0\le v_I<k\\
        v_1+v_2-v_3-v_4+\rho\equiv0\ ({\rm mod}\ k)}}
 \log S_6\!\left(z+\sum_Iv_Ia_I
                      \,\middle|\,\boldsymbol\Omega_{\mathrm B}\right)\,.}
 \label{sine:flat-invariant}
\end{equation}
It is the explicit positive-period form of the projected determinant
of \cite{BenettiGenolini:2026kjy}.

To see the normalization directly, reverse the four negative internal
weights and invert the group element. The numerator becomes a sum
of positive atoms $(z,\rho)\in\mathcal P_{\mathrm B}$ minus their
reflections $(2Q-z,-\rho)$. Expand each occupation number as
$n_I=km_I+v_I$. Projection imposes exactly the congruence in
\eqref{sine:flat-invariant}, while summing $m_I\ge0$ produces
the six periods $\boldsymbol\Omega_{\mathrm B}$.
For a reflected atom use $v'_I=k-1-v_I$. Since
$\sum_Ic_I=0$, the congruence is preserved, and the two arguments
obey
\begin{equation}
 z+\boldsymbol v\cdot\boldsymbol a
 +2Q-z+\boldsymbol v'\cdot\boldsymbol a
 =2Q+(k-1)Q=|\boldsymbol\Omega_{\mathrm B}|\,.
 \label{flat:sine-pairing}
\end{equation}
By \eqref{eq:finite-sine-pair}, the difference of the two Barnes
zeta derivatives is $-\log S_6$. This pairing includes the finite normalization, with
no polynomial discarded in passing to the sine.

At $b=1$ and $d_I=1/2$, the projected character reduces to
\begin{equation}
 H^{\mathrm B}_q(t)
   :=\frac{\coth(qt/4)}{2\sinh^2(t/2)}\,,\qquad
 \mathscr D[H^{\mathrm B}_q]=A_{\mathrm{ABJM}}(q)\,,
 \qquad q>0\,.
 \label{flat:constant-map-character}
\end{equation}
We write $A(q)=A_{\mathrm{ABJM}}(q)$, with the one-variable
constant-map normalization \cite{Hatsuda:2014vsa}
\begin{equation}
 A(q)=\frac{2\zeta(3)}{\pi^2q}
       \left(1-\frac{q^3}{16}\right)
 +\frac{q^2}{\pi^2}\int_0^\infty
       \frac{x\log(1-\e^{-2x})}{\e^{qx}-1}\,\rd x\,,
 \qquad q>0\,.
 \label{eq:constant-map}
\end{equation}
Plain $A$ denotes this function, while $\cA$ denotes the Airy
coefficient of the theory under consideration. Thus $\cC=2/(\pi^2k)$,
$\cB=k/24+1/(3k)$ and $\cA=A_{\mathrm{ABJM}}(k)$,
in agreement with the microscopic Airy partition function
\cite{Fuji:2011km,Marino:2011eh}.

The direct spectral calculation in
\cite[Eqs.~(5.4)--(5.15)]{Kurlyand:2026cyz} recovers the
same block from the combined Kaluza--Klein and harmonic
three-form sectors. After restoring the singleton at $k=1$,
its one-loop free-energy integrand is $2H^{\mathrm B}_k+R$,
where $R(t)=\e^{-2t}+\e^{-3t}-4/(\e^t-1)$, with an overall
factor $-1/2$ in the zeta functional. The $k$-independent
remainder and the zero-mode measure enter the normalization
of the canonical free energy separately from
$\mathscr D[H^{\mathrm B}_k]$.

The microscopic normalization is specified by the exact density
kernel \cite[Eqs.~(3.2)--(3.5)]{Marino:2011eh}
\begin{equation}
 \rho_k(x,y)=\frac1{2\pi k}
 \frac1{\sqrt{2\cosh(x/2)}}
 \frac1{2\cosh((x-y)/(2k))}
 \frac1{\sqrt{2\cosh(y/2)}}\,.
 \label{flat:ABJM-kernel}
\end{equation}
It acts on $L^2(\mathbb R,\rd x)$, with effective Planck
constant $\hbar=2\pi k$ in the canonical variables of that
construction. Its Fredholm determinant
$\Xi(\e^\mu)=\det(1+\e^\mu\widehat\rho_k)$ generates the
normalized sphere integrals. In particular,
$Z_1=\Tr\widehat\rho_k=1/(4k)$.
This fixes the fugacity and the finite normalization against
which the bulk determinant is compared.
The cubic part of $\log\Xi$ produces the perturbative Airy
partition function \cite[Eqs.~(5.65)--(5.67)]{Marino:2011eh}.
The exact logarithm also contains exponentially small terms
at large real $\mu$.
Appendix~\ref{app:numerics} states the common Fredholm and
spectral conventions used in the subsequent microscopic tests.

\subsection{The complete perturbative Type IIA expansion}
\label{flat:ABJM-large-parameter}

For each $I$, let $J$ denote the other index of the same
circle charge and let $R,S$ denote the opposite-charge indices.
Removing the charged coordinate at its pole leaves the triple
\begin{equation}
 (u_I,v_I,w_I)=(a_J-a_I,a_I+a_R,a_I+a_S)\,,
 \qquad h_I=a_I\,,\qquad u_I+v_I+w_I=Q\,.
 \label{flat:IIA-ABJM-triples}
\end{equation}
The exact circle reduction of
\cite[Section~4 and Appendix~C]{BenettiGenolini:2026kjy} is
\begin{equation}
 H^{\mathrm{ABJM}}_k(t)=\frac12\sum_{I=1}^4
  \Phi_{u_I,v_I,w_I}(t)\coth\frac{ka_It}{2}\,.
 \label{flat:IIA-ABJM-circle}
\end{equation}
Here $\Phi$ is the reduced kernel \eqref{iia:Phi}.
The four poles remove the circle direction from the tangent
denominator and the numerator simultaneously. Their root averages
give the cotangents. After the pole terms are subtracted, the remainder
is a rational function on the circle-fugacity sphere whose limits
at zero and infinity fix it to zero. This is a finite-$k$ identity.
Coincident same-charge weights are treated by combining their two
terms before taking the limit, as in \eqref{iia:coincident-character}.

Reading \eqref{flat:ABJM-CB} in the form \eqref{iia:input} gives
the rank data
\begin{align}
 C_0&=\frac{2}{\pi^2Q^4\prod_Id_I}\,,
 & B_0&=\frac1{24}\,,
 & B_1&=-\frac1{12}\sum_I\frac1{d_I}
          +\frac1{6Q^2}\sum_{I<J}\frac1{d_Id_J}\,.
 \label{flat:IIA-ABJM-rank}
\end{align}
The explicit finite Bernoulli polynomial
$p_m(u,v,w)$ of \eqref{iia:pcoef} and the finite Barnes
function $D(u,v,w)$ in \eqref{iia:Dpolarized} give the determinant
coefficients
\begin{equation}
 \boxed{\begin{aligned}
 \alpha_0&=\frac{\zeta'(-2)}2
                \sum_{I=1}^4a_I^2p_{-1}(u_I,v_I,w_I)\,,
 &\ell_A&=\frac16\,,\\
 \alpha_1&=\frac12\sum_{I=1}^4D(u_I,v_I,w_I)
             -\frac1{24}\log\frac{\prod_Ia_I}{(2\pi)^4}\,,\\
 \alpha_g&=\Gamma(2g-2)\zeta(2g-2)
      \sum_{I=1}^4a_I^{2-2g}p_{g-1}(u_I,v_I,w_I)\,,
 &&g\ge2\,.
 \end{aligned}}
 \label{flat:IIA-ABJM-alpha}
\end{equation}
All sums at a fixed genus are finite. The signed chart weights in
\eqref{flat:IIA-ABJM-triples} use the common polarization in
\eqref{iia:Dpolarized}, while coincident charts have the regular finite
Barnes expression \eqref{iia:coincident-Barnes}.

The planar coefficient can also be evaluated as a single rational
function. Set $s_+=a_1+a_2$, $s_-=a_3+a_4$,
$x=a_1a_2$, $y=a_3a_4$, and
\begin{equation}
 D_\times=\prod_{I=1,2;\,J=3,4}(a_I+a_J)
          =(x-y)^2+Q(s_-x+s_+y)\,.
 \label{flat:IIA-ABJM-planar-denominator}
\end{equation}
Substituting \eqref{iia:lowp} in \eqref{flat:IIA-ABJM-alpha} gives
\begin{equation}
 \alpha_0=-\frac{\zeta(3)}{8\pi^2}
 \left[
   2(1-x-y)
   +\frac{2(2x+2y+s_+s_--1)(x-y)^2}{D_\times}
 \right]\,.
 \label{flat:IIA-ABJM-planar-constant}
\end{equation}
At $b=1$, $-\alpha_0$ agrees with the general-source planar
constant inferred from matrix-model data in
\cite[Eq.~(4.32)]{Geukens:2024zmt}.

At round superconformal sources, the coefficients in
\eqref{flat:IIA-ABJM-alpha} simplify to
\begin{equation}
 \begin{gathered}
 \alpha_0=-\frac{\zeta(3)}{8\pi^2}\,,\qquad
 \alpha_1=2\zeta'(-1)+\frac16\log(4\pi)\,,\\
 \boxed{\displaystyle
 \alpha_{m+1}=-\frac{2^{2m}\zeta(2m)B_{2m+2}}{m(m+1)}\,,
 \qquad m\ge1\,.}
 \end{gathered}
 \label{flat:ABJM-large}
\end{equation}
The scalar formula follows by expanding
$\log[\sinh(t/k)/(t/k)]$ in the convergent Bose integral
for $A_{\mathrm{ABJM}}(k)$. Appendix~\ref{flat:IIA-scalar}
keeps its finite term explicit. Substituting these data in the
universal Airy convolution \eqref{iia:F0}--\eqref{iia:Fg} gives,
for $L=\lambda-1/24$,
\begin{equation}
 F_{0,\mathrm{ABJM}}=
       \frac{\pi\sqrt2}{3}L^{3/2}+\frac{\zeta(3)}{8\pi^2}\,.
 \label{flat:ABJM-planar}
\end{equation}
The same substitution determines every higher $F_g$, including
all shifted-rank and Airy fluctuations. It recovers the established
perturbative ABJM string expansion
\cite{Drukker:2010nc,Fuji:2011km,Marino:2011eh}.
The weakly coupled Type IIA overlap is
$1\ll\lambda\ll k^4$.

\subsection{RR flux and equivariant characteristic numbers}
\label{flat:IIA-ABJM-geometry}

The reduced triples have a global geometric interpretation. The
primitive circle moment map is
$\mu_M=|z_1|^2+|z_2|^2-|z_3|^2-|z_4|^2$.
At positive level the quotient is the resolved conifold with
base $[z_1:z_2]$, while at negative level its flopped resolution has
base $[z_3:z_4]$. The two chambers have the form
\begin{equation}
 Y_\pm\simeq
 \operatorname{Tot}\!\left[
       \mathcal O_{\mathbb P^1}(-1)\oplus
       \mathcal O_{\mathbb P^1}(-1)\right]\,.
 \label{flat:IIA-conifold-chambers}
\end{equation}
The zero-level invariants $z_Iz_J$, with opposite charges,
form a $2\times2$ matrix of rank at most one. Its vanishing determinant
is the conifold equation.
These threefolds are the symplectic-reduction slices of the
seven-dimensional circle quotient.

On the chart centered at $z_I\ne0$, the quotient coordinates
are $z_J/z_I,z_Iz_R,z_Iz_S$. Their actual tangent weights are
$(-u_I,-v_I,-w_I)$. The compensating circle transformation also determines the
fixed-point weight of the primitive line
\begin{equation}
 c_1^T(L_M)|_{p_I}=\frac{c_IQd_I}{2}\,,
 \qquad \varrho|_{p_I}=c_Id_I\,.
 \label{flat:IIA-ABJM-RR}
\end{equation}
With a common complex orientation the line has degree $+1$
on the positive exceptional curve and $-1$ on the negative
one. Its $k$-th power carries the physical RR flux.
The circle-source change $d_I\mapsto d_I+c_I\eta$ leaves the
three tangent weights unchanged and shifts every $\varrho|_{p_I}$
by $\eta$. The line insertion is therefore needed to retain the
full chemical-potential dependence of the reduction.

For a threefold with tangent roots $\xi_1,\xi_2,\xi_3$, the
roots of $\Lambda^2TY$ are their pairwise sums. Applying this
to the charts gives the characteristic pairing \eqref{iia:Ered}
in the form
\begin{equation}
 \boxed{\displaystyle
 \mathcal E^{\mathrm{red}}_{g,\mathrm{ABJM}}
 =\sum_{I=1}^4d_I^{2-2g}
 \frac{(d_J+d_R)(d_J+d_S)(2+d_I-d_J)}
      {(d_J-d_I)(d_I+d_R)(d_I+d_S)}\,.}
 \label{flat:IIA-ABJM-E}
\end{equation}
This is the flux-dependent constant-map invariant of
\cite{BenettiGenolini:2026kjy}. The same tangent and line data
give every degree in the finite refinement grading:
\begin{equation}
 \mathcal I^{\mathrm{ABJM}}_{g,n}
 =\sum_{I=1}^4 d_I^{2-2g}
 H_{g,n}\!\left(\frac{d_J-d_I}{2},
               \frac{d_I+d_R}{2},\frac{d_I+d_S}{2}\right)\,,
 \qquad 0\le n\le g\,.
 \label{flat:IIA-ABJM-refinement}
\end{equation}
Here $H_{g,n}$ is the finite Bernoulli expression
\eqref{iia:Hgn}, and $\mathcal I_{g,n}$ is the equivariant
integral of $\varrho^{2-2g}\mathscr P_{g,n}(TY)$.
Equation~\eqref{iia:Fhat} fixes the normalization of
$\widehat F^{\mathrm{red}}_{g,n}$.

Coincident same-charge sources turn the isolated points into a
fixed exceptional curve. They do not create a singular invariant.
For $d_1=d_2=a_+$, the positive-chamber contribution obtained
by integrating on that curve is
\begin{equation}
 \mathcal E^{\mathrm{red}}_{g,+}
 =a_+^{2-2g}
 \left[
 \frac{8}{(a_++d_3)(a_++d_4)}
        -2+\frac{4g-4}{a_+}\right]\,.
 \label{flat:IIA-ABJM-fixedcurve}
\end{equation}
The last term comes from the ordinary first Chern class of the
RR line. If also $d_3=d_4=a_-$, with $a_++a_-=1$, this
becomes
\begin{equation}
 \mathcal E^{\mathrm{red}}_{g,\mathrm{ABJM}}
 =6\big(a_+^{2-2g}+a_-^{2-2g}\big)
 +(4g-4)\big(a_+^{1-2g}+a_-^{1-2g}\big)\,.
 \label{flat:IIA-ABJM-pairs}
\end{equation}
In particular, the superconformal value is
$2^{2g}(4g-1)$.
Appendix~\ref{flat:IIA-fixedcurves} derives
\eqref{flat:IIA-ABJM-fixedcurve} and its explicit extension to
all refinement degrees by fixed-curve integration.

\section{ADHM: the supported gauge sector and the large-flavor limit}
\label{sec:ADHM}

\subsection{The source family and resolved curvature}
\label{sec:flat-curvature}

The $\mathcal N=4$ ADHM theory has gauge group
$\mathrm U(N)_0$, three adjoint chirals
$\Psi_1,\Psi_2,\Psi_3$, and $f\in\mathbb Z_{>0}$
fundamental pairs $(q_a,\widetilde q_a)$. Its superpotential is
\begin{equation}
 W_{\mathrm{ADHM}}
 =\operatorname{Tr}\!\left(\Psi_3[\Psi_1,\Psi_2]\right)
        +\sum_{a=1}^f\widetilde q_a\Psi_3q_a\,.
 \label{flat:ADHM-superpotential}
\end{equation}
We set the independent traceless flavor splittings to zero,
$\nu_a=0$, and choose the equal fundamental representative
$\Delta_q=\Delta_{\widetilde q}=1-\Delta_3/2$.
The three adjoint charges obey
$\Delta_1+\Delta_2+\Delta_3=2$. Including the topological
chemical potential $\Delta_T$, the geometric dictionary is
\begin{equation}
 \boldsymbol d=
 \left(\Delta_1,\Delta_2,
       \frac{\Delta_3}{2}-\frac{\Delta_T}{f},
       \frac{\Delta_3}{2}+\frac{\Delta_T}{f}\right)\,,
 \qquad \zeta=\frac{\mathrm iQ\Delta_T}{2}\,,
 \qquad a_I=\frac Q2d_I\,.
 \label{flat:ADHM-dictionary}
\end{equation}
Thus $\sum_Id_I=2$, with three independent geometric sources.
The circle charges are now $(0,0,1,-1)$, and the quotient is
$\mathbb C^2\times(\mathbb C^2/\mathbb Z_f)$.
Its fixed surface has link $S^3$, with normal link
$S^3/\mathbb Z_f$.

The transverse minimal resolution is smooth and crepant. To evaluate
its curvature, put $s=a_3+a_4$ and label its $f$ torus
charts by $r=0,\ldots,f-1$. The two normal periods are
\begin{equation}
 x_r=(f-r)a_3-ra_4\,,\qquad
 y_r=-(f-r-1)a_3+(r+1)a_4\,,\qquad x_r+y_r=s\,.
 \label{flat:ADHM-resolution-weights}
\end{equation}
They satisfy $y_r=-x_{r+1}$, and hence
\begin{equation}
 \sum_{r=0}^{f-1}\frac1{x_ry_r}
 =\frac1s\left(\frac1{x_0}-\frac1{x_f}\right)
 =\frac1{fa_3a_4}\,.
 \label{flat:ADHM-curvature-telescope}
\end{equation}
By \eqref{eq:CB-characteristic}, the inverse-Euler sum gives
$\cC=(8\pi^2fa_1a_2a_3a_4)^{-1}$, unchanged by the resolution.
For the curvature term, let $\mathcal R_r$ be the coefficient
of $z^4$ in
$(1+Qz+z^2)(1-a_1z)(1-a_2z)(1-x_rz)(1-y_rz)$,
divided by $a_1a_2x_ry_r$. Expanding the polynomial gives
\begin{equation}
 \mathcal R_r
 =1+\frac{1-Q(a_1+a_2)}{a_1a_2}
 +\frac{1-Qs+(a_1+a_2)s/(a_1a_2)}{x_ry_r}\,,
 \qquad \cB=\frac1{24}\sum_{r=0}^{f-1}\mathcal R_r\,.
 \label{flat:ADHM-chart-curvature}
\end{equation}
The chart-independent part occurs $f$ times, and the remaining
term uses \eqref{flat:ADHM-curvature-telescope}. The combined
sum is taken before any limit in which a normal period vanishes.
Its difference from the covering integral is
\begin{equation}
 \cB_{\mathrm{ADHM}}-\beta_{\mathrm{cov}}(f)
 =\frac{f-f^{-1}}{24}
 \left[1-2\left(\frac1{d_1}+\frac1{d_2}\right)
                   +\frac4{Q^2d_1d_2}\right]\,.
 \label{flat:ADHM-curvature-excess}
\end{equation}
Combining this with \eqref{flat:covering-B} gives
\begin{equation}
 \boxed{\begin{aligned}
 \cC_{\mathrm{ADHM}}&=\frac{2}{\pi^2fQ^4\prod_Id_I}\,,\\
 \cB_{\mathrm{ADHM}}&=\frac f{24}
 -\frac f{12}\left(\frac1{d_1}+\frac1{d_2}\right)
 -\frac1{12f}\left(\frac1{d_3}+\frac1{d_4}\right)\\
 &\quad+\frac f{6Q^2d_1d_2}
 +\frac1{6fQ^2}
    \left(\sum_{I<J}\frac1{d_Id_J}-\frac1{d_1d_2}\right)\,.
 \end{aligned}}
 \label{flat:ADHM-CB}
\end{equation}
The result agrees with the Airy coefficients of
\cite{Bobev:2025ltz,Cassia:2025jkr}. In particular,
at $b=1$ and $d_I=1/2$,
$\cB_{\mathrm{ADHM}}=-f/8+1/(2f)$.

\subsection{The complete enhanced constant}
\label{sec:flat-constants}

The transverse Cartan index and its adjoint completion were
introduced for the singular quadric in \cite{Hosseini:2026kyx}.
The same prescription on the smooth fixed surface gives the
supported relative class
$\mathcal O_F-K_F$, with
$F=\mathbb C^2_{\mathrm{ext}}\times\mathbb C^2$.
Repolarizing its two internal tangent weights gives
\begin{equation}
 H_{\mathrm{loc}}(t)=
 \frac{\mathrm e^{-(a_1+a_2)t}-\mathrm e^{-Qt}}
 {(1-\mathrm e^{-bt})(1-\mathrm e^{-t/b})
  (1-\mathrm e^{-a_1t})(1-\mathrm e^{-a_2t})}\,.
 \label{flat:local-character}
\end{equation}
The canonical subtraction fixes the relative sign. With the
physical adjoint prescription \eqref{eq:ADE-enhancement}, the
full character and constant are
\begin{equation}
 H^{\mathrm{ADHM}}_f=H_{\mathrm{inv},f}+(f^2-1)H_{\mathrm{loc}}\,,
 \qquad \cA_{\mathrm{ADHM}}=\mathscr D[H^{\mathrm{ADHM}}_f]\,.
 \label{flat:constants}
\end{equation}
The added $f^2-1$ copies correspond to the generators of
$\mathfrak{su}(f)$.

For the finite multiple-sine expression, use the period vector
and numerator data
\begin{equation}
 \begin{aligned}
 \boldsymbol\Omega_{\mathrm A}
   &=(b,b^{-1},a_1,a_2,fa_3,fa_4)\,,\\
 \mathcal P_{\mathrm A}
   &=\{(b,0),(b^{-1},0),(Q+a_1,0),(Q+a_2,0),
                         (Q+a_3,1),(Q+a_4,-1)\}\,.
 \end{aligned}
 \label{flat:ADHM-sine-data}
\end{equation}
Only the two charged occupations in \eqref{eq:finite-projection}
must be decomposed modulo $f$.
The reflected pairing in \eqref{flat:sine-pairing}, now with
two uncharged periods, gives the complete finite expression
\begin{equation}
 \boxed{\begin{aligned}
 \cA_{\mathrm{ADHM}}
 ={}&-\sum_{(z,\rho)\in\mathcal P_{\mathrm A}}
       \ \sum_{\substack{0\le r,s<f\\
                   r-s+\rho\equiv0\ ({\rm mod}\ f)}}
 \log S_6(z+ra_3+sa_4\mid\boldsymbol\Omega_{\mathrm A})\\
 &-(f^2-1)
       \log S_4(a_1+a_2\mid b,b^{-1},a_1,a_2)\,.
 \end{aligned}}
 \label{flat:ADHM-sine}
\end{equation}
The second line follows because the two numerator arguments
of \eqref{flat:local-character} sum to the four periods.
In particular, its normalized value per supported copy is
\begin{equation}
 A_{\mathrm{loc}}
 =-\log S_4(a_1+a_2\mid b,b^{-1},a_1,a_2)\,.
 \label{flat:finite-local-A}
\end{equation}
The formulas apply throughout the chamber $d_I>0$ and extend
with the common spectral cut. They retain the topological
source in \eqref{flat:ADHM-dictionary}.

The supported contribution already contained in the invariant
character can be isolated before regularization. After reversing
the four internal periods in \eqref{eq:molien} and relabeling
the root of unity by its inverse, put
\begin{equation*}
 z_+=\omega\mathrm e^{-a_3t}\,,\qquad
 z_-=\omega^{-1}\mathrm e^{-a_4t}\,,\qquad
 P=z_+z_-=\mathrm e^{-st}\,,\qquad \omega^f=1\,.
\end{equation*}
The polarized numerator has a common factor $\mathrm e^{-Qt}$.
Its normal part obeys
\begin{equation*}
 z_++z_--z_+^{-1}-z_-^{-1}
 =P-P^{-1}+(P^{-1}-1)(1-z_+)(1-z_-)\,.
\end{equation*}
The first term replaces the normal pair by its product, whose
period is $s=a_3+a_4$. It gives the reduced tangent--cotangent
character $\Phi_{a_1,a_2,s}$ defined in \eqref{iia:Phi}.
The second term cancels both normal denominators. Its remaining
numerator is
$\mathrm e^{-Qt}(P^{-1}-1)=\mathrm e^{-(a_1+a_2)t}-\mathrm e^{-Qt}$,
which is precisely the numerator of \eqref{flat:local-character}.
Thus the polarized Molien summand satisfies
\begin{equation}
 H^{\mathrm{pol}}_\omega(t)
 =\Phi_{a_1,a_2,s}(t)
       \frac{1-P}{(1-z_+)(1-z_-)}+H_{\mathrm{loc}}(t)\,.
 \label{flat:IIA-normal-pair}
\end{equation}

The normal factor is
$(1-z_+)^{-1}+(1-z_-)^{-1}-1$.
Its root-of-unity average retains occupations divisible by $f$,
\begin{equation}
 \frac1f\sum_{\omega^f=1}
       \frac{1-P}{(1-z_+)(1-z_-)}
 =\frac{1-\mathrm e^{-fst}}
        {(1-\mathrm e^{-fa_3t})(1-\mathrm e^{-fa_4t})}
 =\frac12\left(\coth\frac{fa_3t}{2}
                        +\coth\frac{fa_4t}{2}\right).
 \label{flat:IIA-root-average}
\end{equation}
The projected normal tower is consequently
\begin{equation}
 H_{\mathrm{tower}}(t)
 =\frac{\Phi_{a_1,a_2,s}(t)}2
       \left(\coth\frac{fa_3t}{2}
                         +\coth\frac{fa_4t}{2}\right)\,.
 \label{large:tower}
\end{equation}
On the resolution charts \eqref{flat:ADHM-resolution-weights},
the product $P$ is unchanged and adjacent multiplicative normal
weights are inverses. The normal factors in \eqref{flat:IIA-normal-pair}
telescope, while the supported term occurs once per chart.
This gives
\begin{equation}
 \begin{aligned}
 H_{\mathrm{inv},f}&=H_{\mathrm{tower}}+H_{\mathrm{loc}}\,,\\
 H_{\mathrm{res},f}&=H_{\mathrm{tower}}+fH_{\mathrm{loc}}\,,\\
 H^{\mathrm{ADHM}}_f&=H_{\mathrm{tower}}+f^2H_{\mathrm{loc}}\,.
 \end{aligned}
 \label{large:three-sectors}
\end{equation}
The first two identities follow from quotient and resolution
geometry. The third uses \eqref{flat:constants}, adding the
proposed adjoint sector to the single supported copy already
present in the invariant character. All three statements concern
the finite-$f$ sphere determinant.

At round superconformal sources this decomposition reduces to
\begin{equation}
 H_{\mathrm{inv},f}
   =\frac12H^{\mathrm B}_f+\frac12H^{\mathrm B}_1\,,
 \qquad H_{\mathrm{loc}}=\frac12H^{\mathrm B}_1\,.
 \label{flat:round-factorization}
\end{equation}
Consequently
\begin{equation}
 \boxed{\displaystyle
 \cA_{\mathrm{ADHM}}(f)
 =\frac12A_{\mathrm{ABJM}}(f)
       +\frac{f^2}{2}A_{\mathrm{ABJM}}(1)\,.}
 \label{flat:round-ADHM-A}
\end{equation}
This is the constant conjectured for the $N_f$ Fermi gas
\cite{Hatsuda:2014vsa}. Its reproduction
by the fixed-locus prescription is described in
\cite{Hosseini:2026kyx}. A spectral calculation combining the
invariant bulk spectrum with the seven-dimensional
$\SU(f)$ vector multiplet on $\mathrm{AdS}_4\times S^3$
obtains the same round result
\cite[Appendix~H]{Kurlyand:2026cyz}. Each of its
$f^2-1$ adjoint generators contributes
$A_{\mathrm{ABJM}}(1)/2$, in agreement with the supported
character in \eqref{flat:round-factorization}. This supplies
a spectral check at the round superconformal point.
The general-source formula
\eqref{flat:ADHM-sine} allows the supported operator to be
tested away from this symmetric specialization.

\subsection{Geometric specializations and microscopic comparisons}
\label{flat:QFT}

The source dependence of the sphere constant distinguishes the
normal circle tower from the spectrum supported on the singular
surface. Two source families have explicit microscopic spectral
descriptions that test this separation, including its finite
normalization. Their different adjoint assignments lead to
different squashing dependence.

\subsubsection{Correlated sources}
\label{flat:QFT-correlated}

For $b>0$ and $\eta_1,\eta_2\in(-1,1)$, take
\begin{equation}
 \boldsymbol d=\frac1{1+b^2}
 \bigl(b^2(1+\eta_2),b^2(1-\eta_2),1+\eta_1,1-\eta_1\bigr)\,.
 \label{flat:correlated-family}
\end{equation}
The equivariant periods are
\begin{equation}
 (a_1,a_2,a_3,a_4)=
 \left(\frac{b(1+\eta_2)}2,\frac{b(1-\eta_2)}2,
       \frac{1+\eta_1}{2b},\frac{1-\eta_1}{2b}\right)\,.
 \label{flat:correlated-periods}
\end{equation}
In particular, $a_1+a_2=b$ and $a_3+a_4=b^{-1}$.
Writing $D_j=1-\eta_j^2$, the products
$a_1a_2=b^2D_2/4$ and $a_3a_4=D_1/(4b^2)$ make the
inverse-Euler sum independent of $b$. The curvature density
\eqref{flat:ADHM-chart-curvature} simplifies to
\begin{equation}
 \mathcal R_r=1-\frac4{D_2}
       +\frac{4/D_2-1}{b^2x_ry_r}\,.
 \label{flat:correlated-curvature}
\end{equation}
Its first term contributes $f(1-4/D_2)$ to the chart sum.
The second uses
$\sum_r(x_ry_r)^{-1}=4b^2/(fD_1)$, so its dependence
on $b$ also cancels. The two characteristic integrals give
\begin{equation}
 \cC=\frac{2}{\pi^2fD_1D_2}\,,\qquad
 \cB=\frac{3+\eta_2^2}{24D_2}
             \left(\frac4{fD_1}-f\right)\,.
 \label{flat:correlated-CB}
\end{equation}

The determinant simplifies for the same geometric reason.
The reduced triple $(a_1,a_2,b^{-1})$ contains an external
period, while its other two periods sum to $b$.
In the numerator of \eqref{iia:Phi}, the two
$\sinh(t/b)$ terms cancel. The identity
\begin{equation*}
 \sinh((a_1+a_2)t)-\sinh(a_1t)-\sinh(a_2t)
 =4\sinh\frac{bt}{2}\sinh\frac{a_1t}{2}\sinh\frac{a_2t}{2}
\end{equation*}
cancels three denominator factors, leaving
\begin{equation}
 \Phi_{a_1,a_2,b^{-1}}(t)
            =\frac1{4\sinh^2(t/(2b))}\,.
 \label{flat:correlated-Phi}
\end{equation}
In the supported character \eqref{flat:local-character},
$a_1+a_2=b$ cancels the factor $1-\mathrm e^{-t/b}$.
The remaining expression is
\begin{equation}
 H_{\mathrm{loc}}(t)
 =\frac1{8\sinh(bt/2)\sinh(a_1t/2)\sinh(a_2t/2)}
 =\frac{\coth(a_1t/2)+\coth(a_2t/2)}{8\sinh^2(bt/2)}\,.
 \label{flat:correlated-local-kernel}
\end{equation}
Together with the normal projection \eqref{large:tower},
this expresses both contributions through the normalized
ABJM character \eqref{flat:constant-map-character}:
\begin{align}
 H_{\mathrm{tower}}(t)
   =\frac14\sum_{\pm}H^{\mathrm B}_{f(1\pm\eta_1)}(t/b)\,,\qquad
 H_{\mathrm{loc}}(t)
   =\frac14\sum_{\pm}H^{\mathrm B}_{1\pm\eta_2}(bt)\,.
 \label{flat:correlated-factorization}
\end{align}
Each complete ABJM block has spectral zeta value zero at
the origin. By \eqref{geom:scale-invariance}, neither rescaling
of $t$ adds a finite logarithm to its determinant. Applying $\mathscr D$ to
$H_{\mathrm{tower}}+f^2H_{\mathrm{loc}}$ gives
\begin{equation}
 \cA=\frac14\sum_{\pm}A_{\mathrm{ABJM}}(f(1\pm\eta_1))
       +\frac{f^2}{4}
                  \sum_{\pm}A_{\mathrm{ABJM}}(1\pm\eta_2)\,.
 \label{flat:correlated-A}
\end{equation}
All three Airy coefficients are independent of squashing along
this correlated source path. The topological deformation
$\eta_1$ changes the normal tower in the determinant, whereas
$\eta_2$ changes its supported part. For $f>1$, the invariant
and resolved spectra replace $f^2$ by $1$ and $f$ in the
second term, giving distinct finite constants.

The microscopic matrix integral has precisely the same
squashing independence. Its normalized density operator is
the deformed hyperbolic gas after the rescaling
$t=\pi\sigma/b$. Appendix~\ref{app:ADHM-correlated}
derives this identification, including the cancellation
between the neutral-adjoint factor and the measure Jacobian.
It realizes the enhanced-supersymmetry squashing relation
\cite[Appendix~A.2]{Minahan:2021pfv} in its source-rescaled
form \cite[Eq.~(40)]{Thull:2022lif}.
The spectral coefficients \cite[Eq.~(1.12)]{Nosaka:2015iiw}
then agree with \eqref{flat:correlated-CB}.
Equation~\eqref{flat:correlated-A} also reproduces the finite
constant proposed from the WKB expansion
\cite[Section~4.1]{Nosaka:2015iiw}, whose independent
finite-rank tests in that work concern the deformed ABJM
family \cite[Section~5]{Nosaka:2015iiw}.
The geometric calculation fixes this same constant, including
its source dependence and absolute normalization, within the
proposed adjoint prescription.

\subsubsection{Tuned adjoint mass}
\label{flat:QFT-tuned}

The tuned family is defined for real $b>1$ by
\begin{equation}
 \boldsymbol d=
 \left(\frac{2}{b^2+1},\frac{b^2-1}{b^2+1},
       \frac{1+\eta}{2},\frac{1-\eta}{2}\right)\,,\qquad
 \Delta_T=-\frac{f\eta}{2}\,,\qquad |\eta|<1\,.
 \label{flat:tuned-sources}
\end{equation}
It has $\Delta_3=1$ and equal fundamental charges $1/2$,
whereas \eqref{flat:correlated-family} assigns
$\Delta_3=2/(1+b^2)$. These are distinct microscopic
source families for $b>1$, with vanishing independent
flavor splittings in both cases.
The geometric periods are
\begin{equation}
 (a_1,a_2,a_3,a_4)=
 \left(\frac1b,\frac{b^2-1}{2b},
       \frac{Q(1+\eta)}4,\frac{Q(1-\eta)}4\right)\,.
 \label{flat:tuned-periods}
\end{equation}
Both pairs now sum to $Q/2$, and their products are
$a_1a_2=(b^2-1)/(2b^2)$ and
$a_3a_4=Q^2(1-\eta^2)/16$.
The volume follows from their product. For the curvature,
\eqref{flat:ADHM-chart-curvature} becomes
\begin{equation}
 \mathcal R_r=-\frac{b^4-b^2+2}{b^2-1}
       +\frac{3b^4+1}{2b^2(b^2-1)x_ry_r}\,.
 \label{flat:tuned-curvature}
\end{equation}
The first term occurs in each of the $f$ charts.
The normal telescope \eqref{flat:ADHM-curvature-telescope}
sums the second, giving
\begin{align}
 \cC&=\frac{4b^4}
 {\pi^2f(b^2-1)(b^2+1)^2(1-\eta^2)}\,,\notag\\
 \cB&=\frac{3b^4+1}
 {3f(b^2-1)(b^2+1)^2(1-\eta^2)}
       -\frac{f(b^4-b^2+2)}{24(b^2-1)}\,.
 \label{flat:tuned-CB}
\end{align}
These two terms in $\cB$ come from resolved curvature.
The adjoint completion enters separately through the finite
determinant.

The reduced periods are $(b^{-1},(b^2-1)/(2b),Q/2)$.
They again contain $b^{-1}$, and the remaining pair sums to
$b$. Symmetry of $\Phi$ in its three internal periods gives
the same cancellation as in \eqref{flat:correlated-Phi},
\begin{equation}
 \Phi_{1/b,(b^2-1)/(2b),Q/2}(t)
             =\frac1{4\sinh^2(t/(2b))}\,.
 \label{app:ADHM-tuned-Phi}
\end{equation}
The supported character has a different reduction.
Using $b-a_2=Q/2$ in \eqref{flat:local-character} gives
\begin{equation}
 H_{\mathrm{loc}}(t)
 =\frac{\sinh(Qt/4)}
 {8\sinh(bt/2)\sinh^2(t/(2b))\sinh(a_2t/2)}
 =\frac{\coth(a_2t/2)-\coth(bt/2)}
             {8\sinh^2(t/(2b))}\,.
 \label{flat:tuned-local-kernel}
\end{equation}
The difference of hyperbolic cotangents and the normal tower give
\begin{align}
 H_{\mathrm{tower}}(t)
  =\frac14\sum_\pm
       H^{\mathrm B}_{f(b^2+1)(1\pm\eta)/2}(t/b)\,,\qquad
 H_{\mathrm{loc}}(t)
  =\frac14\left[
       H^{\mathrm B}_{b^2-1}(t/b)-H^{\mathrm B}_{2b^2}(t/b)
                \right]\,.
 \label{app:ADHM-tuned-character}
\end{align}
All arguments are positive in the stated source chamber.
The normalized determinant of \eqref{large:three-sectors}
is consequently
\begin{align}
 \cA={}\frac14\sum_{\pm}
 A_{\mathrm{ABJM}}\!\left(\frac{f(b^2+1)(1\pm\eta)}2\right)
 +\frac{f^2}{4}
 \left[A_{\mathrm{ABJM}}(b^2-1)-A_{\mathrm{ABJM}}(2b^2)\right]\,.
 \label{flat:tuned-A}
\end{align}
As in the correlated example, the complete ABJM blocks add
no scale logarithm. Here the FI deformation changes only
the normal tower, while squashing changes both the tower
and the supported contribution. The factor $f^2$ has the
same geometric and adjoint origin as in
\eqref{flat:correlated-A}. No restriction to integer $b^2$
has entered the character calculation.

For this source assignment the matrix integral also admits
an exact normalized density operator at continuous $b>1$
\cite[Eqs.~(5.5)--(5.9)]{Kubo:2025dot}.
Appendix~\ref{app:ADHM-tuned} gives the mass and FI dictionary
and tracks the neutral factors and integration measure.
At $b^2=2n-1$, $n\ge2$, the fundamental determinant becomes
a finite product of shifted hyperbolic functions. This
identifies the operator with a round-sphere circular-quiver
operator at specified complex sources
\cite[Eqs.~(5.12)--(5.13)]{Kubo:2025dot}.
Its semiclassical coefficients agree with
\eqref{flat:tuned-CB} \cite[Eq.~(5.18)]{Kubo:2025dot}.
Appendix~\ref{app:ADHM-b3} gives a complementary check of
the FI-dependent $\cB$ at $b^2=3$ by comparing coordinate
potentials within the formal Wigner expansion.

The $f=1$ specialization of \eqref{flat:tuned-A} agrees
with the three-term quantum-curve result at odd $b^2$
\cite[Section~3.2, Eq.~(3.40)]{Kubo:2024qhq}.
The general-flavor expression was proposed from finite-rank
sphere integrals on the same odd-$b^2$ family
\cite[Eq.~(3.9) and Appendix~C.2]{Bobev:2025ltz}.
The circular-quiver calculation recovers it through a proposed
WKB resummation and a numerically checked summation identity
\cite[Sections~III.B--III.C and Eq.~(5.17)]{Kubo:2025dot}.
The extension of the complete microscopic Airy expression to
continuous $b$ remains conjectural. The bulk constant
\eqref{flat:tuned-A} follows throughout $b>1$ from the exact
character reduction and the proposed adjoint completion.

\subsection{Exact circle reduction and arbitrary-genus coefficients}
\label{large:fixed}
\label{large:reduced}
\label{flat:IIA-ADHM}

We take $N,f\to\infty$ at fixed geometric sources and fixed
$\lambda=N/f$. In particular, fixing a nonzero
$d_4-d_3$ also fixes $\Delta_T/f$. The exact finite-order
decomposition \eqref{large:three-sectors} separates the
normal circle tower from the supported term. In the notation
of Section~\ref{sec:IIA}, its reduced periods and circle
spacings are
\begin{equation}
 (u,v,w)=(a_1,a_2,a_3+a_4)\,,\qquad
 (h_+,h_-)=(a_3,a_4)\,.
 \label{large:ADHM-reduction}
\end{equation}

Collecting the powers of $f$ in \eqref{flat:ADHM-CB} gives
the rank data for \eqref{iia:input},
\begin{align}
 C_0&=\frac{2}{\pi^2Q^4d_1d_2d_3d_4}\,,\notag\\
 B_0&=\frac1{24}
      -\frac1{12}\left(\frac1{d_1}+\frac1{d_2}\right)
      +\frac1{6Q^2d_1d_2}\,,\notag\\
 B_1&=-\frac1{12}\left(\frac1{d_3}+\frac1{d_4}\right)
      +\frac1{6Q^2}
        \left(\sum_{I<J}\frac1{d_Id_J}-\frac1{d_1d_2}\right)\,.
 \label{flat:IIA-ADHM-rank}
\end{align}
Equations~\eqref{iia:lowalpha} and \eqref{iia:pcoef} then give
the complete determinant expansion
\begin{equation}
 \boxed{\begin{aligned}
 \alpha_0&=A_{\mathrm{loc}}
  +\frac{\zeta'(-2)}2p_{-1}(u,v,w)(h_+^2+h_-^2)\,,
 &\ell_A&=\frac1{12}\,,\\
 \alpha_1&=D(u,v,w)
       -\frac1{24}\log\frac{h_+h_-}{(2\pi)^2}\,,\\
 \alpha_g&=\Gamma(2g-2)\zeta(2g-2)\,
    p_{g-1}(u,v,w)
       \bigl(h_+^{2-2g}+h_-^{2-2g}\bigr)\,,
 &&g\ge2\,.
 \end{aligned}}
 \label{flat:IIA-ADHM-alpha}
\end{equation}
The constant $A_{\mathrm{loc}}$ is the explicit fourth-order
sine \eqref{flat:finite-local-A}. All periods of $D(u,v,w)$
are positive in the initial ADHM chamber.
The two thermal towers inherit $p_0=-1/12$ from
\eqref{iia:lowp}. Each contributes $-\log(fh/2\pi)/24$
through the $m=0$ term of \eqref{iia:Mellin}, giving
$-\log f/12$ in $\cA$ and $+\log f/12$ in the free energy.
Together, \eqref{flat:IIA-ADHM-rank} and \eqref{flat:IIA-ADHM-alpha}
determine the full perturbative strong-coupling $F_g$ at
arbitrary genus through \eqref{iia:F0}--\eqref{iia:Fg}, with
all three geometric sources retained.

On the two source families, \eqref{flat:correlated-Phi} and
\eqref{app:ADHM-tuned-Phi} give
$\Phi(t)=\sum_{n\ge1}n\e^{-nt/b}$, whose spectral zeta is
$b^s\zeta(s-1)$. Its value at zero is $-1/12$, and hence
$D=\zeta'(-1)-\log b/12$. This scale term belongs to the
reduced determinant, whose parity differs from that of the
complete sphere character.

At round superconformal sources, $D=\zeta'(-1)$.
The local character has spectral zeta
\begin{equation}
 \zeta_{\mathrm{loc}}(s)
 =2^{s-2}\zeta(s-2)+(1/4-2^{s-2})\zeta(s)\,.
 \label{flat:IIA-ADHM-local-zeta}
\end{equation}
This follows by expanding the specialization
$x^2/[(1-x)^3(1+x)]$ of \eqref{flat:local-character},
with $x=\mathrm e^{-t/2}$.
The coefficient of $x^n$ is
$n^2/4-1/8+(-1)^n/8$.
Differentiating at zero fixes
\begin{equation}
 \begin{gathered}
 \alpha_0=\frac{\log2-\zeta(3)/\pi^2}{8}\,,\qquad
 \alpha_1=\zeta'(-1)+\frac1{12}\log(4\pi)\,,\\
 \boxed{\displaystyle
 \alpha_{m+1}
   =-\frac{2^{2m-1}\zeta(2m)B_{2m+2}}{m(m+1)}\,,
 \qquad m\ge1\,.}
 \end{gathered}
 \label{flat:IIA-ADHM-round}
\end{equation}
Here $(C_0,B_0,B_1)=(2/\pi^2,-1/8,1/2)$. With
$L=\lambda+1/8$, the first two full coefficients are
\begin{align}
 F_{0,\mathrm{ADHM}}
   &=\frac{\pi\sqrt2}{3}L^{3/2}
                  -\frac{\log2-\zeta(3)/\pi^2}{8}\,,\notag\\
 F_{1,\mathrm{ADHM}}
   &=-\frac{\pi\sqrt{2L}}4+\frac14\log(2L)
     +\frac56\log2-\frac1{12}\log\pi-\zeta'(-1)\,.
 \label{flat:IIA-ADHM-F01}
\end{align}
The expansion also contains the separate $+\log f/12$.
The genus-one expression agrees, including its finite
normalization, with the algebraic strong-coupling part of the
exact matrix-model result \cite{Grassi:2014vwa}.
Appendix~\ref{flat:IIA-GM} derives the additive conversion
from the Gaussian limit of the microscopic integral.
The constant in $F_0$ follows from the leading large-$f$
term of \eqref{flat:round-ADHM-A}, in agreement with the
$N_f$ Fermi-gas proposal \cite{Hatsuda:2014vsa}.

\subsection{The reduced threefold, its D6 divisor and characteristic classes}
\label{flat:IIA-ADHM-geometry}

Write the charged coordinates as $y_+,y_-$ and put
$T=y_+y_-$. The circle moment map is
$\mu_M=|y_+|^2-|y_-|^2$.
At positive level $y_+$ is nonzero, so the complexified circle
sets $y_+=1$. At negative level $y_-$ is nonzero and can
instead be set to one. Both quotient charts
are therefore global affine threefolds,
\begin{equation}
 Y_\pm=\mathbb C^3_{z_1,z_2,T}\,,\qquad
 D_{\mathrm A}=\{T=0\}\simeq\mathbb C^2\,.
 \label{flat:IIA-ADHM-quotient}
\end{equation}
The finite quotient has invariant equation
$UV=T^f$, with $U=y_+^f,V=y_-^f$.
Its transverse $A_{f-1}$ singularity reduces to $f$
coincident D6 branes on $D_{\mathrm A}$, as in
\cite[Section~6.1.1]{Benini:2009qs}.
The primitive line remembers the degeneration even though
each chamber is affine.

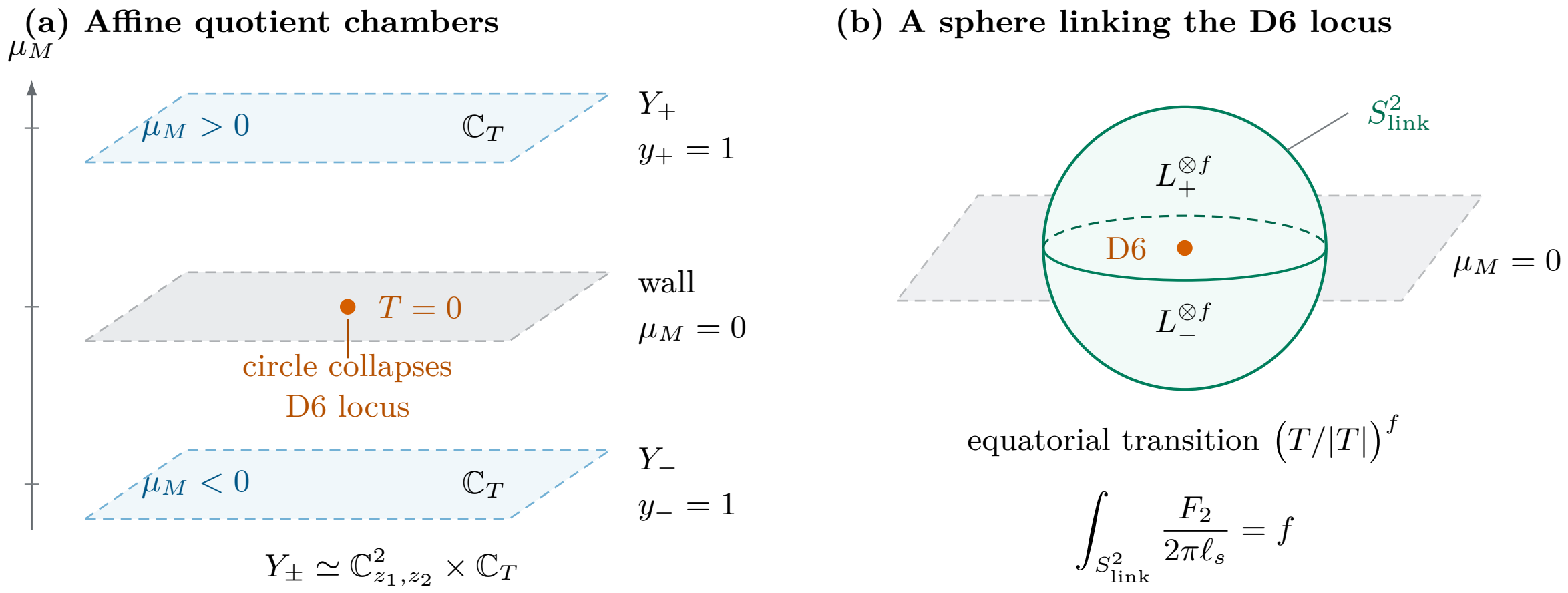
\begin{figure}[htbp]
\centering
\begingroup%
\definecolor{acBlue}{HTML}{0072B2}%
\definecolor{acGreen}{HTML}{009E73}%
\definecolor{acD6}{HTML}{D55E00}%
\definecolor{acInk}{HTML}{333A40}%
\definecolor{acWall}{HTML}{E9EBED}%
\begin{tikzpicture}[x=1cm,y=1cm,
  font=\fontsize{9}{10.6}\selectfont,
  acAxis/.style={draw=acInk!75,line width=.55pt,
    -{Latex[length=1.6mm,width=1.1mm]}},
  acCut/.style={draw=acBlue!55,densely dashed,line width=.5pt},
  acLeader/.style={draw=acInk!65,line width=.45pt},
  acSphere/.style={draw=acGreen!80!black,line width=.8pt}]
\path[use as bounding box] (0,0) rectangle (15.8,5.95);

\node[anchor=west,font=\fontsize{9}{10.6}\selectfont\bfseries]
 at (.08,5.68) {(a) Affine quotient chambers};
\node[anchor=west,font=\fontsize{9}{10.6}\selectfont\bfseries]
 at (8.12,5.68) {(b) A sphere linking the D6 locus};

\draw[acAxis] (.30,.67)--(.30,5.13);
\node[anchor=south] at (.30,5.18) {$\mu_M$};
\foreach \acH in {1.12,4.65}{
 \path[fill=acBlue!6]
  (.83,\acH-.34)--(5.03,\acH-.34)
  --(6.03,\acH+.34)--(1.83,\acH+.34)--cycle;
 \draw[acCut]
  (.83,\acH-.34)--(5.03,\acH-.34)
  --(6.03,\acH+.34)--(1.83,\acH+.34)--cycle;}

\path[fill=acWall]
 (.83,2.54)--(5.03,2.54)--(6.03,3.22)--(1.83,3.22)--cycle;
\draw[draw=acInk!40,densely dashed,line width=.5pt]
 (.83,2.54)--(5.03,2.54)--(6.03,3.22)--(1.83,3.22)--cycle;
\foreach \acH in {1.12,2.88,4.65}
 \draw[draw=acInk!65,line width=.45pt] (.23,\acH)--(.37,\acH);

\node[anchor=west,align=left] at (6.17,4.65)
 {$Y_+$\\[2pt]$y_+=1$};
\node[anchor=west,align=left] at (6.17,2.88)
 {wall\\[2pt]$\mu_M=0$};
\node[anchor=west,align=left] at (6.17,1.12)
 {$Y_-$\\[2pt]$y_-=1$};
\node[anchor=west,text=acBlue!75!black] at (1.25,4.65)
 {$\mu_M>0$};
\node[anchor=west,text=acBlue!75!black] at (1.25,1.12)
 {$\mu_M<0$};
\node[anchor=west] at (4.43,4.65) {$\mathbb C_T$};
\node[anchor=west] at (4.43,1.12) {$\mathbb C_T$};

\coordinate (acOriginA) at (3.43,2.88);
\fill[acD6] (acOriginA) circle (2.2pt);
\node[anchor=west,text=acD6!85!black] at (3.60,2.88) {$T=0$};
\draw[draw=acD6!80!black,line width=.5pt]
 (3.43,2.76)--(3.43,2.37);
\node[align=center,text=acD6!85!black] at (3.43,2.10)
 {circle collapses\\[1pt]D6 locus};
\node[align=center] at (3.87,.30)
 {$Y_\pm\simeq\mathbb C^2_{z_1,z_2}\times\mathbb C_T$};

\coordinate (acOriginB) at (11.72,3.46);
\path[fill=acWall!75]
 (8.87,2.94)--(13.87,2.94)--(14.67,3.98)--(9.67,3.98)--cycle;
\draw[draw=acInk!35,densely dashed,line width=.5pt]
 (8.87,2.94)--(13.87,2.94)--(14.67,3.98)--(9.67,3.98)--cycle;
\path[fill=acGreen!5] (acOriginB) circle (1.40cm);
\draw[acSphere] (acOriginB) circle (1.40cm);
\draw[draw=acGreen!65!black,densely dashed,line width=.6pt]
 (10.32,3.46) arc[start angle=180,end angle=0,x radius=1.40cm,y radius=.32cm];
\draw[draw=acGreen!80!black,line width=.7pt]
 (10.32,3.46) arc[start angle=180,end angle=360,x radius=1.40cm,y radius=.32cm];
\node at (11.72,4.17) {$L_+^{\otimes f}$};
\node at (11.72,2.72) {$L_-^{\otimes f}$};
\fill[acD6] (acOriginB) circle (2.2pt);
\node[anchor=east,text=acD6!85!black] at (11.48,3.46) {D6};
\draw[acLeader] (12.73,4.43)--(13.34,4.80);
\node[anchor=west,text=acGreen!70!black] at (13.39,4.80) {$S^2_{\rm link}$};
\node[anchor=west] at (14.24,3.31) {$\mu_M=0$};
\node[align=center] at (11.72,1.57)
 {equatorial transition $\bigl(T/|T|\bigr)^f$};
\node at (11.72,.60)
 {$\displaystyle\int_{S^2_{\rm link}}\frac{F_2}{2\pi\ell_s}=f$};
\end{tikzpicture}%
\endgroup%
\caption{The ADHM circle reduction in the transverse orbit space
with coordinates $(2\operatorname{Re}T,2\operatorname{Im}T,\mu_M)$.
The common $\mathbb C^2_{z_1,z_2}$ factor is suppressed.
(a) Nonzero moment levels give the affine chambers $Y_\pm$.
The grey central plane is the wall $\mu_M=0$.
The circle collapses only at its marked origin $T=0$, whose
product with the suppressed $\mathbb C^2$ is the D6 locus.
At all other points of the wall the circle remains nondegenerate.
(b) A small linking sphere crosses the wall along its equator.
The unitary transition of the physical circle line is
$(T/|T|)^f$, giving the displayed flux in the RR normalization
of Section~\ref{sec:RR-classes}.
The sphere is oriented for positive D6 charge.
The planes are shown as truncated coordinate patches.}
\label{geom:ADHM-circle}
\end{figure}

The tangent roots on either chamber are $(-u,-v,-w)$
with \eqref{large:ADHM-reduction}. For an associated-line
coordinate $v$ of primitive charge $+1$ and no independent
torus weight, the regular coordinates $v_+=v/y_+$ and
$v_-=y_-v$ have weights $a_3$ and $-a_4$, respectively.
The common tangent roots therefore accompany different
equivariant line lifts. Using \eqref{iia:varrho} gives
\begin{equation}
 c_1^T(L_+)|_0=h_+\,,\qquad
 c_1^T(L_-)|_0=-h_-\,,\qquad
 (\varrho_+,\varrho_-)=(d_3,-d_4)\,.
 \label{flat:IIA-ADHM-RR}
\end{equation}
On the overlap, $v_-=Tv_+$. The physical $f$-fold
line has transition $T^f$, so
\begin{equation}
 c_1^T(L_-)-c_1^T(L_+)=[D_{\mathrm A}]_T
                      =-(a_3+a_4)\,.
 \label{flat:IIA-ADHM-wall}
\end{equation}
This jump gives the charge-$f$ RR magnetic source at $T=0$
on the wall $\mu_M=0$ (Figure~\ref{geom:ADHM-circle}).
A small two-sphere linking the D6 locus
in the real seven-dimensional quotient has nonzero circle
Chern number, even though the ordinary line on each
$\mathbb C^3$ slice is trivial.

Equivariant integration now has one fixed point per chamber.
The ratio $c_3^T(\Lambda^2TY)/e_T(TY)$ is
$(u+v)(u+w)(v+w)/(uvw)$, so \eqref{iia:Ered} gives
\begin{equation}
 \boxed{\displaystyle
 \mathcal E^{\mathrm{red}}_{g,\mathrm{ADHM}}
 =\frac{(d_1+d_2)(d_1+d_3+d_4)(d_2+d_3+d_4)}
        {d_1d_2(d_3+d_4)}
          \bigl(d_3^{2-2g}+d_4^{2-2g}\bigr)\,.}
 \label{flat:IIA-ADHM-E}
\end{equation}
For every refinement degree, the same substitution in
\eqref{iia:Ichar} gives
\begin{equation}
 \mathcal I^{\mathrm{ADHM}}_{g,n}
 =\bigl(d_3^{2-2g}+d_4^{2-2g}\bigr)
 H_{g,n}\!\left(\frac{d_1}{2},\frac{d_2}{2},
                              \frac{d_3+d_4}{2}\right)\,,
 \qquad 0\le n\le g\,.
 \label{flat:IIA-ADHM-refinement}
\end{equation}
Together with \eqref{iia:Fhat}, this evaluates the bulk
characteristic classes at arbitrary sources and genus.
At symmetric sources,
$\mathcal E^{\mathrm{red}}_{g,\mathrm{ADHM}}=9\,2^{2g-1}$.

For the rank-$f$ Chan--Paton bundle $\mathcal V_f$, the supported class
$(\mathcal O_F-K_F)\otimes\operatorname{End}\mathcal V_f$
combines the neutral term of the projected cover with the
proposed $\mathfrak{su}(f)$ completion. Its contribution
$f^2A_{\mathrm{loc}}$ in \eqref{large:three-sectors} shifts
$F_0$ by $-A_{\mathrm{loc}}$ at fixed geometric sources.
Away from the D6 locus,
$\mathrm e^\phi\sim\lambda^{1/4}/f$, so the boundary-number
counting of \eqref{iia:Veneziano} applies.

Holding the microscopic FI parameter fixed in
\eqref{flat:ADHM-dictionary} instead gives
$d_4-d_3=O(f^{-1})$ and requires expanding
$\cC,\cB,\cA$ along the same source path.

\section{The quadric: free circles and a singular D6 divisor}
\label{v52:section}

The cone over $V^{5,2}$ provides two reductions with the same
leading volume and different localized spectra.  It is the
Calabi--Yau quadric
\begin{equation}
 X=\{z_0^2+A_1B_1+A_2B_2=0\}\subset\mathbb C^5 \,.
 \label{v52:cone}
\end{equation}
A circle rotating both $A_a$'s with charge $+1$ and both
$B_a$'s with charge $-1$ acts freely on the link.  Rotating
only $A_1,B_1$ fixes an $A_1$ surface in the cone.  Their
finite quotients give, respectively, a Chern--Simons theory and
a theory with fundamental matter
\cite{Martelli:2009ga,Jafferis:2009th}.  The distinction persists
after circle reduction. The first reduction yields a smooth six-dimensional
Type IIA internal space, while the second carries D6 branes on a
singular divisor.

The relative determinant on the covering quadric and its free
projection were introduced in
\cite[Section~6]{BenettiGenolini:2026kjy}.  The fixed-locus extension,
the symmetric-source curvature coefficients, and their relation to
the effective twisted superpotential were developed in
\cite{Hosseini:2026kyx}.  We retain these prescriptions and evaluate the
finite-squashing sphere function throughout its geometric source
family.  The resulting determinant admits an exact microscopic
test at $b^2=2$.  Its circle decomposition also identifies the
reduced tangent geometry and RR line, from which we obtain the
complete strong-coupling genus expansion and its finite refinement
grading.

\subsection{The two theories and their source dictionaries}
\label{v52:models}

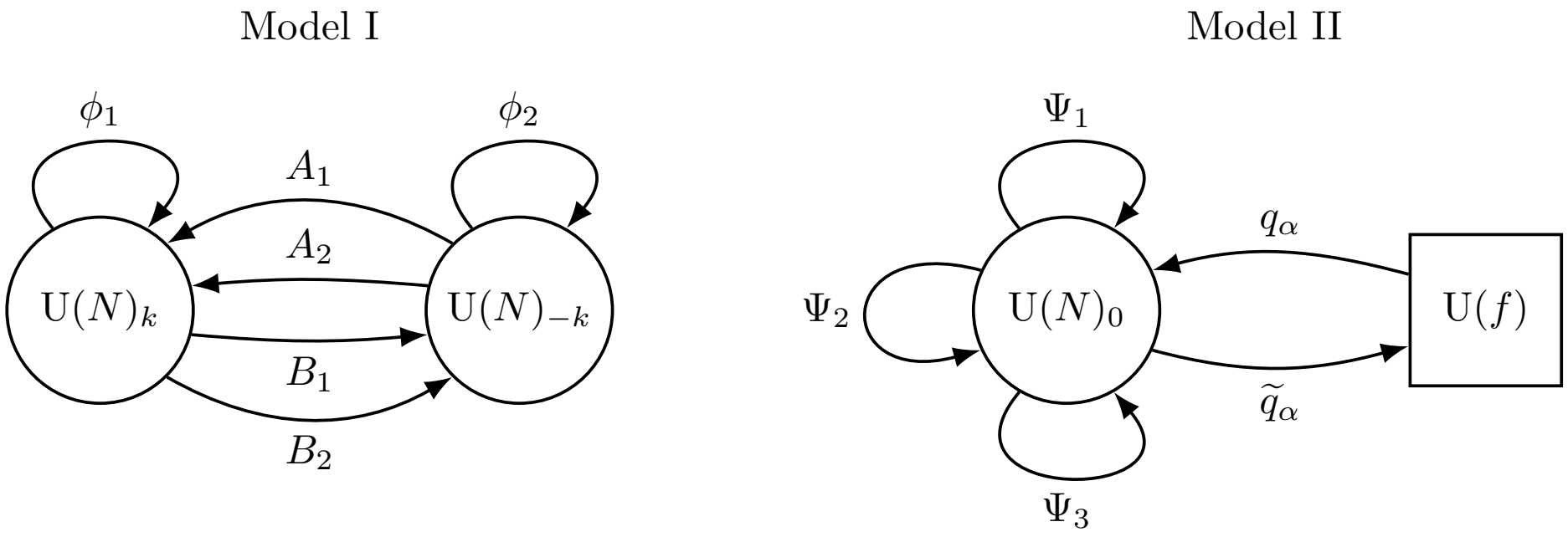
\begin{figure}[htbp]
 \centering
\begin{tikzpicture}[>=Latex,line width=.7pt,font=\small,scale=.92,transform shape,
 gauge/.style={circle,draw,minimum size=16mm,inner sep=1pt},
 flavor/.style={rectangle,draw,minimum size=13mm,inner sep=1pt}]
 \node at (1.8,2.45) {Model I};
 \node[gauge] (L) at (0,0) {$\U(N)_k$};
 \node[gauge] (R) at (3.6,0) {$\U(N)_{-k}$};
 \draw[->] (R.135) to[out=150,in=30]
      node[above] {$A_1$} (L.45);
 \draw[->] (R.165) to[out=175,in=5]
      node[above] {$A_2$} (L.15);
 \draw[->] (L.345) to[out=-5,in=185]
      node[below] {$B_1$} (R.195);
 \draw[->] (L.315) to[out=-30,in=210]
      node[below] {$B_2$} (R.225);
 \draw[->] (L.120) to[out=130,in=50,looseness=4]
      node[above] {$\phi_1$} (L.60);
 \draw[->] (R.120) to[out=130,in=50,looseness=4]
      node[above] {$\phi_2$} (R.60);
 \node at (10.0,2.45) {Model II};
 \node[gauge] (G) at (8.3,0) {$\U(N)_0$};
 \node[flavor] (F) at (11.9,0) {$\U(f)$};
 \draw[->] (F.155) to[out=165,in=15]
      node[above] {$q_\alpha$} (G.25);
 \draw[->] (G.335) to[out=-15,in=195]
      node[below] {$\widetilde q_\alpha$} (F.205);
 \draw[->] (G.120) to[out=130,in=50,looseness=4]
      node[above] {$\Psi_1$} (G.60);
 \draw[->] (G.155) to[out=165,in=195,looseness=5]
      node[left] {$\Psi_2$} (G.205);
 \draw[->] (G.240) to[out=230,in=310,looseness=4]
      node[below] {$\Psi_3$} (G.300);
 \end{tikzpicture}
 \caption{The two $V^{5,2}$ quivers. In all quiver figures, circles
 are labelled by the full gauge group and its Chern--Simons level,
 and squares by the flavor group. Each arrow represents a chiral
 multiplet, fundamental at its head and antifundamental at its tail.
 A loop denotes an adjoint chiral multiplet of the corresponding
 gauge group. Model I has two pairs of bifundamentals, and Model II
 has three adjoints and $f$ fundamental pairs indexed by
 $1\leq\alpha\leq f$. Their superpotentials are given in
 \eqref{v52:superpotentials}.}
 \label{v52:quivers}
\end{figure}

We call the free quotient Model I.  Its gauge group is
$\U(N)_k\times\U(N)_{-k}$, with $A_1,A_2$ in
$(\boldsymbol N,\overline{\boldsymbol N})$, $B_1,B_2$ in
the conjugate representation, and adjoints $\phi_1,\phi_2$.
Model II has gauge group $\U(N)_0$, adjoints
$\Psi_1,\Psi_2,\Psi_3$, and $f$ fundamental pairs
$(q_\alpha,\widetilde q_\alpha)$.
Here $k,f$ are positive integers. The superpotentials of the quivers in
Figure~\ref{v52:quivers} are
\cite{Martelli:2009ga,Jafferis:2009th}
\begin{align}
 W_{\mathrm I}
 &=\Tr\!\left[
 \phi_1^3+\phi_2^3+\phi_1(A_1B_1+A_2B_2)
                  +\phi_2(B_1A_1+B_2A_2)\right]\,,\notag\\
 W_{\mathrm{II}}
 &=\Tr\!\bigl(\Psi_3[\Psi_1,\Psi_2]\bigr)
 +\sum_{\alpha=1}^{f}\widetilde q_\alpha
       (\Psi_1\Psi_2+\Psi_2\Psi_1-\Psi_3^2)q_\alpha \,.
 \label{v52:superpotentials}
\end{align}

The two geometric Cartan parameters are $r_1,r_2$.  In the
dimensionless convention of Section~\ref{sec:conventions}, their
microscopic realization is
\begin{align}
 &\Delta_{A_a}=\frac23(1+r_a)\,,\qquad
 \Delta_{B_a}=\frac23(1-r_a)\,,\qquad
 \Delta_{\phi_1}=\Delta_{\phi_2}=\frac23\,,
 &&\text{Model I}\,,\notag\\
 &\Delta_{\Psi_1}=\frac23(1+r_2)\,,\qquad
 \Delta_{\Psi_2}=\frac23(1-r_2)\,,\qquad
 \Delta_{\Psi_3}=\frac23\,,\notag\\
 &\Delta_{q_\alpha}=\Delta_{\widetilde q_\alpha}=\frac13\,,\qquad
 \Delta_T=-\frac{2fr_1}{3}\,,
 &&\text{Model II}\,.
 \label{v52:source-dictionary}
\end{align}
The common topological chemical potential $\Delta_T$ corresponds
to the sphere FI parameter $\zeta=\ii Q\Delta_T/2$.  The
fundamentals have no independent traceless splitting, so
$\nu_\alpha=0$.  Every monomial in
\eqref{v52:superpotentials} has total charge two. In particular,
the flavor coupling fixes
$\Delta_q+\Delta_{\widetilde q}+2\Delta_{\Psi_3}=2$.
We initially work in
\begin{equation}
 b>0\,,\qquad |r_1|<1\,,\qquad |r_2|<1 \,,
 \label{v52:chamber}
\end{equation}
and continue to complex sources with the common spectral cut.

On the abelian mesonic branch of Model I, the F-terms set
$\phi_2=-\phi_1$ and
$3\phi_1^2+A_1B_1+A_2B_2=0$, so
$z_0=\sqrt3\phi_1$ gives \eqref{v52:cone}.
The Chern--Simons interaction leaves the finite relative gauge
action.  In Model II, the monopole relation is
$UV=(2\Psi_1\Psi_2-\Psi_3^2)^f$.
Constant complex rescalings identify the two resulting actions on
$(z_0,A_1,B_1,A_2,B_2)$ as
\begin{equation}
 (0,1,-1,1,-1)\quad\text{for }\mathbb Z_k\,,\qquad
 (0,1,-1,0,0)\quad\text{for }\mathbb Z_f \,.
 \label{v52:quotient-actions}
\end{equation}
The first has no fixed point on the link.  The fixed surface of
the second is
\begin{equation}
 S=\{A_1=B_1=0,\ z_0^2+A_2B_2=0\}
       \simeq\mathbb C^2/\mathbb Z_2 \,,
 \label{v52:fixed-surface}
\end{equation}
whose link is $\mathbb{RP}^3$.  Away from its vertex, the
quotient has a transverse $A_{f-1}$ singularity.
The determinant below uses trivial adjoint holonomy on this link,
as in \cite{Hosseini:2026kyx}.

Permitted FI sources in Model I can be retained without enlarging
the determinant calculation.  With eigenvalue measure
$\rd\lambda/(2\pi)$ and FI insertion
$\exp[\ii\zeta_1\sum\lambda_i+\ii\zeta_2\sum\widetilde\lambda_i]$,
completion of the Chern--Simons squares gives
\begin{equation}
 Z_{\mathrm I}(N;\zeta_1,\zeta_2;\boldsymbol r)
 =\e^{-\ii\pi N(\zeta_1^2-\zeta_2^2)/k}
   Z_{\mathrm I}(N;0,0;\boldsymbol r')\,,\qquad
 r'_a=r_a+\frac{3\ii(\zeta_1+\zeta_2)}{kQ}\,.
 \label{v52:FI-shift}
\end{equation}
Indeed, translating
$\lambda_i=x_i-2\pi\zeta_1/k$ and
$\widetilde\lambda_i=y_i+2\pi\zeta_2/k$ removes the linear
terms and produces the displayed phase and bifundamental-source
shift.  The contour translation is first performed without crossing
chiral poles and then analytically continued.  This fixes both the
source dictionary and the rank-dependent phase.

\subsection{Intrinsic curvature and the partial resolution}
\label{v52:action}

Set
\begin{equation}
 a=\frac Q3\,,\qquad u=-a\,,\qquad
 D_V=(1-r_1^2)(1-r_2^2)\,,\qquad
 \Sigma_V=r_1^2+r_2^2 \,.
 \label{v52:short-data}
\end{equation}
The five ambient tangent weights are
$u,u(1+r_1),u(1-r_1),u(1+r_2),u(1-r_2)$, and
the defining equation has weight $2u$.
Its intrinsic virtual tangent class therefore has Chern polynomial
\begin{equation}
 c(T^{\mathrm{vir}}X;z)=
 \frac{(1+uz)
       [(1+uz)^2-u^2r_1^2z^2]
       [(1+uz)^2-u^2r_2^2z^2]}{1+2uz}\,.
 \label{v52:chern-polynomial}
\end{equation}
Here $z$ is a formal variable.  Expansion gives
\begin{equation}
 c_1=3u\,,\quad c_2=u^2(4-\Sigma_V)\,,\quad
 c_3=u^3(2-\Sigma_V)\,,\quad c_4=u^4D_V\,,\qquad
 e_X=\frac{u^4D_V}{2}\,.
 \label{v52:chern-classes}
\end{equation}
The last quantity is the hypersurface Euler factor, obtained by
dividing the product of the ambient weights by the normal weight.
It supplies the localization measure, while $c_4$ supplies a
characteristic insertion.

For Model I the intrinsic integrals acquire a factor $1/k$.
The relative isolated-orbifold contribution is fixed separately.
The circle-preserving smoothing
$z_0^2+A_1B_1+A_2B_2=\varepsilon^2$ has two fixed points,
$z_0=\pm\varepsilon$, with four local charges
$(1,-1,1,-1)$.  Each carries gravitational M2 charge
$-(k-k^{-1})/24$ in the reference local sector
\cite{Bergman:2009zh}.  Transporting that relative charge to the
cone gives $\Delta\cB=(k-k^{-1})/12$, with the sign dictated
by the fixed-Page-charge transform.  This charge prescription,
established in \cite{Hosseini:2026kyx}, uses the smoothing to count
the local defects while evaluating the equivariant integrals on
the cone.  We retain its equal-rank reference sector and boundary
refinement.  Combining \eqref{v52:chern-classes} with
\eqref{eq:CB-characteristic} yields
\begin{equation}
 \boxed{\begin{aligned}
 \cC_{\mathrm I}
 &=\frac{81}{4\pi^2kQ^4D_V}\,,\\
 \cB_{\mathrm I}
 &=\frac{k}{12}-\frac{2-\Sigma_V}{4kD_V}
                 +\frac{3(4-\Sigma_V)}{4kQ^2D_V}\,.
 \end{aligned}}
 \label{v52:CB-I}
\end{equation}
For example, the intrinsic part independent of $Q^{-2}$ is
$[1-3(2-\Sigma_V)/D_V]/(12k)$. Adding the isolated charge
gives the first two terms displayed above.

The transverse resolution in Model II has a different global
geometry.  Introduce
$U=A_1^f$, $V=B_1^f$, $T=A_1B_1$, so that
\begin{equation}
 UV=T^f\,,\qquad T+z_0^2+A_2B_2=0\,.
 \label{v52:coarse}
\end{equation}
In chart $j$, $0\leq j<f$, the minimal resolution of the
first equation is
\begin{equation}
 U=\xi_j^{j+1}\eta_j^j\,,\qquad
 V=\xi_j^{f-j-1}\eta_j^{f-j}\,,\qquad
 T=\xi_j\eta_j \,.
 \label{v52:ALE-monomials}
\end{equation}
The strict transform of the second equation is consequently
\begin{equation}
 z_0^2+A_2B_2+\xi_j\eta_j=0 \,.
 \label{v52:residual-chart}
\end{equation}
The ambient surface resolution is crepant and the Cartier
equation contains no exceptional divisor, so adjunction
proves crepancy of the fourfold map. The gradient of the strict-transform
equation vanishes only at each chart origin, where the Hessian has rank five.  The
partial resolution retains $f$ four-dimensional ordinary
double points.  In contrast to the $Q^{1,1,1}$ resolution in
Figure~\ref{geom:resolution-figure}, it is not a smooth crepant
fourfold.  Appendix~\ref{v52:geometry-appendix} proves that these
residual nodes are factorial and terminal, and hence have no
projective smooth crepant resolution.

The intrinsic virtual class of each hypersurface
\eqref{v52:residual-chart} nevertheless defines its equivariant
curvature insertion.  Put
$\epsilon_\pm=u(1\pm r_1)$ and $\sigma_N=2u$.
The two normal weights in chart $j$ are
\begin{equation}
 p_j=f\epsilon_+-j\sigma_N\,,\qquad
 q_j=\sigma_N-p_j=-p_{j+1}\,,\qquad E_j=p_jq_j \,.
 \label{v52:chart-weights}
\end{equation}
Telescoping their inverse Euler factors gives
\begin{equation}
 \frac1{E_j}=\frac1{\sigma_N}
       \left(\frac1{p_j}-\frac1{p_{j+1}}\right)\,,\qquad
 \sum_{j=0}^{f-1}\frac1{E_j}
       =\frac1{fu^2(1-r_1^2)}\,.
 \label{v52:Euler-telescope}
\end{equation}
The chart Chern polynomial is that of
$S$, multiplied by $(1+p_jz)(1+q_jz)=1+2uz+E_jz^2$.  Since
\begin{equation}
 c(T^{\mathrm{vir}}S;z)
 =\frac{(1+uz)[(1+uz)^2-u^2r_2^2z^2]}{1+2uz}\,,
 \label{v52:surface-chern-polynomial}
\end{equation}
the required coefficients are
\begin{equation}
 c_{2,j}=E_j+u^2(3-r_2^2)\,,\qquad
 c_{3,j}=uE_j+u^3(1-r_2^2)\,,\qquad
 c_{4,j}=u^2(1-r_2^2)E_j \,.
 \label{v52:chart-chern}
\end{equation}
Dividing by $e_j=u^2(1-r_2^2)E_j/2$ and using
\eqref{v52:Euler-telescope} gives the characteristic integrals
in \eqref{eq:CB-characteristic}:
\begin{align}
 I_0&=\frac2{fu^4D_V}\,,&
 I_2&=\frac{2(f^2+3-f^2r_1^2-r_2^2)}{fu^2D_V}\,,\notag\\
 I_3&=\frac2u\left[
       \frac1{f(1-r_1^2)}+\frac f{1-r_2^2}\right]\,,&
 I_4&=2f \,.
 \label{v52:II-moments}
\end{align}
The answer is
\begin{equation}
 \boxed{\begin{aligned}
 \cC_{\mathrm{II}}
 &=\frac{81}{4\pi^2fQ^4D_V}\,,\\
 \cB_{\mathrm{II}}
 &=-\frac{f(2+r_2^2)}{12(1-r_2^2)}
   -\frac1{4f(1-r_1^2)}
   +\frac{3(f^2+3-f^2r_1^2-r_2^2)}{4fQ^2D_V}\,.
 \end{aligned}}
 \label{v52:CB-II}
\end{equation}
Individual charts with a vanishing weight are regulated before
summation.  Equations \eqref{v52:CB-I} and \eqref{v52:CB-II}
coincide at $k=f=1$ for all sources.
At $r_1=r_2=0$, they reproduce the curvature results of
\cite{Hosseini:2026kyx}, including the independently proposed
Model-II sphere shift of \cite{Bobev:2025ltz}.

\subsection{The complete sphere constants}
\label{v52:characters}

The determinant remembers both the charged numerator and the
fixed-surface relation.  Define positive internal periods
\begin{equation}
 (h_0,h_1,h_2,h_3,h_4)
 =a(1,1+r_1,1-r_1,1+r_2,1-r_2)\,,
 \qquad x_i=\e^{-h_it}\,,
 \quad q_1=\e^{-bt}\,,\quad q_2=\e^{-t/b}\,.
 \label{v52:periods}
\end{equation}
Thus $q_1q_2=x_0^3$ and
$x_1x_2=x_3x_4=x_0^2$.
For a quotient of order $\kappa$, write
\begin{equation}
 (\kappa,\boldsymbol\gamma)=
 (k;(1,-1,1,-1))\quad\hbox{or}\quad
 (f;(1,-1,0,0))
 \label{v52:projection-data}
\end{equation}
for Models I and II.  If $\omega^\kappa=1$, the polarized
covering character is
\begin{align}
 H_\omega(t)
 &=\frac{q_1q_2(1+x_0)\,\mathcal N_\omega}
 {(1-q_1)(1-q_2)\prod_{i=1}^4(1-\omega^{\gamma_i}x_i)}\,,
 \notag\\
 \mathcal N_\omega
 &=q_1^{-1}-q_1+q_2^{-1}-q_2+x_0-x_0^{-1}
   +x_0^{-2}-x_0^2
   +\sum_{i=1}^4
       (\omega^{\gamma_i}x_i-\omega^{-\gamma_i}x_i^{-1})\,,\notag\\
 H^{\mathrm{inv}}_{\kappa,\boldsymbol\gamma}
 &=\frac1\kappa\sum_{\omega^\kappa=1}H_\omega \,.
 \label{v52:invariant-character}
\end{align}
The factor $1+x_0$ is the repolarized Koszul factor of the
quadric, while $x_0^{-2}-x_0^2$ subtracts its normal
tangent--cotangent class.  Both are needed to implement the
intrinsic hypersurface prescription \eqref{eq:LCI}.

For Model II the fixed-support character is
\begin{equation}
 H_{\mathrm{loc}}(t)=
 \frac{x_0+x_0^2-x_0^3-x_0^4}
 {(1-q_1)(1-q_2)(1-x_3)(1-x_4)} \,.
 \label{v52:local-character}
\end{equation}
One obtains its numerator by multiplying the intrinsic
$A_1$-surface character by the canonical subtraction in
$\mathcal O_F-K_F$, with $F=\mathbb C^2_{\mathrm{ext}}\times S$.
Indeed, the repolarized structure character of $S$ is
$(x_0+x_0^2)/[(1-x_3)(1-x_4)]$, and the canonical
weight on $F$ is $x_0^2$.
The resolution identity \eqref{eq:ADE-Cartan} and the adjoint
completion \eqref{eq:ADE-enhancement}, already applied to this
surface in \cite{Hosseini:2026kyx}, give
\begin{align}
 H_{\mathrm I}&=H^{\mathrm{inv}}_{k,(1,-1,1,-1)}\,,\notag\\
 H_{\mathrm{II}}^{\mathrm{res}}
 &=H^{\mathrm{inv}}_{f,(1,-1,0,0)}+(f-1)H_{\mathrm{loc}}\,,\notag\\
 H_{\mathrm{II}}
 &=H^{\mathrm{inv}}_{f,(1,-1,0,0)}+(f^2-1)H_{\mathrm{loc}} \,.
 \label{v52:full-characters}
\end{align}
The second line is an exact relation between intrinsic
resolution and projected covering characters.  The last is the
specified enhanced fluctuation complex, with the additional root
states counted once.

The root projection can be performed in finite terms before
taking a determinant.  Put
\begin{equation}
 L_i=\begin{cases}\kappa\,,&\gamma_i\ne0\,,\\1\,,&\gamma_i=0\,,\end{cases}
 \qquad
 \boldsymbol\Omega_\kappa
 =(b,b^{-1},L_1h_1,L_2h_2,L_3h_3,L_4h_4)\,,
 \label{v52:sine-periods}
\end{equation}
and introduce the multiset of positive numerator atoms
\begin{equation}
 \mathcal P=
 \{(Q-b,0),(Q-b^{-1},0),(Q+a,0),(Q-2a,0)\}
 \sqcup\{(Q+h_i,\gamma_i):1\leq i\leq4\}\,.
 \label{v52:positive-atoms}
\end{equation}
The union is a multiset, so coincident arguments retain their
multiplicity.  In the Barnes normalization of
\eqref{eq:multiple-sine}, the full projected constant is
\begin{equation}
 \boxed{\displaystyle
 \cA^{\mathrm{inv}}_{\kappa,\boldsymbol\gamma}
 =-\sum_{\nu=0}^{1}\sum_{(z,\rho)\in\mathcal P}
   \sum_{\substack{0\leq v_i<L_i\\
          \sum_i\gamma_iv_i+\rho\equiv0\ ({\rm mod}\ \kappa)}}
 \log S_6\!\left(
       z+\nu a+\sum_i v_ih_i\,\middle|\,\boldsymbol\Omega_\kappa
           \right)\,.}
 \label{v52:sine-invariant}
\end{equation}
Every period and argument is positive in \eqref{v52:chamber}.
The finite summation ranges make this expression directly
applicable at arbitrary $b$, without commensurability of the
weights.

To derive \eqref{v52:sine-invariant}, apply the finite projection
\eqref{eq:finite-projection} with occupations $n_i=L_im_i+v_i$.
The group average selects precisely the displayed congruence,
leaving no residual $1/\kappa$.  The negative partner of
$(z,\rho)$ is $(2Q-z,-\rho)$.
Under
\begin{equation}
 v_i\longmapsto L_i-1-v_i\,,\qquad \nu\longmapsto1-\nu \,,
 \label{v52:residue-involution}
\end{equation}
the two Barnes arguments sum to
$2Q+a+\sum_i(L_i-1)h_i=|\boldsymbol\Omega_\kappa|$.
The congruence is preserved because
$\sum_i\gamma_i(L_i-1)=0$.  Pairing these atoms through
\eqref{eq:finite-sine-pair} gives $-\log S_6$, including its
finite normalization.

The supported contribution is a sum of two fourth-order sines
\begin{equation}
 \cA_{\mathrm{loc}}
 =-\log S_4(a\mid b,b^{-1},h_3,h_4)
  -\log S_4(2a\mid b,b^{-1},h_3,h_4)\,.
 \label{v52:sine-local}
\end{equation}
Their reflected arguments are $4a$ and $3a$, respectively,
since $b+b^{-1}+h_3+h_4=5a$.
Thus the complete sphere constants are
\begin{equation}
 \boxed{\begin{aligned}
 \cA_{\mathrm I}
 &=\cA^{\mathrm{inv}}_{k,(1,-1,1,-1)}\,,\\
 \cA_{\mathrm{II}}
 &=\cA^{\mathrm{inv}}_{f,(1,-1,0,0)}
                    +(f^2-1)\cA_{\mathrm{loc}} \,.
 \end{aligned}}
 \label{v52:complete-A}
\end{equation}
Together with \eqref{v52:CB-I} and \eqref{v52:CB-II}, these
are explicit Airy coefficients throughout the source family.

At the round symmetric unit quotient, the two constants reduce to
\begin{equation}
 \cA_{\mathrm I}(1,1;\boldsymbol0)
 =\cA_{\mathrm{II}}(1,1;\boldsymbol0)
 =\frac{11\zeta(3)}{18\pi^2}
   +\frac{2\operatorname{Cl}_2(\pi/3)}{9\pi}
   +\frac32\log2-\frac{10}{9}\log3 \,.
 \label{v52:round-unit}
\end{equation}
The supported part at the same sources is
\begin{equation}
 \cA_{\mathrm{loc}}(1;\boldsymbol0)
 =-\frac{\zeta(3)}{36\pi^2}
   +\frac{\operatorname{Cl}_2(\pi/3)}{9\pi}
   +\frac12\log2-\frac7{18}\log3 \,.
 \label{v52:round-local}
\end{equation}
Appendix~\ref{v52:det-appendix} derives these evaluations and
a finite Hurwitz-zeta reduction at every integer quotient order.
The uniform formulas in Appendix~\ref{v52:uniform-round}
express the round superconformal constants through a fixed
number of ABJM constants and one double-sine value per model.

\subsection{An exact microscopic reduction at finite squashing}
\label{v52:spectral}

At $b=\sqrt2$, the double-sine functional equations convert
the two matrix integrals into a common positive spectral problem.
In the reflection normalization of the chiral determinant,
\begin{equation}
 s_b\!\left(\frac{\ii}{2b}+z\right)
 s_b\!\left(\frac{\ii}{2b}-z\right)
       =\frac1{2\cosh(\pi z/b)}\,,\qquad
 s_b(\ii Q/6)=2^{-1/2}\,.
 \label{v52:double-sine-special}
\end{equation}
The neutral adjoint factors in the second identity cancel the
Jacobian of the necessary eigenvalue rescaling.  Model I becomes
the deformed round-sphere ABJM integral at level $2k$, with
chiral potentials $(1\pm r_a)/2$.\footnote{While this work was being written, the normalized finite-rank
relation for Model I at $r_1=r_2=0$ and vanishing FI sources was
independently derived in
\cite[Eq.~(6.23) and Appendix~F.5]{BenettiGenolini:2026gjn}.}
In Model II, the third adjoint cancels one vector factor,
the other two adjoints form the shifted Cauchy determinant, and
each fundamental pair gives a factor
$(2\cosh2t)^{-1}$.  The FI source supplies $\e^{2fr_1t}$.
Keeping all neutral weights and measures gives
\begin{equation}
 Z_M(N)=\frac1{N!}\int_{\mathbb R^N}
       \det[\rho_M(t_i,t_j)]\prod_i\rd t_i\,,\qquad
 \Xi_M(\e^\mu)=\det(1+\e^\mu\rho_M)\,,
 \label{v52:fredholm}
\end{equation}
where $M=\mathrm I,\mathrm{II}$ and
\begin{equation}
 \rho_M(t,s)=
 \frac{\sqrt{V_M(t)V_M(s)}}
       {2\pi\cosh(t-s+\ii\pi r_2/2)}\,,\qquad
 V_M(t)=\frac{\e^{\kappa_{\mathrm{sp}}\mathfrak q r_1t}}
                  {(2\cosh\kappa_{\mathrm{sp}}t)^{\mathfrak q}}\,,
 \label{v52:spectral-kernel}
\end{equation}
with $(\kappa_{\mathrm{sp}},\mathfrak q)=(2k,1)$ for Model I
and $(2,f)$ for Model II.
The parameter $\kappa_{\mathrm{sp}}$ fixes the Planck constant
$\hbar=2\pi\kappa_{\mathrm{sp}}$ of this spectral problem.
For real sources in \eqref{v52:chamber}, both operators are
positive and trace class. Appendix~\ref{v52:spectral-appendix}
gives the exact map from the matrix integrals, including the
source signs and the proof of positivity.

Under the identification in Appendix~\ref{v52:spectral-coefficients},
the deformed-gas coefficient formula
\cite[Eq.~(1.12)]{Nosaka:2015iiw} specializes to
\begin{align}
 \cC_{\mathrm I}&=\frac1{\pi^2kD_V}\,,&
 \cB_{\mathrm I}&=\frac{k}{12}
                  +\frac{2+\Sigma_V}{12kD_V}\,,\notag\\
 \cC_{\mathrm{II}}&=\frac1{\pi^2fD_V}\,,&
 \cB_{\mathrm{II}}&=\frac{3+r_2^2}{12fD_V}
                  -\frac{fr_2^2}{12(1-r_2^2)} \,.
 \label{v52:special-CB}
\end{align}
Substituting $Q^2=9/2$ in \eqref{v52:CB-I} and
\eqref{v52:CB-II} gives the same coefficients.

At the same squashing, $a=1/\sqrt2$, so $x=\e^{-at}$
gives $q_1=x^2$ and $q_2=x_0=x$. Write
\begin{equation}
 P_1=(1-\omega x^{1+r_1})(1-\omega^{-1}x^{1-r_1})\,,
 \qquad
 P_2=(1-\omega^{\gamma_3}x^{1+r_2})
                         (1-\omega^{-\gamma_3}x^{1-r_2})\,,
 \label{v52:special-pair-factors}
\end{equation}
where $\gamma_3=1$ in Model I and $\gamma_3=0$ in Model II.
The two multiplicative weights in each pair have product $x^2$.
The numerator in \eqref{v52:invariant-character} therefore becomes
\begin{equation*}
 \mathcal N_\omega=x^{-2}(1-x^2)(P_1+P_2)\,.
\end{equation*}
Cancelling $1-q_1=1-x^2$ in the denominator gives
\begin{equation}
 H_\omega(t)=\frac{x(1+x)}{1-x}
                  \left(\frac1{P_1}+\frac1{P_2}\right)\,.
 \label{v52:character-factorization}
\end{equation}
For a pair with source $r$ and quotient order $n$, the
root average \eqref{eq:ADE-hilbert} now gives
\begin{equation}
 \begin{aligned}
 &\frac{x(1+x)}{1-x}\frac1n\sum_{\omega^n=1}
 \frac1{(1-\omega x^{1+r})(1-\omega^{-1}x^{1-r})}\\
 &\qquad=\frac{x}{(1-x)^2}
 \frac{1-x^{2n}}
      {(1-x^{n(1+r)})(1-x^{n(1-r)})}\\
 &\qquad=\frac1{8\sinh^2(at/2)}
       \sum_{\epsilon=\pm1}\coth\frac{na(1+\epsilon r)t}{2}
 =\frac14\sum_{\epsilon=\pm1}
       H^{\mathrm B}_{2n(1+\epsilon r)}(at)\,.
 \end{aligned}
 \label{v52:pair-ABJM-character}
\end{equation}
The last equality uses the normalized ABJM character
\eqref{flat:constant-map-character}.
Both pairs are charged in Model I, so this identity applies
with $n=k$ to each. In Model II, only the first pair is
projected, with $n=f$. The second term of
\eqref{v52:character-factorization} is uncharged, and direct
specialization of \eqref{v52:local-character} gives
\begin{equation}
 H_{\mathrm{loc}}(t)\big|_{b^2=2}
 =\frac{x(1+x)}{(1-x)P_2}
 =\frac14\sum_{\epsilon=\pm1}
          H^{\mathrm B}_{2(1+\epsilon r_2)}(at)\,.
 \label{v52:special-local-character}
\end{equation}
The invariant character therefore already contains one supported
copy. Equation~\eqref{v52:full-characters} raises its coefficient
to $f$ for the intrinsic partial resolution and to $f^2$ for the
proposed enhanced complex, as in the ADHM decomposition
\eqref{large:three-sectors}. The projected first pair supplies
the normal circle towers in all three prescriptions.

Each complete ABJM block has $\zeta(0)=0$, so the scale
$t\mapsto at$ introduces no finite logarithm by
\eqref{geom:scale-invariance}. Taking the normalized determinants
gives
\begin{equation}
 \boxed{\begin{aligned}
 \cA_{\mathrm I}\big|_{b^2=2}
 &=\frac14\sum_{a=1}^2\sum_{\epsilon=\pm1}
            A_{\rm ABJM}\!\left(2k(1+\epsilon r_a)\right)\,,\\
 \cA_{\mathrm{II}}\big|_{b^2=2}
 &=\frac14\sum_{\epsilon=\pm1}
            A_{\rm ABJM}\!\left(2f(1+\epsilon r_1)\right)
   +\frac{f^2}{4}\sum_{\epsilon=\pm1}
            A_{\rm ABJM}\!\left(2(1+\epsilon r_2)\right)\,.
 \end{aligned}}
 \label{v52:special-A}
\end{equation}
This exact reduction of the proposed bulk determinant reproduces
the microscopic constant-map expression conjectured from the WKB
expansion \cite[Section~4.1]{Nosaka:2015iiw}.
That resummation was tested against finite-rank partition functions
for the deformed ABJM family \cite[Section~5.2]{Nosaka:2015iiw}.

The normalized Fredholm determinants \eqref{v52:fredholm} also
permit a direct numerical test of both models without using the
conjectured constant.
For Model II, the invariant curvature coefficient follows from
\eqref{v52:CB-I} by setting $k=f$ and removing the isolated-orbifold
charge contribution. Subtracting it from the resolved coefficient
\eqref{v52:CB-II} gives
\begin{equation}
\cB_{\mathrm{res}}-\cB_{\mathrm{inv}}
=
\frac{f-f^{-1}}{12(1-r_2^2)}
\left(\frac{9}{Q^2}-2-r_2^2\right)\,.
 \label{v52:resolved-invariant-B}
\end{equation}
At $b^2=2$, the two prescriptions agree when $r_2=0$.
For $f>1$, a nonzero $r_2$ separates them. At
$f=2$, $(r_1,r_2)=(1/5,1/3)$, the resolved curvature
coefficient is $151/1152$, while the invariant alternative is
$169/1152$.  The three determinant choices give
\begin{equation}
 \cA^{\rm inv}=-0.21624821\ldots\,,\qquad
 \cA^{\rm res}=-0.24120809\ldots\,,\qquad
 \cA=-0.29112785\ldots \,.
 \label{v52:discriminating-constants}
\end{equation}
A free fit of the cubic, linear and constant terms of the
microscopic grand potential on $\mu=32,36,40$ differs from
the resolved $\cB$ by $1.7\times10^{-9}$ and from the
enhanced $\cA$ by $4.2\times10^{-8}$.  These are
finite-window differences, with spatial cutoff and mesh changes
many orders smaller.  The numerical method, comparison
windows, and an additional independent source point are given
in Appendix~\ref{v52:numerics}. The gauge theory data support the
resolved $\cB$ and the enhanced $\cA$ at this source point.

\subsection{The free quotient and its reduced threefold}
\label{v52:IIA-free}

The same charge assignment that defines Model I determines a
smooth Type IIA reduction of its Sasaki--Einstein link.  This
reduction, including the RR two-form flux, was constructed in
\cite[Sections~3.2 and~3.5]{Martelli:2009ga}.
The circle length is bounded away from zero on the link.
In the regime $k^5\gg N\gg k$, curvature and string-loop
corrections are both controlled.  The simultaneous limit
$N,k\to\infty$ with $\lambda=N/k$ fixed organizes the
string-loop expansion, whose perturbative strong-coupling part
is given by the formulas below.

To identify the geometry entering the characteristic numbers,
perform the complexified circle quotient of the cone at nonzero
moment level.  The invariant functions
\begin{equation}
 m_{11}=A_1B_1\,,\quad m_{12}=A_1B_2\,,\quad
 m_{21}=A_2B_1\,,\quad m_{22}=A_2B_2
 \label{v52:IIA-invariants}
\end{equation}
satisfy $m_{11}m_{22}=m_{12}m_{21}$ and
$m_{11}+m_{22}+z_0^2=0$.  At zero moment level, the
threefold is
\begin{equation}
 W_2^0=
 \left\{m_{12}m_{21}
      +(m_{11}+z_0^2/2)^2-z_0^4/4=0\right\}\,.
 \label{v52:IIA-contraction}
\end{equation}
This is the $n=2$ member of the threefold family in
\cite[Section~2.4]{Martelli:2009ga}.
Denote the positive and negative moment-level reductions by
$Y_+$ and $Y_-$.
At positive level, $(A_1,A_2)\ne(0,0)$.
On $A_1\ne0$, use
\begin{equation*}
 s=A_2/A_1\,,\qquad w=A_1B_2\,,\qquad z_0\,;
 \qquad m_{11}=-z_0^2-sw\,,\quad m_{21}=sm_{11}\,.
\end{equation*}
On the $A_2\ne0$ chart take $w'=A_2B_1$. The coordinates are related by
\begin{equation}
 s'=s^{-1}\,,\qquad z'_0=z_0\,,\qquad
 w'=-s^2w-sz_0^2 \,.
 \label{v52:IIA-Laufer-transition}
\end{equation}
These charts identify $Y_+$ with the closed incidence variety
in $W_2^0\times\mathbb P^1$ on which the line $\ell=[A_1:A_2]$
contains the columns of $M=(m_{ij})$. Projection to $W_2^0$
is therefore projective and hence proper. Wherever $M\ne0$, any
nonzero column recovers $\ell$ and gives the inverse map.
If $M=0$, the trace relation forces $z_0=0$ and $\ell$ is arbitrary.
The fiber over the origin is thus the curve $C_{\rm ex}\simeq\mathbb P^1$,
given by $z_0=w=0$ on the first chart. Its codimension in the smooth
threefold $Y_+$ is two, so the resolution is small.

On $m_{12}\ne0$, the hypersurface residue
$\rd m_{11}\wedge\rd m_{12}\wedge\rd z_0/m_{12}$
pulls back to $\rd s\wedge\rd z_0\wedge\rd w$.
The transition \eqref{v52:IIA-Laufer-transition} has unit Jacobian,
so this form extends over both charts without a zero or pole.
The resolution is therefore crepant. In the negative chamber the
projective coordinate is $[B_1:B_2]$, the row line when $M\ne0$.

Linearizing \eqref{v52:IIA-Laufer-transition} along the curve
gives
\begin{equation}
 N_{C_{\rm ex}/Y_+}\simeq
       \mathcal O\oplus\mathcal O(-2)\,.
 \label{v52:IIA-normal}
\end{equation}
The nonlinear term is essential because a first-order displacement
$z_0=\varepsilon$ would require
$w'=-s^2w-s\varepsilon^2$ at second order.  After dividing
by the transition of $\mathcal O(-2)$, the last term
is the cocycle $\varepsilon^2/s$, representing the
nonzero class in $H^1(\mathbb P^1,\mathcal
O(-2))$.  The apparently trivial normal direction is
quadratically obstructed.  This explains why replacing this
neighborhood by the resolved conifold would lose the relevant
tangent geometry.

For generic sources, the two chambers each have two torus
fixed points.  Index them by the coordinate used to fix the
circle, with $i=1,3$ for $A_1,A_2$ and $i=2,4$ for
$B_1,B_2$.  Define
\begin{equation}
 j_1=3\,,\quad j_2=4\,,\quad j_3=1\,,\quad j_4=2\,,\qquad
 \delta_i=h_{j_i}-h_i\,,\qquad
 \boldsymbol x_i=\frac1Q(a,\delta_i,2a-\delta_i)\,.
 \label{v52:IIA-fixed-data}
\end{equation}
The actual threefold tangent roots are
$(-a,-\delta_i,-2a+\delta_i)$.  For example, fixing
$A_1=1$ gives weights $-\delta_1,-a,-2a+\delta_1$
for $s,z_0,w$.  At the same point the primitive
circle line has
\begin{equation}
 c_1^T(L_M)|_i=\gamma_i h_i\,,\qquad
 \varrho_i=\gamma_i\frac{2h_i}{Q}\,,\qquad
 \boldsymbol\gamma=(1,-1,1,-1)\,.
 \label{v52:IIA-RR}
\end{equation}
For a fiber coordinate $v$ of circle charge one, the two
positive-chamber gauges give $v/A_2=s^{-1}(v/A_1)$.
The primitive line thus has degree $+1$ on $C_{\rm ex}$.
In the negative chamber the coordinates $B_i v$ give degree $-1$
with the complex orientation on each curve. The finite quotient
replaces $L_M$ by $L_M^{\otimes k}$, giving the RR period $k$ on the
positive-chamber generator \cite[Eq.~(3.47)]{Martelli:2009ga}.

The character reduces on these same charts.  At a charged
circle pole, the coordinate paired with that pole has the
weight of the quadric equation, so its tangent class cancels
the virtual normal.  The remaining three roots are exactly
\eqref{v52:IIA-fixed-data}.  Write
\begin{equation}
 \Phi_i(t)=\Phi_{a,\delta_i,2a-\delta_i}(t)\,,
 \label{v52:IIA-Phi}
\end{equation}
using the reduced kernel \eqref{iia:Phi}.
Partial fractions in the circle fugacity $z$ give
\begin{equation}
 H(z,t)=\sum_{i=1}^4
       \frac{\Phi_i(t)}{1-z^{\gamma_i}\e^{-h_it}}
                     -\frac12\sum_{i=1}^4\Phi_i(t)\,.
 \label{v52:IIA-circle-partial-fractions}
\end{equation}
The residues fix the first sum.  The character vanishes at
$z=0,\infty$, and the sums of residues for the two charges
coincide, fixing the constant term.  Root averaging now yields
the exact finite-$k$ identity
\begin{equation}
 H_{\mathrm I,k}(t)=
       \frac12\sum_{i=1}^4\Phi_i(t)
                           \coth\frac{kh_it}{2}\,.
 \label{v52:IIA-free-circle}
\end{equation}
It connects the complete sphere determinant to the tangent
geometry of the reduction, before any large-$k$ expansion.

\subsubsection{Characteristic numbers and arbitrary genus}

The RR-dressed integrals of \eqref{iia:Ichar} are
\begin{equation}
 \boxed{\displaystyle
 \mathcal I^{\mathrm I}_{g,n}
 =\sum_{i=1}^4
       \left(\frac{2h_i}{Q}\right)^{2-2g}
                      H_{g,n}(\boldsymbol x_i)\,,
 \qquad g\ge2\,,\quad 0\leq n\leq g \,.}
 \label{v52:IIA-free-grades}
\end{equation}
Here $H_{g,n}$ is the finite Bernoulli expression
\eqref{iia:Hgn}, so \eqref{v52:IIA-free-grades} contains no
unevaluated heat-kernel coefficient.
The normalized coefficients
$\widehat F^{\rm red}_{g,n}$ follow from \eqref{iia:Fhat}.

For the zero refinement degree one can carry out the tangent
pairing in elementary rational terms.  Put
\begin{equation}
 d=r_2-r_1\,,\qquad
 R_V(d)=\frac{2(1+d)(3-d)}{d(2-d)}
       =2+\frac6{d(2-d)} \,.
 \label{v52:IIA-RV}
\end{equation}
For the roots in \eqref{v52:IIA-fixed-data},
$c_3^T(\Lambda^2TY)/e_T(TY)=R_V(d)$ or
$R_V(-d)$.  Inserting the line weights
\eqref{v52:IIA-RR} gives directly
\begin{equation}
 \boxed{\begin{aligned}
 \mathcal E^{\rm red}_{g,\mathrm I}
 =\left(\frac32\right)^{2g-2}\bigg\{&
 R_V(d)\big[(1+r_1)^{2-2g}+(1-r_2)^{2-2g}\big]\\
 &+R_V(-d)\big[(1-r_1)^{2-2g}+(1+r_2)^{2-2g}\big]
 \bigg\}\,.
 \end{aligned}}
 \label{v52:IIA-free-E}
\end{equation}
At $r_1=r_2=r$, the isolated fixed points merge into the
exceptional curve in each chamber.  The apparent poles in
\eqref{v52:IIA-free-E} have a geometric regularization.
Let $H=c_1(\mathcal O_{\mathbb P^1}(1))$, with
$H^2=0$ and $\int_{\mathbb P^1}H=1$.  On the
fixed curve, the equivariant roots and line insertion are
\begin{equation}
 (2H,-a,-2H-2a)\,,\qquad
 \varrho_\pm=\pm\frac2{3a}[H+a(1\pm r)] \,.
 \label{v52:IIA-curve-roots}
\end{equation}
The normal Euler class is $2a(a+H)$, and direct multiplication
gives
\begin{equation}
 \frac{c_3^T(\Lambda^2TY)|_{C_{\rm ex}}}{e_T(N_{C_{\rm ex}/Y})}
          =-3a+7H \pmod{H^2}\,.
 \label{v52:IIA-curve-class}
\end{equation}
Taking the coefficient of $H$, including the derivative of
the RR insertion, therefore gives
\begin{equation}
 \boxed{\displaystyle
 \mathcal E^{\rm red}_{g,\mathrm I}(r,r)
 =\left(\frac32\right)^{2g-2}
   \sum_{\tau=\pm1}(1+\tau r)^{2-2g}
          \left[7+\frac{3(2g-2)}{1+\tau r}\right]\,.}
 \label{v52:IIA-free-E-diagonal}
\end{equation}
At $r=0$, this is
$(3/2)^{2g-2}(12g+2)$.  The same fixed-curve integration
evaluates every $n$ in \eqref{v52:IIA-free-grades}.
Appendix~\ref{v52:IIA-curve-appendix} gives a finite Bernoulli
formula on the whole diagonal.  The RR derivative is also the
derivative of the circle kernel in the coincident-chart formula
\eqref{iia:coincident-character}.

\subsubsection{Normalized genus coefficients}

From \eqref{v52:CB-I}, the rank data for \eqref{iia:input} are
\begin{equation}
 C_0=\frac{81}{4\pi^2Q^4D_V}\,,\qquad
 B_0=\frac1{12}\,,\qquad
 B_1=-\frac{2-\Sigma_V}{4D_V}
                 +\frac{3(4-\Sigma_V)}{4Q^2D_V}\,.
 \label{v52:IIA-free-rank}
\end{equation}
In \eqref{iia:lowalpha}, each circle tower contributes
$-\zeta(3)h_i^2p_{-1}/(8\pi^2)$ to $\alpha_0^{\mathrm I}$,
since $\zeta'(-2)=-\zeta(3)/(4\pi^2)$. Evaluating \eqref{iia:lowp}
on the weights of \eqref{v52:IIA-Phi} gives the $t^{-2}$ coefficient
$p_{-1}=2+3(2a^2-1)/[\delta_i(2a-\delta_i)]$.
The spacings \eqref{v52:periods} give $\sum_i h_i^2=2a^2(2+\Sigma_V)$.
In the remaining sum, $\delta_1=\delta_4=ad$ and
$\delta_2=\delta_3=-ad$, so
\begin{equation*}
 \sum_{i=1}^4\frac{h_i^2}{\delta_i(2a-\delta_i)}
 =\frac1d\left[\frac{2+\Sigma_V-2d}{2-d}
              -\frac{2+\Sigma_V+2d}{2+d}\right]
 =-\frac{2(2-\Sigma_V)}{4-d^2}\,.
\end{equation*}
The sum is regular at $d=0$.

The common $t^0$ coefficient $p_0=-1/12$ gives a thermal term
$-\tfrac1{24}\log(kh_i/(2\pi))$ for each tower.
The product $\prod_{i=1}^4h_i=a^4D_V$ fixes the finite part of
this logarithmic sum. Separating the coefficient of $-\log k$
and including the vacuum half of each tower, we obtain
\begin{align}
 \alpha_0^{\mathrm I}
 &=-\frac{\zeta(3)}{8\pi^2}
 \left[
 4a^2(2+\Sigma_V)
 -\frac{6(2a^2-1)(2-\Sigma_V)}
                  {4-(r_1-r_2)^2}\right]\,,
 \qquad \ell_A^{\mathrm I}=\frac16\,,\notag\\
 \alpha_1^{\mathrm I}
 &=\frac12\sum_{i=1}^4D(a,\delta_i,2a-\delta_i)
       -\frac16\log\frac a{2\pi}-\frac1{24}\log D_V \,.
 \label{v52:IIA-free-low}
\end{align}
Here the finite Barnes function $D$ is \eqref{iia:Dpolarized},
and the sum is taken before specializing coincident charts.
For all higher orders, an explicit formula is
\begin{equation}
 \alpha_g^{\mathrm I}
 =\Gamma(2g-2)\zeta(2g-2)
       \sum_{i=1}^4h_i^{\,2-2g}
       \sum_{n=0}^{g}Q^{2n}H_{g,n}(\boldsymbol x_i)\,,
       \qquad g\ge2\,.
 \label{v52:IIA-free-alpha}
\end{equation}
Equations \eqref{v52:IIA-free-rank}--\eqref{v52:IIA-free-alpha},
inserted in \eqref{iia:F0}--\eqref{iia:Fg}, give the complete
perturbative sphere free energy at every genus, including the
Airy fluctuations and shifted-rank terms.  In particular,
\begin{equation}
 F_0^{\mathrm I}
 =\frac{4\pi Q^2\sqrt{D_V}}{27}
       \left(\lambda-\frac1{12}\right)^{3/2}
                         -\alpha_0^{\mathrm I}\,.
 \label{v52:IIA-free-F0}
\end{equation}

At $b=1$, $r_1=r_2=0$, the constants simplify to scalar
Bernoulli and Euler expressions.  Define Euler numbers by
$\operatorname{sech}t=\sum_{m\ge0}E_{2m}t^{2m}/(2m)!$ and set
\begin{equation}
 K_m^V=1-(2m+1)2^{-2m}
            +(10m+2)(3/2)^{2m}+2^{2m+1}\,.
 \label{v52:IIA-free-round-K}
\end{equation}
Then
\begin{align}
 \alpha_0^{\mathrm I}&=-\frac{35\zeta(3)}{72\pi^2}\,,\notag\\
 \alpha_1^{\mathrm I}
 &=-4\zeta'(-1)+\frac7{12}\log2-\frac16\log3
        +\frac16\log\pi
        +\log\frac{\Gamma(3/4)}{\Gamma(1/4)}\,,\notag\\
 \alpha_{m+1}^{\mathrm I}
 &=\frac{\zeta(2m)}m
     \left[\frac{B_{2m+2}K_m^V}{(2m+1)(2m+2)}
                      -\frac{E_{2m}}{2^{2m+1}}\right]\,,
            \qquad m\ge1 \,.
 \label{v52:IIA-free-round}
\end{align}
The corresponding rank data are
$(C_0,B_0,B_1)=(81/(64\pi^2),1/12,1/4)$.
Appendix~\ref{v52:IIA-spectral-appendix} derives the scalar
spectral decomposition, including the finite gamma-function
ratio. The Euler numbers come from the term $-1/[2\cosh(t/3)]$
in \eqref{v52:IIA-round-free-kernels}.

\subsection{The fixed circle, D6 sectors, and the large-flavor expansion}
\label{v52:IIA-singular}

For Model II, the circle rotates only $A_1,B_1$.  Write
$G=-(z_0^2+A_2B_2)$, so the covering equation is
$A_1B_1=G$.  At positive moment level $A_1\ne0$, so
the gauge $A_1=1$ eliminates $B_1$.  The negative
chamber uses $B_1=1$.  Both regular reductions are
\begin{equation}
 Y_\pm\simeq\mathbb C^3_{z_0,A_2,B_2}\,,\qquad
 D_6=\{G=0\}\simeq\mathbb C^2/\mathbb Z_2 \,.
 \label{v52:IIA-D6-space}
\end{equation}
The circle degenerates over $D_6$ at zero moment level.
This reduction and its D6 interpretation appear in
\cite[Appendix~C]{Martelli:2009ga} and
\cite[Section~5.2]{Jafferis:2009th}.
After the $\mathbb Z_f$ quotient, the degeneration has
charge $f$.  Smoothness of the regular threefold chambers
is compatible with the residual fourfold nodes in
\eqref{v52:residual-chart}, since the two constructions resolve
different maps.

The tangent and positive circle weights are
\begin{equation}
 (u_D,v_D,w_D)=(a,a(1+r_2),a(1-r_2))\,,\qquad
 h_\pm=a(1\pm r_1)\,,
 \label{v52:IIA-sing-data}
\end{equation}
with actual tangent roots $(-u_D,-v_D,-w_D)$.
The primitive line lifts are
$c_1^T(L_+)|_0=h_+$ and
$c_1^T(L_-)|_0=-h_-$.  Their global relation across
the divisor can be seen directly.  If $v$ is a fiber
coordinate of circle charge $+1$, the invariant local
coordinates
\begin{equation*}
 v_+=v/A_1\,,\qquad v_-=B_1v
\end{equation*}
obey $v_-=Gv_+$.  The transition becomes $G^f$ after
the finite quotient.  Thus the difference of primitive
equivariant first Chern classes is the divisor class,
\begin{equation}
 c_1^T(L_-)-c_1^T(L_+)=[D_6]_T=-2a \,.
 \label{v52:IIA-line-jump}
\end{equation}
This clutching gives $f$ units of RR magnetic charge
on a sphere linking the D6 support.  Although the line
is ordinarily trivial in either affine chamber, it does
not extend as a free circle bundle through the wall.

The associated character is the sum of a chamber part
and a supported relative index
\begin{equation}
 H_{\mathrm{II},f}(t)=
 \frac{\Phi_{u_D,v_D,w_D}(t)}2
       \left[\coth\frac{fh_+t}{2}
                        +\coth\frac{fh_-t}{2}\right]
                    +f^2H_{\mathrm{loc}}(t)\,.
 \label{v52:IIA-sing-circle}
\end{equation}
The charged-pair identity fixes the
coefficient of the supported term.  Let $X,Y$ denote
the multiplicative tangent weights of the charged pair
and $P=XY=\e^{2at}$.  For the neutral weights
$\boldsymbol\omega_{\mathrm{neu}}=(b,b^{-1},-a,-v_D,-w_D)$,
include the hypersurface normal by defining
\begin{equation}
 \begin{aligned}
 \mathcal N_{\mathrm{neu}}&=\sum_{\omega\in\boldsymbol\omega_{\mathrm{neu}}}
            (\e^{\omega t}-\e^{-\omega t})-(P^{-1}-P)\,,\\
 D_{\mathrm{neu}}&=\frac{\prod_{\omega\in\boldsymbol\omega_{\mathrm{neu}}}
                              (1-\e^{-\omega t})}{1-P}\,.
 \end{aligned}
 \label{v52:IIA-neutral-class}
\end{equation}
Equation~\eqref{eq:ADE-normal} gives the reduced prefactor
$(\mathcal N_{\mathrm{neu}}+P^{-1}-P)/[D_{\mathrm{neu}}(1-P)]$. This is the actual
$\mathbb C^3$ tangent character because
both the normal subtraction and its Koszul factor cancel.
In the signed convention it equals
$-\Phi_{u_D,v_D,w_D}$, while the averaged
normal bracket is
$-\tfrac12[\coth(fh_+t/2)+\coth(fh_-t/2)]$.
Their product gives the first term of
\eqref{v52:IIA-sing-circle}.
The remaining term
$(1-P^{-1})/D_{\mathrm{neu}}$ retains the intrinsic
Koszul factor of $G=0$ and repolarizes to
\eqref{v52:local-character}.
Its supported multiplicity is one for the projected
covering class, $f$ for the intrinsic partial-resolution
class, and $f^2$ for the enhanced prescription.
The latter combines the exact Cartan identity with the
physical adjoint extension described in Section~\ref{sec:ADE}.

There is one torus fixed point in each regular chamber.
Since
\begin{equation}
 \frac{c_3^T(\Lambda^2TY_\pm)}{e_T(TY_\pm)}
       =\frac{(u_D+v_D)(u_D+w_D)(v_D+w_D)}{u_Dv_Dw_D}
       =\frac{2(4-r_2^2)}{1-r_2^2}\,,
 \label{v52:IIA-sing-insertion}
\end{equation}
direct integration gives
\begin{equation}
 \boxed{\displaystyle
 \mathcal E^{\rm red}_{g,\mathrm{II}}
 =\frac{2(4-r_2^2)}{1-r_2^2}
   \left(\frac32\right)^{2g-2}
   \big[(1+r_1)^{2-2g}+(1-r_1)^{2-2g}\big]\,.}
 \label{v52:IIA-sing-E}
\end{equation}
At symmetric sources this is
$16(3/2)^{2g-2}$.
Every finite refinement degree has the equally explicit
form
\begin{equation}
 \boxed{\begin{aligned}
 \mathcal I^{\mathrm{II}}_{g,n}
 ={}\left(\frac32\right)^{2g-2}
   \big[(1+r_1)^{2-2g}+(1-r_1)^{2-2g}\big]
 H_{g,n}\!\left(\frac13,\frac{1+r_2}{3},
                            \frac{1-r_2}{3}\right)\,,
 \qquad 0\leq n\leq g \,.
 \end{aligned}}
 \label{v52:IIA-sing-grades}
\end{equation}
For example, at genus two,
\begin{equation}
 \left(\widehat F^{\rm red}_{2,0},
       \widehat F^{\rm red}_{2,1},
       \widehat F^{\rm red}_{2,2}\right)
 =\frac{1+r_1^2}{(1-r_1^2)^2}
 \left(
 \frac{4-r_2^2}{640(1-r_2^2)},\
 \frac{(3-r_2^2)^2}{3840(1-r_2^2)},\
 \frac{4-r_2^2}{17280}\right)\,.
 \label{v52:IIA-sing-g2}
\end{equation}

The support in \eqref{v52:IIA-sing-circle} is the intrinsic
class
\begin{equation}
 [\mathcal O_F-K_F]\otimes\operatorname{End}\mathcal V_f\,,
 \qquad F=\mathbb C^2_{\mathrm{ext}}\times D_6\,,
 \label{v52:IIA-supported-class}
\end{equation}
where the Chan--Paton bundle $\mathcal V_f$ has rank $f$.
Its endomorphism character is $f^2$ in the unsplit,
trivial-holonomy sector.  The hypersurface relation in
$D_6$ is already included in \eqref{v52:local-character}.
Replacing this support by a smooth plane would change the
determinant.  At fixed geometric sources, this entire
relative index contributes $f^2\cA_{\mathrm{loc}}$ and
hence enters the planar free energy.  The higher determinant
coefficients are the bulk chamber integrals
\eqref{v52:IIA-sing-grades}.

For the simultaneous limit $N,f\to\infty$ at
$\lambda=N/f$, \eqref{v52:CB-II} gives the rank coefficients
\begin{align}
 C_0=\frac{81}{4\pi^2Q^4D_V}\,,\qquad
 B_0=-\frac{2+r_2^2}{12(1-r_2^2)}
                       +\frac3{4Q^2(1-r_2^2)}\,,\qquad
 B_1=-\frac1{4(1-r_1^2)}
        +\frac{3(3-r_2^2)}{4Q^2D_V}\,.
 \label{v52:IIA-sing-rank}
\end{align}
Their normalized low determinant terms are
\begin{align}
 \alpha_0^{\mathrm{II}}
 &=\cA_{\mathrm{loc}}
 -\frac{\zeta(3)(1+r_1^2)
                   (8a^2-2a^2r_2^2-3)}
              {4\pi^2(1-r_2^2)}\,,\qquad
 \ell_A^{\mathrm{II}}=\frac1{12}\,,\notag\\
 \alpha_1^{\mathrm{II}}
 &=D(a,a(1+r_2),a(1-r_2))
       -\frac1{24}\log\frac{a^2(1-r_1^2)}{(2\pi)^2}\,.
 \label{v52:IIA-sing-low}
\end{align}
The coefficient of $t^{-2}$ in the reduced kernel is
$(8a^2-2a^2r_2^2-3)/[a^2(1-r_2^2)]$.
Substitution in \eqref{iia:lowalpha}, with the two weights
$h_\pm$, proves the planar term and logarithm.
For every higher order,
\begin{equation}
 \alpha_g^{\mathrm{II}}
 =\Gamma(2g-2)\zeta(2g-2)
   (h_+^{\,2-2g}+h_-^{\,2-2g})
   \sum_{n=0}^{g}Q^{2n}
      H_{g,n}\!\left(\frac13,\frac{1+r_2}{3},
                                    \frac{1-r_2}{3}\right)\,.
 \label{v52:IIA-sing-alpha}
\end{equation}
The complete $F_g$, rather than only its constant part,
is obtained by using \eqref{v52:IIA-sing-rank}--%
\eqref{v52:IIA-sing-alpha} in \eqref{iia:F0}--\eqref{iia:Fg}.

At the round symmetric point,
$(C_0,B_0,B_1)=(81/(64\pi^2),1/48,5/16)$, and
\begin{align}
 \alpha_0^{\mathrm{II}}
 &=-\frac{\zeta(3)}{6\pi^2}
  +\frac{\operatorname{Cl}_2(\pi/3)}{9\pi}
  +\frac12\log2-\frac7{18}\log3\,,\notag\\
 \alpha_1^{\mathrm{II}}
 &=-3\zeta'(-1)+\frac14\log3-\frac14\log2
  +\frac1{12}\log\pi+\log\frac{\Gamma(2/3)}{\Gamma(1/3)}\,,\notag\\
 \alpha_{m+1}^{\mathrm{II}}
 &=\frac{\zeta(2m)}m
 \bigg[
 \frac{[(3/2)^{2m}+3-2^{-2m}]B_{2m+2}}{2m+2}
 \notag\\
 &\hspace{18mm}
 +\frac{2\,3^{2m}}{2m+1}
       \{B_{2m+1}(1/6)-B_{2m+1}(1/3)\}\bigg]\,,
 \qquad m\ge1 \,.
 \label{v52:IIA-sing-round}
\end{align}
The Bernoulli-polynomial terms arise from the residues modulo
six of the reduced spectrum, as derived in
Appendix~\ref{v52:IIA-spectral-appendix}.
The planar constant is
$-\alpha_0^{\mathrm{II}}\simeq0.0650672769944$.
It agrees to the displayed accuracy with the independent
round-sphere matrix-model estimate in
\cite[Section~4.1.2 and Table~2]{Geukens:2024zmt},
where an analytic expression for this constant was left open.
In that normalization $F/N^2=F_0/\lambda^2+o(1)$, so
the coefficient denoted $\mathfrak c^{V^{5,2}}$ is
$-\alpha_0^{\mathrm{II}}$.

At fixed geometric sources, $\Delta_T/f=-2r_1/3$
is constant.  A fixed microscopic FI parameter instead gives
$r_1=-3\Delta_T/(2f)$ and requires a Taylor
re-expansion of the complete $F_g$.  In Model I,
FI parameters of order $k$ are absorbed by
\eqref{v52:FI-shift}, with its explicit phase contributing
to $F_0$. For $\zeta_v=k\xi_v$, the addition is
$\ii\pi\lambda(\xi_1^2-\xi_2^2)$.
At fixed FI parameters the explicit phase instead contributes
$\ii\pi\lambda(\zeta_1^2-\zeta_2^2)$ to $F_1$.
The source displacement in \eqref{v52:FI-shift}
also re-expands the full genus functions and can produce
odd powers of $k^{-1}$ at generic sources.

\section{Two singular supports: \texorpdfstring{$Q^{1,1,1}/\mathbb Z_f$}{Q111/Zf}}
\label{q111:sec}

The cone over $Q^{1,1,1}$ offers a particularly direct probe of gauge
enhancement. On its smooth filling the circle fixes two surfaces.
For $f>1$ the cyclic quotient has a transverse $A_{f-1}$ singularity
along each of them. The supported character vanishes at symmetric
chemical potentials. A deformation gives a nonzero contribution to
$\cA$ on a family where the microscopic grand partition function
has an exact Fredholm representation. After circle
reduction each surface supports a D6 stack at its own moment level. The
large-$f$ expansion admits an explicit chamberwise characteristic
description.

\subsection{The cone, its smooth filling and the source dictionary}

\begin{figure}[htbp]
 \centering
\begin{tikzpicture}[>=Latex,line width=.7pt,font=\small,scale=.92,transform shape,
 gauge/.style={circle,draw,minimum size=16mm,inner sep=1pt},
 flavor/.style={rectangle,draw,minimum size=13mm,inner sep=1pt}]
 \node[gauge] (L) at (-3.1,0) {$\U(N)_0$};
 \node[gauge] (R) at (3.1,0) {$\U(N)_0$};
 \node[flavor] (Fp) at (0,2.7) {$\U(f)_+$};
 \node[flavor] (Fm) at (0,-2.7) {$\U(f)_-$};
 \draw[->] (R.140) to[out=160,in=20]
      node[above] {$a_+$} (L.40);
 \draw[->] (R.165) to[out=175,in=5]
      node[above] {$a_-$} (L.15);
 \draw[->] (L.345) to[out=-5,in=185]
      node[below] {$b_+$} (R.195);
 \draw[->] (L.320) to[out=-20,in=200]
      node[below] {$b_-$} (R.220);
 \draw[->] (L.70) -- node[above left] {$p_{+,\alpha}$} (Fp.200);
 \draw[->] (Fp.340) -- node[above right] {$q_{+,\alpha}$} (R.110);
 \draw[->] (L.290) -- node[below left] {$p_{-,\alpha}$} (Fm.160);
 \draw[->] (Fm.20) -- node[below right] {$q_{-,\alpha}$} (R.250);
 \end{tikzpicture}
 \caption{The $Q^{1,1,1}/\mathbb Z_f$ quiver with its two flavor
 spaces. The index $1\leq\alpha\leq f$ labels each flavor family.
 The upper and lower triangles couple to $a_+$ and $a_-$,
 respectively, through $p_{s,\alpha}a_s q_{s,\alpha}$ in
 \eqref{q111:superpotential}. The displayed flavor groups are
 those before common central identifications.}
 \label{q111:quiver}
\end{figure}
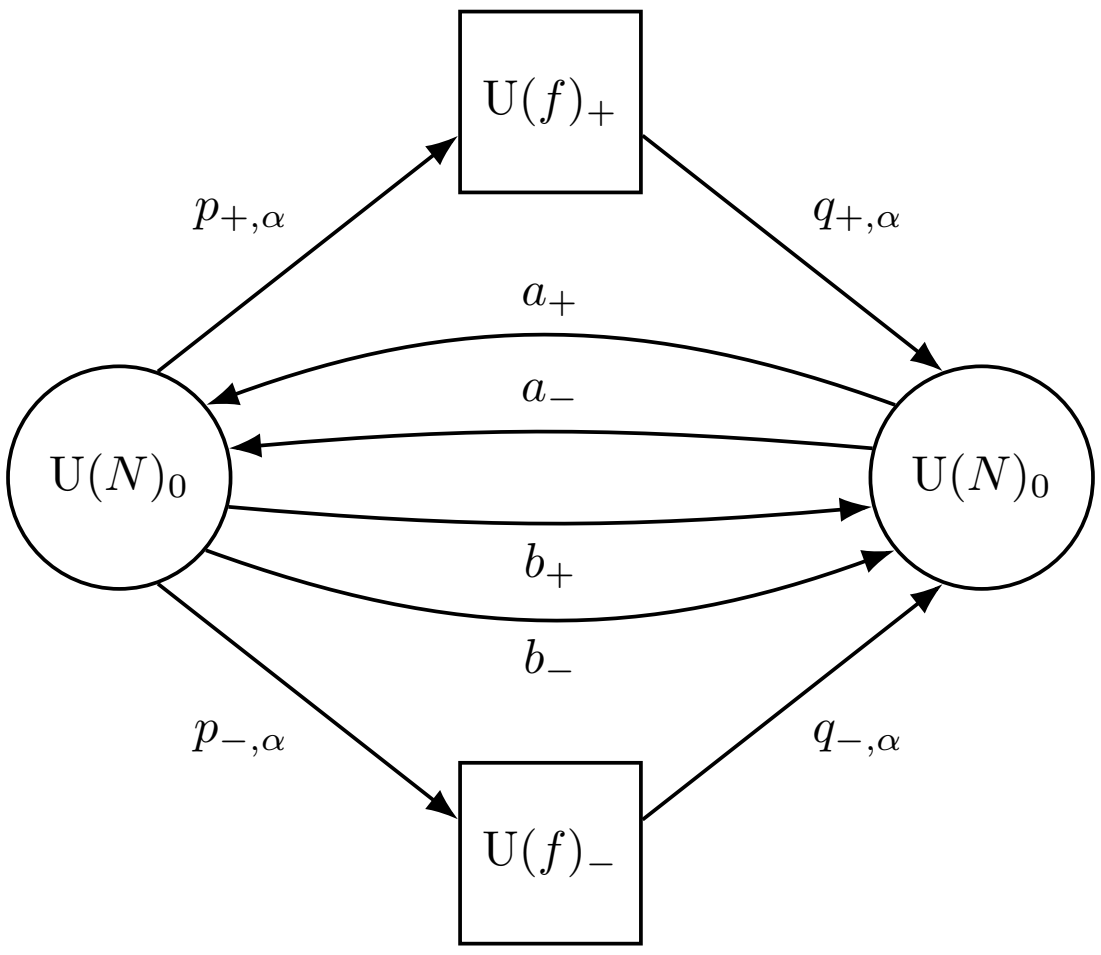

The quiver in Figure~\ref{q111:quiver} has gauge group
$\U(N)_0\times\U(N)_0$, with
$f\in\mathbb Z_{>0}$ flavors in each family. There are two
bifundamentals $a_s$, two oppositely oriented bifundamentals $b_s$,
and $f$ flavor pairs $(p_{s,\alpha},q_{s,\alpha})$ for each
$s=\pm1$, $1\leq\alpha\leq f$. We take $a_s$ to be fundamental
at the first node, $p_{s,\alpha}$ antifundamental there, and
$q_{s,\alpha}$ fundamental at the second. The superpotential is
\begin{equation}
 W_{Q}=
 \Tr(a_+b_+a_-b_--a_+b_-a_-b_+)
 +\sum_{s=\pm1}\sum_{\alpha=1}^{f}p_{s,\alpha}a_sq_{s,\alpha}\,.
 \label{q111:superpotential}
\end{equation}

For $f=1$ the geometric branch of the abelian theory is the cone
over $Q^{1,1,1}$ \cite[Section~6.2.3]{Benini:2009qs}.
The parent cone has homogeneous doublets $A_s,B_\tau,C_\eta$,
with two quotient charge rows
$(1,1,0,0,-1,-1)$ and $(0,0,1,1,-1,-1)$. Its eight
invariant generators are
\begin{equation}
 Z_{s\tau\eta}=A_sB_\tau C_\eta\,,\qquad s,\tau,\eta=\pm1\,,
 \label{q111:segre}
\end{equation}
subject to the rank-one tensor relations. At degree $n$ the
coordinate ring has dimension $(n+1)^3$, giving Hilbert series
$(1+4z+z^2)/(1-z)^4$ in the degree fugacity $z$
\cite[Eq.~(6.29)]{Cremonesi:2016nbo}.
In homogeneous coordinates the bifundamentals are
$b_s=A_s$ and $a_\tau=B_\tau C_{-\tau}$.
The circle with charges $(0,\tau/2,\eta/2)$ leaves them neutral
and gives $B_\tau C_\tau$ charge $\tau$.
On the $\mathbb Z_f$ quotient the invariant powers
$T_\tau=(B_\tau C_\tau)^f$ represent the two diagonal monopoles.
Every generator in \eqref{q111:segre} has integral circle charge
$(\tau+\eta)/2$. Adding half the second quotient row gives
the integral lift in \eqref{q111:IIAGLSM}.

We parametrize the geometric sources by
\begin{equation}
 \Delta(Z_{s\tau\eta})=1+sr_1+\tau r_2+\eta r_3\,,\qquad
 |r_1|+|r_2|+|r_3|<1\,,
 \qquad d=r_2-r_3\,,\quad e=r_2+r_3\,.
 \label{q111:chamber}
\end{equation}
The holomorphic four-form has charge two. Choosing
$\Delta(A_s)=1/2+sr_1$ in \eqref{q111:chamber} gives
$\Delta(a_\tau)=1/2+\tau d$ and $\Delta(T_\tau)=f/2+\tau fe$.
The circle charge in the parent monopole Hilbert series counts
diagonal magnetic flux \cite[Appendix~F]{Cremonesi:2016nbo}.
Here $T_\tau$ has flux $\tau$ at each node, so its topological
shift is $\tau(\Delta_{T,1}+\Delta_{T,2})$.
Splitting the common source equally between the nodes and
setting the traceless flavor sources to zero gives
\begin{equation}
 \begin{aligned}
 \Delta_{a_s}&=\frac12+sd\,,\qquad&
 \Delta_{b_s}&=\frac12+sr_1\,,\\
 \Delta_{p_{s,\alpha}}=\Delta_{q_{s,\alpha}}
     &=\frac34-\frac12sd\,,&
 \Delta_{T,1}=\Delta_{T,2}&=\frac12fe\,,\qquad
 \zeta_v=\frac{\ii Q}{2}\Delta_{T,v}\,.
 \end{aligned}
 \label{q111:dictionary}
\end{equation}
Each monomial in \eqref{q111:superpotential} has charge two.
Within \eqref{q111:chamber} we start the real-contour integral at
$|r_1|,|d|,|e|<1/2$. Under a common translation
$\sigma_{v,i}\mapsto\sigma_{v,i}+x$, the flavor and FI factors
give the large-$|x|$ damping $\exp[-\pi QfN(|x|/2+ex)]$.
Absolute convergence in both directions requires $|e|<1/2$.
The larger geometric chamber is reached by
continuing the contour and spectral cut.

The two monopole representatives obey the flavored relation
$T_+T_-=(a_+a_-)^f$ \cite[Eq.~(3.15)]{Benini:2009qs}. Taking
invariants under the relative gauge group gives the coordinate
ring of the geometric branch,
\begin{equation}
 \mathbb C[X_f]=
 \left[
 \frac{\mathbb C[a_\pm,b_\pm,T_\pm]}
 {\,T_+T_--(a_+a_-)^f\,}
 \right]^{\mathbb C^*}\,,
 \qquad
 q_{\mathbb C^*}=(1,1,-1,-1,f,f)\,.
 \label{q111:monopoles}
\end{equation}

A useful smooth parent filling is
\begin{equation}
 Y_1=\operatorname{Tot}\!\left[
 \mathcal O(-1,-1)^{\oplus2}\longrightarrow
 \mathbb P^1_A\times\mathbb P^1_B\right]\,.
 \label{q111:resolution}
\end{equation}
It records the lines $\ell_A=[A_+:A_-]$ and $\ell_B=[B_+:B_-]$
with $Z\in\ell_A\otimes\ell_B\otimes\mathbb C^2$.
Projection from this closed incidence variety is projective.
A nonzero tensor determines both lines, and the fiber over the apex
is the zero section of codimension two. The canonical bundle is trivial.

On $A_sB_\tau\ne0$ the base coordinates are $A_{-s}/A_s$ and
$B_{-\tau}/B_\tau$, and the fiber coordinates are $Z_{s\tau+}$ and
$Z_{s\tau-}$. The circle acts on $B_{-\tau}/B_\tau$ and
$Z_{s\tau\tau}$ with weights $-\tau$ and $\tau$. Their common
zero locus has fiber coordinate $Z_{s\tau,-\tau}$ over $\mathbb P^1_A$.
The two choices of $\tau$ give disjoint fixed surfaces,
\begin{equation}
 F_\tau^{\mathrm{int}}\simeq
 \operatorname{Tot}\mathcal O_{\mathbb P^1_A}(-1)\,,\qquad
 N_{F_\tau^{\mathrm{int}}/Y_1}
      \simeq\mathcal O\oplus\mathcal O(-1)\,,\qquad \tau=\pm1\,.
 \label{geom:q111-main-normal}
\end{equation}
The image of $F_\tau^{\mathrm{int}}$ is the coordinate plane in
\eqref{q111:segre} on which only $Z_{+,\tau,-\tau}$ and
$Z_{-,\tau,-\tau}$ can be nonzero. The blowdown contracts the zero
section of each surface to the apex, where the two planes meet.

On changing $A$-charts, the transition of the normal bundle in
\eqref{geom:q111-main-normal} rescales $Z_{s\tau\tau}$ and fixes
$B_{-\tau}/B_\tau$. This rescaling
acts through the torus of the transverse $A_{f-1}$ quotient and
therefore lifts to its minimal resolution, preserving each exceptional
curve. The curves thus form ruled divisors over $F_\tau^{\mathrm{int}}$.

\begin{figure}[htbp]
\centering
\definecolor{gmSupport}{HTML}{0072B2}%
\definecolor{gmExceptional}{HTML}{009E73}%
\definecolor{gmResidual}{HTML}{D55E00}%
\noindent\begin{tikzpicture}[x=1cm,y=1cm,
  font=\fontsize{9}{10.8}\selectfont,
  gmEdge/.style={draw=black!63,line width=.62pt,line cap=round,line join=round},
  gmHidden/.style={draw=black!32,line width=.45pt,dash pattern=on 2.1pt off 1.8pt},
  gmRefine/.style={draw=gmExceptional!70!black,line width=.42pt,opacity=.57},
  gmCurve/.style={draw=gmExceptional,line width=1.25pt,line cap=round},
  gmMap/.style={draw=black!56,line width=.62pt,-{Latex[length=1.65mm,width=1.1mm]}},
  gmSmall/.style={font=\fontsize{9}{10.8}\selectfont},
  gmTitle/.style={font=\fontsize{9}{10.8}\selectfont\bfseries,anchor=west},
  gmBrace/.style={draw=black!45,line width=.45pt,decorate,
    decoration={brace,amplitude=3pt,mirror}}]
\path[use as bounding box] (0,0) rectangle (15.8,7.95);

\node[gmTitle] at (.15,7.71) {(a) $Q^{1,1,1}/\mathbb Z_f$};
\node[gmSmall,anchor=west] at (.15,7.25) {A smooth global toric resolution};
\coordinate (gmAp) at (6.05,4.25);
\coordinate (gmAm) at (1.15,4.25);
\coordinate (gmBp) at (2.375,6.372);
\coordinate (gmBm) at (4.825,2.128);
\coordinate (gmCp) at (2.375,2.128);
\coordinate (gmCm) at (4.825,6.372);

\path[fill=gmSupport!3] (gmAp)--(gmBm)--(gmCm)--cycle;
\path[fill=gmSupport!7] (gmAm)--(gmBp)--(gmCm)--cycle;
\path[fill=gmSupport!4] (gmAm)--(gmBm)--(gmCp)--cycle;
\path[fill=gmSupport!10] (gmAm)--(gmBm)--(gmCm)--cycle;

\draw[gmHidden] (gmAp)--(gmBp);
\draw[gmHidden] (gmAp)--(gmCp);
\draw[gmHidden] (gmBp)--(gmCp);

\foreach \j in {1,2,3}{
  \coordinate (gmWm\j) at ($(gmBp)!\j/4!(gmCm)$);
  \coordinate (gmWp\j) at ($(gmBm)!\j/4!(gmCp)$);
  \draw[gmRefine] (gmAm)--(gmWm\j);
  \draw[gmRefine] (gmAm)--(gmWp\j);
}

\draw[draw=black!59,line width=.72pt,dash pattern=on 4.0pt off 2.2pt]
  (gmCp)--(gmCm);

\draw[gmEdge] (gmAm)--(gmCm)--(gmBm)--cycle;
\draw[gmEdge] (gmAp)--(gmCm)--(gmBp)--(gmAm)--(gmCp)--(gmBm)--cycle;
\draw[gmCurve] (gmBp)--(gmCm);
\draw[gmCurve] (gmBm)--(gmCp);
\foreach \P in {gmAp,gmAm,gmBp,gmBm,gmCp,gmCm}
  \fill[black!82] (\P) circle (1.45pt);
\foreach \j in {1,2,3}{
  \filldraw[draw=white,line width=.4pt,fill=gmExceptional]
    (gmWm\j) circle (2.1pt);
  \filldraw[draw=white,line width=.4pt,fill=gmExceptional]
    (gmWp\j) circle (2.1pt);
}

\node[anchor=east] at (1.00,4.25) {$A_-$};
\node[anchor=west] at (6.20,4.25) {$A_+$};
\node[anchor=south east] at (2.25,6.40) {$B_+$};
\node[anchor=south west] at (4.95,6.40) {$C_-$};
\node[anchor=north east] at (2.25,2.09) {$C_+$};
\node[anchor=north west] at (4.95,2.09) {$B_-$};
\node[gmSmall,text=gmSupport] at (3.60,6.82)
  {new rays over $F_-^{\rm int}$};
\node[gmSmall,text=gmSupport] at (3.60,1.62)
  {new rays over $F_+^{\rm int}$};
\node[gmSmall,align=center] at (3.60,.87)
  {$f-1$ exceptional divisors over each $F_\tau^{\rm int}$\\[3pt]
   $4f=16$ unimodular maximal cones};

\draw[black!14,line width=.45pt] (7.45,.30)--(7.45,7.80);

\node[gmTitle] at (8.00,7.71) {(b) The singular $V^{5,2}$ quotient};
\node[gmSmall,anchor=west] at (8.00,7.25)
  {A crepant partial resolution};
\node at (11.85,6.74)
  {$z_0^2+A_2B_2+\xi_j\eta_j=0$};
\node[gmSmall] at (10.20,6.19) {$t=0$: fourfold nodes};
\node[gmSmall] at (13.80,6.19) {$t=t_*\ne0$: smooth};

\foreach \x in {9.0,12.6}{
  \draw[gmCurve] (\x,5.42)--({\x+2.4},5.42);
  \foreach \j in {1,2,3}{
    \node[gmSmall] at ({\x+.8*\j-.4},5.75) {$E_{\j}$};
  }
  \draw[gmBrace] (\x,5.18)--({\x+2.4},5.18);
}
\foreach \j in {0,1,2,3}{
  \draw[draw=gmResidual,line width=1.05pt,line cap=round]
    ({9.0+.8*\j-.065},5.355)--({9.0+.8*\j+.065},5.485);
  \draw[draw=gmResidual,line width=1.05pt,line cap=round]
    ({9.0+.8*\j-.065},5.485)--({9.0+.8*\j+.065},5.355);
  \fill[black!83] ({12.6+.8*\j},5.42) circle (1.55pt);
}

\path[draw=gmSupport!32,fill=gmSupport!4,line width=.55pt]
  (8.35,1.32)--(14.85,1.32)--(15.55,2.72)--(9.05,2.72)--cycle;
\draw[draw=gmSupport!50,line width=.5pt,-{Latex[length=1.45mm]}]
  (9.85,1.32)--(10.55,2.72);
\draw[draw=gmSupport,line width=.8pt,-{Latex[length=1.65mm]}]
  (8.72,2.02)--(15.13,2.02);
\node[gmSmall,anchor=north east,text=gmSupport] at (15.13,1.93) {$\operatorname{Re}t$};
\node[gmSmall,anchor=south west,text=gmSupport] at (10.54,2.74) {$\operatorname{Im}t$};

\draw[gmMap] (10.20,4.91)--(10.20,2.20);
\draw[gmMap] (13.80,4.91)--(13.80,2.20);
\node[gmSmall,anchor=west] at (10.32,3.84) {$\pi_f$};
\node[gmSmall,anchor=west] at (13.92,3.84) {$\pi_f$};
\fill[gmSupport] (10.20,2.02) circle (1.65pt);
\fill[gmSupport] (13.80,2.02) circle (1.65pt);
\node[gmSmall] at (10.20,1.65) {$\iota(0)=0$};
\node[gmSmall] at (13.80,1.65) {$\iota(t_*)$};
\node[gmSmall,text=gmSupport] at (11.85,.88) {$\iota(\mathbb C)\subset S$};
\node[gmSmall] at (11.85,.38)
  {$\iota(t)=(z_0,A_2,B_2)=(0,t,0)$};
\end{tikzpicture}%
\caption{Two global outcomes of transverse ADE
resolution, illustrated at $f=4$.
(a) A height-one projection of the toric diagram of
$Q^{1,1,1}/\mathbb Z_f$, with vertices labelled by the homogeneous
coordinates of \eqref{q111:segre}. The $C_+C_-$ diagonal selects
the parent small resolution. Subdividing the two marked edges
gives $4f$ unimodular maximal cones; the additional interior
refinement edges are suppressed. Each new green point specifies
an exceptional threefold divisor over one of the disjoint surfaces
$F_\pm^{\rm int}\subset Y_1$.
(b) Exceptional fibers of the quadric partial-resolution map
$\pi_f$, restricted to the embedded complex line
$\iota(t)=(z_0,A_2,B_2)=(0,t,0)$ in
$S=\{z_0^2+A_2B_2=0\}$. Each green interval is the circle-orbit
image of one $E_i\simeq\mathbb P^1$. The displayed chart equation
has $0\leq j<f$. The total fourfold is smooth above $t\ne0$,
whereas its $f$ normal fixed points above $t=0$ remain ordinary
double points (vermilion crosses). The blue plane is a coordinate
patch of $\iota(\mathbb C)$.}
\label{geom:resolution-figure}
\end{figure}
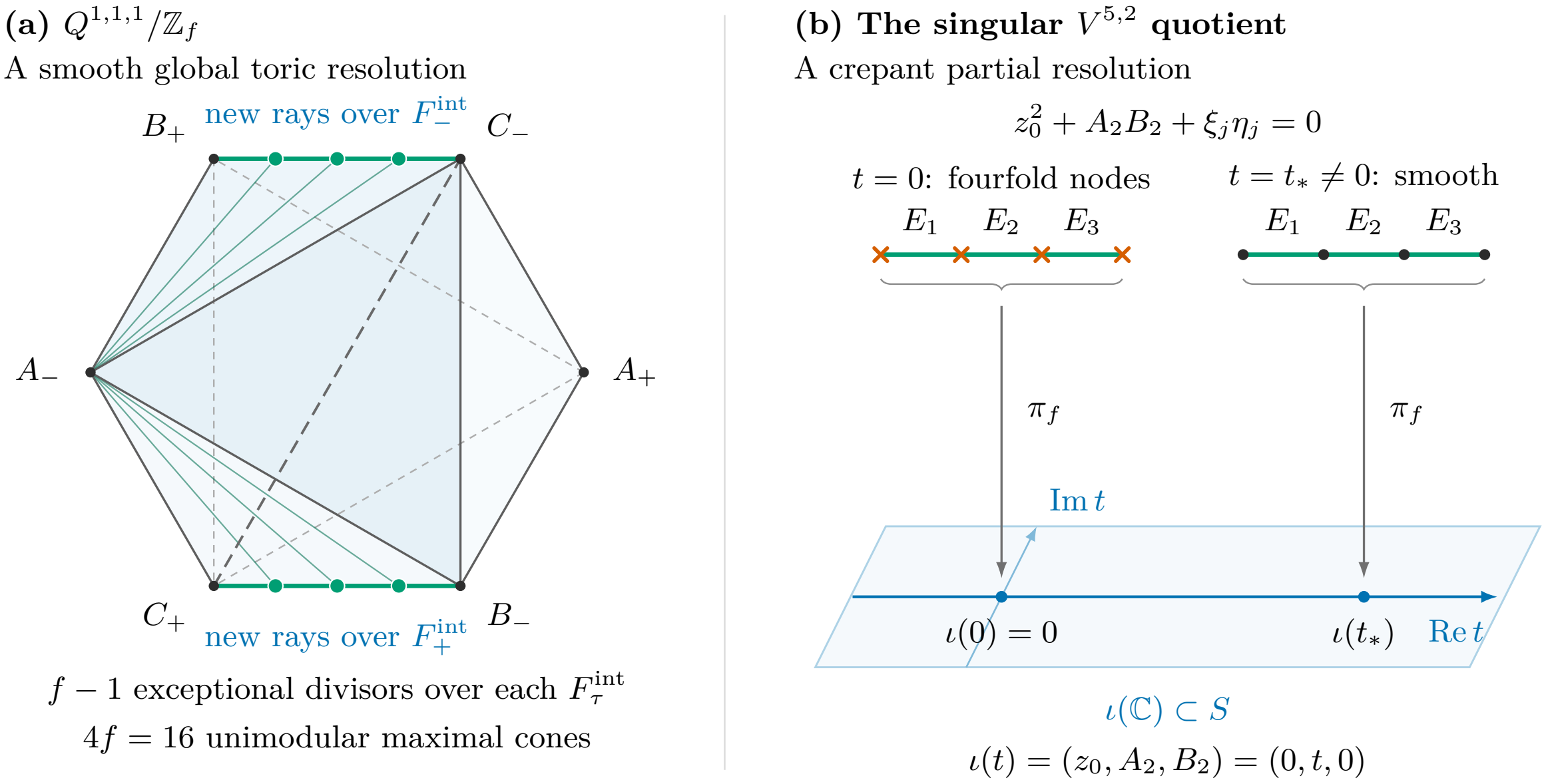

In the height-one diagram the normal directions determine the edge
$B_{-\tau}C_\tau$. Its subdivision into $f$ primitive segments refines
both parent cones along that edge. The four parent cones give the
$4f$ cones in \eqref{q111:fan-cones}, each unimodular in the quotient
lattice, so the resulting fourfold $Y_f$ is smooth. All rays have
height one, which gives crepancy, and the coherent lifting
\eqref{q111:fan-height} makes the resolution projective over the
affine cone. For the quadric, the transverse resolution leaves an
ordinary double point at the origin of each chart in
\eqref{v52:residual-chart}. Figure~\ref{geom:resolution-figure}
compares the two resolutions.
\FloatBarrier

\subsection{Equivariant curvature and the rank coefficients}

Put $\upsilon=-Q/2$ and $a_i=\upsilon r_i$. The weights of the
two base ratios are differences of homogeneous weights. For the
two fiber coordinates they are $\upsilon\Delta(Z_{s\tau\eta})$
from \eqref{q111:chamber}. In this order the chart weights are
\begin{equation}
 (-2sa_1,-2\tau a_2,\,
   \upsilon+sa_1+\tau a_2+a_3,\,
   \upsilon+sa_1+\tau a_2-a_3)\,.
 \label{q111:parent-weights}
\end{equation}
Near the fixed surface write the neutral weights as
$\alpha_s=-2sa_1$ and
$\lambda_{s\tau}=\upsilon+sa_1+\tau(a_2-a_3)$, and the
charged normal weights as
$\epsilon_+=-2\tau a_2$,
$\epsilon_-=\upsilon+sa_1+\tau(a_2+a_3)$.
The normal monomials in \eqref{eq:ADE-charts} give the $f$ resolved charts
\begin{equation}
 \begin{aligned}
 \omega_j^+&=(f-j)\epsilon_+-j\epsilon_-\,,\\
 \omega_j^-&=-(f-j-1)\epsilon_++(j+1)\epsilon_-\,,
 \qquad 0\leq j<f\,,\\
 \boldsymbol v_{s\tau j}
     &=(\alpha_s,\lambda_{s\tau},\omega_j^+,\omega_j^-)\,.
 \end{aligned}
 \label{q111:resolved-weights}
\end{equation}
Every list sums to $-Q$.

The characteristic sums can be written with four rational functions.
Define
\begin{equation}
\begin{alignedat}{2}
\Sigma_Q
  &= r_1^2+r_2^2+r_3^2\,,
  &\qquad D_Q
  &= \prod_{s,\tau,\eta=\pm1}
     (1+sr_1+\tau r_2+\eta r_3)\,,\\
\mathcal V_Q
  &= \frac{2\bigl[3-2\Sigma_Q-\sum_i r_i^4
     +2\sum_{i<j}r_i^2r_j^2\bigr]}{D_Q}\,,
  &\qquad \mathcal T_Q
  &= \sum_{s,\tau,\eta=\pm1}
     \frac{1}{1+sr_1+\tau r_2+\eta r_3}\,,\\
\mathcal L_Q
  &= \sum_{s,\tau=\pm1}
     \frac{1}{1+sr_1+\tau d}\,,
  &\qquad \mathcal E_Q
  &= \sum_{\tau=\pm1}
     \frac{1}{(1+\tau d)^2-r_1^2}\,.
\end{alignedat}
\label{q111:rational-functions}
\end{equation}
Write $I_j^{(f)}=\sum_{s,\tau,j'}e_j(\boldsymbol
v_{s\tau j'})/e_4(\boldsymbol v_{s\tau j'})$, where
$e_j$ is the elementary symmetric polynomial and $e_0=1$.
At $f=1$, the four Euler denominators in
\eqref{q111:parent-weights} give
\begin{equation*}
 I_0^{(1)}=\sum_{s,\tau=\pm1}
 \frac{1}{4s\tau a_1a_2
       [(\upsilon+sa_1+\tau a_2)^2-a_3^2]}
 =\frac{\mathcal V_Q}{\upsilon^4}\,.
\end{equation*}
Since $e_3/e_4$ is the sum of the four reciprocal weights,
the base terms cancel between opposite charts and the fiber terms
give $I_3^{(1)}=\mathcal T_Q/\upsilon$.
For the degree-two class the same weights yield
\begin{equation*}
 \frac{e_2}{e_4}
 =\frac{2\upsilon^2(1-\Sigma_Q)}{e_4}
       -\frac{1}{4s\tau a_1a_2}\,.
\end{equation*}
The last term cancels in the sum over $s,\tau$, leaving
$I_2^{(1)}=2\upsilon^2(1-\Sigma_Q)I_0^{(1)}$.

The resolution replaces the normal pair while leaving
$\alpha_s$ and $\lambda_{s\tau}$ fixed.
The sum $\omega_j^++\omega_j^-=\epsilon_++\epsilon_-$
is independent of $j$, so the Euler telescope
\eqref{eq:ADE-curvature} also gives
\begin{equation*}
 \sum_{j=0}^{f-1}\left(\frac1{\omega_j^+}
                         +\frac1{\omega_j^-}\right)
 =\frac1f\left(\frac1{\epsilon_+}+\frac1{\epsilon_-}\right)\,.
\end{equation*}
In $e_3/e_4=\sum_i v_i^{-1}$ and
$e_2/e_4=\sum_{i<j}(v_iv_j)^{-1}$, the normal and mixed
parts therefore sum to $1/f$ of their parent values. The remaining terms are
$\alpha_s^{-1}+\lambda_{s\tau}^{-1}$ and
$(\alpha_s\lambda_{s\tau})^{-1}$, respectively.
Each occurs once on every resolved chart. Relative to $1/f$
of the parent sum, their excess multiplicity is $f-f^{-1}$, so
\begin{equation}
 \begin{aligned}
 I_2^{(f)}&=\frac{I_2^{(1)}}f
       +(f-f^{-1})\sum_{s,\tau}
                           \frac1{\alpha_s\lambda_{s\tau}}\,,\\
 I_3^{(f)}&=\frac{I_3^{(1)}}f
       +(f-f^{-1})\sum_{s,\tau}
                    \left(\frac1{\alpha_s}+\frac1{\lambda_{s\tau}}\right).
 \end{aligned}
 \label{q111:curvature-resolution}
\end{equation}
At fixed $\tau$, pairing $s=\pm1$ gives
$\sum_s(\alpha_s\lambda_{s\tau})^{-1}
=\{\upsilon^2[(1+\tau d)^2-r_1^2]\}^{-1}$,
so the first chart sum is $\mathcal E_Q/\upsilon^2$.
In the second sum the $\alpha_s^{-1}$ terms cancel, leaving
$\mathcal L_Q/\upsilon$. Together with
$I_0^{(f)}=I_0^{(1)}/f$ and $I_4^{(f)}=4f$, this gives
\begin{equation}
 \begin{aligned}
 I_0^{(f)}&=\frac{\mathcal V_Q}{f\upsilon^4}\,,
 & I_4^{(f)}&=4f\,,\\
 I_2^{(f)}&=\frac1{\upsilon^2}
   \left[\frac{2(1-\Sigma_Q)\mathcal V_Q}{f}
                         +(f-f^{-1})\mathcal E_Q\right]\,,\\
 I_3^{(f)}&=\frac1{\upsilon}
   \left[\frac{\mathcal T_Q}{f}
                         +(f-f^{-1})\mathcal L_Q\right]\,.
 \end{aligned}
 \label{q111:chern}
\end{equation}

Substituting \eqref{q111:chern} in \eqref{eq:CB-characteristic}
gives
\begin{equation}
 \boxed{\begin{aligned}
 \cC_Q&=\frac{2\mathcal V_Q}{\pi^2 fQ^4}\,,\\
 \cB_Q&=\frac f6-\frac{\mathcal T_Q}{12f}
       -\frac{f-f^{-1}}{12}\mathcal L_Q
       +\frac1{Q^2}\left[
          \frac{(1-\Sigma_Q)\mathcal V_Q}{3f}
          +\frac{f-f^{-1}}6\mathcal E_Q\right]\,.
 \end{aligned}}
 \label{q111:CB}
\end{equation}
At the superconformal sources $r_i=0$, the four rational
functions are $(6,8,4,2)$, and
\begin{equation}
 \cC_{Q,*}=\frac{12}{\pi^2fQ^4}\,,\qquad
 \cB_{Q,*}=-\frac f6-\frac1{3f}
                   +\frac{f^2+5}{3fQ^2}\,.
 \label{q111:SC-CB}
\end{equation}
In particular the round volume is $\pi^4/(8f)$. The
positivity of the full source-dependent volume follows from
\begin{equation}
 \mathcal V_Q=\int_0^\infty
 \e^{-t}\prod_{i=1}^{3}\frac{\sinh(r_i t)}{r_i}\,\rd t\,.
 \label{q111:volume-integral}
\end{equation}
The continuous value of each quotient at $r_i=0$ is $t$.
Expanding the hyperbolic sines reproduces
\eqref{q111:rational-functions}. Each factor is at least $t$,
so the volume is minimized uniquely at $r_i=0$.

At $b=1$, the superconformal coefficients
\eqref{q111:SC-CB} agree with the independent
quantum-curve calculation for every positive integer
$f$ \cite[footnote~21]{Hristov:2026zjh}.\footnote{
The earlier round-sphere conjecture
\cite[Eq.~(5.11)]{Geukens:2024zmt} and the round limit
of the squashed-sphere proposal
\cite[Table~1 and Eq.~(2.3a)]{Bobev:2025ltz}
instead give $\cB_Q=(3-f^2)/(12f)$.
For the same normalized equal-rank sphere partition
function, this exceeds the result of
\eqref{q111:SC-CB} at $Q=2$ by $1/(6f)$.
The earlier $1/f$ coefficient is incorrect for this
observable.}

For $f=1$, the agreement extends to a two-parameter
family of round-sphere sources. The paired-bifundamental
condition $\Delta_{a_s}+\Delta_{b_s}=1$ imposes
$r_1=-d$ through \eqref{q111:dictionary}. The remaining
parameters are identified with the quantum-curve variables
by $\widetilde D=2d$ and $D_m=[\Delta(T_+)-\Delta(T_-)]/2=e$
\cite[Eqs.~(3.72)--(3.75)]{Hristov:2026zjh}.
On this locus, \eqref{q111:CB} becomes
\begin{equation}
 \cC_Q=\frac{3-3d^2-e^2}
 {4\pi^2(1-4d^2)[1-(d-e)^2][1-(d+e)^2]}\,,
 \qquad
 \frac{\cB_Q}{\pi^2\cC_Q}=d^2+\frac{e^2}{3}\,,
 \label{q111:one-flavor-CB}
\end{equation}
in agreement with \cite[Eq.~(3.66)]{Hristov:2026zjh}
for $|d|,|e|<1/2$.

\subsection{The complete multiple-sine constant}

Let $h(\boldsymbol w;t)$ be the tangent--cotangent character
\eqref{eq:smooth-character}. The resolved contribution is
$H_{\mathrm{res}}=\sum_{s,\tau,j}h(b,b^{-1},
\boldsymbol v_{s\tau j};t)$. Summing the two projective charts
of each fixed surface gives the relative supported character
\begin{equation}
 H_{\mathrm{loc}}(t)=
 \sum_{\tau=\pm1}
 \frac{\e^{-Q(1+\tau d)t}-\e^{-Qt}}
 {(1-\e^{-bt})(1-\e^{-t/b})
  (1-\e^{-\frac Q2(1+r_1+\tau d)t})
  (1-\e^{-\frac Q2(1-r_1+\tau d)t})}\,.
 \label{q111:Hloc}
\end{equation}
At fixed $\tau$, put $U_s=\e^{-\lambda_{s\tau}t}$.
On the $A_s\ne0$ chart of $\operatorname{Tot}\mathcal O(-1)$
the fiber and base have characters $U_s$ and $U_{-s}/U_s$.
With the common external denominator suppressed, the two
structure-sheaf terms sum to $1/[(1-U_+)(1-U_-)]$.
Weighting each chart by its canonical character $\e^{-Qt}U_{-s}$
gives the same sum multiplied by $\e^{-Qt}U_+U_-$.
For $\mathcal O_F-K_F$ we take the difference.
Reversing the two internal periods then leaves the numerator
$(U_+U_-)^{-1}-\e^{-Qt}$ of \eqref{q111:Hloc}.
The resolution identity and the physical
adjoint completion of Section~\ref{sec:ADE} then read
\begin{equation}
 H_{\mathrm{res}}-H_{\mathrm{inv}}=(f-1)H_{\mathrm{loc}}\,,
 \qquad
 H_{\mathrm{enh}}=H_{\mathrm{res}}+f(f-1)H_{\mathrm{loc}}
                =H_{\mathrm{inv}}+(f^2-1)H_{\mathrm{loc}}\,.
 \label{q111:enhanced-character}
\end{equation}
The first equality is geometric, while the second assigns the root
sector of the localized gauge algebra. At $d=0$ the numerator
of \eqref{q111:Hloc} vanishes on each support, for every $r_1$
and $e$ in the chamber. All three prescriptions then give the
same determinant.

To obtain a finite expression for the complete constant, define
for each nondegenerate real chart
\begin{equation}
 \begin{aligned}
 \boldsymbol w_{s\tau j}&=(b,b^{-1},\boldsymbol v_{s\tau j})\,,\qquad
 &\boldsymbol\Omega_{s\tau j}&=(|w_1|,\ldots,|w_6|)\,,\\
 L_{s\tau j}&=-\sum_{w_i<0}w_i\,,
 &m_{s\tau j}&=\#\{i:w_i<0\}\,.
 \end{aligned}
 \label{sine:q111-charts}
\end{equation}
Since $\sum_iw_i=0$, we have
$|\boldsymbol\Omega_{s\tau j}|=2L_{s\tau j}$.
Reversing every negative denominator gives
\begin{equation}
 h(\boldsymbol w;t)=(-1)^m
 \frac{\sum_{i=1}^{6}
       [\e^{-(L-w_i)t}-\e^{-(L+w_i)t}]}
      {\prod_{i=1}^{6}(1-\e^{-|w_i|t})}\,.
 \label{q111:polarized-chart}
\end{equation}
The arguments in each numerator are reflected about the
half-sum of the positive periods. Define also
\begin{equation}
 \boldsymbol\Omega_\tau^{\mathrm{loc}}=
 \left(b,b^{-1},\frac Q2(1+r_1+\tau d),
                    \frac Q2(1-r_1+\tau d)\right)\,.
 \label{q111:localized-periods}
\end{equation}
Using the Barnes normalization \eqref{eq:multiple-sine} gives
\begin{equation}
 \boxed{\begin{aligned}
 \cA_Q={}&-\sum_{s,\tau=\pm1}\sum_{j=0}^{f-1}
       (-1)^{m_{s\tau j}}\sum_{i=1}^{6}
       \log S_6\!\left(L_{s\tau j}-w_{s\tau j,i}
                    \,\middle|\,\boldsymbol\Omega_{s\tau j}\right)\\
 &-f(f-1)\sum_{\tau=\pm1}
       \log S_4\!\left(Q(1+\tau d)
                    \,\middle|\,\boldsymbol\Omega_\tau^{\mathrm{loc}}\right)\,.
 \end{aligned}}
 \label{sine:q111-constant}
\end{equation}
This expression contains $4f$ smooth charts and two supported
terms, with their finite normalization fixed by
\eqref{q111:polarized-chart}. At a vanishing chart weight the
rational charts are combined before taking the limit. In the
geometric chamber the supported periods are positive.

The symmetric-source result has a regulator-free form involving
only positive periods. Put $a_0=Q/2$,
$\boldsymbol\Omega_B=(b,b^{-1},fa_0)$ and
$\boldsymbol\Omega_0=(a_0,a_0,fa_0)$. Then
\begin{equation}
 \boxed{\begin{aligned}
 \cA_Q(b,f;0)={}&
 -2f\log S_4(fa_0\mid b,b^{-1},fa_0,fa_0)
 +2f\log S_3(fa_0\mid a_0,fa_0,fa_0)\\
 &-4\log S_3(a_0\mid\boldsymbol\Omega_B)
   -2\log S_3(2a_0\mid\boldsymbol\Omega_B)\\
 &+2\log S_3(a_0\mid\boldsymbol\Omega_0)
   +2\log S_3(2a_0\mid\boldsymbol\Omega_0)-\log a_0 \,.
 \end{aligned}}
 \label{sine:q111-symmetric}
\end{equation}
To obtain it, retain a circle fugacity before coalescing the
four parent charts and apply the finite cyclic projection.
With $x=\e^{-a_0t}$, $q_1=\e^{-bt}$, $q_2=\e^{-t/b}$ and
$T_f(x)=(1+x^f)/(1-x^f)$, the result is
\begin{equation}
 \begin{aligned}
 H_{f,b}(t)={}&
 \frac{1-x^2}{(1-q_1)(1-q_2)}
 \left[xT_f'(x)+\frac{1+4x+x^2}{1-x^2}T_f(x)\right]\\
 &-\frac{1+x}{1-x}
 \left[xT_f'(x)+\frac{1+x}{1-x}T_f(x)\right]\,.
 \end{aligned}
 \label{q111:HSC}
\end{equation}
The derivative term supplies the repeated periods in
\eqref{sine:q111-symmetric}. The two zero-mode subtractions
cancel at the level of $H_{f,b}$, but their endpoint
normalizations leave $-\log a_0$, which is essential away
from $b=1$. Appendix~\ref{q111:app-character} derives the
projection and endpoint limit.

On the round superconformal sphere \eqref{q111:HSC} reduces to
$\coth(ft/2)/[2\sinh^2(t/2)]$. Thus
\begin{equation}
 \begin{aligned}
 \cA_Q(1,f;0)
 &=-2\log S_3(1\mid1,1,f)=A_{\mathrm{ABJM}}(2f)\\
 &=-\frac{\zeta(3)}{2\pi^2 f}
   -\frac1f\sum_{m=1}^{f-1}m(f-m)
                    \log\!\left(2\sin\frac{\pi m}{f}\right)\,,
 \end{aligned}
 \label{q111:round-A}
\end{equation}
where $A_{\mathrm{ABJM}}$ is the normalized one-variable
function in \eqref{eq:constant-map}. Its integer evaluation is
given in Ref.~\cite{Hatsuda:2014vsa}.

\subsection{A microscopic test of the enhanced gauge sector}
\label{q111:tests}

For $f>1$, the invariant, resolved, and enhanced
prescriptions differ in their contributions to the
constant $\cA_Q$. At $d=0$, however, the supported
character \eqref{q111:Hloc} vanishes on both fixed
surfaces, so all three prescriptions give the same
constant. To distinguish their spectra, we consider
a deformation with nonzero $d$. Keeping the
bifundamentals paired and the FI source zero,
we take
\begin{equation}
 b=1\,,\qquad
 (r_1,r_2,r_3)=(-d,d/2,-d/2)\,,
 \qquad |d|<\frac12\,.
 \label{q111:round-family}
\end{equation}

The supported determinant is even in $d$, with
$\cA_{\mathrm{loc}}(d)=d^2/6+O(d^4)$
(Appendix~\ref{q111:source-series}).
The proposed adjoint completion
\eqref{q111:enhanced-character} adds $f(f-1)$
copies of this contribution relative to the resolved
spectrum. It therefore predicts
\begin{equation}
 \cA_Q-\cA_{\mathrm{res}}
 =f(f-1)\cA_{\mathrm{loc}}(d)\,,
 \qquad
 \left.\partial_d^2
 (\cA_Q-\cA_{\mathrm{res}})\right|_{d=0}
 =\frac{f(f-1)}3\,.
 \label{q111:source-susceptibility}
\end{equation}

To test the enhanced-spectrum prediction, we use the
exact Cauchy reduction of the quiver partition function
on \eqref{q111:round-family}. The resulting Fredholm
determinant \eqref{q111:Fredholm-exact} reproduces the
normalized sphere integrals, with the original node
measures and flavor factors retained and $Z_0=1$.
The equivalent positive trace-class representation
\eqref{q111:positive-determinant} ensures that
$J(\mu)=\log\Xi(\e^\mu)$ is real for real $\mu$.

To extract the constant from the microscopic grand
potential, we first determine its cubic and linear
coefficients. An equivalent quantum-curve representation
of the Fredholm determinant is derived in
Appendix~\ref{q111:app-curve}. The corresponding
phase-space analysis requires the continuation to
complex Weyl coefficients assumed in
\cite[Eq.~(2.50) and footnote~10]{Hristov:2026zjh}.
With this assumption, the polygon volume, its corner
corrections, and the Sommerfeld term
\eqref{q111:Sommerfeld} yield
\begin{equation}
 \cC_Q=\frac{3}{4\pi^2f(1-d^2)(1-4d^2)}\,,
 \qquad
 \cB_Q=\frac{1-f^2+(f^2+8)d^2}
 {12f(1-d^2)(1-4d^2)}\,.
 \label{q111:deformed-CB}
\end{equation}
These coefficients agree with the geometric result \eqref{q111:CB}
on \eqref{q111:round-family} and fix the subtraction independently
of the proposed root multiplicity.

\begin{figure}[!htbp]
 \centering
 \includegraphics[width=.80\textwidth]{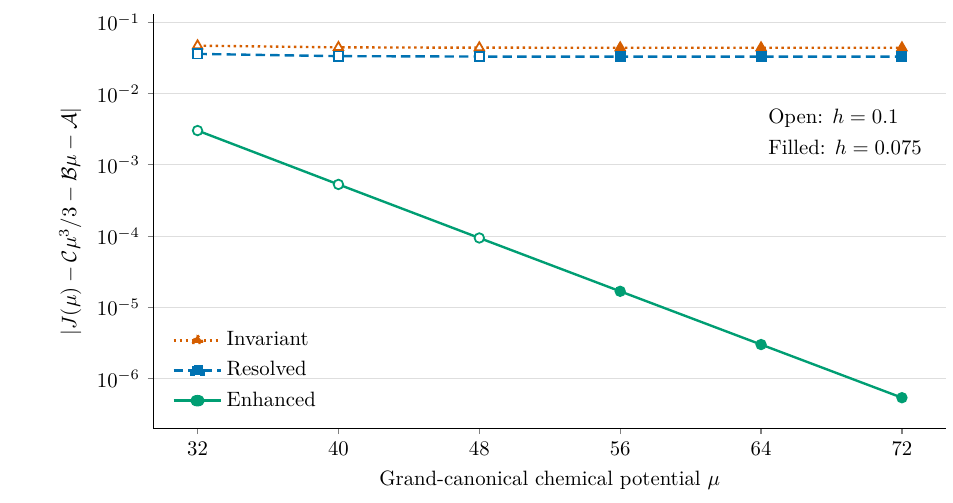}
 \caption{Absolute deviations of $J(\mu)-\cC_Q\mu^3/3-\cB_Q\mu$ from the
 three constants \eqref{q111:source-candidates} at $f=3$, $d=1/6$ on the
 round sphere. The subtraction uses \eqref{q111:deformed-CB}. Open and
 filled symbols have spacings $0.1$ and $0.075$ in $t=\pi\sigma$.}
 \label{q111:source-figure}
\end{figure}

At $f=3$, $d=1/6$, one copy of the supported character contributes
$\cA_{\mathrm{loc}}=0.0054885785\ldots$ to the constant. The
resolved and enhanced predictions lie two and eight such increments
above the invariant value. Figure~\ref{q111:source-figure} compares
all three with $J(\mu)-\cC_Q\mu^3/3-\cB_Q\mu$. At $\mu=72$ the
residual lies $5.43\times10^{-7}$ above the enhanced constant
$-0.7159346654\ldots$, whose nearest alternative is the resolved
value, $0.0329$ lower. The residual still drifts with $\mu$ on
a scale larger than the observed mesh and cutoff effects. Allowing
all three coefficients to vary on the last three points gives an
intercept $3.12\times10^{-4}$ above the enhanced value
(Appendix~\ref{q111:source-numerics}).

\FloatBarrier

The comparison extends to finite squashing.
The double-sine identities \eqref{q111:paired-sines}
give Cauchy kernels with scales $b$ and $b^{-1}$
on the zero-FI source family
\begin{equation}
 r_2=d/2\,,\qquad r_3=-d/2\,,\qquad
 r_1+d=\frac{b^2-1}{b^2+1}\,.
 \label{q111:cauchy-locus}
\end{equation}
At the balanced sources $r_1=d$, the fitted ranges
\eqref{q111:enhancement-numerics} contain only the enhanced
prediction among the three candidates for
$(f,b^2)=(2,2),(2,3),(3,2)$. Their width reflects the variation
of the assumed finite-$\mu$ remainder. For example, at $f=3$,
$b^2=2$ the inferred multiplicity ranges from $7.69$ to $8.34$
copies of the supported character above the invariant spectrum.

\subsection{The circle reduction and its two D6 walls}
\label{q111:IIAreduction}

The conifold reduction with two flavor divisors is the
geometric origin of the quiver
\cite[Section~6.2.3]{Benini:2009qs}. The resolved filling
\eqref{q111:resolution} makes its RR line and its three
chambers explicit. Add the integral circle row
\begin{equation}
 \begin{array}{c|rrrrrr}
 &A_+&A_-&B_+&B_-&C_+&C_-\\ \hline
\rule{0pt}{2.8ex}
 G_A&1&1&0&0&-1&-1\\
 G_B&0&0&1&1&-1&-1\\
 M'&0&0&1&0&0&-1
 \end{array}
 \label{q111:IIAGLSM}
\end{equation}
to the two quotient rows. The symmetric circle lift differs
from $M'$ by $-G_B/2$. Let $t_A,t_B>0$ be the auxiliary
Kähler levels, and let $\zeta_M$ be the symmetric circle
moment level. These resolution parameters are distinct from
the chemical potentials and microscopic FI sources.
Writing $z_M=\zeta_M+t_B/2$, the charged-pair equations are
\begin{equation}
 |B_+|^2-|C_-|^2=z_M\,,\qquad
 |B_-|^2-|C_+|^2=t_B-z_M\,.
 \label{q111:IIAmoments}
\end{equation}
The invariants $X=B_+C_-$, $Y=B_-C_+$ both have
residual $G_A$ charge $-1$. Since $A\neq0$, each
regular chamber is the resolved conifold
\begin{equation}
 Y^{\mathrm{red}}\simeq
 \operatorname{Tot}\!\left[
 \mathcal O(-1)\oplus\mathcal O(-1)\longrightarrow\mathbb P^1_A
 \right]\,.
 \label{q111:IIAthreefold}
\end{equation}
We denote the lower and upper outer chambers by
$Y_-^{\mathrm{red}}$ and $Y_+^{\mathrm{red}}$, respectively.
At $X=Y=0$, the zero-section area is
$t_A+\max(0,|\zeta_M|-t_B/2)$.
At $z_M=0$ the first pair in \eqref{q111:IIAmoments} can
vanish together. In that fiber $X=0$ forces $B_+=C_-=0$,
so $F_-^{\mathrm{int}}$ descends to $D_X=\{X=0\}$ at
$\zeta_M=-t_B/2$. At $z_M=t_B$ the second pair gives
$B_-=C_+=0$ on $D_Y=\{Y=0\}$, the image of
$F_+^{\mathrm{int}}$ at $\zeta_M=t_B/2$.
These are disjoint divisors in different real fibers of
the seven-dimensional quotient. Each has a stack of $f$
D6-branes after the cyclic quotient.

Set $r=r_1$, $a_0=Q/2$, and
$\eta_A=c_1^T(\mathcal O(1))$, with
$\eta_A|_{p_s}=a_0sr$. The global reduced tangent roots
are
\begin{equation}
 2\eta_A\,,\qquad -\eta_A-a_0(1+d)\,,\qquad
 -\eta_A-a_0(1-d)\,.
 \label{q111:IIAtangent}
\end{equation}
They sum to $-Q$. The signs of the two levels in
\eqref{q111:IIAmoments} select a nonzero coordinate from each
charged pair. In the lower, middle and upper charts, respectively,
$Z_{s--}$, $B_+/B_-$ and $Z_{s++}$ are nonzero and invariant under
$G_A,G_B$. Their circle charges are $-1,1,1$. Fixing a function
of torus weight $\omega$ and circle charge $q$ requires a compensating
circle weight $-\omega/q$. The ratio in the middle chart has
weight $-2a_0r_2$, and the outer weights follow from \eqref{q111:chamber}.
\begin{equation}
 \begin{array}{c|c|c|c}
 \text{chamber}&\text{nonzero coordinates}
 &c_1^T(L_M)|_{p_s}&\int_{\mathbb P^1_A}c_1(L_M)\\[1.0ex] \hline
\rule{0pt}{2.8ex}
 \zeta_M<-t_B/2&A_s,B_-,C_-&-a_0(1+sr-e)&-1\\
 |\zeta_M|<t_B/2&A_s,B_+,B_-&a_0(d+e)&0\\
 \zeta_M>t_B/2&A_s,B_+,C_+&a_0(1+sr+e)&1
 \end{array}
 \label{q111:IIARR}
\end{equation}
In order of increasing $\zeta_M$ the line classes are
$-\eta_A-a_0(1-e)$, $a_0(d+e)$ and $\eta_A+a_0(1+e)$.
The $f$-th tensor power has degrees $-f,0,+f$ on $\mathbb P^1_A$,
so the flux jumps by $f$ at each D6 divisor.

To identify the chambers in the character, write the two
normal characters on the $B_\tau\ne0$ chart as
$X_{\mathrm n}=z^{-\tau}\e^{-\epsilon_+t}$,
$Y_{\mathrm n}=z^\tau\e^{-\epsilon_-t}$ and set
$P_{\mathrm n}=X_{\mathrm n}Y_{\mathrm n}$.
The neutral weights are
$(b,b^{-1},2a_0sr,-a_0(1+sr+\tau d))$.
In \eqref{eq:ADE-normal} the relative remainder sums to
$H_{\mathrm{loc}}$. The other term replaces the two normal
weights by their sum $-a_0(1+sr-\tau d)$. Together with the
neutral weight $-a_0(1+sr+\tau d)$ this gives the same pair
of reduced periods for either $\tau$. The reduced triple
and the positive outer-chamber spacing are
\begin{equation}
 (u_s,v_s,w_s)=
 \bigl(-2a_0sr,a_0(1+sr+d),a_0(1+sr-d)\bigr)\,,\qquad
 h_{s\tau}=a_0(1+sr+\tau e)\,.
 \label{q111:IIAtowers}
\end{equation}
Here $u_s+v_s+w_s=Q$. With these signed weights the reduced
prefactor is $-\Phi_{u_s,v_s,w_s}(t)$ in the convention of
\eqref{iia:Phi}. The root average \eqref{flat:IIA-root-average}
applies to $(1-P_{\mathrm n})/[(1-X_{\mathrm n})(1-Y_{\mathrm n})]$,
now with periods $\epsilon_+=\tau a_0(d+e)$ and $\epsilon_-=-h_{s\tau}$.
The tower on this chart is
\begin{equation}
 \frac{\Phi_{u_s,v_s,w_s}(t)}{2}
 \left[\coth\frac{fh_{s\tau}t}{2}
       -\coth\frac{f\tau a_0(d+e)t}{2}\right].
 \label{q111:IIA-chart-tower}
\end{equation}
The second cotangent contains the middle line weight of
\eqref{q111:IIARR} with opposite orientations. Since its prefactor
is independent of $\tau$, it cancels at each $s$ before taking
$r_2=0$. Adding the invariant remainder $H_{\mathrm{loc}}$ and
the $f^2-1$ copies in \eqref{q111:enhanced-character} gives
\begin{equation}
 H_{\mathrm{enh},f}(t)=
 f^2H_{\mathrm{loc}}(t)
 +\frac12\sum_{s,\tau=\pm1}
 \Phi_{u_s,v_s,w_s}(t)\coth\frac{fh_{s\tau}t}{2}\,.
 \label{q111:IIAcircle}
\end{equation}
The invariant and resolved expressions have coefficients
$1$ and $f$, respectively, in front of $H_{\mathrm{loc}}$.

\subsection{Arbitrary genus and geometric characteristic classes}
\label{q111:IIAgenus}

For $N,f\to\infty$ with $\lambda=N/f$ fixed, all sources
in \eqref{q111:chamber} are held fixed. Equation~\eqref{q111:CB}
supplies the input coefficients of \eqref{iia:input},
\begin{equation}
 C_0=\frac{2\mathcal V_Q}{\pi^2Q^4}\,,\qquad
 B_0=\frac16-\frac{\mathcal L_Q}{12}
                     +\frac{\mathcal E_Q}{6Q^2}\,,\qquad
 B_1=\frac{\mathcal L_Q-\mathcal T_Q}{12}
       +\frac{(1-\Sigma_Q)\mathcal V_Q/3-\mathcal E_Q/6}{Q^2}\,.
 \label{q111:IIACB}
\end{equation}
Let $p_m(u,v,w)$ be the finite Bernoulli sum in
\eqref{iia:pcoef}, and $D(u,v,w)$ the normalized finite
Barnes expression \eqref{iia:Dpolarized}. Applying
\eqref{iia:lowalpha} to the four towers in \eqref{q111:IIAcircle}
gives
\begin{equation}
 \boxed{\begin{aligned}
 \alpha_0&=\cA_{\mathrm{loc}}
   +\frac{\zeta'(-2)}2
       \sum_{s,\tau=\pm1}p_{-1}(u_s,v_s,w_s)h_{s\tau}^2\,,
 &\ell_A&=\frac16\,,\\
 \alpha_1&=\sum_{s=\pm1}D(u_s,v_s,w_s)
                 -\frac1{24}\sum_{s,\tau=\pm1}
                              \log\frac{h_{s\tau}}{2\pi}\,,\\
 \alpha_g&=\Gamma(2g-2)\zeta(2g-2)
       \sum_{s,\tau=\pm1}
       p_{g-1}(u_s,v_s,w_s) h_{s\tau}^{\,2-2g}\,,
 &&g\geq2 \,.
 \end{aligned}}
 \label{q111:IIAalpha}
\end{equation}
Here
$\cA_{\mathrm{loc}}=-\sum_\tau\log S_4
(Q(1+\tau d)\mid\boldsymbol\Omega_\tau^{\mathrm{loc}})$.
All sums are finite and preserve the full squashing and
source dependence. Equations~\eqref{iia:F0}--\eqref{iia:Fg},
with \eqref{q111:IIACB} and \eqref{q111:IIAalpha}, give the
complete perturbative strong-coupling genus functions.

The characteristic interpretation can be evaluated directly
from the reduction. On the outer chamber $\tau$, write
$L_\tau=L_M|_{Y_\tau^{\mathrm{red}}}$. Then
$\varrho_\tau=-2c_1^T(L_\tau)/c_1^T(TY_\tau^{\mathrm{red}})$
has fixed-point value $\tau(1+sr+\tau e)$. The ratio of the
geometric insertion to the Euler class is
\begin{equation}
 R_s=
 \frac{c_3^T(\Lambda^2TY_\tau^{\mathrm{red}})|_{p_s}}
      {e^T(TY_\tau^{\mathrm{red}})|_{p_s}}
 =-\frac{(1+sr)[(1-sr)^2-d^2]}
         {sr[(1+sr)^2-d^2]}\,.
 \label{q111:IIAratio}
\end{equation}
The RR-dressed integral in \eqref{iia:Ered} is therefore
\begin{equation}
 \boxed{\mathcal E_g^{\mathrm{red}}
 =\sum_{\tau=\pm1}\int_{Y_\tau^{\mathrm{red}}}^{T}
       \varrho_\tau^{\,2-2g}
                 c_3^T(\Lambda^2TY_\tau^{\mathrm{red}})
 =\sum_{s,\tau=\pm1}\frac{R_s}{(1+sr+\tau e)^{2g-2}}\,.}
 \label{q111:IIAE}
\end{equation}
At $r=0$ the torus fixes the whole zero section. Its
nilpotent class satisfies $\eta_A^2=0$. With
$D_d=1-d^2$, the integrand on this curve is obtained from
\begin{equation}
 \begin{aligned}
 \frac{c_3^T(\Lambda^2TY^{\mathrm{red}})}
      {e^T(N_{\mathbb P^1_A/Y^{\mathrm{red}}})}
 &=-2a_0\left[1+\left(1-\frac4{D_d}\right)
                                      \frac{\eta_A}{a_0}\right]\,,\\
 \varrho_\tau^{\,2-2g}
 &=(1+\tau e)^{2-2g}
   \left[1-\frac{(2g-2)\eta_A}{a_0(1+\tau e)}\right]\,.
 \end{aligned}
 \label{q111:IIAfixedcurve}
\end{equation}
Since $\int_{\mathbb P^1_A}\eta_A=1$,
\begin{equation}
 \begin{aligned}
 \mathcal E_g^{\mathrm{red}}(0,d,e)
 &=2\sum_{\tau=\pm1}\left[
 \frac{4/(1-d^2)-1}{(1+\tau e)^{2g-2}}
 +\frac{2g-2}{(1+\tau e)^{2g-1}}\right]\,,\\
 \mathcal E_g^{\mathrm{red}}(0,0,0)&=4(2g+1)\,.
 \end{aligned}
 \label{q111:IIAEwall}
\end{equation}
The second term is the RR-line variation along the fixed
curve. It is retained automatically by the coalescing
circle kernel \eqref{iia:coincident-character}.

At the fixed point $p_s$ the normalized roots
$\boldsymbol\xi/c_1$ of \eqref{q111:IIAtangent} depend on $s$
through $z=sr$. Their elementary symmetric functions are
\begin{equation}
\begin{aligned}
\boldsymbol x(z,d)
  &= \left(-z,\frac{1+z+d}{2},
     \frac{1+z-d}{2}\right)\,,\\
s_2(z,d)
  &= \frac{1-2z-3z^2-d^2}{4}\,,
  \qquad
  s_3(z,d)=-\frac{z[(1+z)^2-d^2]}{4}\,.
\end{aligned}
\label{q111:IIAnormalized}
\end{equation}
Dividing the intrinsic class \eqref{iia:Pclass} by $c_1^3$ and
using $c_3(\Lambda^2TY)/c_1^3=s_2-s_3$ gives its numerator
\begin{equation}
 \mathscr N_{g,n}(z,d)=
 (s_2-s_3)\sum_{\ell=0}^{n}
 R_\ell(\boldsymbol x(z,d))E_{g-\ell,n-\ell}
 -\mathbf1_{n=g-1}J_g(\boldsymbol x(z,d))\,.
 \label{q111:IIAnumerator}
\end{equation}
The Euler class is $c_1^3s_3$, so the fixed-point factor
in \eqref{iia:Hgn} is $\mathscr N_{g,n}/s_3$. Weighting it by
$\varrho_\tau^{2-2g}$ as in \eqref{iia:Ichar} gives
\begin{equation}
 \boxed{\mathcal I_{g,n}=
 -4\sum_{s,\tau=\pm1}
 \frac{\mathscr N_{g,n}(sr,d)}
 {sr[(1+sr)^2-d^2](1+sr+\tau e)^{2g-2}}\,,
 \qquad 0\leq n\leq g\,.}
 \label{q111:IIArefinement}
\end{equation}
The universal conversion to $\widehat F^{\mathrm{red}}_{g,n}$ is
\eqref{iia:Fhat}. Appendix~\ref{q111:IIAcoalescence}
evaluates every grade at $r=0$ by finite polynomials.
For example, at symmetric sources
\begin{equation}
 (\mathcal I_{2,0},\mathcal I_{2,1},\mathcal I_{2,2})
   =\left(\frac1{12},-\frac1{30},\frac1{240}\right)\,,\qquad
 \alpha_2=\pi^2\left(\frac1{18Q^2}-\frac1{45}
                                         +\frac{Q^2}{360}\right)\,.
 \label{q111:IIAg2}
\end{equation}

An especially compact specialization retains a nonzero common
topological source on the round sphere. For $r=d=0$,
$|e|<1$, the coalesced form of \eqref{q111:IIAcircle}
gives the exact identity
\begin{equation}
 \cA_Q(1,f;0,e/2,e/2)=
 \frac12\left[
 A_{\mathrm{ABJM}}(2f(1+e))
 +A_{\mathrm{ABJM}}(2f(1-e))\right]\,.
 \label{q111:IIApureFI}
\end{equation}
The arguments use the positive-real continuation of
$A_{\mathrm{ABJM}}$. Specializing \eqref{q111:IIACB}
and expanding \eqref{q111:IIApureFI} using the ABJM
coefficients \eqref{flat:ABJM-large} gives
\begin{equation}
\begin{gathered}
C_0=\frac{3-e^2}{4\pi^2(1-e^2)^2}\,,
\qquad
B_0=-\frac{1}{12}\,,
\qquad
B_1=\frac{1+e^2}{12(1-e^2)^2}\,,\\
\alpha_0=-\frac{\zeta(3)}{2\pi^2}(1+e^2)\,,
\qquad
\alpha_1=2\zeta'(-1)+\frac16\log(2\pi)
         -\frac1{12}\log(1-e^2)\,,
\end{gathered}
\label{q111:IIApureFIlow}
\end{equation}
and
\begin{equation}
 \alpha_g=-\frac{\zeta(2g-2)B_{2g}}{2g(g-1)}
       \left[(1+e)^{2-2g}+(1-e)^{2-2g}\right]\,,
 \qquad g\geq2 \,.
 \label{q111:IIApureFIall}
\end{equation}
The $B_{2g}$ are Bernoulli numbers in the convention of
Section~\ref{sec:circle}. This specialization exhibits
ordinary Bernoulli coefficients at every genus while keeping
a genuine geometric FI deformation.

\section{A wrapped sector on the conifold times \texorpdfstring{$\mathbb C$}{C}}
\label{con:sec}

The product of the conifold with a complex line supplies a
localized sector of a different kind. Its small resolution
contains one primitive rational curve in each threefold
slice. A membrane wrapped on this curve gives a
hypermultiplet, whose motion along the remaining complex
line is retained in the relative determinant. The geometric
exceptional character and the proposed wrapped contribution
can be evaluated separately. Microscopic sphere observables
then distinguish the resolved curvature class from the
intrinsic one and test the wrapped contribution to the
constant.

\subsection{The exceptional family and geometric sources}
\label{con:sources}

Write
\begin{equation}
 \mathfrak C=\{X_{++}X_{--}-X_{+-}X_{-+}=0\}
          \subset\mathbb C^4\,,\qquad
 X=\mathfrak C\times\mathbb C_z \,.
 \label{con:cone}
\end{equation}
The singular locus is $\{0\}\times\mathbb C_z$.
Assign the invariant-coordinate charges
\begin{equation}
 \Delta_{s\tau}=\rho+sx+\tau y\,,\qquad
 c=\Delta_z=2-2\rho\,,\qquad s,\tau=\pm1\,,
 \qquad
 0<\rho<1\,,\quad |x|+|y|<\rho \,.
 \label{con:charges}
\end{equation}
The defining equation has charge $2\rho$, so its residue
four-form has charge $4\rho+c-2\rho=2$.

Factorizing $X_{s\tau}=a_sb_\tau$, with
$(a,b,z)\sim(\lambda a,\lambda^{-1}b,z)$, and requiring
$a\neq0$ gives
\begin{equation}
 Y=Y_{\mathrm c}\times\mathbb C_z\,,\qquad
 Y_{\mathrm c}=
 \operatorname{Tot}\!\left[
 \mathcal O(-1)\oplus\mathcal O(-1)\longrightarrow\mathbb P^1
 \right]\,.
 \label{con:resolution}
\end{equation}

\begin{figure}[!htbp]
\centering
\begingroup%
\definecolor{gmSupport}{HTML}{0072B2}%
\definecolor{gmCurve}{HTML}{009E73}%
\definecolor{gmInk}{HTML}{333A40}%
\definecolor{gmFacet}{HTML}{EEF0F2}%
\definecolor{gmFacetWarm}{HTML}{E9E7E2}%
\noindent%
\begin{tikzpicture}[x=1cm,y=1cm,
  font=\fontsize{9}{10.6}\selectfont,
  gmRay/.style={draw=gmInk!72,line width=.65pt,
    -{Latex[length=1.7mm,width=1.2mm]}},
  gmCut/.style={draw=gmInk!28,densely dashed,line width=.45pt},
  gmProjection/.style={draw=gmInk!55,line width=.6pt,
    -{Latex[length=1.6mm,width=1.1mm]}},
  gmFiber/.style={draw=gmCurve,line width=1.65pt},
  gmPoint/.style={fill=gmInk,draw=none},
  gmBasePoint/.style={fill=gmSupport,draw=white,line width=.45pt}]
\path[use as bounding box] (0,-.36) rectangle (15.8,6.35);

\node[anchor=west,font=\fontsize{9}{10.6}\selectfont\bfseries]
 at (.1,6.08) {(a) A fixed conifold slice};
\node[anchor=west] at (.1,5.58)
 {$P_\ell=\{m_\pm\geq0,\ 0\leq m_E\leq\ell+m_++m_-\}$};

\coordinate (gmcA) at (3.70,1.80);
\coordinate (gmcB) at ($(gmcA)+(0,1.30)$);
\coordinate (gmcX0) at ($(gmcA)+(3.135,-.495)$);
\coordinate (gmcY0) at ($(gmcA)+(-2.860,-.495)$);
\coordinate (gmcX1) at ($(gmcB)+(3.135,.935)$);
\coordinate (gmcY1) at ($(gmcB)+(-2.860,.935)$);
\path[fill=gmFacet] (gmcA)--(gmcB)--(gmcY1)--(gmcY0)--cycle;
\path[fill=gmFacetWarm!80] (gmcA)--(gmcX0)--(gmcX1)--(gmcB)--cycle;
\path[fill=gmFacet!60] (gmcA)--(gmcY0)--(gmcX0)--cycle;
\path[fill=gmFacetWarm!45] (gmcB)--(gmcX1)--(gmcY1)--cycle;
\draw[gmRay] (gmcA)--($(gmcA)+(3.3345,-.5265)$);
\draw[gmRay] (gmcA)--($(gmcA)+(-3.0420,-.5265)$);
\draw[gmRay] (gmcB)--($(gmcB)+(3.3345,.9945)$);
\draw[gmRay] (gmcB)--($(gmcB)+(-3.0420,.9945)$);
\draw[gmFiber] (gmcA)--(gmcB);
\fill[gmPoint] (gmcA) circle (1.45pt);
\fill[gmPoint] (gmcB) circle (1.45pt);
\draw[draw=gmCurve!80!black,line width=.5pt,
  {Latex[length=1.25mm,width=.9mm]}-{Latex[length=1.25mm,width=.9mm]}]
 ($(gmcA)+(-.29,.04)$)--($(gmcB)+(-.29,-.04)$);
\node[anchor=east,text=gmCurve!65!black] at (3.25,2.45) {$\ell$};
\node at (1.89,2.60) {$m_+=0$};
\node at (5.53,2.60) {$m_-=0$};
\node at (3.69,3.67) {$a_+=0$};
\node at (3.69,1.43) {$a_-=0$};
\node[align=center] at (3.70,.62)
 {The compact edge lifts to $E_z\simeq\mathbb P^1$;\\[2pt]
  its orbit circle collapses at both endpoints.};

\node[anchor=west,font=\fontsize{9}{10.6}\selectfont\bfseries]
 at (8.10,6.08) {(b) The product fourfold};
\node[anchor=west] at (8.10,5.58)
 {$\mathcal E/\mathrm U(1)_E\simeq[0,\ell]\times\mathbb C_z$};

\coordinate (gmbO) at (8.94,.66);
\coordinate (gmbR) at (13.94,.66);
\coordinate (gmbI) at (10.30,1.54);
\coordinate (gmbRI) at (15.30,1.54);
\path[fill=gmSupport!8] (gmbO)--(gmbR)--(gmbRI)--(gmbI)--cycle;
\draw[draw=gmSupport!40,line width=.45pt]
 (gmbI)--(gmbRI)--(gmbR);
\draw[draw=gmSupport!85,line width=.65pt,
  -{Latex[length=1.7mm,width=1.2mm]}]
 (gmbO)--($(gmbR)+(.42,0)$);
\draw[draw=gmSupport!85,line width=.65pt,
  -{Latex[length=1.7mm,width=1.2mm]}]
 (gmbO)--($(gmbI)+(.28,.18)$);
\node[anchor=west,text=gmSupport!80!black] at (14.41,.66) {$\operatorname{Re}z$};
\node[anchor=south,text=gmSupport!80!black] at (10.44,1.78) {$\operatorname{Im}z$};

\foreach \gmshift/\gmopacity in {2.05/5,3.50/8}{
 \path[fill=gmSupport!\gmopacity]
  ($(gmbO)+(0,\gmshift)$)--($(gmbR)+(0,\gmshift)$)
  --($(gmbRI)+(0,\gmshift)$)--($(gmbI)+(0,\gmshift)$)--cycle;
 \draw[gmCut]
  ($(gmbO)+(0,\gmshift)$)--($(gmbR)+(0,\gmshift)$)
  --($(gmbRI)+(0,\gmshift)$)--($(gmbI)+(0,\gmshift)$)--cycle;}
\node[anchor=east] at (8.82,2.71) {$m_E=0$};
\node[anchor=east] at (8.82,4.16) {$m_E=\ell$};

\coordinate (gmz1) at (10.10,.88);
\coordinate (gmz2) at (12.16,1.22);
\coordinate (gmz3) at (13.70,.88);
\foreach \gmz/\gmlab in {gmz1/1,gmz2/2,gmz3/3}{
 \draw[gmFiber] ($(\gmz)+(0,2.05)$)--($(\gmz)+(0,3.50)$);
 \fill[gmPoint] ($(\gmz)+(0,2.05)$) circle (1.25pt);
 \fill[gmPoint] ($(\gmz)+(0,3.50)$) circle (1.25pt);
 \draw[gmProjection] ($(\gmz)+(0,1.94)$)--($(\gmz)+(0,.12)$);
 \fill[gmBasePoint] (\gmz) circle (1.75pt);}
\node[anchor=north,text=gmSupport!80!black] at (10.10,.64) {$z_1$};
\node[anchor=north,text=gmSupport!80!black] at ($(gmz2)+(0,-.10)$) {$z_2$};
\node[anchor=north,text=gmSupport!80!black] at (13.70,.64) {$z_3$};
\node[anchor=east,text=gmCurve!65!black] at (11.98,3.96) {$E_{z_2}/\mathrm U(1)_E$};
\node[anchor=west] at (12.37,2.12) {$\pi|_{\mathcal E}$};
\node[anchor=east,text=gmSupport!80!black] at (15.37,-.06)
 {$\{0\}\times\mathbb C_z\subset\mathfrak C\times\mathbb C_z$};
\end{tikzpicture}%
\endgroup%
\caption{Orbit spaces of the conifold small resolution.
Set $m_\pm=|b_\pm|^2/2$, $m_E=|a_-|^2/2$, and introduce the
auxiliary positive quotient level
$\ell=(|a_+|^2+|a_-|^2-|b_+|^2-|b_-|^2)/2$.
(a) In the residual toric moment image $P_\ell$, the unique
compact edge lifts to $E_z\simeq\mathbb P^1$; its black endpoints
are the two torus-fixed points. Arrowed rays continue to infinity.
(b) The circle $\mathrm U(1)_E$ rotates the relative phase of $a_-/a_+$.
Quotienting only this circle and retaining the full complex
coordinate $z$ gives
$\mathcal E/\mathrm U(1)_E\simeq[0,\ell]\times\mathbb C_z$.
Each green interval lifts to one $E_z$; the blowdown $\pi$
contracts it to the corresponding point of the blue singular line
$\{0\}\times\mathbb C_z$. The planes are truncated coordinate
patches. The interval collapses in the zero-area limit
$\ell\to0$ used for the localized wrapped sector.}
\label{geom:conifold-figure}
\end{figure}
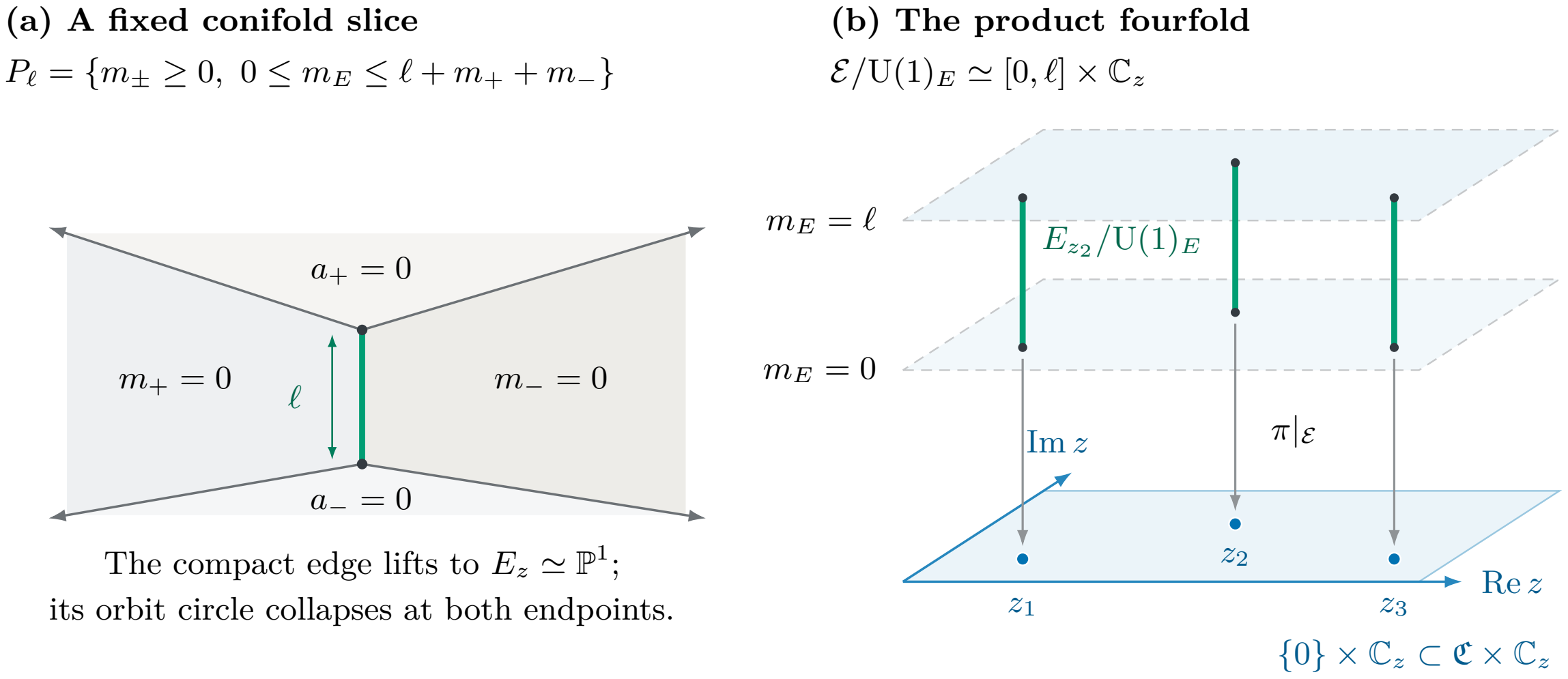

The incidence equations
$a_-X_{+\tau}=a_+X_{-\tau}$ realize $Y$ as a closed
subvariety of $X\times\mathbb P^1$. Projection to $X$
is projective and is an isomorphism away from
$\{0\}\times\mathbb C_z$, contracting the codimension-two
surface $\mathcal E=\mathbb P^1\times\mathbb C_z$ fiberwise.
Denote its curve over $z$ by $E_z$, keeping this
notation distinct from the coordinate line $\mathbb C_z$.
On the two base charts the transition is
$(u,v_+,v_-)\mapsto(u^{-1},uv_+,uv_-)$.
It has constant Jacobian determinant $-1$, so the
resolution is crepant, and the fiber transitions give
\begin{equation}
 N_{E_z/Y_{\mathrm c}\times\{z\}}
       =\mathcal O(-1)^{\oplus2}\,,\qquad
 N_{E_z/Y}=\mathcal O(-1)^{\oplus2}\oplus\mathcal O\,.
 \label{geom:conifold-normal-bundles}
\end{equation}
Thus the curve is rigid in a threefold slice. Its one
unobstructed deformation in the fourfold moves it along
$\mathbb C_z$. The total space retracts onto
$\mathbb P^1$, so the fibers represent the same primitive
class in $H_2(Y,\mathbb Z)$.
Figure~\ref{geom:conifold-figure} shows the orbit
polyhedron of a slice and the partial orbit space of the
exceptional family.

The two tangent R-weight lists and their sphere weights are
\begin{equation}
 \begin{aligned}
 \boldsymbol r_+=(-2x,\Delta_{++},\Delta_{+-},c)\,,\qquad
 \boldsymbol r_-=(2x,\Delta_{-+},\Delta_{--},c)\,,\qquad
 \boldsymbol w_\pm=(b,b^{-1},-Q\boldsymbol r_\pm/2)\,.
 \end{aligned}
 \label{con:chart-weights}
\end{equation}
Each internal list sums to two. The second small resolution
exchanges $x$ and $y$.

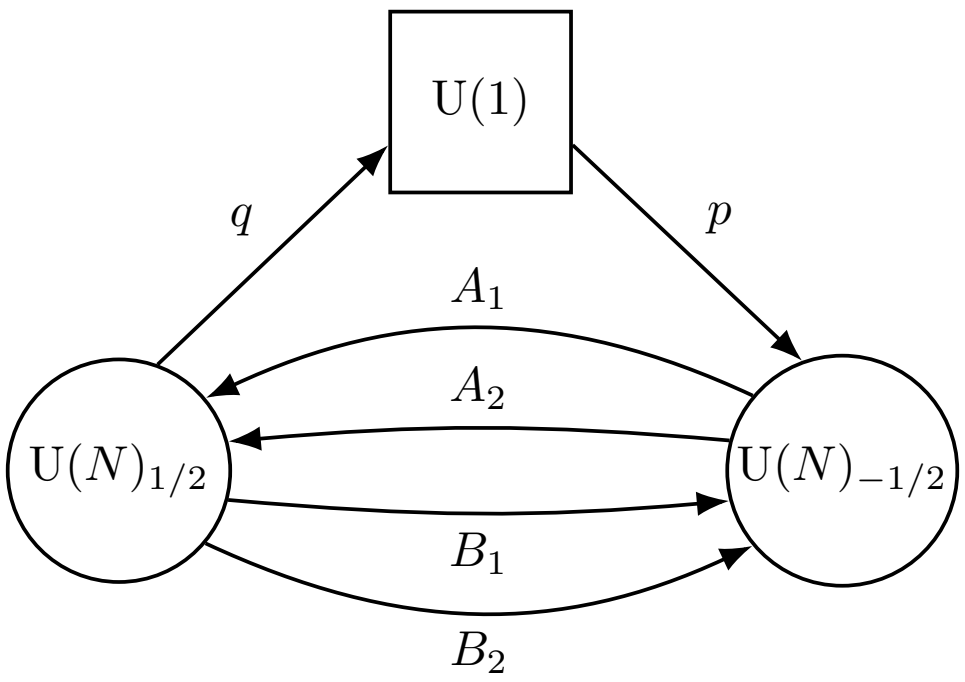
\begin{figure}[!htbp]
 \centering
\begin{tikzpicture}[>=Latex,line width=.7pt,font=\small,scale=.92,transform shape,
 gauge/.style={circle,draw,minimum size=16mm,inner sep=1pt},
 flavor/.style={rectangle,draw,minimum size=13mm,inner sep=1pt}]
 \node[gauge] (L) at (-2.6,0) {$\U(N)_{1/2}$};
 \node[gauge] (R) at (2.6,0) {$\U(N)_{-1/2}$};
 \node[flavor] (F) at (0,2.65) {$\U(1)$};
 \draw[->] (R.140) to[out=155,in=25]
      node[above] {$A_1$} (L.40);
 \draw[->] (R.165) to[out=175,in=5]
      node[above] {$A_2$} (L.15);
 \draw[->] (L.345) to[out=-5,in=185]
      node[below] {$B_1$} (R.195);
 \draw[->] (L.320) to[out=-25,in=205]
      node[below] {$B_2$} (R.220);
 \draw[->] (L.70) -- node[above left] {$q$} (F.205);
 \draw[->] (F.335) -- node[above right] {$p$} (R.110);
 \end{tikzpicture}
 \caption{The one-flavor conifold quiver. The flavor triangle
 couples through $qA_1p$. The displayed
 half-levels are the bare levels in the fixed double-sine
 parity-contact-term convention.}
 \label{con:quiver}
\end{figure}

The microscopic theory is the chirally flavored conifold
quiver of Refs.~\cite{Benini:2009qs,Jafferis:2011zi}. It has
two $\U(N)$ nodes, bifundamentals $A_1,A_2$ fundamental
at the first node, oppositely oriented $B_1,B_2$, and one
pair $q,p$, antifundamental at the first node and
fundamental at the second. The superpotential of the quiver in
Figure~\ref{con:quiver} is
\begin{equation}
 W_{\mathrm{con}}=
 \Tr(A_1B_1A_2B_2-A_1B_2A_2B_1)+qA_1p \,.
 \label{con:superpotential}
\end{equation}
In the double-sine regulator the bare Chern--Simons levels
are $(1/2,-1/2)$, with half-integral parts that accompany
the fermionic parity contact terms. We keep this scheme
when comparing source-dependent constants.

The monopole relation $T_1T_2=A_1$ identifies
$(a_+,a_-,b_+,b_-,z)=(T_1,A_2,B_1,B_2,T_2)$
\cite{Benini:2009qs,Hosseini:2019ddy}.
Introduce a factorization charge $\gamma$, so that
$\Delta(a_\pm)=\gamma\pm x$ and
$\Delta(b_\pm)=\rho-\gamma\pm y$. With
$\Delta_T=\Delta_{T,1}+\Delta_{T,2}$, the dictionary is
\begin{equation}
 \begin{aligned}
 \Delta_{A_1}&=\gamma+x+c\,,\qquad&
 \Delta_{A_2}&=\gamma-x\,,\\
 \Delta_{B_1}&=\rho-\gamma+y\,,&
 \Delta_{B_2}&=\rho-\gamma-y\,,\qquad&
 \Delta_T&=\frac{\gamma+x-c}{2}\,.
 \end{aligned}
 \label{con:dictionary}
\end{equation}
Equation~\eqref{con:dictionary} gives $\Delta(T_1)=\Delta_{A_1}/2+\Delta_T=\gamma+x$
and $\Delta(T_2)=\Delta_{A_1}/2-\Delta_T=c$.
The mesonic representative often used for this theory has
\begin{equation}
 (\gamma+x)(\gamma-x)
  =(\rho-\gamma+y)(\rho-\gamma-y)\,,\qquad
 \gamma=\frac{\rho^2+x^2-y^2}{2\rho}\,.
 \label{con:mesonic-section}
\end{equation}
Changing $\gamma$ with the corresponding FI source is a
gauge--R regrading. Its finite-rank contact factor is
derived in Appendix~\ref{con:app-sources}.

The geometric family also requires
\begin{equation}
 h_{\mathrm{rel}}=
 (\Delta_{T,1}-\Delta_{T,2})
                  -\frac12(\Delta_p-\Delta_q)=0 \,.
 \label{con:relative-source}
\end{equation}
We use the representative
$\Delta_p=\Delta_q=1-\Delta_{A_1}/2$ and
$\Delta_{T,1}=\Delta_{T,2}=\Delta_T/2$.
This retains the common topological source. With one
flavor pair there is no additional traceless splitting.

\subsection{Resolved and intrinsic curvature}

Define
\begin{equation}
 \begin{aligned}
 D_{\mathrm{con}}&=\prod_{s,\tau=\pm1}\Delta_{s\tau}
       =[\rho^2-(x+y)^2][\rho^2-(x-y)^2]\,,\\
 T_{\mathrm{con}}&=\sum_{s,\tau=\pm1}\Delta_{s\tau}^{-1}
       =\frac{4\rho(\rho^2-x^2-y^2)}{D_{\mathrm{con}}}\,.
 \end{aligned}
 \label{con:DT}
\end{equation}
Let $K_j=\sum_{\sigma=\pm}
e_j(\boldsymbol r_\sigma)/e_4(\boldsymbol r_\sigma)$.
Writing $A_\pm=(\rho\pm x)^2-y^2$, the Euler sum is
\begin{equation}
 K_0=\frac1{2xc}\left(\frac1{A_-}-\frac1{A_+}\right)
       =\frac{2\rho}{cD_{\mathrm{con}}}\,.
 \label{con:Euler-sum}
\end{equation}
The base terms in $e_3/e_4$ cancel between the two
charts. For their three conifold weights,
$\sum e_2/e_3=T_{\mathrm{con}}$ and
$\sum e_1/e_3=4\rho^2/D_{\mathrm{con}}$.
Appending the free line gives
\begin{equation}
 K_2=\frac{T_{\mathrm{con}}}{c}
                   +\frac{4\rho^2}{D_{\mathrm{con}}}\,,
 \qquad K_3=\frac2c+T_{\mathrm{con}}\,,\qquad K_4=2 \,.
 \label{con:Chern}
\end{equation}
These expressions are regular at $x=0$ and symmetric
under $x\leftrightarrow y$, as required by the two
small resolutions. Substituting $I_j=(-Q/2)^{j-4}K_j$
into \eqref{eq:CB-characteristic} gives
\begin{equation}
 \boxed{\cC_{\mathrm{con}}=
       \frac{4\rho}{\pi^2Q^4cD_{\mathrm{con}}}\,,\qquad
 \cB_{\mathrm{con}}=
       -\frac{K_3-1}{12}+\frac{K_2}{6Q^2}\,.}
 \label{con:CB}
\end{equation}
In R-charge units, \eqref{eq:Serre-data} gives the hypersurface
Hilbert character
\begin{equation}
 H_R(t)=\frac{1-\e^{-2\rho t}}
 {(1-\e^{-ct})\prod_{s,\tau}(1-\e^{-\Delta_{s\tau}t})}
 \sim \frac{K_0}{t^4}\qquad(t\to0^+)\,.
 \label{con:hilbert-character}
\end{equation}
In geometric Reeb units the character is $H_R(2t)$, so the
volume formula \cite[Eq.~(7.16)]{Martelli:2006yb} gives
\begin{equation}
 \operatorname{Vol}(Y_7)
 =\frac{\pi^4}{3}\lim_{t\to0^+}t^4H_R(2t)
 =\frac{\pi^4}{3}\frac{K_0}{16}
 =\frac{\pi^4\rho}{24cD_{\mathrm{con}}}\,.
 \label{con:volume}
\end{equation}
This volume is minimized at $x=y=0,\rho=3/4,c=1/2$, where
\begin{equation}
 \cC_*=\frac{512}{27\pi^2Q^4}\,,\qquad
 \cB_*=-\frac{25}{36}+\frac{80}{27Q^2}\,,\qquad
 \operatorname{Vol}(Y_7)=\frac{16\pi^4}{81}\,.
 \label{con:SC-CB}
\end{equation}
The round leading free energy
$\frac{2N^{3/2}}{3\sqrt{\mathcal C_*}}=\frac{\pi\sqrt6}{4}N^{3/2}$ agrees with the microscopic
large-$N$ saddle
\cite[Eq.~(6.11)]{Jafferis:2011zi}.

The intrinsic hypersurface tangent class is different from
the resolved tangent bundle. Its Chern polynomial and
Euler factor are
\begin{equation}
 c(T^{\mathrm{vir}}X;t)=
 \frac{(1+ct)\prod_{s,\tau}(1+\Delta_{s\tau}t)}{1+2\rho t}\,,
 \qquad
 e_{\mathrm{vir}}=\frac{cD_{\mathrm{con}}}{2\rho}\,.
 \label{con:virtual-Chern}
\end{equation}
Expansion gives $K_0^{\mathrm{vir}}=K_0$,
$K_2^{\mathrm{vir}}=K_2$,
$K_3^{\mathrm{vir}}=T_{\mathrm{con}}$,
$K_4^{\mathrm{vir}}=2\rho/c$. Hence
\begin{equation}
 \cC_{\mathrm{res}}=\cC_{\mathrm{vir}}\,,\qquad
 \cB_{\mathrm{res}}-\cB_{\mathrm{vir}}
                      =-\frac{\rho}{4c}\,.
 \label{con:B-difference}
\end{equation}
At the round superconformal point,
$\cB_{\mathrm{con}}=\cB_{\mathrm{res}}=5/108$,
whereas $\cB_{\mathrm{vir}}=91/216$.
The microscopic quantum curves below select the
resolved shift on their source loci.

\subsection{The exceptional character and wrapped determinant}
\label{con:constant}

Let $H_{\mathrm{res}}=
h(\boldsymbol w_+;t)+h(\boldsymbol w_-;t)$,
with $h$ as in \eqref{eq:smooth-character}.
The intrinsic character $H_{\mathrm{vir}}$ is given by
\eqref{eq:LCI}, including the five ambient internal weights,
the Koszul factor of the relation and its normal-line subtraction.
Use the positive quantities
\begin{equation}
 a_{s\tau}=\frac Q2\Delta_{s\tau}\,,\qquad
 v=\frac Q2c\,,\qquad w_F=Q\rho\,,\qquad
 a_{++}+a_{--}=a_{+-}+a_{-+}=w_F\,,\quad v+w_F=Q\,,
 \label{con:positive-weights}
\end{equation}
and write $q_1=\e^{-bt}$, $q_2=\e^{-t/b}$ and
$Z=\e^{vt}$. The equivariant canonical character on
$\mathscr F=\mathbb C^2_{\mathrm{ext}}\times\mathbb C_z$
is $\kappa_{\mathscr F}=q_1q_2Z=\e^{-w_Ft}$.
The two-chart calculation in Appendix~\ref{con:app-character}
gives the exceptional character before and after polarization,
\begin{equation}
 \begin{aligned}
 H_{\mathrm{res}}-H_{\mathrm{vir}}
 &=\frac{1+\kappa_{\mathscr F}}
 {(1-q_1)(1-q_2)(1-Z)}\\
 &=-\frac{\e^{-vt}+\e^{-Qt}}
 {(1-\e^{-bt})(1-\e^{-t/b})(1-\e^{-vt})}\,.
 \end{aligned}
 \label{con:exceptional-character}
\end{equation}
The unpolarized numerator represents
$\mathcal O_{\mathscr F}+K_{\mathscr F}$ in
\eqref{eq:conifold-geometric-class}. Its plus sign is
the Serre pairing on a three-dimensional support.
Polarizing the negative free-line weight introduces
the overall minus sign in the second line.
The Barnes convention \eqref{eq:multiple-sine} then gives
\begin{equation}
 \cA_{\mathrm{res}}-\cA_{\mathrm{vir}}
                   =\log S_3(v\mid b,b^{-1},v)\,.
 \label{con:A-difference}
\end{equation}

The wrapped hypermultiplet identified in
Section~\ref{sec:conifold-sector} propagates on the
singular-circle worldvolume. At the superconformal point,
the product-cone metric has the join
\begin{equation}
 \rd s_{Y_7}^2=\rd\theta^2+\sin^2\theta\,\rd\varphi^2
                      +\cos^2\theta\,\rd s_{T^{1,1}}^2\,,
 \qquad 0\leq\theta\leq\pi/2\,,\quad\varphi\sim\varphi+2\pi\,,
 \label{con:join}
\end{equation}
with $\operatorname{Ric}(g_{T^{1,1}})=4g_{T^{1,1}}$
\cite{Jafferis:2011zi}.
In the eleven-dimensional metric
$\rd s_{\mathrm{AdS}_4,L}^2+4L^2\rd s_{Y_7}^2$,
this worldvolume is
$\mathbb H^4_L\times S^1_{2L}$.
Its conformal compactification is a branched five-sphere.
The smooth supersymmetric resolution of this background has
equivariant periods $(1,1,1/2)$, and the massless matter factor
is $S_3(5/4\mid1,1,1/2)^{-1}$
\cite[Section~3.3]{Hama:2014iea}. Appendix~\ref{con:app-cap}
describes the resolved cap and its regular R-symmetry connection.

In the matter localization complex, contraction with the preserved
supersymmetry spinor turns the scalar R-symmetry doublet into
a spinor \cite[eqs.~(2.24)--(2.25)]{Hama:2014iea}.
For positive periods $\boldsymbol\Omega$, the unpaired
towers have the spinorial shift $|\boldsymbol\Omega|/2$,
and a full hypermultiplet contributes
$S_3(|\boldsymbol\Omega|/2\mid\boldsymbol\Omega)^{-1}$
\cite[eqs.~(73)--(74) and (81)--(83)]{Imamura:2012efi}.
On $\mathscr F$, the unpolarized half-canonical weight is
$\kappa_{\mathscr F}^{1/2}=\e^{-(Q-v)t/2}$.
Polarizing the free-line denominator shifts its exponent by
$v$, producing the midpoint $(Q+v)/2$. Thus the
holomorphically trivial line $K_{\mathscr F}$ retains a
nontrivial equivariant weight, whose square root is taken
on the spin lift of the torus action.

We use this matter factor for the relative wrapped sector
at zero exceptional area and zero internal Wilson mass,
continuing its periods to $\boldsymbol\Omega=(b,b^{-1},v)$.
Identifying the modes regular on the cap with the relative
unpaired spectrum, with no additional finite boundary factor,
is part of the localization prescription. In the conventions
of \eqref{eq:determinant-functional}, this gives
\begin{equation}
 \begin{aligned}
 H_{\mathrm{hyp}}(t)
 &=-\frac{2\kappa_{\mathscr F}^{1/2}}
 {(1-q_1)(1-q_2)(1-Z)}
 =\frac{2\e^{-(Q+v)t/2}}
 {(1-\e^{-bt})(1-\e^{-t/b})(1-\e^{-vt})}\,,\\
 \cA_{\mathrm{hyp}}
 &=-\log S_3\!\left(\frac{Q+v}{2}\,\middle|\,b,b^{-1},v\right)\,.
 \end{aligned}
 \label{con:hyper}
\end{equation}
The inverse triple sine in \eqref{eq:multiple-sine}
pairs Barnes towers at $z$ and $|\boldsymbol\Omega|-z$.
At zero mass these coincide at $z=(Q+v)/2$, giving the
factor of two for one full hypermultiplet. The negative
unpolarized coefficient follows from reversing the
free-line polarization.

Combining \eqref{con:exceptional-character} and
\eqref{con:hyper} gives the completed supported character
\begin{equation}
 \begin{aligned}
 H_{\mathrm{res}}+H_{\mathrm{hyp}}-H_{\mathrm{vir}}
 &=\frac{(1-\kappa_{\mathscr F}^{1/2})^2}
 {(1-q_1)(1-q_2)(1-Z)}\\
 &=-\frac{(\e^{-vt/2}-\e^{-Qt/2})^2}
 {(1-\e^{-bt})(1-\e^{-t/b})(1-\e^{-vt})}\,.
 \end{aligned}
 \label{con:supported-square}
\end{equation}
In this zero-mass sector the wrapped determinant changes
$\cA$, leaving the resolved action
\eqref{con:CB} unchanged.

The complete constant has a finite expression with positive
periods throughout \eqref{con:charges}. Define
\begin{equation}
 \begin{aligned}
 \boldsymbol\Omega_7&=(b,b^{-1},a_{++},a_{+-},a_{-+},a_{--},v)\,,\\
 \boldsymbol\Omega_{++}&=(b,b^{-1},a_{++},a_{+-},a_{-+},v)\,,\\
 \boldsymbol\Omega_{--}&=(b,b^{-1},a_{+-},a_{-+},a_{--},v)\,,\\
 \mathcal P_{\mathrm{con}}&=
       \{b,b^{-1},v,Q+v\}
       \sqcup\{Q+a_{s\tau}:s,\tau=\pm1\}\,.
 \end{aligned}
 \label{sine:conifold-periods}
\end{equation}
The final line is a multiset. Polarization of the intrinsic
complex gives
\begin{equation}
 H_{\mathrm{vir}}(t)=
 \frac{1-\e^{-w_Ft}}
      {\prod_{j=1}^{7}(1-\e^{-\Omega_{7,j}t})}
 \sum_{z\in\mathcal P_{\mathrm{con}}}
                    (\e^{-zt}-\e^{-(2Q-z)t})\,.
 \label{con:intrinsic-positive}
\end{equation}
Since $|\boldsymbol\Omega_7|=2Q+w_F$, each pair and
its Koszul shift contribute
$\log S_7(z+w_F\mid\boldsymbol\Omega_7)
-\log S_7(z\mid\boldsymbol\Omega_7)$.
Shifting one summation index in \eqref{eq:Barnes} and using
\eqref{eq:multiple-sine} gives the Barnes recurrence
\begin{equation}
 \log S_r(z+\Omega_i\mid\boldsymbol\Omega)
 -\log S_r(z\mid\boldsymbol\Omega)
 =-\log S_{r-1}(z\mid\widehat{\boldsymbol\Omega}_i)\,,
 \label{eq:multiple-sine-recurrence}
\end{equation}
where $\widehat{\boldsymbol\Omega}_i$ omits the indicated period.
Since $w_F=a_{++}+a_{--}$, split the $S_7$ difference at
$z+a_{--}$. The shifts by $a_{--}$ and $a_{++}$ omit those
periods from $\boldsymbol\Omega_7$, leaving
$\boldsymbol\Omega_{++}$ at $z$ and
$\boldsymbol\Omega_{--}$ at $z+a_{--}$. The difference is therefore
\begin{equation}
 -\log S_6(z\mid\boldsymbol\Omega_{++})
 -\log S_6(z+a_{--}\mid\boldsymbol\Omega_{--})\,.
 \label{con:finite-sine-reduction}
\end{equation}
The underlying identity holds for the convergent Barnes series,
so analytic continuation introduces no additional normalization term.
Adding \eqref{con:A-difference} and
\eqref{con:hyper} yields
\begin{equation}
 \boxed{\begin{aligned}
 \cA_{\mathrm{con}}={}&
 -\sum_{z\in\mathcal P_{\mathrm{con}}}
 \left[
 \log S_6(z\mid\boldsymbol\Omega_{++})
 +\log S_6(z+a_{--}\mid\boldsymbol\Omega_{--})
 \right]\\
 &+\log S_3(v\mid b,b^{-1},v)
 -\log S_3\!\left(\frac{Q+v}{2}\,\middle|\,b,b^{-1},v\right)\,.
 \end{aligned}}
 \label{sine:conifold-constant}
\end{equation}
The formula is regular at $x=y=0$ and displays the
intrinsic, exceptional and wrapped contributions in the
same spectral convention.

On the round sphere the wrapped term has a simpler expression
for every $0<c<2$. Setting $b=1$ in \eqref{con:hyper}
gives $v=c$. Using $\coth x-\coth(2x)=1/\sinh(2x)$ and the
ABJM character \eqref{flat:constant-map-character}, we obtain
\begin{align}
 H_{\mathrm{hyp}}(t)\big|_{b=1}
 &=\frac1{4\sinh^2(t/2)\sinh(ct/2)}
   =\frac12\left[H^{\mathrm B}_c(t)-H^{\mathrm B}_{2c}(t)\right],
 \notag\\
 \cA_{\mathrm{hyp}}(1,c)
 &=\frac12\left[A_{\mathrm{ABJM}}(c)
                         -A_{\mathrm{ABJM}}(2c)\right].
 \label{con:round-hyper-ABJM}
\end{align}
The lowest spectral value is $1+c/2>0$, and the complete
character has $\zeta_{\mathrm{hyp}}(0)=0$. Passing through
$\mathscr D$ therefore requires neither a zero-mode subtraction
nor a finite scale term. The factor $1/2$ expresses the full
wrapped hypermultiplet as a difference of ABJM blocks.
At $c=1/2$, it reproduces the value obtained directly from
the periodic spectrum in \eqref{con:round-hyper}.

On the round superconformal sphere the complete constant reduces to
\begin{equation}
 \boxed{\cA_*=
 \frac{21\zeta(3)}{64\pi^2}
 +\frac{3G}{4\pi}
 +\frac{2\operatorname{Cl}_2(\pi/3)}{3\pi}
 +\frac56\log3-\frac{51}{32}\log2 \,.}
 \label{con:round-A}
\end{equation}
The resolved and hypermultiplet terms are
$0.14123664\ldots$ and $0.14358186\ldots$, respectively.
Appendix~\ref{con:app-round} derives the reduction to
ordinary constants from the periodic spectral
multiplicities.

\subsection{Independent sphere comparisons}
\label{con:tests}

The three round quantum curves for this cone in
Ref.~\cite{Hristov:2026zjh} give $\cC,\cB$ on restricted
microscopic charge families. Their invariant-coordinate
dictionaries in Appendix~\ref{con:app-quantum} identify
Eqs.~(3.36), (3.41) and (3.46) of that reference with exact
restrictions of \eqref{con:CB}. The coefficients for
configurations (a) and (b) rely on the phase-volume
continuation discussed there.
The agreement selects the resolved curvature over the
intrinsic alternative through the nonzero shift
\eqref{con:B-difference}. These polynomial state counts
leave $\cA$ undetermined and are therefore insensitive
to the wrapped contribution \eqref{con:hyper}.

The constant is extracted independently from the normalized
Fredholm determinant. On the finite-squashing family
\begin{equation}
 \Delta_{A_1}=\frac bQ+\delta\,,\qquad
 \Delta_{B_1}=\frac bQ-\delta\,,\qquad
 \Delta_{A_2}=\frac1{bQ}+\varepsilon\,,\qquad
 \Delta_{B_2}=\frac1{bQ}-\varepsilon\,,
 \label{con:Cauchy-family}
\end{equation}
paired double sines give Cauchy kernels of frequencies
$b^{-1}$ and $b$. The flavor factors and the half-level Gaussian
form conjugate node multipliers when
$h_{\mathrm{rel}}=0$.
Appendix~\ref{con:app-Fredholm} derives the resulting
Fredholm operator with its original parity phases
and node measures.

The comparisons vary $b$, both conifold Cartans and
the free-coordinate charge. They include the
superconformal geometry at $b^2=5/3$, represented at
zero FI by
\begin{equation}
 (\Delta_{A_1},\Delta_{A_2},\Delta_{B_1},\Delta_{B_2};
 \Delta_q,\Delta_p)=(1,1/2,1/4,1/4;1/2,1/2)\,.
 \label{con:superconformal-test-sources}
\end{equation}
The source transformation in
Appendix~\ref{con:app-sources} relates this point to
the mesonic representative with nonzero common
topological mixing.

The effective constant
$J(\mu)-\cC_{\mathrm{con}}\mu^3/3-\cB_{\mathrm{con}}\mu$
approaches \eqref{sine:conifold-constant} on the tested
profiles. At fixed $b,c$, changes in the conifold Cartans
vary the resolved determinant while leaving the wrapped
contribution fixed. For the sources
\begin{equation}
 b^2=2\,,\qquad \delta=\frac1{12}\,,\qquad
 \varepsilon=\frac1{10}\,,\qquad \Delta_T=0
 \label{con:new-profile}
\end{equation}
the dictionary \eqref{con:dictionary} and the resolved
action \eqref{con:CB} give
\begin{equation}
 (\rho,x,y,c)=
 \left(\frac{13}{16},-\frac7{240},\frac7{40},\frac38\right)\,,
 \qquad
 \cC_{\mathrm{con}}=\frac{332800}{307257\pi^2}\,,\qquad
 \cB_{\mathrm{con}}=-\frac{83083}{2458056}\,.
 \label{con:new-CB}
\end{equation}
The separately evaluated contributions are
$\cA_{\mathrm{res}}=0.16737935\ldots$ and
$\cA_{\mathrm{hyp}}=0.23742144\ldots$.
At $\mu=20$, the microscopic result differs from their
sum by approximately $-3.76\times10^{-9}$ after mesh
and cutoff refinement. The observed continuum variations
are much smaller than the wrapped term and are quantified
in Appendix~\ref{con:app-numerics}, together with the
other source profiles in Table~\ref{con:numerical-table}.

\section{Discussion}
\label{sec:discussion}

The quantum theory at an M-theory singularity must account for the
particles that become massless when exceptional cycles collapse.
The sphere comparisons constrain their background couplings and
multiplicities through a normalized observable. A direct localization
of the seven-dimensional gauge theory or five-dimensional matter theory
in the inherited supersymmetric background would test the proposed
relative determinants. The AdS boundary conditions are essential to
this problem, since they specify which modes enter the path integral
and how its finite measure is defined. For gauge enhancement, the Cartan character
identity identifies the modes already supplied by a resolution, allowing the
geometric and wrapped-state descriptions to be compared without
counting those modes twice.

The source dependence permits further tests through boundary CFT
observables. At the superconformal point on the round sphere,
physical real-mass derivatives of the full free energy determine
integrated correlators of flavor-current multiplets
\cite[Section~4]{Closset:2012vg}. Such constraints have already been
extracted from the ABJM bulk determinant
\cite[Appendix~F]{BenettiGenolini:2026kjy}.
For $Q^{1,1,1}$, the supported character vanishes at symmetric
sources, while the susceptibility \eqref{q111:source-susceptibility}
predicts an additional, rank-independent contribution to an Abelian
current two-point coefficient after continuation to a physical real
mass. Extending the bulk prescription to independent traceless flavor
masses would permit comparisons with the nonabelian flavor-current
correlators computed microscopically for ADHM
\cite{Chester:2023qwo}.

The large-flavor limit shows that a quantum contribution at fixed flavor
number can become part of the planar string answer. At generic fixed
geometric sources, the supported term in $\cA$ grows as $f^2$ and
survives in $F_0$ when $N/f$ is held fixed. Circle reduction identifies
this sector with D6-branes. Flavor multiplicities then compensate the
powers of the string coupling associated with worldsheet boundaries,
so the genus coefficients sum over boundary number. A worldsheet
description could resolve this sum into individual boundary amplitudes
and explain how the localized sector enters the string expansion.

The characteristic integrals describe the reduced determinant's
contribution to the sphere free energy. At the lowest formal refinement
degree, the constant-map Hodge factor accompanies the insertion
$\varrho^{2-2g}c_3^T(\Lambda^2TY)$ in \eqref{iia:Ered}.
The RR line retains information beyond the tangent geometry of the
threefold, and its weight enters at every genus. A worldsheet
derivation must explain this flux dependence together with the
specific tangent insertion. The finite squashing grading extends the
question to the higher characteristic classes. It remains to understand
which worldsheet observable produces these insertions and how it
couples to the D6 boundary sectors in the flavored cases.

The localized spectrum may also affect the instanton expansion.
Recent membrane calculations in ABJM and the free $V^{5,2}$ quotient
\cite{BenettiGenolini:2026gjn}, and geometric reconstructions of
leading-WKB membrane series on round-sphere quantum-curve loci
\cite{Hristov:2026nhx}, give concrete comparisons beyond the Airy
approximation. Candidate membrane actions are also available on the
ADHM fixed locus \cite{Hristov:2026avm}.
For a membrane meeting such a locus, the coupling to localized gauge
or matter fields may change its fermion zero modes and fluctuation
weight, and hence whether it contributes to the partition function.
These finite-action configurations are distinct from the massless
wrapped particles already included in $\cA$. On the microscopic loci
studied here, the normalized Fredholm operators give access to the
exponentially small remainder. Its source dependence could test the
coupling of the localized theory to Euclidean membrane saddles.

\section*{Acknowledgments}
We thank Kiril Hristov for valuable comments on the manuscript.

\appendix
\section{Coincident circle charts and asymptotic normalization}
\label{app:coalescence}

\subsection{The regular character at a fixed curve}
\label{iia:coalescence}

When two reduced fixed points merge, an isolated chart
can develop a zero tangent weight while the complete
character remains regular. Taking a determinant of
each singular chart separately would obscure the
finite normalization. The following calculation
gives the combined limit used in the model sections.

Take $U,V>0$ with $U+V=Q$ and fix $0\le\vartheta\le1$. The reduced character \eqref{iia:Phi} expands as
\begin{equation}
 \Phi_{\delta,U-\vartheta\delta,V-(1-\vartheta)\delta}(t)
       =\frac{\mathcal R(t)}{\delta}
                         +\mathcal U_\vartheta(t)+O(\delta)\,.
 \label{iia:coincident-expand}
\end{equation}
Introduce
\begin{equation}
 D_4(t)=\prod_{\omega\in(b,b^{-1},U,V)}\sinh(\omega t/2)\,,
 \qquad
 N_0(t)=\sinh(bt)+\sinh(t/b)-\sinh(Ut)-\sinh(Vt)\,.
 \label{iia:coincident-auxiliary-kernels}
\end{equation}
The simple pole comes from
$\sinh(\delta t/2)^{-1}=2/(\delta t)+O(\delta)$.
Differentiating the displaced numerator and the two
nonzero periods gives
\begin{align}
 \mathcal R(t)&=\frac{N_0(t)}{8tD_4(t)}\,,\notag\\
 \mathcal U_\vartheta(t)
 &=\frac{\vartheta\cosh(Ut)+(1-\vartheta)\cosh(Vt)-1}
                                      {8D_4(t)}\notag\\
 &\quad+\frac{N_0(t)}{16D_4(t)}
      \left[\vartheta\coth(Ut/2)
                    +(1-\vartheta)\coth(Vt/2)\right]\,.
 \label{iia:coincident-kernels}
\end{align}
For the two circle spacings $h\mp\delta/2$, the
$1/\delta$ poles cancel. The derivative of the
cotangent leaves the finite limit
\begin{equation}
 \mathcal U_\vartheta(t)\coth(\mathfrak k ht/2)
       +\frac{\mathfrak k t\mathcal R(t)}4
                                \operatorname{csch}^2(\mathfrak k ht/2)\,.
 \label{iia:coincident-character}
\end{equation}
This derivative term is the spectral counterpart
of the ordinary Chern class of $L_M$ in the
fixed-curve integral \eqref{iia:fixedcurve}.

The coefficients of $\mathcal R,\mathcal U_\vartheta$
are also finite sums. For $m\ge-1$, sum over
$j,n_1,n_2,n_U,n_V\ge0$ satisfying
$j+n_1+n_2+n_U+n_V=m+1$, and set
\begin{equation}
 l=2j+3\,,\quad T_l=b^l+b^{-l}-U^l-V^l\,,\quad
 c_{j,\boldsymbol n}
 =\frac{2d_{n_1}^{\mathrm B}d_{n_2}^{\mathrm B}d_{n_U}^{\mathrm B}d_{n_V}^{\mathrm B}}{l!}
        b^{2n_1-2n_2}U^{2n_U-1}V^{2n_V-1}\,.
 \label{iia:coincident-coef-data}
\end{equation}
The centered Bernoulli numbers $d_n^{\mathrm B}$ are those
of \eqref{iia:pcoef}. Expanding the four
nonzero denominators and differentiating
the displaced periods gives
\begin{align}
 \mathcal R_m&=\sum c_{j,\boldsymbol n}T_l\,,\notag\\
 \mathcal U_{\vartheta,m}
 &=\sum c_{j,\boldsymbol n}
 \left[
 l\{\vartheta U^{l-1}+(1-\vartheta)V^{l-1}\}
 -T_l\left\{\frac{\vartheta(2n_U-1)}U+
           \frac{(1-\vartheta)(2n_V-1)}V\right\}\right]\,.
 \label{iia:coincident-coefficients}
\end{align}
Here $\mathcal R_m,\mathcal U_{\vartheta,m}$
multiply $t^{2m}$. In particular
$\mathcal R_0=0$ and
$\mathcal U_{\vartheta,0}=-1/12$.
For each pair, the thermal series
$\operatorname{csch}^2(x/2)
 =4\sum_{n\ge1}n\e^{-nx}$ then yields
\begin{align}
 \alpha_0^{\rm pair}
   &=\zeta'(-2)
            (h^2\mathcal U_{\vartheta,-1}-h\mathcal R_{-1})\,,
 \notag\\
 \alpha_1^{\rm pair}
   &=D_{\mathcal U}-\frac1{12}\log\frac h{2\pi}\,,
 \notag\\
 \alpha_{m+1}^{\rm pair}
   &=\Gamma(2m)\zeta(2m)h^{-2m}
        \left(2\mathcal U_{\vartheta,m}
                         +\frac{2m}{h}\mathcal R_m\right)\,,
 \qquad m\ge1\,,
 \label{iia:coincident-alpha}
\end{align}
where $D_{\mathcal U}=\mathscr D[\mathcal U_\vartheta]$.
The logarithmic coefficient is $1/12$, the sum
of the two noncoincident chart contributions.

\subsection{The finite determinant without a zero period}

To evaluate the finite term $D_{\mathcal U}$ in
\eqref{iia:coincident-alpha} with the Barnes normalization
\eqref{eq:Barnes}, put $\boldsymbol\Omega_4=(b,b^{-1},U,V)$,
$\boldsymbol\sigma_4=(1,1,-1,-1)$,
$k_U=\vartheta$ and $k_V=1-\vartheta$.
Expansion of \eqref{iia:coincident-kernels}
into exponentials gives
\begin{align}
 D_{\mathcal U}={}&
 \sum_{x\in\{U,V\}}k_x
     [G_4(Q-x\mid\boldsymbol\Omega_4)
                     +G_4(Q+x\mid\boldsymbol\Omega_4)]
                   -2G_4(Q\mid\boldsymbol\Omega_4)
 \notag\\
 &+\frac12\sum_{x\in\{U,V\}}k_x
      \sum_{i=1}^4\sigma_{4,i}\sum_{\epsilon=0}^1
 \big[
 G_5(Q-\Omega_{4,i}+\epsilon x\mid\boldsymbol\Omega_4,x)
 \notag\\[-2pt]
 &\hspace{55mm}
 -G_5(Q+\Omega_{4,i}+\epsilon x\mid\boldsymbol\Omega_4,x)
 \big]\,.
 \label{iia:coincident-Barnes}
\end{align}
The first line comes from the cosines and the
constant in the numerator. In the second,
$\coth(xt/2)=(1+\e^{-xt})/(1-\e^{-xt})$
adds one period $x$ and two shifts.
Since all periods are positive, equations
\eqref{iia:coincident-alpha} and
\eqref{iia:coincident-Barnes}
fix the finite term at coincident sources
without an ambiguous zero-period Barnes limit.

For ABJM, a coincident pair $a_1=a_2=h$ in
\eqref{flat:IIA-ABJM-triples} uses $\vartheta=1/2$,
$U=h+a_3$ and $V=h+a_4$. For the free quadric, the
coincidence $r_1=r_2=r$ in \eqref{v52:IIA-fixed-data}
uses $\vartheta=0$, $U=a$, $V=2a$ and the two values
$h=a(1\pm r)$. For $Q^{1,1,1}$, the $r=0$ limit of
\eqref{q111:IIAtowers} uses $\vartheta=1/2$,
$U=a_0(1+d)$, $V=a_0(1-d)$ and $h=a_0(1\pm e)$.
These are removable fixed-point coincidences.
A vanishing positive circle spacing $h$
instead reaches a boundary of the
large-parameter expansion.

\subsection{Meaning of the Mellin expansion}
\label{app:Mellin}

The thermal part of each circle character is
localized near $t=0$ as $\mathfrak k$ grows.
For parameters in a compact subset of a
real convergence chamber, choose $T>0$
below the nearest nonzero complex
singularity of the combined reduced
kernel. Subtract its Taylor expansion
through $t^{2M}$ on $0<t<T$.
The remainder there is
$O(t^{2M+2})$, uniformly on that
parameter set. Integrating it against
$(\e^{\mathfrak k h t}-1)^{-1}\rd t/t$
gives an error of order
$\mathfrak k^{-2M-2}$.
For $t\ge T$, the thermal denominator
provides exponential suppression when
$h$ is bounded away from zero. Any
fixed growth of the reduced character
is dominated for sufficiently large
$\mathfrak k$.

The two subtracted singular terms
require the analytic continuation
shown in \eqref{iia:Mellin}, while
the vacuum half is the full
Barnes determinant. This separation
justifies the large-$\mathfrak k$ expansion
\eqref{iia:lowalpha} without replacing its finite
term by a local heat coefficient.
At coincident sources the argument
is applied to the combined kernel
\eqref{iia:coincident-character}.
The estimate ceases to be uniform as the circle spacing approaches zero.

The coefficients generally grow
factorially with genus. The
formulas in this paper specify
their perturbative asymptotic
expansion. Recovering the
complete finite-coupling function
would require a summation prescription
and additional exponential sectors.

\section{Spectral reductions and absolute normalization in ADHM}
\label{app:ADHM-spectral}

\subsection{The correlated source family}
\label{app:ADHM-correlated}

The spectral comparison in Section~\ref{flat:QFT-correlated}
uses an exact reduction of the sphere integral to a deformed
hyperbolic Fermi gas. Keeping the neutral adjoints and the
measure in this reduction fixes its absolute normalization.

The double sine of \eqref{eq:double-sine} is related to the
Barnes normalization by
\begin{equation}
 s_b(z)=S_2(Q/2-\mathrm iz\mid b,b^{-1})\,,
 \label{flat:app-double-sine}
\end{equation}
and its $b^{-1}$ shift is
\begin{equation}
 \frac{s_b(z+\mathrm i/(2b))}{s_b(z-\mathrm i/(2b))}
   =\frac1{2\cosh(\pi z/b)}\,.
 \label{app:ADHM-period-shift}
\end{equation}
Together with reflection and the $b$ shift, this gives
\begin{align}
 s_b\!\left(\frac{\mathrm i}{2b}+x\right)
 s_b\!\left(\frac{\mathrm i}{2b}-x\right)
     &=\frac1{2\cosh(\pi x/b)}\,,\notag\\
 s_b(\mathrm i\delta_b+x)s_b(\mathrm i\delta_b-x)
     &=\frac{\sinh(\pi x/b)}{\sinh(\pi bx)}\,,
 \qquad \delta_b=\frac{b-b^{-1}}2 \,.
 \label{app:paired-sines}
\end{align}
The second identity follows by taking the quotient of the
two period-shift identities and using reflection. At $x=0$,
it fixes $s_b(\mathrm i\delta_b)=b^{-1}$, on the positive
branch continued from $b=1$.

The dictionary \eqref{flat:ADHM-dictionary} maps
\eqref{flat:correlated-family} to the microscopic sources
\begin{align}
 \Delta_{1,2}&=\frac{b^2(1\pm\eta_2)}{1+b^2}\,,
 &\Delta_3&=\frac2{1+b^2}\,,\notag\\
 \Delta_q=\Delta_{\widetilde q}
     &=\frac{b^2}{1+b^2}\,,
 &\Delta_T&=-\frac{f\eta_1}{1+b^2}\,,
 &\zeta&=-\frac{\mathrm if\eta_1}{2b}\,.
 \label{app:ADHM-correlated-sources}
\end{align}
The third adjoint multiplies each vector pair by the
second identity in \eqref{app:paired-sines}, converting it
to $4\sinh^2(\pi\sigma_{ij}/b)$, while its diagonal
weights give $b^{-N}$. Set
$t_i=\pi\sigma_i/b$ and $\alpha=\pi\eta_2/2$.
The two remaining adjoints supply the factors
$[2\cosh(t_{ij}+\mathrm i\alpha)]^{-1}$, including
$(2\cos\alpha)^{-N}$ on the diagonal, and the
fundamental pairs give $(2\cosh t_i)^{-f}$.
The measure \eqref{eq:measure} and the third-adjoint diagonal
combine to $\mathrm d\sigma_i/b=\mathrm dt_i/\pi$.

The required Cauchy identity is
\begin{equation}
 \det_{i,j}\frac1{2\cosh(t_i-t_j+\mathrm i\alpha)}
 =(2\cos\alpha)^{-N}
 \prod_{i<j}
 \frac{\sinh^2(t_i-t_j)}
 {\cosh(t_i-t_j+\mathrm i\alpha)
  \cosh(t_i-t_j-\mathrm i\alpha)}\,.
 \label{app:Cauchy}
\end{equation}
It follows from the rational Cauchy determinant after setting
$x_i=\mathrm e^{2t_i}$ and
$y_j=\mathrm e^{2t_j-2\mathrm i\alpha}$.
The coordinate potential is
\begin{equation}
 V(t)=\frac{\mathrm e^{f\eta_1t}}{(2\cosh t)^f}\,,
 \qquad \alpha=\frac{\pi\eta_2}{2}\,.
 \label{app:ADHM-correlated-potential}
\end{equation}
Multiplying the rows and columns of \eqref{app:Cauchy} by
$\sqrt{V(t_i)}$ and $\sqrt{V(t_j)}$ incorporates the
fundamental and FI factors. Absorbing $\pi^{-N}$ from the
measure into the determinant then gives
\begin{equation}
 Z_N=\frac1{N!}\int_{\mathbb R^N}\prod_i\mathrm dt_i\,
                   \det\nolimits_{i,j}\rho(t_i,t_j)\,,\qquad
 \rho(t,s)=
 \frac{\sqrt{V(t)V(s)}}{2\pi\cosh(t-s+\mathrm i\alpha)}\,.
 \label{flat:ADHM-kernel}
\end{equation}
No rank-dependent normalization remains outside this kernel.
With $Z_0=1$, its Fredholm expansion is exactly the
grand-canonical sum of these sphere integrals.

For $|\alpha|<\pi/2$, shifting the Fourier contour without
crossing a pole yields
\begin{equation}
 \int_{\mathbb R}
 \frac{\mathrm e^{-\mathrm ipt}\,\mathrm dt}
              {2\pi\cosh(t+\mathrm i\alpha)}
       =\frac{\mathrm e^{-\alpha p}}{2\cosh(\pi p/2)}\,.
 \label{app:positive-Cauchy}
\end{equation}
On $L^2(\mathbb R,\mathrm dt)$, take
$\hat p=-\mathrm i\partial_t$, so $[\hat t,\hat p]=\mathrm i$.
The one-particle operator is therefore
\begin{align}
 \hat\rho&=\mathrm e^{-U(\hat t)/2}
          \mathrm e^{-T(\hat p)}
          \mathrm e^{-U(\hat t)/2}\,,\notag\\
 U(t)&=f\log(2\cosh t)-f\eta_1t\,,\qquad
 T(p)=\log(2\cosh(\pi p/2))+\alpha p\,.
 \label{app:ADHM-operator}
\end{align}
The positive Fourier multiplier proves positivity of $\hat\rho$.
Its trace is
$\int_{\mathbb R}V(t)\,\mathrm dt/(2\pi\cos\alpha)$,
which is finite for the real source chamber under consideration.
The exact Hamiltonian is $-\log\hat\rho$. Its leading Wigner
symbol is $U(t)+T(p)$.

The positive slopes $a_\pm$ and $c_\pm$ on the coordinate and
momentum half-lines are
\begin{equation}
 a_+=f(1-\eta_1)\,,\quad a_-=f(1+\eta_1)\,,\qquad
 c_+=\frac\pi2(1+\eta_2)\,,\quad
 c_-=\frac\pi2(1-\eta_2)\,.
 \label{app:ADHM-slopes}
\end{equation}
In each quadrant the asymptotic Fermi sea is a right triangle
of area $E^2/(2a_\epsilon c_{\epsilon'})$.
The phase-space cell has area $2\pi$, so their sum gives
\begin{equation}
 \cC=\frac1{4\pi}
 \left[\frac1{f(1-\eta_1)}+\frac1{f(1+\eta_1)}\right]
 \left[\frac2{\pi(1-\eta_2)}+\frac2{\pi(1+\eta_2)}\right]
 =\frac2{\pi^2f(1-\eta_1^2)(1-\eta_2^2)}\,.
 \label{app:ADHM-phase-area}
\end{equation}

In the variables $x=2t$ and $P=\pi p$, the commutator is
$[\hat x,\hat P]=2\pi\mathrm i$. The potentials take the
form used in the deformed hyperbolic-gas calculation
\cite{Nosaka:2015iiw},
\begin{equation}
 U_{\mathrm N}(x)=q_{\mathrm N}\log(2\cosh(x/2))
                  -\frac{\xi_{\mathrm N}x}{2}\,,\qquad
 T_{\mathrm N}(P)=p_{\mathrm N}\log(2\cosh(P/2))
                  -\frac{\eta_{\mathrm N}P}{2}\,.
 \label{app:ADHM-Nosaka-potentials}
\end{equation}
The complete identification is
\begin{equation}
 (q_{\mathrm N},p_{\mathrm N},k_{\mathrm N},
       \xi_{\mathrm N},\eta_{\mathrm N})
       =(f,1,1,f\eta_1,-\eta_2)\,,\qquad
 \hbar_{\mathrm N}=2\pi k_{\mathrm N}\,.
 \label{app:ADHM-Nosaka-dictionary}
\end{equation}
Here $q_{\mathrm N},p_{\mathrm N}$ are the exponents of the
two hyperbolic potentials, and $\xi_{\mathrm N},\eta_{\mathrm N}$
are their linear deformations. The parameter $k_{\mathrm N}$
is the Chern--Simons level of the circular quiver considered in
that reference and sets its gas Planck constant. Identifying
the two density operators at $k_{\mathrm N}=1$ leaves the
ADHM gauge Chern--Simons level equal to zero.
The phase-space measures are related by
$\mathrm dx\,\mathrm dP/(2\pi\hbar_{\mathrm N})
=\mathrm dt\,\mathrm dp/(2\pi)$.

With \eqref{app:ADHM-Nosaka-dictionary}, the coefficient
formula of \cite[Eq.~(1.12)]{Nosaka:2015iiw} separates into
\begin{equation}
 \cB=\frac{\pi^2\cC}{3}
   -\frac1{6f(1-\eta_1^2)}
   -\frac f{6(1-\eta_2^2)}+\frac f{24}\,.
 \label{app:ADHM-B-contributions}
\end{equation}
The first term is the Sommerfeld correction in
\eqref{fg:Sommerfeld}. The next two are the classical corner
corrections, obtained by
integrating
$f\log(1+\mathrm e^{-2|t|})$ and
$\log(1+\mathrm e^{-\pi|p|})$ against the reciprocal
slopes of the other potential. The final term is the Wigner
correction computed in \cite[Section~3]{Nosaka:2015iiw}.
Their sum is \eqref{flat:correlated-CB}.

\subsection{The tuned source family}
\label{app:ADHM-tuned}

The dictionary \eqref{flat:ADHM-dictionary} maps
\eqref{flat:tuned-sources} to
\begin{equation}
 (\Delta_1,\Delta_2,\Delta_3)
 =\left(\frac2{b^2+1},\frac{b^2-1}{b^2+1},1\right)\,,\qquad
 \Delta_q=\Delta_{\widetilde q}=\frac12\,,\qquad
 \zeta=-\frac{\mathrm if(b^2+1)\eta}{4b}\,.
 \label{app:ADHM-tuned-charges}
\end{equation}
In the conventions of \cite[Section~V.A]{Kubo:2025dot}, this is
\begin{equation}
 N_f=f\,,\qquad y_a=0\,,\qquad
 m=m_b=\frac{\mathrm i(b^2-3)}{4b}\,,\qquad
 \zeta_{\rm KNP}=\zeta\,.
 \label{app:ADHM-KNP-dictionary}
\end{equation}
The hypermultiplet mass $m_b$ corresponds to individual
chiral masses $m_{\Psi_1}=-m_b$, $m_{\Psi_2}=m_b$ in our
convention $\Delta=R-2\mathrm im/Q$. The geometric quartet
in Eq.~(5.20) of that reference is
$(d_1,d_2,d_4,d_3)$; its last two entries are interchanged
relative to \eqref{flat:ADHM-dictionary}.

The microscopic normalization follows from the same
double-sine shifts as in Appendix~\ref{app:ADHM-correlated}.
The first adjoint has argument $\mathrm i\delta_b$.
Its paired weights convert the vector determinant to
$4\sinh^2 t_{ij}$, and its neutral weights supply $b^{-N}$.
For the second adjoint, two $b^{-1}$ shifts give
\begin{equation}
 s_b(\mathrm i/b+\sigma)s_b(\mathrm i/b-\sigma)
 =\frac1{4\cosh(t+\mathrm i\alpha_b)
                  \cosh(t-\mathrm i\alpha_b)}\,,\qquad
 t=\frac{\pi\sigma}{b}\,,\quad
 \alpha_b=\frac{\pi}{2b^2}\,.
 \label{app:ADHM-tuned-shifts}
\end{equation}
Its neutral weights give $(2\cos\alpha_b)^{-N}$, exactly
the diagonal in \eqref{app:Cauchy}. The charge-one adjoint
cancels by reflection, including its neutral weights.
Finally, $\mathrm d\sigma=b\,\mathrm dt/\pi$ cancels the
first neutral factor. The normalized operator is therefore
\eqref{flat:ADHM-kernel}, with
\begin{equation}
 \alpha=\alpha_b\,,\qquad
 V_b(t)=\mathrm e^{f(b^2+1)\eta t/2}
 \left[
 s_b\!\left(\frac{\mathrm iQ}{4}+\frac{bt}{\pi}\right)
 s_b\!\left(\frac{\mathrm iQ}{4}-\frac{bt}{\pi}\right)
 \right]^f\,.
 \label{app:ADHM-tuned-kernel}
\end{equation}
This is the symmetric representative of the density operator
in \cite[Eq.~(5.9)]{Kubo:2025dot}. All flavor masses vanish,
so no translation removing a mean flavor mass, or its
associated overall factor, is used. There is no remaining
scalar or contact phase and no shift of the fugacity.
The canonical variables $x=2t$, $P=\pi p$ obey
$[\hat x,\hat P]=2\pi\mathrm i$, with the measure specified
in Appendix~\ref{app:ADHM-correlated}.

For real $b>1$ and $|\eta|<1$, the paired double sine is
positive, and
$V_b(t)\sim\exp[-f(b^2+1)(|t|-\eta t)/2]$.
Together with $|\alpha_b|<\pi/2$ and
\eqref{app:positive-Cauchy}, this proves positivity and
trace class in the stated chamber. The positive coordinate
and momentum slopes are respectively
$f(b^2+1)(1\mp\eta)/2$ and
$\pi(1\pm b^{-2})/2$. Their phase-space areas already give
the continuous-$b$ coefficient $\cC$ in
\eqref{flat:tuned-CB}.

At $b^2=2n-1$, $n\ge2$, the fundamental pair becomes a
finite product \cite[Eq.~(A19)]{Kubo:2025dot}:
\begin{equation}
 s_b\!\left(\frac{\mathrm iQ}{4}+\frac{bt}{\pi}\right)
 s_b\!\left(\frac{\mathrm iQ}{4}-\frac{bt}{\pi}\right)
 =\prod_{j=1}^{n}
 \left[2\cosh\!\left(t+
       \frac{\mathrm i\pi(n+1-2j)}{2b^2}\right)\right]^{-1}.
 \label{app:ADHM-odd-potential}
\end{equation}
The normalized circular-quiver identification is
\cite[Eqs.~(5.12)--(5.13)]{Kubo:2025dot}
\begin{align}
 (q,\widetilde q,k)&=(nf,1,1)\,,&
 M&=-\mathrm i\eta\,,&\widetilde M&=\frac{\mathrm i}{b^2}\,,\notag\\
 \eta_{(a,j)}&=\frac{\mathrm i(n+1-2j)}{b^2}\,,&
 \widetilde\eta_1&=0\,,&
 a&=1,\ldots,f\,,\quad j=1,\ldots,n\,.
 \label{app:ADHM-quiver-dictionary}
\end{align}
Here all symbols on the left use the circular-quiver
conventions of that reference; $k=1$ fixes its spectral
Planck constant and does not change the ADHM
Chern--Simons level. The correspondence identifies the
normalized sphere spectral problems.

Under \eqref{app:ADHM-KNP-dictionary}, the quadratic
combination $(b^2+1)^2f^2+16b^2\zeta^2$ in
\cite[Eq.~(5.18)]{Kubo:2025dot} becomes
$(b^2+1)^2f^2(1-\eta^2)$, and the $f$ and $1/f$ terms
in $\cB$ separately give \eqref{flat:tuned-CB}.
The flavor-pair sum in $\cA$ reduces to $f^2$ times the
ABJM-function difference in \eqref{flat:tuned-A}, with
the normalization of \eqref{eq:constant-map}.
The microscopic constant still uses the proposed
resummation and summation identity described in
Section~\ref{flat:QFT-tuned}. At $n=2$, a comparison of
coordinate potentials also determines the FI-dependent
linear coefficient, as follows.

\subsection{A complementary check at \texorpdfstring{$b^2=3$}{b squared equals 3}}
\label{app:ADHM-b3}

At $n=2$, \eqref{app:ADHM-odd-potential} gives
\begin{equation}
 \alpha=\frac\pi6\,,\qquad
 V_3(t)=\frac{\mathrm e^{2f\eta t}}{(1+2\cosh2t)^f}\,.
 \label{flat:b3-potential}
\end{equation}
The operator at $\eta=0$ and its classical and first
quantum spectral traces were obtained in
\cite[Section~3.3]{Hatsuda:2016uqa}. The general
normalization above includes its neutral adjoints and
measure. A comparison of coordinate potentials gives a
short check of the FI-dependent linear coefficient,
\begin{equation}
 \cC_3=\frac9{8\pi^2f(1-\eta^2)}\,,\qquad
 \cB_3=\frac7{24f(1-\eta^2)}-\frac f6\,.
 \label{flat:b3-coefficients}
\end{equation}

Take $x=4t$, $P=\pi p$, so $[\hat x,\hat P]=4\pi\mathrm i$,
and compare
\begin{equation}
 U_1(x)=f\log(1+2\cosh(x/2))-f\eta x/2\,,\qquad
 U_0(x)=f\log(2\cosh(x/2))-f\eta x/2\,.
 \label{app:b3-potentials}
\end{equation}
Both gases have $T(P)=\log(2\cosh(P/2))+P/6$.
The reference gas $U_0$ has
$(q_{\mathrm N},p_{\mathrm N},k_{\mathrm N},
\xi_{\mathrm N},\eta_{\mathrm N})=(f,1,2,f\eta,-1/3)$
in \eqref{app:ADHM-Nosaka-potentials}; hence
$\cB_0=7/[24f(1-\eta^2)]-f/96$
\cite[Eq.~(1.12)]{Nosaka:2015iiw}.

The difference $\delta U=U_1-U_0$ is even, independent of
$\eta$, and exponentially small at large $|x|$.
With $y=\mathrm e^{-|x|/2}$, its integral is
\begin{align}
 \frac1f\int_{\mathbb R}\delta U\,\mathrm dx
 &=4\int_0^1\frac{\mathrm dy}{y}
 \bigl[\log(1-y^3)-\log(1-y)-\log(1+y^2)\bigr]\notag\\
 &=4\left(-\frac{\pi^2}{18}
                  +\frac{\pi^2}{6}-\frac{\pi^2}{24}\right)
 =\frac{5\pi^2}{18}\,.
 \label{app:b3-smoothing}
\end{align}
The two momentum slopes are $2/3$ and $1/3$.
Raising the coordinate potential by $\delta U(x)$
therefore decreases the allowed momentum interval by
$(3/2+3)\delta U(x)$ at large energy. Dividing the area
change by $2\pi\hbar=8\pi^2$ gives
\begin{equation}
 \delta n_0=-\frac{3/2+3}{8\pi^2}
                   \int_{\mathbb R}\delta U\,\mathrm dx
            =-\frac{5f}{32}\,.
 \label{app:b3-counting-shift}
\end{equation}
The two gases have the same asymptotic slopes, so $\cC$
and its Sommerfeld contribution in \eqref{fg:Sommerfeld}
are unchanged.

Their quantum corner contributions also agree order by
order in the formal Wigner expansion. At a large-energy
corner one potential is linear, and the corrections reduce
to derivatives of the other potential. The integral of
$U''$ is its asymptotic slope jump; integrals of higher
derivatives vanish. These boundary data coincide for
$U_0$ and $U_1$. Additional Wigner terms in the spectral
projector have coefficients independent of the linear
coordinate, so their delta derivatives integrate to zero,
up to exponentially small corner-cut boundary terms
\cite[Eqs.~(5.59)--(5.63)]{Marino:2011eh}.
The corner argument of \cite[Section~3]{Nosaka:2015iiw}
therefore gives $\cB_3=\cB_0-5f/32$ throughout the formal
expansion, as in \eqref{flat:b3-coefficients}. Its
continuation to the physical value $\hbar=4\pi$ remains
an assumption of this semiclassical calculation.

\subsection{Canonical normalization of the genus-one matrix-model comparison}
\label{flat:IIA-GM}

To fix the additive genus-one normalization in
\eqref{flat:IIA-ADHM-F01}, we use the Gaussian limit
$\lambda=N/f\to0$ of the round ADHM integral.
In the normalization of \eqref{flat:ADHM-kernel}, it is
\begin{equation}
 Z(N,f)=\frac1{N!}
 \int\prod_{i=1}^N\frac{\mathrm dx_i}{4\pi}
       (2\cosh(x_i/2))^{-f}
       \prod_{i<j}\tanh^2\frac{x_i-x_j}{2}\,.
 \label{flat:app-GM-integral}
\end{equation}
It is Eq.~(3.3) of \cite{Grassi:2014vwa}.

Keeping $f\log2+fx_i^2/8$ in the potential and
$(x_i-x_j)^2/4$ in each pair, set
$x_i=2y_i/\sqrt f$. The Gaussian eigenvalue integral
\begin{equation*}
 \int_{\mathbb R^N}\prod_i\mathrm dy_i\,
 \mathrm e^{-\sum_i y_i^2/2}
      \prod_{i<j}(y_i-y_j)^2
       =(2\pi)^{N/2}\prod_{j=1}^Nj!
\end{equation*}
gives
\begin{align}
 Z_G
 &=\frac{2^{-fN}}{N!}(4\pi)^{-N}
     2^{-N(N-1)}(2/\sqrt f)^{N^2}
          (2\pi)^{N/2}\prod_{j=1}^Nj!\notag\\
 &=2^{-fN}(2\pi)^{-N/2}f^{-N^2/2}G_{\mathrm B}(N+1)\,.
 \label{flat:app-GM-Gaussian}
\end{align}
Here $G_{\mathrm B}$ is the ordinary Barnes function
defined by $G_{\mathrm B}(1)=1$ and
$G_{\mathrm B}(z+1)=\Gamma(z)G_{\mathrm B}(z)$.
This function differs from the multiple-zeta logarithms $G_r$
used in \eqref{iia:Dpolarized}.
Its asymptotic expansion begins \cite[Eqs.~(5.11.1), (5.17.5), and (5.17.7)]{NIST:DLMF}
\begin{equation*}
 \log G_{\mathrm B}(N+1)
 =\frac{N^2}{2}\log N-\frac34N^2
    +\frac N2\log(2\pi)-\frac1{12}\log N+\zeta'(-1)
    +O(N^{-2})\,.
\end{equation*}
Consequently
\begin{equation}
 \log Z_G=f^2\left[
 -\lambda\log2+\frac{\lambda^2}{2}\log\lambda
                       -\frac{3\lambda^2}{4}\right]
 -\frac1{12}\log(f\lambda)+\zeta'(-1)+O(f^{-2})\,.
 \label{flat:app-GM-weak}
\end{equation}
The interaction corrections vanish as $\lambda\to0$,
so this fixes the integration constant at genus one.

Let $F_1^{\mathrm{GM}}$ denote the function in
\cite{Grassi:2014vwa}, whose free-energy sign is
$\log Z$. Its weak-coupling constant, given in
Eq.~(3.38), is
$-\log\lambda/12-\log(\pi^3/2)/6$.
After separating $-\log f/12$, the canonical
$\log Z$ coefficient is therefore
\begin{equation}
 F_{1,\log Z}^{\mathrm{can}}
 =F_1^{\mathrm{GM}}+\zeta'(-1)
                    +\frac12\log\pi-\frac16\log2\,.
 \label{flat:app-GM-conversion}
\end{equation}
The algebraic strong-coupling part of its Eq.~(3.55) is
\begin{equation}
 F_1^{\mathrm{GM}}
 =\frac{\pi\sqrt{2L}}4-\frac14\log(2L)
                  -\frac23\log2-\frac5{12}\log\pi\,,
 \qquad L=\lambda+\frac18 \,.
 \label{flat:app-GM-strong}
\end{equation}
Using \eqref{flat:app-GM-conversion} and changing to
$-\log Z$ gives exactly
\eqref{flat:IIA-ADHM-F01}. This fixes the finite match
from the microscopic measure, independently of the
proposed localized determinant.

\section{ABJM asymptotics and fixed-curve integrals}
\label{flat:IIA-appendix}

\subsection{The scalar constant-map expansion}
\label{flat:IIA-scalar}

The scalar expansion \eqref{flat:ABJM-large} follows from
the normalized Bose integral \eqref{eq:constant-map}
of \cite{Hatsuda:2014vsa}. Changing its integration
variable to $u=kx$ and using
\begin{equation*}
 \log(1-\mathrm e^{-2u/k})
   =\log(2u/k)-u/k
          +\log\frac{\sinh(u/k)}{u/k}
\end{equation*}
cancels its explicit $k^{-1}$ term and gives
\begin{align}
 A_{\mathrm{ABJM}}(k)
 ={}&-\frac{\zeta(3)}{8\pi^2}k^2-\frac16\log k
  +\frac{\log2+1-\gamma_{\mathrm E}}6
  +\frac{\zeta'(2)}{\pi^2}\notag\\
 &+\frac1{\pi^2}\int_0^\infty
   \frac{u}{\mathrm e^u-1}
           \log\frac{\sinh(u/k)}{u/k}\,\mathrm du \,.
 \label{flat:app-ABJM-Bose}
\end{align}
Here $\gamma_{\mathrm E}$ is Euler's constant.
Differentiating the zeta functional equation at
$-1$ converts the finite term in the first line to
$2\zeta'(-1)+\log(4\pi)/6$.
The series
\begin{equation*}
 \log\frac{\sinh z}{z}
  =\sum_{m\ge1}
       \frac{2^{2m-1}B_{2m}}{m(2m)!}z^{2m}
\end{equation*}
and the Bose moments
$\int_0^\infty u^{2m+1}/(\mathrm e^u-1)\,\mathrm du
=\Gamma(2m+2)\zeta(2m+2)$
give
\begin{equation}
 \alpha_{m+1}
 =\frac{2^{2m-1}(2m+1)B_{2m}\zeta(2m+2)}{m\pi^2}
 =-\frac{2^{2m}\zeta(2m)B_{2m+2}}{m(m+1)}\,.
 \label{flat:app-ABJM-Bernoulli}
\end{equation}
The second equality is Euler's even-zeta identity.
At any fixed order, split the integral at $u=\delta k$,
with $0<\delta<\pi$. The Taylor remainder is uniformly
bounded on the first interval, while the Bose factor
makes the second exponentially small. This establishes
the asymptotic expansion. The first
three inverse-order coefficients are
$\pi^2/90,-2\pi^4/2835,8\pi^6/42525$.

\subsection{Localization on the exceptional curve}
\label{flat:IIA-fixedcurves}

The coincident-source result \eqref{flat:IIA-ABJM-fixedcurve}
and its finite refinements follow by applying
\eqref{iia:fixedcurve} to the ABJM exceptional curve.
Suppose $d_1=d_2=a_+$, and put
\begin{equation}
 A=\frac Q2(a_++d_3)\,,\qquad
 B=\frac Q2(a_++d_4)\,,\qquad A+B=Q\,.
 \label{flat:app-curve-normal-weights}
\end{equation}
For the positive exceptional curve let
$H=c_1(\mathcal O_{\mathbb P^1}(1))$, so
$H^2=0$ and $\int_{\mathbb P^1}H=1$.
The tangent roots, the primitive RR class and the
normal Euler class restrict to
\begin{equation}
 (2H,-H-A,-H-B)\,,\qquad
 \varrho_+=a_++\frac{2H}{Q}\,,\qquad
 e_T(N_{\mathbb P^1/Y_+})=(H+A)(H+B)\,.
 \label{flat:app-curve-roots}
\end{equation}
The pairwise sums of the tangent roots are
$H-A,H-B,-2H-Q$. Dividing their product by the
normal Euler class yields
\begin{equation}
 \frac{c_3^T(\Lambda^2TY_+)}
          {e_T(N_{\mathbb P^1/Y_+})}
 =-Q+\left(\frac{2Q^2}{AB}-2\right)H
                  \pmod{H^2}\,.
 \label{flat:app-curve-class}
\end{equation}
Since $H^2=0$, the RR insertion is
$\varrho_+^{2-2g}
=a_+^{2-2g}\bigl(1-2(2g-2)H/(Qa_+)\bigr)$.
The coefficient of $H$ in its product with
\eqref{flat:app-curve-class} is
\eqref{flat:IIA-ABJM-fixedcurve}.
This derivation explains the RR derivative term
that accompanies coalescing poles in the character.

The entire finite refinement grading has a particularly
compact form when both pairs coincide,
$d_1=d_2=a_+$, $d_3=d_4=a_-$,
$a_++a_-=1$. Let $E_{r,n}$ be the external Bernoulli coefficients
of \eqref{iia:external}, and define
\begin{equation}
 \begin{aligned}
 \overline r_\ell&=\frac1{4^\ell(2\ell+1)!}\,,
 \qquad
 \overline j_g=\frac{B_{2g}}{4^g(2g)!}\,,\\
 S_{g,n}^{(0)}&=\sum_{\ell=0}^n
              \overline r_\ell E_{g-\ell,n-\ell}\,,\\
 S_{g,n}^{(1)}&=\sum_{\ell=1}^n(2-2\ell)\overline r_\ell
                              E_{g-\ell,n-\ell}\,.
 \end{aligned}
 \label{flat:app-pair-data}
\end{equation}
Writing $\delta_{n,g-1}$ for the Kronecker delta,
fixed-curve integration gives the finite expression
\begin{equation}
 \boxed{\begin{aligned}
 \mathcal I^{\mathrm{ABJM}}_{g,n}
 =\sum_{\epsilon=\pm}a_\epsilon^{2-2g}
 \bigg[&
 6S_{g,n}^{(0)}-2S_{g,n}^{(1)}
              +(32g-16)\delta_{n,g-1}\overline j_g\\
 &+\frac{2(2g-2)}{a_\epsilon}
        \bigl(S_{g,n}^{(0)}
                    -4\delta_{n,g-1}\overline j_g\bigr)
 \bigg]\,,
 \qquad 0\le n\le g \,.
 \end{aligned}}
 \label{flat:app-pair-refinement}
\end{equation}
All source dependence and every finite summation range
are explicit.

To establish \eqref{flat:app-pair-refinement}, set
$\varepsilon=2H/Q$. The normalized tangent roots on
either curve become
$\boldsymbol x(\varepsilon)
=(-\varepsilon,(1+\varepsilon)/2,(1+\varepsilon)/2)$.
The functions $R(y;\boldsymbol x)$ and
$J(y;\boldsymbol x)$ in \eqref{iia:generators}
reduce at $\varepsilon=0$ to
\begin{equation}
 R(y)=\frac{\sinh(y/2)}{y/2}\,,\qquad
 J(y)=\frac y4\coth\frac y4 \,.
 \label{flat:app-pair-generators}
\end{equation}
Differentiating their defining products at fixed $y$
gives
\begin{equation}
 \dot R=3R-\cosh(y/2)-2\,,\qquad
 \dot J=2J-2J^2=2yJ'-\frac{y^2}{8}\,.
 \label{flat:app-pair-derivatives}
\end{equation}
Here a dot denotes $\partial_\varepsilon|_0$, and
a prime denotes $\partial_y$. Thus
$\dot R_\ell=(2-2\ell)\overline r_\ell$ for
$\ell\ge1$, $\dot R_0=0$, and
$\dot J_g=4g\,\overline j_g$ for $g\ge2$.
Inserting these coefficients in
$\mathscr P_{g,n}/e_T(N_{\mathbb P^1/Y})$, using \eqref{iia:Pclass}, gives
\begin{align}
 Q\bigl[-S_{g,n}^{(0)}
                    +4\delta_{n,g-1}\overline j_g\bigr]
 +H\bigl[
 6S_{g,n}^{(0)}-2S_{g,n}^{(1)}
              +(32g-16)\delta_{n,g-1}\overline j_g\bigr]\,.
 \label{flat:app-pair-insertion}
\end{align}
Finally multiply by
$\varrho^{2-2g}=a_\epsilon^{2-2g}
 \bigl(1-2(2g-2)H/(Qa_\epsilon)\bigr)$
and integrate. The negative-chamber overall sign of
$\varrho$ drops out because $2-2g$ is even.
The result is \eqref{flat:app-pair-refinement}, whose
$n=0$ component gives \eqref{flat:IIA-ABJM-pairs}
with the universal Bernoulli normalization
\eqref{iia:kappa}.

\section{Quadric geometry and determinant evaluations}
\label{v52:det-appendix}

\subsection{The global partial resolution and its residual nodes}
\label{v52:geometry-appendix}

We justify the partial resolution used in the Model-II curvature
formula \eqref{v52:CB-II}, including its crepancy and the
obstruction to a projective smooth crepant resolution of the
residual nodes.

The construction \eqref{v52:ALE-monomials} restricts the
crepant minimal resolution of $UV=T^f$, times
$\mathbb C^3_{z_0,A_2,B_2}$, to the Cartier divisor
$T+z_0^2+A_2B_2=0$.
On each ambient exceptional divisor the equation restricts
to the nonzero function $z_0^2+A_2B_2$. The total transform
therefore equals the strict transform, and
adjunction proves crepancy of the induced projective fourfold map.
The quadratic form in \eqref{v52:residual-chart} is nondegenerate,
giving one ordinary double point at each of the $f$ distinct
chart origins above the vertex of $S$. Over the smooth locus
of $S$, the exceptional fibers are the $A_{f-1}$ chains.

The curvature calculation uses the intrinsic virtual tangent
class of \eqref{v52:residual-chart}, subtracting its equation
line of weight $2u$ from the ambient tangent class.
The normal weights $p_j,q_j$ in \eqref{v52:chart-weights}
then give \eqref{v52:chart-chern}.
Pulling back the coarse virtual tangent class would instead
retain the weights $f\epsilon_\pm$ of $U,V$ and the equation
weight $2fu$. The two classes agree on the determinant line
and differ in their higher Chern classes for $f>1$.

Each node has coordinate ring
\begin{equation}
 R=\mathbb C[x_1,x_2,x_3,x_4,x_5]/
            (x_1x_2+x_3x_4+x_5^2)\,.
 \label{v52:node-ring}
\end{equation}
As an isolated four-dimensional complete intersection, its
local ring at the vertex is factorial
\cite[Expos\'e~XI, Corollary~3.14]{Grothendieck:SGA2}.
Blowing up the vertex resolves the node with exceptional
quadric $E\simeq Q^3$. The ambient discrepancy is four and
the equation has multiplicity two, so adjunction gives
\begin{equation}
 K_{\widetilde X}=\pi^*K_X+2E \,.
 \label{v52:node-discrepancy}
\end{equation}
Thus the node is terminal. A crepant resolution would be
small, with no exceptional divisors. A relatively ample
divisor on a projective
small resolution would be the pullback of its Cartier
pushforward to the locally factorial target, giving degree zero on
contracted curves. This excludes a projective smooth crepant
resolution of these nodes.

A smoothing at a fixed nonzero parameter breaks the Reeb
scaling and does not provide the equivariant resolution used
in the sphere calculation.

\subsection{Finite Barnes sums and the round-sphere spectrum}
\label{v52:Barnes-appendix}

We spell out the finite projection underlying
\eqref{v52:sine-invariant}.  With the periods of
\eqref{v52:sine-periods}, define
\begin{equation}
 \mathfrak G_{\boldsymbol\gamma}(z,\rho)
 =\sum_{\substack{0\leq v_i<L_i\\
          \sum_i\gamma_iv_i+\rho\equiv0\ ({\rm mod}\ \kappa)}}
    G_6\!\left(z+\sum_i v_ih_i\,\middle|\,
                              \boldsymbol\Omega_\kappa\right)\,,
 \label{v52:filtered-Barnes}
\end{equation}
where $G_r$ has the normalization \eqref{eq:Barnes}.
The signed atoms $(\varepsilon,z,\rho)$ of the numerator
in \eqref{v52:invariant-character} are
\begin{align}
 \mathcal E={}&
 \{(1,Q-b,0),(-1,Q+b,0),
   (1,Q-b^{-1},0),(-1,Q+b^{-1},0),\notag\\
 &\quad(1,Q+a,0),(-1,Q-a,0),
   (1,Q-2a,0),(-1,Q+2a,0)\}\notag\\
 &\ \sqcup\bigsqcup_{i=1}^4
        \{(1,Q+h_i,\gamma_i),(-1,Q-h_i,-\gamma_i)\}\,.
 \label{v52:signed-atoms}
\end{align}
Expanding the denominators and performing the finite group
average gives
\begin{equation}
 \cA^{\mathrm{inv}}_{\kappa,\boldsymbol\gamma}
 =\sum_{\nu=0}^{1}
    \sum_{(\varepsilon,z,\rho)\in\mathcal E}
           \varepsilon\,
             \mathfrak G_{\boldsymbol\gamma}(z+\nu a,\rho)\,.
 \label{v52:finite-Barnes}
\end{equation}
The two values of $\nu$ come from $1+x_0$.
All arguments in \eqref{v52:finite-Barnes} are positive
in \eqref{v52:chamber}.  The reflected pairing
\eqref{v52:residue-involution} gives exactly the
sixth-order sine formula.  Similarly,
\begin{equation}
\begin{aligned}
\cA_{\mathrm{loc}}
={}& G_4(a\mid b,b^{-1},h_3,h_4)
    +G_4(2a\mid b,b^{-1},h_3,h_4)\\
 &-G_4(3a\mid b,b^{-1},h_3,h_4)
  -G_4(4a\mid b,b^{-1},h_3,h_4).
\end{aligned}
 \label{v52:local-Barnes}
\end{equation}
gives \eqref{v52:sine-local}.  The subtraction is
performed within the same Barnes prescription, so no
independent scale or additive normalization is introduced
between the bulk and supported sectors.

At $b=1$, $r_1=r_2=0$, put $x=\e^{-t/3}$ and
$L=\operatorname{lcm}(6,2\kappa)$.
The full rational character has poles at roots of unity
of order at most three.  At $x=1$, the Calabi--Yau
weight sum removes the linear numerator term and leaves
the cubic zero.  At the possible higher-order poles
$x=-1$ and the primitive cube roots, the numerator
also vanishes. At $x=\pm\ii$ in an even-order free
quotient, the factor $1+x^2$ removes one denominator
zero.  All other poles have at most three vanishing
factors.  The supported character satisfies the same
bound.  Since the full character vanishes at both zero
and infinity, it has the finite representation
\begin{equation}
 (1-x^L)^3H(x)=\sum_{\mathsf{N}=1}^{3L-1}P_{\mathsf{N}} x^{\mathsf{N}} \,.
 \label{v52:round-polynomial}
\end{equation}
Set $P_{\mathsf{N}}=0$ outside this interval.  For
$1\leq r\leq L$, put $\vartheta_r=r/L$.
The expansion $(1-x^L)^{-3}=\sum_{\ell\geq0}\binom{\ell+2}{2}x^{\ell L}$
shows that only $P_r$, $P_{r+L}$, and $P_{r+2L}$ can contribute
to the coefficient of $x^{r+nL}$ in $H(x)$. Define
$\beta_{j,r}$ by the quadratic polynomial
\begin{equation}
 \sum_{m=0}^2P_{r+mL}
 \frac{(X-\vartheta_r-m+1)(X-\vartheta_r-m+2)}2
       =\sum_{j=0}^2\beta_{j,r}X^j \,.
 \label{v52:round-coefficients}
\end{equation}
The coefficient of $x^{r+nL}$ is then
$\sum_j\beta_{j,r}(n+\vartheta_r)^j$.
The binomial factors in \eqref{v52:round-coefficients}
vanish for the initially absent occupations, so this
formula also covers the beginning of each sequence.
The Mellin spectrum is therefore
\begin{equation}
 \zeta_H(s)=(L/3)^{-s}
       \sum_{r=1}^{L}\sum_{j=0}^{2}
             \beta_{j,r}\zeta(s-j,\vartheta_r)\,.
 \label{v52:round-Hurwitz}
\end{equation}
Here $\zeta(s,z)$ denotes the Hurwitz function,
defined by $\sum_{n\ge0}(n+z)^{-s}$ for
$\Re s>1$, $z>0$, and continued meromorphically.

The identity $H(1/x)=-H(x)$ gives
$P_{3L-\mathsf{N}}=P_{\mathsf{N}}$ in \eqref{v52:round-polynomial}.
For $1\leq r<L$, the replacements $r\mapsto L-r$ and
$m\mapsto 2-m$ preserve $P_{r+mL}$ and replace the quadratic
factor in \eqref{v52:round-coefficients} by its value at $-X$.
Thus $\beta_{j,L-r}=(-1)^j\beta_{j,r}$.
For $r=L$, the identities $P_L=P_{2L}$ and $P_{3L}=0$ reduce
the polynomial to $P_LX^2$, so $\beta_{0,L}=\beta_{1,L}=0$.
The odd small-$t$ expansion gives $\zeta_H(0)=0$ by
\eqref{eq:heat-expansion}.
For $0<x<1$, the reflection formulas needed at
the derivative are
\begin{align}
 \zeta'(-2,x)+\zeta'(-2,1-x)
 &=-\frac{\Re\operatorname{Li}_3(\e^{2\pi\ii x})}{2\pi^2}\,,
 \notag\\
 \zeta'(-1,x)-\zeta'(-1,1-x)
 &=\frac{\operatorname{Cl}_2(2\pi x)}{2\pi}\,,\notag\\
 \zeta'(0,x)+\zeta'(0,1-x)&=-\log(2\sin\pi x)\,.
 \label{v52:Hurwitz-reflection}
\end{align}
The first two identities follow by differentiating the Fourier
representation of the Hurwitz zeta function
\cite[Eq.~(25.11.9)]{NIST:DLMF}.
The third follows from
$\zeta'(0,x)=\log\Gamma(x)-\tfrac12\log(2\pi)$
and Euler's gamma reflection formula
\cite[Eqs.~(25.11.18) and (5.5.3)]{NIST:DLMF}.
We use
$\operatorname{Li}_3(z)=\sum_{n\ge1}z^n/n^3$
on $|z|\leq1$, including its convergent boundary
values.  Pairing the residues gives the finite result
\begin{align}
 \cA(1,\kappa;\boldsymbol0)
 ={}&-\frac1{4\pi^2}\sum_{r=1}^{L}
       \beta_{2,r}\Re\operatorname{Li}_3(\e^{2\pi\ii r/L})
 \notag\\
 &+\frac1{4\pi}\sum_{r=1}^{L-1}
       \beta_{1,r}\operatorname{Cl}_2(2\pi r/L)
 -\frac12\sum_{r=1}^{L-1}
       \beta_{0,r}\log(2\sin(\pi r/L))\,.
 \label{v52:round-polylogs}
\end{align}
There is no endpoint logarithm, and the trilogarithm endpoint
is $\zeta(3)$.

At unit quotient order, specializing
\eqref{v52:full-characters} gives
\begin{equation}
 H(x)=
 \frac{x^2(1+x^2)(1+4x+3x^2+4x^3+x^4)}
 {(1-x^2)^3(1+x+x^2)^2}\,.
 \label{v52:unit-rational}
\end{equation}
Its multiplicity at exponent $\mathsf{N}\equiv r\pmod6$ is
$a_r\mathsf{N}^2+b_r\mathsf{N}+c_r$, with
\begin{equation}
 \begin{array}{c|rrrrrr}
 r&1&2&3&4&5&6\\ \hline
\rule{0pt}{2.8ex}
 a_r&5/9&-7/36&5/9&-7/36&5/9&-7/36\\
 b_r&2/9&-2/9&0&2/9&-2/9&0\\
 c_r&-7/9&20/9&-3&20/9&-7/9&0
 \end{array}
 \label{v52:unit-multiplicities}
\end{equation}
These sequences follow by multiplying
\eqref{v52:unit-rational} by $(1-x^6)^3$ and using
\eqref{v52:round-coefficients}.
The quadratic residues give
$-22\zeta'(-2)/9=11\zeta(3)/(18\pi^2)$.
The linear residues give
\begin{equation*}
 \frac2{3\pi}
 \big[\operatorname{Cl}_2(\pi/3)
                   -\operatorname{Cl}_2(2\pi/3)\big]
       =\frac{2\operatorname{Cl}_2(\pi/3)}{9\pi}\,,
\end{equation*}
and gamma reflection in the constant residues gives
$3\log2/2-10\log3/9$.
This proves \eqref{v52:round-unit}.
The same calculation for
\begin{equation}
 H_{\mathrm{loc}}(x)=
       \frac{x^2+x^4-x^6-x^8}{(1-x^3)^2(1-x^2)^2}
 \label{v52:round-local-character}
\end{equation}
has
$\beta_{2,r}=4$,
$\beta_{1,r}=(2/3,-2/3,0,2/3,-2/3,0)$, and
$\beta_{0,r}=(-2/9,7/9,-1,7/9,-2/9,0)$.
It yields \eqref{v52:round-local}.

\subsection{Uniform round-sphere constants}
\label{v52:uniform-round}

At $b=1$ and $r_1=r_2=0$, the complete characters admit
a decomposition into ABJM characters and a double-sine
contribution. The number of terms is independent of the
quotient order. With $A(q)$ normalized by
\eqref{eq:constant-map} and $S_2$ by
\eqref{eq:multiple-sine}, the constants are
\begin{align}
 \cA_{\mathrm I}(1,k;\boldsymbol0)
 ={}&\frac12A(4k)-\frac12A(2k)
       -A\!\left(\frac{4k}{3}\right)-A(k)\notag\\
 &+\frac{k}{2}\left[
        2A\!\left(\frac3k\right)
         -A\!\left(\frac2k\right)
         -A\!\left(\frac4k\right)\right]
       +2\log S_2(1\mid4,2k)-\frac12\log2\,,
 \label{v52:uniform-I}\\
 \cA_{\mathrm{II}}(1,f;\boldsymbol0)
 ={}&\frac12A(4f)-\frac32A(2f)
       -\frac12A\!\left(\frac{4f}{3}\right)
       +f^2\cA_{\mathrm{loc}}(1;\boldsymbol0)\notag\\
 &+2\log S_2(1\mid3,2f)-\frac12\log3\,.
 \label{v52:uniform-II}
\end{align}
These expressions hold for all positive integers $k,f$ in
the reference sector of Section~\ref{v52:section}.
The supported constant is \eqref{v52:round-local}, and
Model~II uses the enhanced character in
\eqref{v52:full-characters}.

To evaluate the projection directly, set $x=\e^{-t/3}$,
$u=x^2$.
For $\omega^\kappa=1$, write
$\sigma_\omega=\omega+\omega^{-1}$ and
$G_\omega(u)=(1-\sigma_\omega u+u^2)^{-1}$.
The average $\langle X_\omega\rangle_\kappa
=\kappa^{-1}\sum_{\omega^\kappa=1}X_\omega$ gives
\begin{equation}
 U_\kappa(u):=\langle G_\omega(u)\rangle_\kappa
       =\frac{1+u^\kappa}{(1-u^2)(1-u^\kappa)}\,.
 \label{v52:uniform-Molien}
\end{equation}
Indeed, the two geometric series in $G_\omega$ leave
occupations whose difference is divisible by $\kappa$.
Differentiating with respect to $u$ and using
$(1-\sigma_\omega u+u^2)G_\omega=1$ then yields
\begin{align}
 \langle G_\omega^2\rangle_\kappa
 =\frac{U_\kappa+uU_\kappa'}{1-u^2}\,,\qquad
 \langle\sigma_\omega G_\omega^2\rangle_\kappa
 =U_\kappa'+2u\langle G_\omega^2\rangle_\kappa\,,\qquad
 \langle\sigma_\omega G_\omega\rangle_\kappa
 =\frac{(1+u^2)U_\kappa-1}{u}\,.
 \label{v52:uniform-averages}
\end{align}
These are all the averages needed for the charged
numerators and denominators in
\eqref{v52:invariant-character}.

Introduce the kernels
\begin{align}
 \mathscr B_{a,d}(x)
 &=\frac{2x^a}{(1-x^a)^2}\frac{1+x^d}{1-x^d}\,,
 &&a,d>0\,,\notag\\
 \mathscr R_{p,\kappa}(x)
 &=-\frac{(x-x^{p-1})(1+x^{2\kappa})}
             {(1-x^p)(1-x^{2\kappa})}\,,
 &&p=3,4\,.
 \label{v52:uniform-kernels}
\end{align}
Substitution of \eqref{v52:uniform-averages} into the
projected characters, followed by the completion
\eqref{v52:full-characters}, gives the exact identities
\begin{align}
 H_{\mathrm I,k}
 ={}&\frac12\mathscr B_{1,2k}
       -\frac12\mathscr B_{2,2k}
       -\mathscr B_{3,2k}-\mathscr B_{4,2k}\notag\\
 &+\frac{k}{2}\bigl(
       2\mathscr B_{2k,3}-\mathscr B_{2k,2}
                         -\mathscr B_{2k,4}\bigr)
       +\mathscr R_{4,k}\,,\notag\\
 H_{\mathrm{II},f}
 ={}&\frac12\mathscr B_{1,2f}
       -\frac32\mathscr B_{2,2f}
       -\frac12\mathscr B_{3,2f}
       +\mathscr R_{3,f}+f^2H_{\mathrm{loc}}\,.
 \label{v52:uniform-characters}
\end{align}
The invariant character determines the total multiplicity in the last
term through the identity
\begin{equation}
 H^{\mathrm{inv}}_{f,(1,-1,0,0)}
 =\frac{x^3(2x^2+x+2)}{(1-x^2)^2(1+x+x^2)^2}
       \frac{1+x^{2f}}{1-x^{2f}}+H_{\mathrm{loc}}\,.
 \label{v52:uniform-neutral}
\end{equation}
It contains one supported copy, to which the adjoint
completion adds $f^2-1$. The supported character itself
has the decomposition
\begin{equation}
 H_{\mathrm{loc}}
 =\frac{x^2(1+x^2)^2}{(1-x^2)(1-x^3)^2}
 =\frac12\mathscr B_{3,1}+\frac14\mathscr B_{1,1}
       -\mathscr B_{1,2}+\frac34\mathscr B_{1,3}\,.
 \label{v52:uniform-local-character}
\end{equation}

Each kernel in \eqref{v52:uniform-kernels} is odd under
$t\mapsto-t$ and decays at positive infinity. Its constant
heat coefficient vanishes, so $\zeta_H(0)=0$ and the
positive rescalings in \eqref{geom:scale-invariance}
leave the determinant unchanged. Under $s=at/3$,
$\mathscr B_{a,d}$ becomes the normalized ABJM character
\eqref{flat:constant-map-character} with parameter $2d/a$.
Thus
\begin{equation}
 \mathscr D[\mathscr B_{a,d}]=A(2d/a)\,.
 \label{v52:uniform-ABJM}
\end{equation}
In particular, \eqref{v52:uniform-local-character} gives
\begin{equation}
 \cA_{\mathrm{loc}}(1;\boldsymbol0)
 =\frac12A\!\left(\frac23\right)+\frac14A(2)
                         -A(4)+\frac34A(6)\,,
 \label{v52:uniform-local}
\end{equation}
which equals the Clausen evaluation \eqref{v52:round-local}.

For the residual kernel, the four numerator shifts are
$1,p-1,1+2\kappa,p-1+2\kappa$, with periods $(p,2\kappa)$.
Writing $G_2(z)=G_2(z\mid p,2\kappa)$, its continued Mellin
derivative is
\begin{align}
 \mathscr D[\mathscr R_{p,\kappa}]
 &=G_2(p-1)-G_2(1)
      +G_2(p-1+2\kappa)-G_2(1+2\kappa)\notag\\
 &=\log\frac{S_2(1\mid p,2\kappa)}{S_2(p-1\mid p,2\kappa)}\,.
 \label{v52:uniform-residual-ratio}
\end{align}
The common factor $1/3$ in the physical periods introduces
no logarithm because the combined residual has
$\zeta_{\mathscr R}(0)=0$.
The Barnes definition \eqref{eq:multiple-sine} also gives
\begin{equation}
 S_2(z\mid p,2\kappa)S_2(p+2\kappa-z\mid p,2\kappa)=1\,,
 \qquad
 S_2(z+2\kappa\mid p,2\kappa)
       =\frac{S_2(z\mid p,2\kappa)}{2\sin(\pi z/p)}\,.
 \label{v52:uniform-sine-identities}
\end{equation}
Reflection of the denominator in
\eqref{v52:uniform-residual-ratio}, followed by the
period shift at $z=1$, therefore gives the ratio as a single
double-sine value
\begin{equation}
 \mathscr D[\mathscr R_{p,\kappa}]
 =2\log S_2(1\mid p,2\kappa)
       -\log\!\left(2\sin\frac\pi p\right)\,.
 \label{v52:uniform-residual}
\end{equation}
All shifts are positive, and the logarithms are the real
Barnes continuations. Applying
\eqref{v52:uniform-ABJM} and \eqref{v52:uniform-residual}
to \eqref{v52:uniform-characters} proves
\eqref{v52:uniform-I}--\eqref{v52:uniform-II} with their
absolute normalization.

These formulas evaluate the same complete characters as
the finite multiple-sine formulas
\eqref{v52:complete-A} and the Hurwitz reduction
\eqref{v52:round-Hurwitz}. At unit order, reflection and
the $p$-period shift give $S_2(1\mid p,2)=\sqrt2$.
The two characters then coincide, and the constants reduce
to \eqref{v52:round-unit}.

\section{The quadric spectral problem at \texorpdfstring{$b^2=2$}{b squared equals two}}
\label{v52:spectral-appendix}

\subsection{The finite-rank matrix integrals and the operator map}

We derive the normalized Fredholm representation
\eqref{v52:fredholm} from the matrix integrals with sources
\eqref{v52:source-dictionary}, retaining the neutral chiral
weights and measure factors that fix its absolute normalization.
The second double-sine pairing identity is
\begin{equation}
 s_b\!\left(\frac{\ii b}{2}+z\right)
 s_b\!\left(\frac{\ii b}{2}-z\right)
       =\frac1{2\cosh(\pi bz)}\,.
 \label{v52:paired-sine-b}
\end{equation}
At $b=\sqrt2$, $Q/6=1/(2b)$ and $Q/3=b/2$.
The first pairing in \eqref{v52:double-sine-special}
sets $s_b(\ii Q/6)^2=1/2$, and
continuation from $s_b(0)=1$ fixes the positive square
root.  If the original eigenvalues are
$\lambda_i=2bt_i$, the off-diagonal weights of an
undeformed adjoint give $(2\cosh t_{ij})^{-1}$, with
$t_{ij}=t_i-t_j$.  Multiplication by its vector
factor gives
\begin{equation}
 \frac{4\sinh(2t_{ij})\sinh t_{ij}}
           {2\cosh t_{ij}}=4\sinh^2t_{ij}\,.
 \label{v52:adjoint-vector}
\end{equation}

In Model I the two adjoints supply the neutral factor
$2^{-N}$.
The change $X_i=\lambda_i/b$,
$Y_i=\widetilde\lambda_i/b$ absorbs this factor and gives
\begin{equation*}
 2^{-N}\prod_i\frac{\rd\lambda_i\rd\widetilde\lambda_i}{(2\pi)^2}
       =\prod_i\frac{\rd X_i\rd Y_i}{(2\pi)^2}\,.
\end{equation*}
The Chern--Simons phase becomes that of level $2k$,
and the bifundamental pair with parameter $r_a$
becomes a shifted hyperbolic cosine.  The exact integral is
\begin{align}
 Z_{\mathrm I}(N)
 ={}&\frac1{(N!)^2}
 \int\prod_i\frac{\rd X_i\rd Y_i}{(2\pi)^2}
       \e^{\frac{\ii(2k)}{4\pi}\sum_i(X_i^2-Y_i^2)}
 \notag\\
 &\times
 \frac{\prod_{i<j}
          [2\sinh((X_i-X_j)/2)]^2
          [2\sinh((Y_i-Y_j)/2)]^2}
      {\prod_{a=1}^{2}\prod_{i,j}
          2\cosh((X_i-Y_j+\ii\pi r_a)/2)} \,.
 \label{v52:exact-I-integral}
\end{align}
Normalize the intermediate measure by $\rd X/(2\pi)$
and take $[X,p]=2\pi\ii$.  The Fourier identity
\begin{equation}
 \frac1{2\cosh((X-Y+\ii\pi r)/2)}
 =\int\frac{\rd p}{2\pi}\,
       \e^{\ii p(X-Y)/(2\pi)}
       \frac{\e^{-rp/2}}{2\cosh(p/2)}
 \label{v52:Fourier}
\end{equation}
fixes both source signs.  Write
$F_r(p)=\e^{-rp/2}/[2\cosh(p/2)]$.
Two applications of \eqref{fg:Cauchy}, followed by the
composition identity \eqref{fg:composition}, give,
up to cyclic reordering,
\begin{align}
 \rho_{\mathrm I}
 &=\e^{\ii\kappa_{\mathrm{sp}}X^2/(4\pi)}
          F_{r_1}(p)
   \e^{-\ii\kappa_{\mathrm{sp}}X^2/(4\pi)}
          F_{-r_2}(p)\notag\\
 &=F_{r_1}(p-\kappa_{\mathrm{sp}}X)F_{-r_2}(p)\,,
             \qquad \kappa_{\mathrm{sp}}=2k\,.
 \label{v52:I-operator}
\end{align}
The second source changes sign when the corresponding
edge is reversed.
With $\widehat x=\kappa_{\mathrm{sp}}X-p$,
$\widehat p=p$, the commutator is
$[\widehat x,\widehat p]=2\pi\ii\kappa_{\mathrm{sp}}$,
and \eqref{v52:I-operator} becomes
$U_{r_1}(\widehat x)U_{r_2}(\widehat p)$, where
$U_r(x)=\e^{rx/2}/[2\cosh(x/2)]$.
Its positive symmetric representative has kernel
\begin{equation}
 \frac{\sqrt{U_{r_1}(x)U_{r_1}(y)}}{2\pi\kappa_{\mathrm{sp}}}
 \frac1{2\cosh((x-y)/(2\kappa_{\mathrm{sp}})
                                      -\ii\pi r_2/2)}
 \label{v52:I-symmetric-kernel}
\end{equation}
with Lebesgue measure.
The unitary change $x=2\kappa_{\mathrm{sp}}t$ gives
\eqref{v52:spectral-kernel} with the opposite imaginary
sign.  Complex conjugation preserves the spectrum of
this Hermitian operator at real sources, and analytic
continuation gives the same Fredholm family.

For Model II, pair the $\Psi_1$ weight $(i,j)$
with the $\Psi_2$ weight $(j,i)$.
Their product is
$[2\cosh(t_{ij}+\ii\pi r_2/2)]^{-1}$.
The third adjoint gives \eqref{v52:adjoint-vector},
and each fundamental pair gives
$(2\cosh2t_i)^{-1}$.
The topological dictionary \eqref{v52:source-dictionary} produces
$\ii\zeta\lambda_i=2fr_1t_i$.
The neutral weights of $\Psi_1,\Psi_2$ give
$[2\cos(\pi r_2/2)]^{-N}$, while those of $\Psi_3$
give $2^{-N/2}$.
The latter cancel the $b^N$ from
$\rd\lambda_i/(2\pi)=b\,\rd t_i/\pi$.
The shifted Cauchy formula
\begin{align}
 \det_{i,j}\frac1{2\cosh(t_i-t_j+\ii\pi r_2/2)}
 ={}&[2\cos(\pi r_2/2)]^{-N}\notag\\
 &\times\prod_{i<j}
 \frac{\sinh^2t_{ij}}
      {\cosh(t_{ij}+\ii\pi r_2/2)
       \cosh(t_{ij}-\ii\pi r_2/2)}
 \label{v52:shifted-Cauchy}
\end{align}
then gives \eqref{v52:fredholm} with
$(\kappa_{\mathrm{sp}},\mathfrak q)=(2,f)$.
The finite-rank normalization is fixed before taking
any large-$\mu$ limit.

\subsection{Identification of the spectral coefficients}
\label{v52:spectral-coefficients}

The two normalized operators belong to the deformed
hyperbolic family of \cite{Nosaka:2015iiw}.
To fix the identification, start from the Fourier pair
$[\widehat t,\widehat p]=\ii$ of
\eqref{v52:spectral-kernel} and set
$X=2\kappa_{\mathrm{sp}}t$, $P=\pi p$.
Then $[\widehat X,\widehat P]=\ii\hbar$ with
$\hbar=2\pi\kappa_{\mathrm{sp}}$, and the potentials are
\begin{equation}
 U(X)=\mathfrak q\log\bigl(2\cosh(X/2)\bigr)
                         -\frac{\mathfrak q r_1X}{2}\,,\qquad
 T(P)=\log\bigl(2\cosh(P/2)\bigr)+\frac{r_2P}{2}\,.
 \label{v52:spectral-potentials}
\end{equation}
In the notation \eqref{app:ADHM-Nosaka-potentials}, the
dictionary is
$(q_{\mathrm N},p_{\mathrm N},k_{\mathrm N},
\xi_{\mathrm N},\eta_{\mathrm N})
=(\mathfrak q,1,\kappa_{\mathrm{sp}},\mathfrak q r_1,-r_2)$.
The sign of $\eta_{\mathrm N}$ follows from the imaginary
shift in the kernel. The phase-space measures obey
$\rd X\,\rd P/(2\pi\hbar)=\rd t\,\rd p/(2\pi)$.
With $D_V$ as in \eqref{v52:short-data}, substitution in
Eq.~(1.12) of \cite{Nosaka:2015iiw} gives
\begin{equation}
 \cC=\frac2{\pi^2\kappa_{\mathrm{sp}}\mathfrak qD_V}\,,\qquad
 \cB=\frac{\pi^2\cC}{3}
 -\frac{\mathfrak q}{6\kappa_{\mathrm{sp}}}
    \left[\frac1{\mathfrak q^2(1-r_1^2)}
                         +\frac1{1-r_2^2}\right]
 +\frac{\kappa_{\mathrm{sp}}\mathfrak q}{24}\,.
 \label{v52:spectral-CB}
\end{equation}
The pairs $(\kappa_{\mathrm{sp}},\mathfrak q)=(2k,1)$ and
$(2,f)$ give \eqref{v52:special-CB}.

The classical trace makes the phase-space normalization
explicit. With $\mathsf H_{\rm cl}=U+T$, the substitutions
$u=\e^X$, $v=\e^P$ in
$\int\rd X\,\rd P\,\e^{-s\mathsf H_{\rm cl}}/(2\pi\hbar)$
give the following product of two Euler beta integrals
\begin{equation}
 \mathcal Z_M^{\mathrm{cl}}(s)
 =\frac1{4\pi^2\kappa_{\mathrm{sp}}}
 \frac{\Gamma(\mathfrak qs(1+r_1)/2)
       \Gamma(\mathfrak qs(1-r_1)/2)}{\Gamma(\mathfrak qs)}
 \frac{\Gamma(s(1+r_2)/2)
       \Gamma(s(1-r_2)/2)}{\Gamma(s)}\,.
 \label{v52:classical-trace}
\end{equation}
Their Laurent expansion is
\begin{equation}
 \mathcal Z_M^{\mathrm{cl}}(s)
 =\frac{2\cC}{s^2}+z_0^{\mathrm{cl}}+O(s)\,,\qquad
 z_0^{\mathrm{cl}}
 =-\frac{\mathfrak q}{6\kappa_{\mathrm{sp}}}
  \left[\frac1{\mathfrak q^2(1-r_1^2)}
                         +\frac1{1-r_2^2}\right]\,.
 \label{v52:classical-Laurent}
\end{equation}
Equation~\eqref{fg:Laurent} supplies the
Sommerfeld term $\pi^2\cC/3$.
The Wigner calculation contributes
$\kappa_{\mathrm{sp}}\mathfrak q/24$ to the finite part.
Higher formal orders give no polynomial correction to the
state count \cite[Section~3]{Nosaka:2015iiw}.
This accounts for every term in \eqref{v52:spectral-CB}.
The coefficient of $s$ in the Laurent expansion of the exact
quantum trace receives further Wigner corrections, so the beta
integrals do not determine the complete $\cA$.

\subsection{Exact trace formulas}
\label{v52:trace-formulas}

The first two spectral traces provide exact finite-rank benchmarks
for the numerical Fredholm calculation. Evaluating the diagonal
trace of \eqref{v52:spectral-kernel} as a beta integral gives
\begin{equation}
 \Tr\rho_M=
 \frac{B(\mathfrak q(1+r_1)/2,\mathfrak q(1-r_1)/2)}
       {4\pi\kappa_{\mathrm{sp}}\cos(\pi r_2/2)} \,,
 \label{v52:first-trace}
\end{equation}
where $B(x,y)=\Gamma(x)\Gamma(y)/\Gamma(x+y)$.
Set $y=\e^{2\kappa_{\mathrm{sp}}t}$ in
$\int V_M(t)\rd t$ to obtain this formula \cite[Eq.~(5.12.3)]{NIST:DLMF}.
For the second trace, put
$\eta=\mathfrak q(1+r_1)$ and
$I_{\mathfrak q}(w)=\int_{\mathbb R}
 V_M(t)V_M(t-w)\rd t$, $w\ge0$.
The same substitution gives
\begin{align}
 I_{\mathfrak q}(w)
 &=\frac{\e^{-\kappa_{\mathrm{sp}}\eta w}}{2\kappa_{\mathrm{sp}}}
 \int_0^\infty
 \frac{y^{\eta-1}\rd y}
      {(1+y)^{\mathfrak q}
       (1+\e^{-2\kappa_{\mathrm{sp}}w}y)^{\mathfrak q}}
 \notag\\
 &=\frac{B(\eta,2\mathfrak q-\eta)}{2\kappa_{\mathrm{sp}}}
 \e^{-\kappa_{\mathrm{sp}}\eta w}
 {}_2F_1\!\left(\mathfrak q,\eta;2\mathfrak q;
                         1-\e^{-2\kappa_{\mathrm{sp}}w}\right)\,.
 \label{v52:convolution}
\end{align}
The second line follows from $y=v/(1-v)$ and the
Euler integral for the Gauss hypergeometric function
${}_2F_1$, normalized to one at zero argument
\cite[Eqs.~(15.6.1) and (15.1.2)]{NIST:DLMF}.
Its real branch is fixed by
$0<\eta<2\mathfrak q$ and
$0\le1-\e^{-2\kappa_{\mathrm{sp}}w}<1$.
Multiplying the translation factors gives
\begin{equation}
 \Tr\rho_M^2=\frac1{2\pi^2}\int_0^\infty
     \frac{I_{\mathfrak q}(w)}
          {\sinh^2w+\cos^2(\pi r_2/2)}\,\rd w \,.
 \label{v52:second-trace}
\end{equation}
This one-dimensional representation is independent of the
Fredholm quadrature.

For $f=2$, $r_1=r_2=0$, the convolution is
\begin{equation}
 I_2(w)=\frac{2w\cosh2w-\sinh2w}{8\sinh^32w}\,,
 \qquad I_2(0)=\frac1{24}\,.
 \label{v52:II-second-trace-convolution}
\end{equation}
With $y=\tanh w$, \eqref{v52:second-trace} becomes
\begin{equation*}
 \Tr\rho_{\mathrm{II}}^2
 =\frac1{64\pi^2}\int_0^1
   \frac{(1-y^2)^2}{y^3}
       \big[(1+y^2)\operatorname{arctanh}y-y\big]\rd y \,.
\end{equation*}
Expansion of $\operatorname{arctanh}y$
\cite[Eq.~(4.38.5)]{NIST:DLMF} removes
the apparent singularity at the origin.
The lowest term integrates to $8/15$, and the
remaining terms sum to
\begin{equation*}
 \sum_{n=1}^\infty\frac1{2n+1}
 \left[\frac1{2n-1}-\frac1{2n+1}
             -\frac1{2n+3}+\frac1{2n+5}\right]
      =\frac{22}{15}-\frac{\pi^2}{8}\,.
\end{equation*}
The nonsquared fractions telescope, while the squared
denominator uses the sum over odd reciprocal squares.
Consequently,
\begin{equation}
 \Tr\rho_{\mathrm{II}}=\frac1{8\pi}\,,\qquad
 \Tr\rho_{\mathrm{II}}^2=\frac1{32\pi^2}-\frac1{512}\,,\qquad
 Z_{\mathrm{II}}(2)=\frac1{1024}-\frac1{128\pi^2}\,.
 \label{v52:exact-Z2}
\end{equation}
For Model I at
$(\kappa_{\mathrm{sp}},\mathfrak q,r_1,r_2)
=(4,1,1/3,1/2)$, the same trace formulas give
\begin{equation}
 \Tr\rho_{\mathrm I}=\frac{\sqrt6}{24}\,,\qquad
 \Tr\rho_{\mathrm I}^2=\frac{9-4\sqrt3}{288}\,.
 \label{v52:I-exact-traces}
\end{equation}
The canonical combination
$Z_{\mathrm I}(2)=
\tfrac12[(\Tr\rho_{\mathrm I})^2-\Tr\rho_{\mathrm I}^2]$
is therefore $(-3+2\sqrt3)/288$, in agreement with
\cite[Eq.~(A.8)]{Nosaka:2015iiw}.

\subsection{Fredholm asymptotics and error control}
\label{v52:numerics}
\enlargethispage{\baselineskip}

For the independent large-rank comparisons with
\eqref{v52:special-CB} and \eqref{v52:special-A}, the grand
potential is evaluated as
$J_M(\mu)=\log\det(1+\e^\mu\rho_M)$.
Nystr\"om quadrature (Appendix~\ref{app:numerical-extraction})
uses $t_j=jh$, $|t_j|\leq L$, with weights $w_j=h$
for $\rd t$, giving $M_{ij}=h\rho_M(t_i,t_j)$.
Complex ball arithmetic controls the finite-matrix
determinant, with 50--80 working decimal digits.
To establish positivity of the continuous kernel, write
\begin{equation}
 \mathcal K_{r_2}(t)=\frac1{2\pi\cosh(t+\ii\pi r_2/2)}\,,
 \qquad
 \widehat{\mathcal K}_{r_2}(p)
 =\frac{\e^{-\pi r_2p/2}}{2\cosh(\pi p/2)}\,,
 \label{v52:positive-Fourier}
\end{equation}
and let $M_{\sqrt{V_M}}$ denote multiplication by $\sqrt{V_M}$,
with $\mathcal K_{r_2}$ also denoting its convolution operator. Then
$\rho_M=M_{\sqrt{V_M}}\mathcal K_{r_2}M_{\sqrt{V_M}}$.
The contour shift in the Fourier transform is valid
for $|r_2|<1$.  Moreover,
$\mathcal K_{r_2}^{1/2}M_{\sqrt{V_M}}$ is
Hilbert--Schmidt, with squared norm
$\mathcal K_{r_2}(0)\int V_M(t)\rd t<\infty$.
Thus $\rho_M$ is positive and trace class, and its
grand potential has a fixed real logarithm at positive
fugacity.

This positivity provides a continuous cutoff bound.
Decompose the operator over $[-L,L]$ and its
complement as
$\rho=\left(\begin{smallmatrix}\mathsf A&\mathsf B\\
\mathsf B^*&\mathsf D\end{smallmatrix}\right)$.
For $z=\e^\mu>0$, the Schur complement of
$1+z\mathsf A$ lies between $1$ and
$1+z\mathsf D$, because
$\mathsf D-\mathsf B^*(\mathsf A+z^{-1})^{-1}\mathsf B
\ge0$.  Monotonicity of the Fredholm determinant
and $\log(1+x)\le x$ give
\begin{align}
 0\le J_M(\mu)-J_{M,[-L,L]}(\mu)
 &\le z\Tr\mathsf D\notag\\
 &\le
 \frac{\e^\mu}{2\pi\cos(\pi r_2/2)}
 \sum_{\epsilon=\pm1}
 \frac{\e^{-\kappa_{\mathrm{sp}}\mathfrak q
                      (1+\epsilon r_1)L}}
      {\kappa_{\mathrm{sp}}\mathfrak q(1+\epsilon r_1)} \,.
 \label{v52:cutoff-bound}
\end{align}
Mesh convergence and arithmetic precision are varied
separately from this spatial bound.  Increasing the
$\mu$ window then assesses the remaining asymptotic
bias.

Table~\ref{v52:fit-table} records the largest retained
windows of freely fitted
$\cC\mu^3/3+\cB\mu+\cA$.
The three-point fits are assessed by changes of
window and by comparison with the analytic coefficients.
For the distinguishing point
$(f,r_1,r_2)=(2,1/5,1/3)$, at $\mu=40$
the change from $h=0.05$ to $0.04$, with
$L=30$, is $4.18\times10^{-28}$, while
\eqref{v52:cutoff-bound} gives
$2.75\times10^{-26}$.
With the independently derived $\cC,\cB$ fixed,
the residual
$J-\cC\mu^3/3-\cB\mu-\cA$ is
$1.02\times10^{-11}$ at this endpoint.
The separation from the two alternative constants in
\eqref{v52:discriminating-constants} is much larger
than the integration and asymptotic effects.

\begin{table}[!ht]
 \centering\small
 \renewcommand{\arraystretch}{1.25}
 \begin{tabular}{@{}lcrrr@{}}
 \toprule
 Model and $(\kappa,r_1,r_2)$& $\mu$ window&
 $|\delta\cC|$&$|\delta\cB|$&$|\delta\cA|$\\
 \midrule
 II $(1,0,0)$&$24,28,32$&
 $3.8\,10^{-22}$&$3.4\,10^{-19}$&$6.8\,10^{-18}$\\
 II $(2,1/5,0)$&$36,40,44$&
 $6.9\,10^{-16}$&$1.3\,10^{-12}$&$3.5\,10^{-11}$\\
 I $(2,1/10,-1/5)$&$28,32,36$&
 $1.5\,10^{-13}$&$1.7\,10^{-10}$&$3.9\,10^{-9}$\\
 II $(2,1/5,1/3)$&$32,36,40$&
 $1.1\,10^{-12}$&$1.7\,10^{-9}$&$4.2\,10^{-8}$\\
 II $(3,-1/6,0)$&$40,44,48$&
 $9.7\,10^{-13}$&$2.1\,10^{-9}$&$6.5\,10^{-8}$\\
 \bottomrule
 \end{tabular}
 \caption{Differences between free three-parameter fits
 of the microscopic grand potentials and
 \eqref{v52:special-CB}, \eqref{v52:special-A}.
 All entries have $b^2=2$, with $\kappa=k$ for
 Model I and $\kappa=f$ for Model II.
 The entries measure finite-window deviations,
 rather than statistical or certified limiting errors.}
 \label{v52:fit-table}
\end{table}

At the additional point $f=2$,
$(r_1,r_2)=(1/7,1/4)$, the three constants are
\begin{equation}
 \begin{aligned}
 \cA_{\rm enh}&=-0.3002883505354322\ldots\,,\\
 \cA_{\rm res}&=-0.2451155504950493\ldots\,,\\
 \cA_{\rm inv}&=-0.2175291504748578\ldots\,.
 \end{aligned}
 \label{v52:additional-constants}
\end{equation}
Fixing $\cC,\cB$ to \eqref{v52:special-CB},
the differences from the enhanced value at
$\mu=16,20,24$ are
$1.21\times10^{-5}$, $7.28\times10^{-7}$,
and $4.40\times10^{-8}$.
At the last point, meshes $h=0.10,0.08$ with
$L=20$ differ by $1.85\times10^{-16}$, and
the continuous cutoff bound is
$2.21\times10^{-21}$.
A free three-parameter fit on this shorter window
shifts $\cA$ by $1.22\times10^{-4}$, exhibiting
the finite-$\mu$ bias that remains when the
integration is already accurate.

\FloatBarrier
\section{Explicit genus formulas for the quadric reductions}
\label{v52:IIA-appendix}

\subsection{All refinement degrees on the fixed exceptional curve}
\label{v52:IIA-curve-appendix}

The characteristic insertion $\mathscr P_{g,n}$
in \eqref{iia:Pclass} is regular when an isolated
tangent weight vanishes.  It can therefore be
integrated directly on the curve with roots
\eqref{v52:IIA-curve-roots}.  This gives an explicit
finite formula at $r_1=r_2=r$, where the isolated
terms in \eqref{v52:IIA-free-grades} are singular.

We give its coefficients without taking derivatives
of a heat character.  Define
\begin{equation}
 \mathfrak s_j=\frac1{2^{2j}(2j+1)!}\,,\qquad
 \mathfrak d_j=\frac{B_{2j}(1/2)}{(2j)!}\,,
 \qquad j\ge0 \,.
 \label{v52:IIA-curve-series}
\end{equation}
They are the coefficients of
$S(y)=\sinh(y/2)/(y/2)$ and $S(y)^{-1}$,
respectively.
For nonnegative indices set
\begin{align}
 W_{\boldsymbol a,\boldsymbol b}
 &=
 \mathfrak s_{a_1}\mathfrak s_{a_2}\mathfrak s_{a_3}
 \mathfrak d_{b_2}\mathfrak d_{b_3}
 (2/3)^{2(a_2+b_3)}(1/3)^{2(a_3+b_2)}\,,\notag\\
 Z_{a,\boldsymbol b}
 &=\mathfrak s_a\mathfrak d_{b_2}\mathfrak d_{b_3}
             (1/3)^{2b_2}(2/3)^{2b_3}\,.
 \label{v52:IIA-curve-weights}
\end{align}
The two coefficients of the finite $R_\ell,J_\ell$
polynomials in \eqref{iia:finiteRJ} along
\begin{equation}
 \boldsymbol x(H)=
 (0,1/3,2/3)+\frac Ha(-2/3,0,2/3)
 \label{v52:IIA-curve-normalized-path}
\end{equation}
are
\begin{align}
 R_\ell^{[0]}
 &=\sum_{\substack{a_1+a_2+a_3+b_2+b_3=\ell\\
                   a_i,b_i\ge0}}W_{\boldsymbol a,\boldsymbol b}\,,
 \notag\\
 R_\ell^{[1]}
 &=\sum_{\substack{a_1+a_2+a_3+b_2+b_3=\ell\\
                   a_i,b_i\ge0}}
       (4a_1/3-4a_3+2b_3)W_{\boldsymbol a,\boldsymbol b}\,,
 \notag\\
 J_\ell^{[0]}
 &=\sum_{\substack{a+b_2+b_3=\ell\\a,b_i\ge0}}
                  Z_{a,\boldsymbol b}\,,\qquad
 J_\ell^{[1]}
 =\sum_{\substack{a+b_2+b_3=\ell\\a,b_i\ge0}}
                 2b_3Z_{a,\boldsymbol b}\,.
 \label{v52:IIA-curve-RJ}
\end{align}
Thus $R_\ell(\boldsymbol x(H))
=R_\ell^{[0]}+(H/a)R_\ell^{[1]}$, and likewise
for $J_\ell$, modulo $H^2$.
For example, the numerator periods $1-x_i$
vary from $(1,2/3,1/3)$ by
$(H/a)(2/3,0,-2/3)$.
Differentiating their ordinary powers gives the
factors $4a_1/3-4a_3$, while the nonconstant denominator
period gives $2b_3$.  The vanishing first
denominator period contributes no linear term
because $S$ is even.  This proves
\eqref{v52:IIA-curve-RJ} directly.

Using the universal external coefficients $E_{r,n}$
of \eqref{iia:external}, put
\begin{equation}
 K_{g,n}^{[j]}
       =\sum_{\ell=0}^{n}
                R_\ell^{[j]}E_{g-\ell,n-\ell}\,,
       \qquad j=0,1\,,
 \label{v52:IIA-curve-convolutions}
\end{equation}
and define
\begin{align}
 \mathfrak a_{g,n}
 &=-3K_{g,n}^{[0]}
      +\frac{27}{2}\mathbf1_{n=g-1}J_g^{[0]}\,,\notag\\
 \mathfrak b_{g,n}
 &=7K_{g,n}^{[0]}-3K_{g,n}^{[1]}
      +\frac{27}{2}\mathbf1_{n=g-1}
                          (J_g^{[1]}-J_g^{[0]})\,.
 \label{v52:IIA-curve-ab}
\end{align}
These are finite rational Bernoulli sums at every
$g,n$.  To identify their geometric meaning,
divide \eqref{iia:Pclass} by the normal Euler class
$2a(a+H)$.  The first part uses
$-3a+7H$, obtained from the roots \eqref{v52:IIA-curve-roots}.
The second uses $c_1=-3a$ and
\begin{equation*}
 -\frac{c_1^3}{2a(a+H)}
       =\frac{27a}{2}-\frac{27H}{2}\,.
\end{equation*}
Consequently
\begin{equation}
 \frac{\mathscr P_{g,n}(TY)|_{C_{\rm ex}}}
                {e_T(N_{C_{\rm ex}/Y})}
       =a\,\mathfrak a_{g,n}
                         +H\,\mathfrak b_{g,n}\pmod{H^2}\,.
 \label{v52:IIA-curve-insertion}
\end{equation}
Multiplying the RR insertion
\eqref{v52:IIA-curve-roots} and integrating gives
\begin{equation}
 \boxed{\displaystyle
 \mathcal I^{\mathrm I}_{g,n}(r,r)
 =\left(\frac32\right)^{2g-2}
 \sum_{\tau=\pm1}(1+\tau r)^{2-2g}
 \left[
 \mathfrak b_{g,n}
       -\frac{(2g-2)\mathfrak a_{g,n}}{1+\tau r}\right]\,.}
 \label{v52:IIA-curve-all-grades}
\end{equation}
At $n=0$, the universal factor
$E_{g,0}$ leaves
$\mathfrak a_{g,0}=-3E_{g,0}$ and
$\mathfrak b_{g,0}=7E_{g,0}$, reproducing
\eqref{v52:IIA-free-E-diagonal}.
The term proportional to $2g-2$ is required by
the nonconstant RR line along the exceptional curve.

\subsection{The symmetric reduced spectra and finite terms}
\label{v52:IIA-spectral-appendix}

The elementary arbitrary-genus expressions
\eqref{v52:IIA-free-round} and
\eqref{v52:IIA-sing-round} follow from rational
spectral decompositions.  We derive them here to fix
their finite terms as well as their inverse-parameter
coefficients.

For the free quotient, set
$L_0(t)=1/[4\sinh^2(t/2)]$.
At $b=1$, $r_1=r_2=0$, the coalesced
circle character is
\begin{equation}
 H_{\mathrm I,k}(t)
       =P(t)\coth(kt/3)
                 +\frac{k}{2}V(t)\operatorname{csch}^2(kt/3)\,,
 \label{v52:IIA-round-free-character}
\end{equation}
where
\begin{align}
 P(t)&=L_0(t/3)-L_0(2t/3)-2L_0(t)-2L_0(4t/3)
                       -\frac1{2\cosh(t/3)}\,,\notag\\
 V(t)&=\frac2{\e^t-1}
           -\frac1{\e^{2t/3}-1}-\frac1{\e^{4t/3}-1}\,.
 \label{v52:IIA-round-free-kernels}
\end{align}
These are rational identities in $\e^{-t/3}$.
They follow either by combining the four residues of
\eqref{v52:IIA-free-circle} before setting
$r_1=r_2=0$, or from the fixed-curve formula
\eqref{iia:coincident-character}.  In particular the second
term is the derivative of the circle factor,
not an additional spectrum.

The ordinary expansions are
\begin{align}
 L_0(x)
 &=x^{-2}-\sum_{m\ge0}
        \frac{(2m+1)B_{2m+2}}{(2m+2)!}x^{2m}\,,\notag\\
 (\e^x-1)^{-1}
 &=x^{-1}-\frac12+\sum_{m\ge0}
                \frac{B_{2m+2}}{(2m+2)!}x^{2m+1}\,.
 \label{v52:IIA-elementary-series}
\end{align}
If $\widehat p_m,\widehat v_m$ denote the
coefficients of $t^{2m}$ in $P$ and
$t^{2m+1}$ in $V$, respectively, the coalesced Mellin
formula \eqref{iia:coincident-alpha} gives the $k^{-2m}$ coefficient
\begin{equation*}
 2\Gamma(2m)\zeta(2m)(3/2)^{2m}
       (\widehat p_m+3m\widehat v_m)\,.
\end{equation*}
Here
$\operatorname{csch}^2(x/2)=
4\sum_{n\ge1}n\e^{-nx}$ fixes the derivative
contribution.  From \eqref{v52:IIA-elementary-series},
the Bernoulli part of the bracket, multiplied by
$(2m+2)!/B_{2m+2}$, is
\begin{equation*}
 -(2m+1)3^{-2m}+(2/3)^{2m}
                     +(10m+2)+2(4/3)^{2m}\,.
\end{equation*}
The last term in $P$ contributes
$-E_{2m}/[2(2m)!3^{2m}]$.
Combining these terms gives
\eqref{v52:IIA-free-round} at every $m\ge1$.

The Mellin spectra that determine the finite term are
\begin{align}
 \zeta_P(s)
 &=[3^s-(3/2)^s-2-2(3/4)^s]\zeta(s-1)
                         -3^s\beta_D(s)\,,\notag\\
 \zeta_V(s)
 &=[2-(3/2)^s-(3/4)^s]\zeta(s)\,,
 \label{v52:IIA-round-free-zeta}
\end{align}
where
$\beta_D(s)=\sum_{n\ge0}(-1)^n(2n+1)^{-s}$
is the Dirichlet beta function, continued
meromorphically from its convergence domain.
Use
$\beta_D(s)=4^{-s}
[\zeta(s,1/4)-\zeta(s,3/4)]$.
Differentiation at zero, with
$\zeta'(0,z)=\log\Gamma(z)-\tfrac12\log(2\pi)$,
produces the gamma ratio in
$\alpha_1^{\mathrm I}$.  The low Mellin
residues give the remaining logarithms and
$-35\zeta(3)/(72\pi^2)$.

For the singular quotient, write $x=\e^{-t/3}$.
The reduced kernel in \eqref{v52:IIA-sing-circle}
at symmetric round sources is
\begin{equation}
 P_{\mathrm S}(t)=
 \frac{x}{(1-x)^2}
 -\frac{3x^2}{(1-x^2)^2}
 -\frac{x^3}{(1-x^3)^2}
 +\frac{-x+x^2-x^4+x^5}{1-x^6}\,.
 \label{v52:IIA-round-sing-kernel}
\end{equation}
The residue classes modulo six give
\begin{align}
 \zeta_{P_{\mathrm S}}(s)
 =2^{-s}\big[&
   (6^s-3\cdot3^s-2^s)\zeta(s-1)
 -\zeta(s,1/6)+\zeta(s,1/3)\notag\\
 &\hspace{18mm}
 -\zeta(s,2/3)+\zeta(s,5/6)\big]\,.
 \label{v52:IIA-round-sing-zeta}
\end{align}
Since
$\zeta(-m,z)=-B_{m+1}(z)/(m+1)$,
one has $\zeta_{P_{\mathrm S}}(-2m)
=(2m)!p_m$, where $p_m$ is the coefficient
of $t^{2m}$.
The two identical towers have $h_+=h_-=2/3$.
Their Mellin contribution is therefore
\begin{equation*}
 2\Gamma(2m)\zeta(2m)(3/2)^{2m}p_m \,.
\end{equation*}
Substitution of \eqref{v52:IIA-round-sing-zeta}
gives the Bernoulli-polynomial expression in
\eqref{v52:IIA-sing-round}.
Differentiating the same spectrum at zero fixes
$\alpha_1^{\mathrm{II}}$, including the ratio
$\Gamma(2/3)/\Gamma(1/3)$.

To determine $\alpha_0^{\mathrm{II}}$, we also need
the determinant of the supported character
\eqref{v52:local-character}.
At the same round sources, the character reduces to
\begin{equation}
 H_{\mathrm{loc}}(t)
 =\frac{x^2(1+x^2)^2}{(1-x^3)^2(1-x^2)}
 =\sum_{\mathsf{N}\ge1}d_{\mathsf{N}}x^{\mathsf{N}}\,.
 \label{v52:IIA-local-generating-function}
\end{equation}
For $\mathsf{N}\equiv r\pmod6$, the supported coefficients in
Appendix~\ref{v52:Barnes-appendix} give
$d_{\mathsf{N}}=\sum_{j=0}^2\beta_{j,r}(\mathsf{N}/6)^j$ in the convention
\eqref{v52:round-coefficients}. Combining the six residue
classes gives
\begin{equation}
 d_{\mathsf{N}}=\frac{\mathsf{N}^2+\mathsf{N}\chi_{-3}(\mathsf{N})-2}{9}
       +\mathbf1_{2\mid \mathsf{N}}-\frac79\mathbf1_{3\mid \mathsf{N}}\,.
 \label{v52:IIA-local-multiplicities}
\end{equation}
Here $\chi_{-3}(\mathsf{N})=0,1,-1$ for $\mathsf{N}=0,1,2\pmod3$,
and $\mathbf1_{m\mid \mathsf{N}}$ is one when $m$ divides $\mathsf{N}$ and zero
otherwise. Since $x=\e^{-t/3}$, the spectral levels are
$\mathsf{N}/3$. Thus, for $\Re s>3$,
\begin{align}
 \zeta_{\mathrm{loc}}(s)
 &=3^s\sum_{\mathsf{N}\ge1}\frac{d_{\mathsf{N}}}{\mathsf{N}^s}\notag\\
 &=3^{s-2}\big[\zeta(s-2)+L(s-1,\chi_{-3})\big]
   +\big[(3/2)^s-2\cdot3^{s-2}-7/9\big]\zeta(s)\,,
 \label{v52:IIA-local-spectrum}
\end{align}
where $L(s,\chi_{-3})=\sum_{n\ge1}\chi_{-3}(n)n^{-s}$.
The continuation to zero has $\zeta_{\mathrm{loc}}(0)=0$,
and \eqref{eq:determinant-functional} gives
\begin{equation}
 \cA_{\mathrm{loc}}=\zeta_{\mathrm{loc}}'(0)
 =\frac{\zeta'(-2)+L'(-1,\chi_{-3})}{9}
       +\frac12\log2-\frac7{18}\log3\,.
 \label{v52:IIA-local-determinant}
\end{equation}
The Hurwitz reflection formulas \eqref{v52:Hurwitz-reflection}
give $\zeta'(-2)=-\zeta(3)/(4\pi^2)$ and
$L'(-1,\chi_{-3})=\operatorname{Cl}_2(\pi/3)/\pi$,%
\footnote{Use the Hurwitz representation
$L(s,\chi_{-3})=3^{-s}[\zeta(s,1/3)-\zeta(s,2/3)]$
\cite[Eq.~(25.15.3)]{NIST:DLMF}. The bracket vanishes at $s=-1$,
so differentiation and \eqref{v52:Hurwitz-reflection} give
$3\operatorname{Cl}_2(2\pi/3)/(2\pi)$.
Here $\operatorname{Cl}_2(2\pi/3)=\tfrac23\operatorname{Cl}_2(\pi/3)$.}
recovering \eqref{v52:round-local}.

The multiplicity $f^2$ in \eqref{v52:IIA-sing-circle}
makes this finite determinant a contribution to
$\alpha_0^{\mathrm{II}}$. The two circle towers have
$p_{-1}=5/4$ from \eqref{v52:IIA-round-sing-kernel} and
$h_+=h_-=2/3$, so \eqref{iia:lowalpha} gives
\begin{equation}
 \alpha_0^{\mathrm{II}}
 =\cA_{\mathrm{loc}}+\frac59\zeta'(-2)
 =\cA_{\mathrm{loc}}-\frac{5\zeta(3)}{36\pi^2}\,,
 \label{v52:IIA-round-leading}
\end{equation}
in agreement with \eqref{v52:IIA-sing-round}.

\section{The \texorpdfstring{$Q^{1,1,1}$}{Q111} filling, determinant and microscopic tests}
\label{q111:app}

\subsection{A global smooth crepant subdivision}
\label{geom:q111-global}

We verify that the resolved charts \eqref{q111:resolved-weights}
belong to a global smooth crepant resolution, projective over
the affine cone. In the incidence description \eqref{q111:resolution}, the
$C$-doublet gives fiber components in the two copies of
$\ell_A\otimes\ell_B$ over $([A],[B])$.
For a rank-two bundle $E$ over a
surface $B$, $K_{\operatorname{Tot}E}=
\pi^*(K_B\otimes\det E^{-1})$. Here
$K_B=\det E=\mathcal O(-2,-2)$, so the canonical
bundle is trivial.

Across the two $A$-charts the normal coordinates
$(B_{-\tau}/B_\tau,Z_{s\tau\tau})$ have transition matrix
$\operatorname{diag}(1,A_{-s}/A_s)$, giving the splitting
in \eqref{geom:q111-main-normal}.

The fan describes how the transverse resolutions fit together
over the affine cone. Write height-one
rays as $(1;x,y,z)$, and take
\begin{equation}
 \begin{array}{c|rrrrrr}
 &A_+&A_-&B_+&B_-&C_+&C_-\\ \hline
\rule{0pt}{2.8ex}
 (x,y,z)&(1,0,0)&(0,1,1)&(0,1,0)&(1,0,1)&(0,0,1)&(1,1,0)\,.
 \end{array}
 \label{q111:fan-rays}
\end{equation}
The two relations among the rays are
$v_{A_+}+v_{A_-}=v_{C_+}+v_{C_-}$ and
$v_{B_+}+v_{B_-}=v_{C_+}+v_{C_-}$.
The parent lattice is $\mathbb Z^4$ because the ray matrix has
rank four and its maximal minors have greatest common
divisor one. The parent fan consists of
$\{v_{A_s},v_{B_\tau},v_{C_+},v_{C_-}\}$.
The geometric circle cocharacter is
\begin{equation}
 \frac12(v_{B_+}-v_{B_-}+v_{C_+}-v_{C_-})
       =(0;-1,0,0)\,,
 \qquad
 N_f=\mathbb Z^4+\frac1f(0;1,0,0)\mathbb Z \,.
 \label{q111:fan-lattice}
\end{equation}
Thus the cyclic quotient changes the lattice while preserving
the height-one octahedron
$P=[0,1]^3\cap\{1\leq x+y+z\leq2\}$.

Its new lattice points lie on precisely two edges. For
$\rho=\pm1$, $0\leq j\leq f$, set
\begin{equation}
 w_{\rho,j}
   =(1-j/f)v_{B_{-\rho}}+(j/f)v_{C_\rho}\,,\qquad
 w_{+,j}=(1;1-j/f,0,1)\,,\quad
 w_{-,j}=(1;j/f,1,0)\,.
 \label{q111:fan-new-rays}
\end{equation}
Indeed, $y,z$ remain integral in $N_f$, and their four possible
pairs select either one of these edges or an $A$-vertex.
Consider the $4f$ tetrahedra
\begin{equation}
 \sigma_{s,\rho,j}=
 \{v_{A_s},v_{C_{-\rho}},w_{\rho,j},w_{\rho,j+1}\}\,,
 \qquad s,\rho=\pm1\,,\quad 0\leq j<f \,.
 \label{q111:fan-cones}
\end{equation}
For fixed $s,\rho$, these tetrahedra join the $f$ consecutive
segments of $B_{-\rho}C_\rho$ to the opposite edge
$A_sC_{-\rho}$ of one parent tetrahedron.
In the lattice basis $\operatorname{diag}(1,1/f,1,1)$,
their ray matrices have determinant $-1$ for $s=+1$ and $+1$
for $s=-1$. Thus each set of four rays is a basis of $N_f$,
so the corresponding affine toric chart is $\mathbb C^4$.

To check that these cones fit together, lift the lattice points
of $P$ into an additional coordinate with heights
\begin{equation}
 h(A_\pm)=h(B_\pm)=0\,,\qquad h(C_\pm)=-f^2\,,\qquad
 h(w_{\rho,j})=j^2-2fj\,.
 \label{q111:fan-height}
\end{equation}
The original toric height remains one. A lifted tetrahedron
is a lower facet when the affine function through its vertices
lies strictly below every other lifted point.
For $\sigma_{+,+,j}$, let $L$ be this affine interpolant.%
\footnote{On the $+$ edge, the line through the two selected
points has slope $d_j=2j+1-2f$ in the index $k$, so
$L(w_{+,k})=d_j k-j(j+1)$. Increasing $k$ by one on this edge
decreases $x$ by $1/f$. Since $L$ is affine, the same
displacement changes $L$ by $d_j$ on the parallel edge.
There are $f-k$ such steps from $C_-=w_{-,f}$ to $w_{-,k}$,
giving $L(w_{-,k})=-f^2+(f-k)d_j$. Finally, the segments
$A_+A_-$ and $C_+C_-$ share a midpoint, so
$L(A_-)=L(C_+)+L(C_-)-L(A_+)=L(w_{+,f})-f^2$.
Subtracting these values from the assigned heights gives
\eqref{q111:fan-gaps}.}
The gaps on the two refined edges and at the opposite
$A$-vertex are
\begin{equation}
 \begin{aligned}
 h(w_{+,k})-L(w_{+,k})&=(j-k)(j-k+1)\,,\\
 h(w_{-,k})-L(w_{-,k})&=(f-k)(3f-2j-k-1)\,,\\
 h(A_-)-L(A_-)&=2f^2+(f-j)(f-j-1)\,.
 \end{aligned}
 \label{q111:fan-gaps}
\end{equation}
For integral $k$, the first gap is a product of consecutive
integers and vanishes only at $k=j,j+1$.
In the second, $3f-2j-k-1\geq1$ for
$0\leq j<f$, $0\leq k\leq f$, so equality occurs only at
$k=f$, namely $w_{-,f}=v_{C_-}$.
The third gap is strictly positive, while $A_+$ lies on the
supporting hyperplane by construction. Equality therefore
holds precisely at the four vertices of $\sigma_{+,+,j}$.
The same calculation applies to the other cone families by symmetry.

\begin{figure}[htbp]
\centering
\definecolor{clBlue}{HTML}{0072B2}%
\definecolor{clGreen}{HTML}{009E73}%
\begin{tikzpicture}[x=1cm,y=1cm,
  font=\fontsize{9}{10.8}\selectfont,
  clTitle/.style={font=\fontsize{9}{10.8}\selectfont\bfseries,anchor=west},
  clAxis/.style={draw=black!55,line width=.5pt,-{Latex[length=1.4mm,width=1mm]}},
  clEdge/.style={draw=black!60,line width=.65pt,line cap=round,line join=round},
  clHidden/.style={draw=black!35,line width=.45pt,dash pattern=on 2pt off 1.7pt},
  clSelected/.style={draw=clGreen!80!black,line width=1.1pt,line cap=round},
  clSmall/.style={font=\fontsize{8}{9.6}\selectfont}]
\path[use as bounding box] (0,0) rectangle (15.65,5.35);

\node[clTitle] at (.15,5.10) {(a) A slice of the lifting};
\node[clTitle] at (8.03,5.10) {(b) One parent tetrahedron};

\draw[clAxis] (.85,1.10)--(.85,4.86);
\draw[clAxis] (.62,1.10)--(6.15,1.10);
\node[anchor=east] at (.57,4.79) {$h$};
\node[anchor=west] at (6.22,1.10) {$k$};
\foreach \h in {0,-8,-16,-24}{
  \draw[black!48,line width=.4pt] (.79,{4.5+.13*\h})--(.91,{4.5+.13*\h});
  \node[clSmall,anchor=east] at (.70,{4.5+.13*\h}) {$\h$};
}
\foreach \k in {0,1,2,3,4}{
  \coordinate (clP\k) at ({.85+1.18*\k},{4.5+.13*(\k*\k-8*\k)});
  \coordinate (clL\k) at ({.85+1.18*\k},{4.5+.13*(-5*\k-2)});
  \draw[black!14,line width=.35pt] ({.85+1.18*\k},1.10)--(clP\k);
  \draw[black!48,line width=.4pt] ({.85+1.18*\k},1.04)--({.85+1.18*\k},1.16);
  \node[clSmall,anchor=north] at ({.85+1.18*\k},.97) {$\k$};
}
\draw[draw=clBlue,line width=.7pt,dash pattern=on 3pt off 2pt]
  (clL0)--({.85+1.18*4.3},{4.5+.13*(-5*4.3-2)});
\draw[clEdge] (clP0)--(clP1)--(clP2)--(clP3)--(clP4);
\draw[clSelected,line width=1.5pt] (clP1)--(clP2);
\foreach \k in {0,3,4}{\fill[black!75] (clP\k) circle (1.6pt);}
\foreach \k in {1,2}{
  \filldraw[fill=clGreen,draw=white,line width=.35pt] (clP\k) circle (2.0pt);
}
\draw[draw=clBlue,line width=.55pt,
  {Latex[length=1.2mm,width=.8mm]}-{Latex[length=1.2mm,width=.8mm]}]
  (clL4)--(clP4);
\node[clSmall,text=clBlue,anchor=west] at (5.76,2.03) {$\Delta h=6$};
\node[text=clBlue,anchor=west] at (5.98,1.48) {$L$};
\node[anchor=west] at (2.33,4.47) {$h(w_{+,k})=k^2-8k$};
\node[clSmall,anchor=south] at (2.56,3.44) {$j=1$};
\node[clSmall,align=center] at (3.49,.30)
  {The supporting line meets the lift at $k=1,2$.};

\draw[black!13,line width=.45pt] (7.38,.20)--(7.38,5.20);

\coordinate (clA) at (9.98,4.134);
\coordinate (clC) at (11.004,2.898);
\foreach \k in {0,1,2,3,4}{
  \coordinate (clW\k) at ({8.7+1.472*\k},1.25);
}

\path[fill=black!2] (clA)--(clW0)--(clW4)--cycle;
\path[fill=clGreen!7] (clA)--(clC)--(clW2)--(clW1)--cycle;
\path[fill=clGreen!13] (clA)--(clW1)--(clW2)--cycle;

\foreach \k in {0,1,2,3,4}{
  \draw[clHidden] (clC)--(clW\k);
}
\foreach \k in {1,2}{
  \draw[black!40,line width=.5pt] (clA)--(clW\k);
}
\path (clA)--node[pos=.42,xshift=1mm,inner sep=1pt,outer sep=0pt]
  (clCLabel) {$C_-$} (clW3);

\begin{scope}[even odd rule]
  \clip (current bounding box.south west)
    rectangle (current bounding box.north east)
    (clCLabel.south west) rectangle (clCLabel.north east);
  \draw[black!40,line width=.5pt] (clA)--(clW3);
\end{scope}
\draw[clEdge] (clA)--(clW0)--(clW4)--cycle;
\draw[draw=clBlue,line width=1.1pt,dash pattern=on 3pt off 1.8pt]
  (clA)--(clC);
\draw[clSelected] (clA)--(clW1)--(clW2)--cycle;
\foreach \k in {1,2}{
  \draw[draw=clGreen!75!black,line width=.7pt,dash pattern=on 2pt off 1.7pt]
    (clC)--(clW\k);
}
\draw[clSelected,line width=1.7pt] (clW1)--(clW2);
\foreach \p in {clA,clC,clW0,clW4}{
  \fill[black!78] (\p) circle (1.6pt);
}
\foreach \k in {1,2,3}{
  \filldraw[fill=clGreen,draw=white,line width=.35pt] (clW\k) circle (2.0pt);
}

\node[anchor=south] at (9.98,4.25) {$A_+$};
\node[anchor=north east] at (8.60,1.13) {$B_-$};
\node[anchor=north west] at (14.69,1.13) {$C_+$};
\node[clSmall,text=clGreen!65!black,fill=clGreen!13,inner sep=1pt]
  at (10.60,2.20) {$j=1$};
\foreach \k in {1,2,3}{
  \node[clSmall,anchor=north] at ({8.7+1.472*\k},1.08) {$w_{+,\k}$};
}
\node[clSmall] at (11.91,.30)
  {$\sigma_{+,+,j}=[A_+,C_-]*[w_{+,j},w_{+,j+1}]$};
\end{tikzpicture}%
\caption{The coherent lifting at $f=4$.
(a) Auxiliary heights along $B_-C_+$ and the supporting line
for $j=1$. The selected segment joins the two points with zero
gap. The remaining inequalities in \eqref{q111:fan-gaps}
check the points away from this edge.
(b) A projection of one parent tetrahedron, subdivided by joining
each interval $[w_{+,j},w_{+,j+1}]$ to the common edge
$[A_+,C_-]$. The cell $\sigma_{+,+,1}$ is highlighted.
Dashed edges lie behind the front face.}
\label{q111:coherent-lifting}
\end{figure}
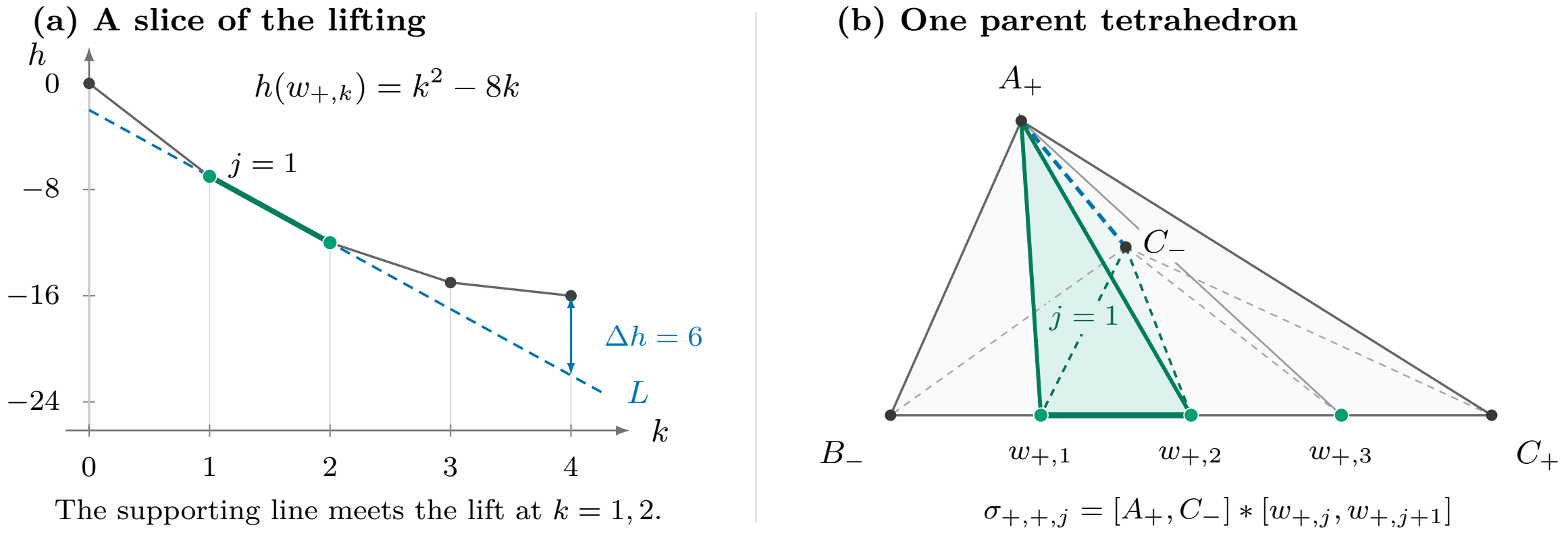

All $4f$ tetrahedra are thus projections of lower facets of
one convex hull, so they meet along common faces and have
disjoint interiors. The affine lattice in $P$ has covolume
$1/f$. Since the ordinary volume of $P$ is $2/3$, its
normalized volume is $3!f(2/3)=4f$, equal to the sum of the
unit tetrahedra. They therefore fill $P$ and define a coherent
unimodular subdivision. Figure~\ref{q111:coherent-lifting}
shows the lifting along one edge and the subdivision of a
parent tetrahedron.

Filling the original cone makes the toric morphism proper.
The common lower envelope, extended homogeneously over the cone,
has integral linear pieces and bends strictly across the internal
faces. It determines a relatively ample toric Cartier divisor,
so the morphism is projective. The unimodular charts give a
smooth fourfold $Y_f$. Every new ray still has toric height one,
so its discrepancy vanishes and the resolution is crepant.
The $f-1$ interior rays on each refined edge give the transverse
$A_{f-1}$ exceptional chain. Their threefold divisors have
generic $\mathbb P^1$ fibers over the corresponding
$F_\rho^{\mathrm{int}}$ in \eqref{geom:q111-main-normal}.
\FloatBarrier

\subsection{Symmetric projection and finite normalization}
\label{q111:app-character}

To derive the symmetric-source determinant
\eqref{sine:q111-symmetric} with its finite normalization,
retain a circle fugacity $z$ while setting the three Cartan
sources to zero. Put $x=\e^{-Qt/2}$ and
$G_z(x)=[(1-zx)(1-z^{-1}x)]^{-1}$.
Combining the four parent charts gives
\begin{equation}
 \begin{aligned}
 H_z&=\frac{1-x^2}{(1-\e^{-bt})(1-\e^{-t/b})}\mathcal R_z
                                                -\mathcal P_z\,,\\
 \mathcal R_z&=(1-x^2)^2G_z^2+4xG_z\,,\\
 \mathcal P_z&=(1+x)^2(G_z+xG_z')
                      +\frac{2x(1+x)}{1-x}G_z \,.
 \end{aligned}
 \label{q111:circle-character}
\end{equation}
On each $B_\tau\ne0$ chart the matrix $(Z_{i\tau j})_{i,j=\pm1}$
obeys the conifold equation $\det(Z_{i\tau j})=0$. The filling
\eqref{q111:resolution} records its $A$-line. Recording its $C$-line
instead gives the small crepant resolution with projective bases $B,C$.
For either ruling the correction to the intrinsic character in
\eqref{con:raw-character-difference} depends only on the weight of
the determinant relation and the common base and external weights.
The two chambers therefore give the same parent tangent--cotangent
character before the cyclic projection.

In the $(B,C)$ chamber the circle acts on both projective factors,
and the neutral $A$-doublet supplies two equal fiber weights at
symmetric sources. On $B_s C_\tau\ne0$ the internal multiplicative weights are
$(z^{-s},z^{-\tau},x^{-1}z^{(s+\tau)/2},
x^{-1}z^{(s+\tau)/2})$. Summing the four chart fractions before
removing the Cartan regulator gives the internal structure-sheaf character
\begin{equation}
 \frac{x^2z[zx^4+2zx^3-2(z^2+z+1)x^2+2zx+z]}
      {(x-1)^2(x-z)^2(xz-1)^2}
 =\frac{x^2}{1-x^2}\mathcal P_z \,.
 \label{q111:internal-structure-character}
\end{equation}
The internal tangent numerator is
$(1-x^2)\mathcal R_z-(1+x^2)\mathcal P_z$.
The external contribution uses
$x^2(q_1^{-1}-q_1+q_2^{-1}-q_2)
=(q_1+q_2)(1-x^2)$, $q_1q_2=x^2$.
Their sum yields \eqref{q111:circle-character}.

Projecting the difference of the two geometric-series exponents
onto multiples of $f$ gives the cyclic average
\begin{equation}
 \frac1f\sum_{z^f=1}G_z(x)
 =\frac1{1-x^2}\frac{1+x^f}{1-x^f}\,.
 \label{q111:Molien}
\end{equation}
Together with $G_z+xG_z'=(1-x^2)G_z^2$, this gives
\eqref{q111:HSC}. The Segre ideal is not a complete
intersection, since its embedding dimension is eight, with nine
independent quadratic relations in codimension four.
The resolved chart sum automatically retains the syzygies
that would be lost by treating those nine relations as
independent normal directions.

To keep the endpoint terms explicit, set $a_0=Q/2$,
$(c_0,c_1,c_2)=(1,4,1)$ and
$(\widetilde c_0,\widetilde c_1,\widetilde c_2)=(1,2,1)$.
The Barnes form of the projected determinant is
\begin{align}
 \cA_Q(b,f;0)={}&
 2f\bigl[\zeta_4'(0,fa_0\mid b,b^{-1},fa_0,fa_0)
       -\zeta_4'(0,(f+2)a_0\mid b,b^{-1},fa_0,fa_0)\bigr]
 \notag\\
 &-2f\bigl[\zeta_3'(0,fa_0\mid a_0,fa_0,fa_0)
       +\zeta_3'(0,(f+1)a_0\mid a_0,fa_0,fa_0)\bigr]
 \notag\\
 &+\sum_{\epsilon=0}^{1}\sum_{\ell=0}^{2}
 \bigl[
 c_\ell\zeta_3^{*\prime}(0,(\ell+\epsilon f)a_0\mid b,b^{-1},fa_0)
 \notag\\[-2pt]
 &\hspace{41mm}
 -\widetilde c_\ell\zeta_3^{*\prime}
             (0,(\ell+\epsilon f)a_0\mid a_0,a_0,fa_0)
 \bigr]\,.
 \label{q111:SC-Barnes}
\end{align}
The star removes the single zero lattice vector only when
the second argument is zero. The derivative term
$xT_f'=2fx^f/(1-x^f)^2$ generates the first two lines.
The remaining two polynomials in \eqref{q111:HSC} generate
the last lines.

The period vectors $\boldsymbol\Omega_B=(b,b^{-1},fa_0)$
and $\boldsymbol\Omega_0=(a_0,a_0,fa_0)$ both have sum
$(f+2)a_0$, so the terms at $0$ and $(f+2)a_0$ form
a reflected pair in each spectrum. The omitted lattice vector
contributes $z^{-s}$ to the Barnes series and $-\log z$ to its
derivative at $s=0$. Thus \eqref{eq:multiple-sine} gives
\begin{equation}
 \zeta_3^{*\prime}(0,0\mid\boldsymbol\Omega)
 +\zeta_3'(0,|\boldsymbol\Omega|\mid\boldsymbol\Omega)
 =-\log\!\left[
   \lim_{z\to0^+}\frac{S_3(z\mid\boldsymbol\Omega)}z
             \right].
 \label{q111:Barnes-endpoint-pair}
\end{equation}
For positive periods, the required limit is%
\footnote{The recurrence
$S_3(z\mid u,v,w)=S_2(z\mid u,v)S_3(z+w\mid u,v,w)$
reduces the limit to the slope of $S_2$ at zero.
Writing $S_2(z\mid u,v)=cz+O(z^2)$ and using
$S_1(z\mid u)=2\sin(\pi z/u)$, the double-sine recurrences give
$S_2(u\mid u,v)=cv/(2\pi)$ and
$S_2(v\mid u,v)=cu/(2\pi)$.
Reflection makes their product one, hence
$c=2\pi/\sqrt{uv}$, with the positive sign fixed by
the Barnes definition \eqref{eq:multiple-sine}
\cite[Sections~4.2 and~4.4]{Narukawa:2003ltf}.}
\begin{equation}
 \lim_{z\to0}\frac{S_3(z\mid u,v,w)}z
     =\frac{2\pi}{\sqrt{uv}}S_3(w\mid u,v,w)\,.
 \label{q111:symmetric-endpoint}
\end{equation}
The two endpoint pairs enter \eqref{q111:SC-Barnes} with
opposite signs. Their combined contribution is therefore
\begin{equation}
 \begin{aligned}
 \lim_{z\to0^+}\log
 \frac{S_3(z\mid\boldsymbol\Omega_0)}
      {S_3(z\mid\boldsymbol\Omega_B)}
 &=\log\frac{(2\pi/a_0)S_3(fa_0\mid\boldsymbol\Omega_0)}
                {2\pi S_3(fa_0\mid\boldsymbol\Omega_B)}\\
 &=-\log a_0+\log S_3(2a_0\mid\boldsymbol\Omega_0)
             -\log S_3(2a_0\mid\boldsymbol\Omega_B)\,.
 \end{aligned}
 \label{q111:symmetric-endpoint-contribution}
\end{equation}
Here reflection replaces $fa_0$ by $2a_0$ for either period
vector. Adding the remaining pairs
$(a_0,(f+1)a_0)$ and $(2a_0,fa_0)$ gives
\eqref{sine:q111-symmetric}, including its finite term
$-\log a_0$.

\subsection{The normalized Fredholm operator}
\label{q111:app-fredholm}

The quantum-curve calculation and the numerical test of $\cA_Q$
must refer to the same normalized sphere observable. On the
source family \eqref{q111:cauchy-locus}, the two-node integral
admits an exact Fredholm representation that retains the node
measures \eqref{eq:measure} and all flavor factors. We derive it for real sources
with $|r_1|,|d|<1/2$, $b>0$ and positive integer $f$.
This family has $e=0$, so \eqref{q111:dictionary} sets both FI
parameters to zero. The Chern--Simons levels also vanish.

The oppositely oriented fields $a_s,b_s$ are paired at the same
value of $s$. With $u=\sigma-\widetilde\sigma$ and
$\delta=Q(d-r_1)/4$, their chiral determinants
\eqref{eq:chiral} take the form
\begin{equation*}
 s_b(\ii c_s-z_s)s_b(\ii c_s+z_s)\,,\qquad
 c_s=\frac Q4[1-s(d+r_1)]\,,\qquad z_s=u+\ii s\delta\,.
\end{equation*}
The locus \eqref{q111:cauchy-locus} gives
$c_+=1/(2b)$ and $c_-=b/2$. In the normalization
\eqref{eq:double-sine}, reflection and the shift relations give
\begin{equation}
 \begin{aligned}
 s_b(\ii/(2b)+z)s_b(\ii/(2b)-z)
       &=[2\cosh(\pi z/b)]^{-1}\,,\\
 s_b(\ii b/2+z)s_b(\ii b/2-z)
       &=[2\cosh(\pi bz)]^{-1}\,.
 \end{aligned}
 \label{q111:paired-sines}
\end{equation}
The $s=+$ and $s=-$ pairs therefore give the kernels $C_a$ and
$C_b$, respectively.
The antifundamentals $p_{s,\alpha}$ at the first node give
the multiplier $P$. The fundamentals $q_{s,\alpha}$ at the
second node have the opposite gauge weight and the same
charges, so their multiplier is $\overline P$ for real sources,
by $\overline{s_b(z)}=s_b(-\overline z)$. Thus, on
$L^2(\mathbb R,\rd\sigma)$,
\begin{equation}
 \begin{aligned}
 C_a(\sigma,\widetilde\sigma)
 &=\frac1{2\cosh[\pi(\sigma-\widetilde\sigma)/b+\ii\alpha_a]}\,,
 &\alpha_a&=\frac{\pi Q(d-r_1)}{4b}\,,\\
 C_b(\sigma,\widetilde\sigma)
 &=\frac1{2\cosh[\pi b(\sigma-\widetilde\sigma)+\ii\alpha_b]}\,,
 &\alpha_b&=-\frac{\pi bQ(d-r_1)}4\,,\\
 P(\sigma)&=\prod_{s=\pm1}
 s_b\!\left(\sigma+\frac{\ii Q}{2}
                         \left[\frac14+\frac{sd}{2}\right]\right)^f \,.
 \end{aligned}
 \label{q111:Fredholm-factors}
\end{equation}
Continuation to complex sources acts analytically on both node
factors, with conjugation understood only on this real slice.

Each vector determinant \eqref{eq:vector} supplies one
Vandermonde at scale $b$ and one at scale $b^{-1}$.
Applying \eqref{fg:Cauchy} at the two scales therefore gives
\begin{equation}
 \begin{aligned}
 Z_N={}&\frac1{(N!)^2}\int\prod_{i=1}^N
       \rd\sigma_i\,\rd\widetilde\sigma_i\,
       P(\sigma_i)\overline{P(\widetilde\sigma_i)}\\
 &\qquad\times
       \det_{i,j}[C_a(\sigma_i,\widetilde\sigma_j)]
       \det_{i,j}[C_b(\sigma_i,\widetilde\sigma_j)]\,.
 \end{aligned}
 \label{q111:Cauchy-integral}
\end{equation}
The constant shifts in the Cauchy kernels leave all within-node
differences unchanged. They generate no scalar factor, and no
integration variable has been rescaled. Integrating over the
second node by \eqref{fg:composition} gives the one-particle kernel
\begin{equation}
 \rho(\sigma,\sigma')=P(\sigma)\int_{\mathbb R}\rd\tau\,
 C_a(\sigma,\tau)\overline{P(\tau)}C_b(\sigma',\tau)\,.
 \label{q111:Fredholm-kernel}
\end{equation}
The order of the arguments accounts for the transpose of $C_b$.
The composition cancels one Weyl factor, leaving precisely the
canonical determinant \eqref{fg:canonical}. Writing $M_P$ for
multiplication by $P$, we obtain
\begin{equation}
 \widehat\rho=M_PC_aM_{\overline P}C_b^{\mathsf T}\,,\qquad
 \Xi(z)=\det(1+z\widehat\rho)=\sum_{N\geq0}z^NZ_N\,,\qquad Z_0=1\,.
 \label{q111:Fredholm-exact}
\end{equation}
The fugacity is $z=\e^\mu$ in the convention \eqref{fg:grand},
with no shift of $\mu$.

The Fredholm determinant has a positive trace-class representation
throughout the real chamber above. In the Fourier convention
$\widehat k(\omega)=\int_{\mathbb R}\e^{-\ii\omega u}k(u)\,\rd u$,
the two convolution operators have multipliers
\begin{equation}
 \widehat C_a(\omega)
 =\frac{b\,\e^{-\delta\omega}}{2\cosh(b\omega/2)}\,,\qquad
 \widehat{C_b^{\mathsf T}}(\omega)
 =\frac{b^{-1}\e^{-\delta\omega}}{2\cosh(\omega/(2b))}\,.
 \label{q111:positive-Fourier}
\end{equation}
The source bounds imply $|\delta|<\min(b,b^{-1})/2$,
so the Fourier contours cross no poles and both multipliers
are positive, bounded and integrable. The flavor asymptotics give
$|P(\sigma)|=\exp[-\pi Qf|\sigma|/4+o(1)]$. Hence
\begin{equation*}
 \|M_PC_a^{1/2}\|_{\mathrm{HS}}^2
 =C_a(0,0)\int_{\mathbb R}|P(\sigma)|^2\,\rd\sigma<\infty\,.
\end{equation*}
It follows that $M_PC_aM_P^*$ is trace class, as is its product
with the bounded operator $C_b^{\mathsf T}$. The Hilbert--Schmidt
operator $T=(C_b^{\mathsf T})^{1/2}M_PC_a^{1/2}$ therefore gives,
by Fredholm cyclicity,
\begin{equation}
 \det(1+z\widehat\rho)=\det(1+zTT^*)\,.
 \label{q111:positive-determinant}
\end{equation}
This uses bounded square roots and requires no inverse kernel.
The positive operator $TT^*$ fixes a real grand potential for
$z>0$.

\subsection{The deformed microscopic quantum curve}
\label{q111:app-curve}

On \eqref{q111:round-family}, the operators in
\eqref{q111:Fredholm-factors} obey $C_b^{\mathsf T}=C_a=C_d$.
Let $P_d$ denote the corresponding flavor multiplier.
Thus \eqref{q111:Fredholm-exact} specializes to
$\widehat\rho=M_{P_d}C_dM_{\overline P_d}C_d$ with the
original measure $\rd\sigma$.  Set $x=2\pi\sigma$ and
$[\widehat x,\widehat p]=2\pi\ii$.  In the convention
$\langle x|y\rangle=\delta(x-y)$, Fourier transformation gives
\begin{equation}
 \widehat C_d=\frac{\e^{-d\widehat p}}
                       {2\cosh(\widehat p/2)}\,,\qquad
 \langle x|\widehat C_d|y\rangle
 =\frac1{4\pi\cosh[(x-y)/2+\ii\pi d]}\,.
 \label{q111:curve-Fourier}
\end{equation}
The factor $1/(2\pi)$ in the kernel accounts for the change
of integration measure.

Write
\begin{equation}
 s_\pm(x)=s_1\!\left(\frac{x}{2\pi}
                         +\ii\left[\frac14\pm\frac d2\right]\right),
 \qquad
 \widehat p_f=\widehat p-\frac f2\widehat x\,,\qquad
 \widehat R_{f,d}=
 \frac{\e^{-d\widehat p_f}}{2\cosh(\widehat p_f/2)}\,.
 \label{q111:elementary-data}
\end{equation}
In these variables $P_d(x/(2\pi))=[s_+(x)s_-(x)]^f$.
In the web integral \cite[Eq.~(2.20) and Eqs.~(A.8)--(A.9)]{Hristov:2026zjh}
the field ordering $(A_1,B_1,A_2,B_2)=(a_+,b_+,a_-,b_-)$ gives
$D_1=D_2=d$ \cite[Eq.~(2.14)]{Hristov:2026zjh}. The two web eigenvalues are
$-2\pi\sigma_i$ and $-2\pi\widetilde\sigma_i$ in our orientation.
The change of variables gives the two node measures in
\eqref{q111:Cauchy-integral}, including both Weyl factors.
At $f=1$ the web FI insertion then becomes
$\exp[-\pi D_m\sum_i(\sigma_i+\widetilde\sigma_i)]$, in agreement
with \eqref{q111:dictionary} at $D_m=e$. On
\eqref{q111:round-family} this insertion is unity.
The charge-one adjoints have unit determinant by double-sine
reflection, including $s_1(0)=1$ on the diagonal.

The two flavored web factors have $(q,F_+,F_-)=(f,0,f)$ and
$(0,f,0)$ \cite[footnote~21]{Hristov:2026zjh}.
Their gauge and flavor Gaussian phases cancel at each
node, since the effective level is $0-f+(f+f)/2=0$ at one node
and its negative at the other. Within each elementary operator
the Gaussian still acts by the shear
$p\mapsto p-[q+(F_+-F_-)/2]x=p-fx/2$
\cite[Eqs.~(A.8)--(A.9) and (A.19)]{Hristov:2026zjh}.
The elementary density operators are
\begin{equation}
 \widehat\rho_-=s_+(\widehat x)^f\widehat R_{f,d}
                            \overline{s_+}(\widehat x)^f\,,\qquad
 \widehat\rho_+=\overline{s_-}(\widehat x)^f\widehat R_{f,d}
                            s_-(\widehat x)^f\,.
 \label{q111:elementary-density}
\end{equation}
For real $d$ the bars denote complex conjugation.
Cyclicity of the Fredholm determinant combines the two
flavor factors into $P_d$.  The unitary shear
$U_f=\e^{\ii f\widehat x^2/(8\pi)}$ satisfies
$\widehat R_{f,d}=U_f\widehat C_dU_f^*$ and then gives
$\det(1+z\widehat\rho_+\widehat\rho_-)
 =\det(1+z\widehat\rho)$.

On the common analytic core, the conjugation and double-sine identities are
\begin{equation}
 \e^{a\widehat p_f}F(\widehat x)\e^{-a\widehat p_f}
 =F(\widehat x-2\pi\ii a)\,,\qquad
 \frac{s_1(z+\ii/2)}{s_1(z-\ii/2)}
 =[2\cosh(\pi z)]^{-1}\,.
 \label{q111:curve-shift-identities}
\end{equation}
Set $\alpha_\pm=d\pm\tfrac12$, so that
$\widehat R_{f,d}^{-1}
=\e^{\alpha_+\widehat p_f}+\e^{\alpha_-\widehat p_f}$.
For real $x$, reflection gives
$\overline{s_+}(x)^{-1}=s_1(x/(2\pi)-\ii \alpha_+/2)$.
Placing half of each exponential on either side of the flavor
factor in $\widehat\rho_-^{-1}$ then gives
\begin{equation*}
 \overline{s_+}(\widehat x)^{-f}
 \e^{a\widehat p_f}s_+(\widehat x)^{-f}
 =\e^{a\widehat p_f/2}
 \left[
 \frac{s_1(\widehat x/(2\pi)+\tfrac\ii2(a-\alpha_+))}
      {s_1(\widehat x/(2\pi)-\tfrac\ii2(a-\alpha_+))}
 \right]^f\e^{a\widehat p_f/2}\,.
\end{equation*}
The ratio is one at $a=\alpha_+$ and $2\cosh(\widehat x/2)$
at $a=\alpha_-$. For $\widehat\rho_+^{-1}$ these assignments
are exchanged. Thus $\widehat T_\pm=\widehat\rho_\pm^{-1}$ are
\begin{equation}
 \begin{aligned}
 \widehat T_-={}&\e^{(1/2+d)\widehat p_f}
 +\e^{(-1/2+d)\widehat p_f/2}
       [2\cosh(\widehat x/2)]^f
       \e^{(-1/2+d)\widehat p_f/2}\,,\\
 \widehat T_+={}&\e^{(-1/2+d)\widehat p_f}
 +\e^{(1/2+d)\widehat p_f/2}
       [2\cosh(\widehat x/2)]^f
       \e^{(1/2+d)\widehat p_f/2}\,.
 \end{aligned}
 \label{q111:curve-factors}
\end{equation}
The inverse curve is the ordered product $\widehat T_-\widehat T_+$.
At the physical commutator, the Baker--Campbell--Hausdorff (BCH) formula gives
\begin{equation}
 \e^{a\widehat x+b\widehat p_f}\e^{c\widehat x+d'\widehat p_f}
 =\e^{\ii\pi(ad'-bc)}
  \e^{(a+c)\widehat x+(b+d')\widehat p_f}\,.
 \label{q111:curve-exponential-product}
\end{equation}
Expanding
$[2\cosh(x/2)]^f=\sum_{j=0}^f\binom fj\e^{(j-f/2)x}$
and applying this rule to the four products gives the Weyl symbol
\begin{equation}
 \begin{aligned}
 O_W(x,p_f)={}&
 \e^{(2d+1)p_f}
 \left[2\cosh\!\left(\frac{x-\ii\pi \alpha_+}{2}\right)\right]^f\\
 &+\e^{(2d-1)p_f}
 \left[2\cosh\!\left(\frac{x+\ii\pi \alpha_-}{2}\right)\right]^f\\
 &+\e^{2dp_f}\left\{1+
 \left[4\cosh\!\left(\frac{x+\ii\pi \alpha_+}{2}\right)
 \cosh\!\left(\frac{x-\ii\pi \alpha_-}{2}\right)\right]^f\right\}\,.
 \end{aligned}
 \label{q111:curve-Weyl-symbol}
\end{equation}
The three momentum rows have exponents $2d-1,2d,2d+1$,
with extreme $x$-exponents $\pm f/2,\pm f,\pm f/2$,
respectively. These six endpoints are the vertices of their
convex hull; the remaining middle-row monomials lie in its interior.
Replacing $p_f$ by $p-fx/2$ gives the exponent vectors
$\boldsymbol n_j$ and coefficient logarithms $\ell_j$ below.
\begin{equation}
 \begin{array}{c|rrr|r}
 j&n_{j,x}&n_{j,p}&\ell_j/(\ii\pi f)
       &\det(\boldsymbol n_j,\boldsymbol n_{j+1})/f\\[0.5ex] \hline
\rule{0pt}{2.8ex}
 1&f(1-d)&2d-1&d/2-1/4&1-d\\
 2&f(1-d)&2d&1/2&1+d\\
 3&-fd&2d+1&-d/2-1/4&1+2d\\
 4&-f(1+d)&2d+1&d/2+1/4&1+d\\
 5&-f(1+d)&2d&-1/2&1-d\\
 6&-fd&2d-1&-d/2+1/4&1-2d
 \end{array}
 \label{q111:curve-walls}
\end{equation}
The index is cyclic, and each adjacent determinant is positive
for $|d|<1/2$. The phases are continued from
\eqref{q111:curve-factors}, rather than reduced separately
modulo $2\pi$.

With $E_j=E-\ell_j$ and
$\kappa_j=\det(\boldsymbol n_j,\boldsymbol n_{j+1})$,
the intersection of adjacent walls is
\begin{equation}
 \boldsymbol v_j=
 \frac{(E_jn_{j+1,p}-n_{j,p}E_{j+1},
         n_{j,x}E_{j+1}-E_jn_{j+1,x})}{\kappa_j}\,.
 \label{q111:polygon-vertices}
\end{equation}
Evaluating
$\frac12\sum_j\det(\boldsymbol v_j,\boldsymbol v_{j+1})$
with \eqref{q111:curve-walls} gives
\begin{equation}
 V_{\mathrm{poly}}(E)
 =\frac{3E^2+\pi^2f^2(4d^4-5d^2+1)}
        {f(1-d^2)(1-4d^2)}
 =\frac{3E^2}{f(1-d^2)(1-4d^2)}+\pi^2f\,.
 \label{q111:polygon-area}
\end{equation}
The coefficient of $E$ vanishes before a change of energy
origin.

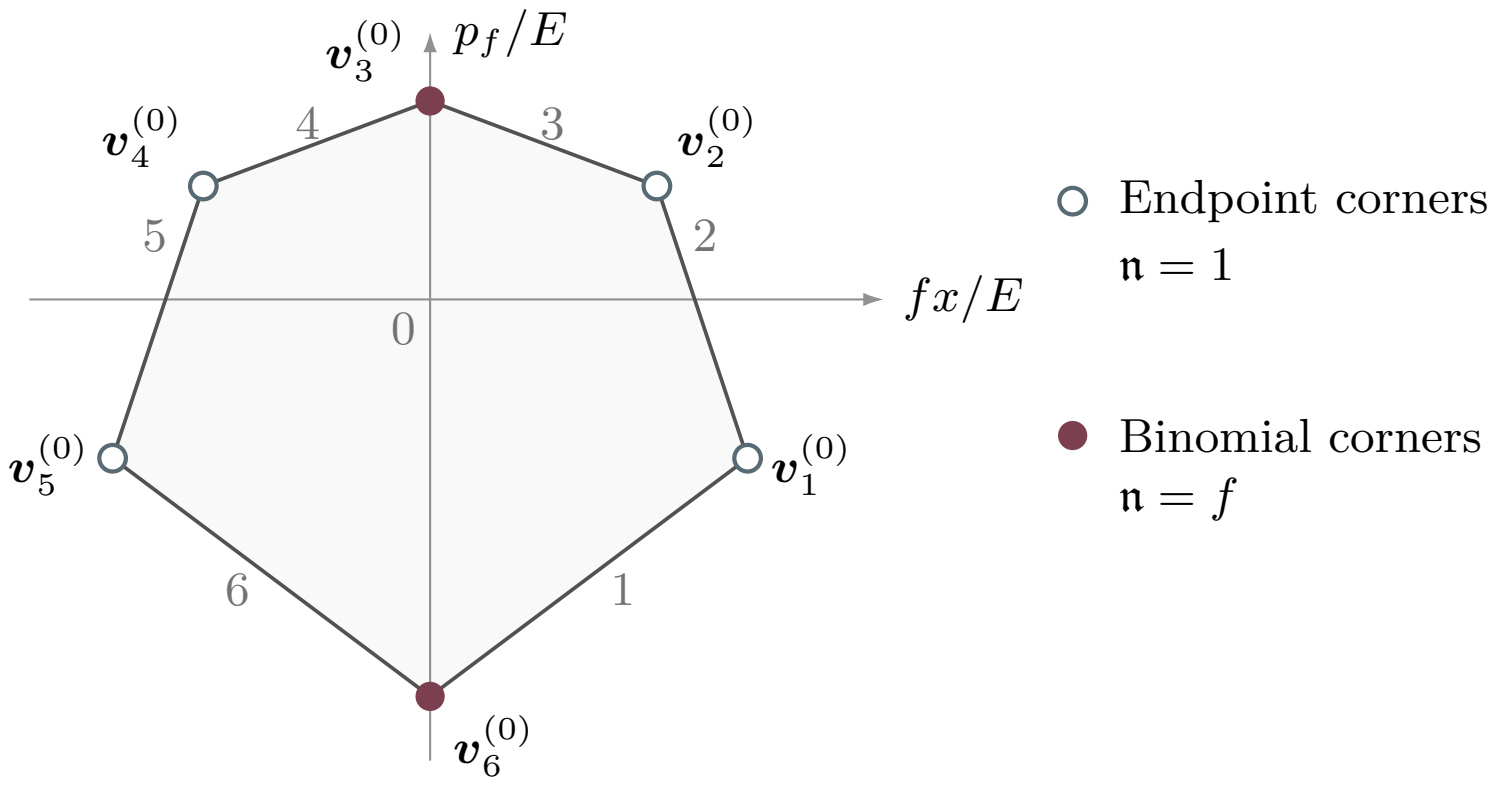
\begin{figure}[htbp]
\centering
\definecolor{fpEndpoint}{HTML}{586A73}%
\definecolor{fpBinomial}{HTML}{7C3F50}%
\begin{tikzpicture}[x=1cm,y=1cm,
  font=\fontsize{9}{10.8}\selectfont,
  fpAxis/.style={draw=black!43,line width=.4pt,
    -{Latex[length=1.35mm,width=.9mm]}},
  fpEdge/.style={draw=black!68,line width=.7pt,
    line cap=round,line join=round},
  fpVertex/.style={inner sep=1.3pt},
  fpIndex/.style={text=black!55,inner sep=1pt,
    font=\fontsize{9}{10.8}\selectfont},
  fpLegend/.style={anchor=west,inner sep=0pt}]
\path[use as bounding box] (0,0) rectangle (10.25,5.25);

\def\fpScale{1.75}
\def\fpOriginX{2.90}
\def\fpOriginY{3.25}
\coordinate (fpV1) at ({\fpOriginX+\fpScale*6/5},{\fpOriginY-\fpScale*3/5});
\coordinate (fpV2) at ({\fpOriginX+\fpScale*6/7},{\fpOriginY+\fpScale*3/7});
\coordinate (fpV3) at (\fpOriginX,{\fpOriginY+\fpScale*3/4});
\coordinate (fpV4) at ({\fpOriginX-\fpScale*6/7},{\fpOriginY+\fpScale*3/7});
\coordinate (fpV5) at ({\fpOriginX-\fpScale*6/5},{\fpOriginY-\fpScale*3/5});
\coordinate (fpV6) at (\fpOriginX,{\fpOriginY-\fpScale*3/2});

\path[fill=black!2.5] (fpV1)--(fpV2)--(fpV3)--(fpV4)--(fpV5)--(fpV6)--cycle;
\draw[fpAxis] (.25,\fpOriginY)--(5.90,\fpOriginY);
\draw[fpAxis] (\fpOriginX,.20)--(\fpOriginX,5.02);
\node[anchor=west,inner sep=1.5pt] at (5.97,\fpOriginY) {$fx/E$};
\node[anchor=west,inner sep=1.5pt] at (3.00,5.01) {$p_f/E$};
\node[anchor=north east,text=black!55,inner sep=2.5pt]
  at (\fpOriginX,\fpOriginY) {$0$};
\draw[fpEdge] (fpV1)--(fpV2)--(fpV3)--(fpV4)--(fpV5)--(fpV6)--cycle;

\node[fpIndex] at ($(fpV6)!.55!(fpV1)+(.12,-.16)$) {$1$};
\node[fpIndex] at ($(fpV1)!.80!(fpV2)+(.20,.03)$) {$2$};
\node[fpIndex] at ($(fpV2)!.50!(fpV3)+(.06,.13)$) {$3$};
\node[fpIndex] at ($(fpV3)!.50!(fpV4)+(-.06,.13)$) {$4$};
\node[fpIndex] at ($(fpV4)!.20!(fpV5)+(-.20,.03)$) {$5$};
\node[fpIndex] at ($(fpV5)!.45!(fpV6)+(-.12,-.16)$) {$6$};

\foreach \j in {1,2,4,5}{
  \draw[draw=fpEndpoint,fill=white,line width=.8pt]
    (fpV\j) circle (2.5pt);
}
\foreach \j in {3,6}{
  \filldraw[draw=fpBinomial,fill=fpBinomial,line width=.5pt]
    (fpV\j) circle (2.5pt);
}
\node[fpVertex,anchor=west] at ($(fpV1)+(.10,-.04)$) {$\boldsymbol v_1^{(0)}$};
\node[fpVertex,anchor=south west] at ($(fpV2)+(.08,.07)$) {$\boldsymbol v_2^{(0)}$};
\node[fpVertex,anchor=south east] at ($(fpV3)+(-.10,.08)$) {$\boldsymbol v_3^{(0)}$};
\node[fpVertex,anchor=south east] at ($(fpV4)+(-.08,.07)$) {$\boldsymbol v_4^{(0)}$};
\node[fpVertex,anchor=east] at ($(fpV5)+(-.10,-.04)$) {$\boldsymbol v_5^{(0)}$};
\node[fpVertex,anchor=north west] at ($(fpV6)+(.10,-.07)$) {$\boldsymbol v_6^{(0)}$};

\draw[draw=fpEndpoint,fill=white,line width=.8pt] (7.15,3.90) circle (2.5pt);
\node[fpLegend] at (7.45,3.90) {Endpoint corners};
\node[fpLegend] at (7.45,3.48) {$\mathfrak n=1$};
\filldraw[draw=fpBinomial,fill=fpBinomial,line width=.5pt]
  (7.15,2.35) circle (2.5pt);
\node[fpLegend] at (7.45,2.35) {Binomial corners};
\node[fpLegend] at (7.45,1.93) {$\mathfrak n=f$};
\end{tikzpicture}%
\caption{Leading real Fermi polygon at $d=1/6$, shown in the scaled
sheared coordinates $(fx/E,p_f/E)$ with $p_f=p-fx/2$.
The vertices $\boldsymbol v_j^{(0)}$ follow from
\eqref{q111:polygon-vertices} with $\ell_j=0$, and edge indices
follow \eqref{q111:curve-walls}.
Open and filled circles mark the four endpoint corners and the
two corners retaining the binomial power $f$ in
\eqref{q111:corner-symbol}.
The continued complex wall shifts supply the constant term
in \eqref{q111:polygon-area}.}
\label{q111:fermi-polygon}
\end{figure}

Each corner of the leading Fermi polygon is dual to an edge of
this exponent hull. The four edges containing only their endpoint
monomials have $\mathfrak n=1$. The upper and lower horizontal
edges retain the full binomial with $\mathfrak n=f$, giving
$\boldsymbol v_3^{(0)},\boldsymbol v_6^{(0)}$ in
Figure~\ref{q111:fermi-polygon}.
For the cyclic endpoints $j,j+1$, write
$L_a=\boldsymbol n_a\cdot\boldsymbol z+\ell_a$ with
$\boldsymbol z=(x,p)$. The monomials on the edge sum to
\begin{equation}
 O_{W,j}^{\mathrm{edge}}
 =\left(\e^{L_j/\mathfrak n}
       +\e^{L_{j+1}/\mathfrak n}\right)^{\mathfrak n}\,.
 \label{q111:edge-symbol}
\end{equation}
The exponentials use the continued logarithms in
\eqref{q111:curve-walls}; for $\mathfrak n=f$ they reproduce
all $f+1$ terms of the binomial, including their phases.

First set the coefficient logarithms to zero and introduce
real linear coordinates by
\begin{equation}
 m x_0=\frac{(\boldsymbol n_j+\boldsymbol n_{j+1})
                  \cdot\boldsymbol z}{2}\,,\qquad
 n p_0=\frac{(\boldsymbol n_{j+1}-\boldsymbol n_j)
                  \cdot\boldsymbol z}{\mathfrak n}\,.
 \label{q111:corner-real-coordinates}
\end{equation}
Their Jacobian is $\kappa_j/(mn\mathfrak n)$, so choosing
$m,n>0$ with $mn\mathfrak n=\kappa_j$ makes this a real
symplectic map.

\begin{samepage}
Restoring the coefficient logarithms translates these coordinates by
$\Delta x=(\ell_j+\ell_{j+1})/(2m)$ and
$\Delta p=(\ell_{j+1}-\ell_j)/(n\mathfrak n)$.
For complex $\ell_a$, this affine continuation preserves the
holomorphic symplectic form and sends the real plane to a
complex contour. Writing the resulting local coordinates again
as $(x,p)$ and $\kappa_j$ as $\kappa$ gives
\begin{equation}
 O_W=\e^{m x}[2\cosh(np/2)]^{\mathfrak n}\,,\qquad
 \kappa=mn\mathfrak n\,,\quad m,n>0 \,.
 \label{q111:corner-symbol}
\end{equation}
\end{samepage}
The four endpoint corners have $\kappa=f(1-d)$ or $f(1+d)$,
each twice, while the two binomial corners have
$\kappa=f(1\pm2d)$.
For real $\ell_a$ the translations act on the smooth corner
and its asymptotic walls together within the real plane.
We evaluate the classical and formal quantum corrections there,
then analytically continue the subtracted results with the
branches fixed above. The sharp Hamiltonian in the real local
model is $mx+\mathfrak n n|p|/2$; subtracting it and integrating gives
\begin{equation}
 \delta V_{\mathrm{cl}}\big|_{\mathrm{corner}}
 =-\frac{\mathfrak n}{m}
      \int_{\mathbb R}\log(1+\e^{-n|p|})\,\rd p
 =-\frac{\mathfrak n^2\pi^2}{6\kappa}\,.
 \label{q111:corner-classical}
\end{equation}
The last equality follows by integrating the alternating
exponential series on each half-line.

For the formal Wigner expansion we hold the coefficients of
the physical Weyl-ordered curve fixed while varying $\hbar$
\cite[Appendix~C, footnote~24]{Hristov:2026zjh}.
Set $y(p)=\mathfrak n\log[2\cosh(np/2)]$,
$X=m\widehat x$ and $Y=y(\widehat p)$.
The Weyl quantization of \eqref{q111:corner-symbol} is
$\e^{X/2}\e^Y\e^{X/2}$.
Since functions of $\widehat p$ form an abelian ideal under
commutation with $X$, the symmetric BCH
series gives the formal identity\footnote{
This is an abelian-ideal specialization of the BCH formula;
see \cite[Sec.~3.4]{VanBrunt:2018bch}.
For a direct derivation, set $D=\operatorname{ad}_X$ and
$U(t)=\e^{-tX}\e^{t(X+F)}$ with $F=F(\widehat p)$.
Then $U'(t)=(\e^{-tD}F)U(t)$, and the functions
$\e^{-tD}F$ commute for different $t$. Hence
$\e^{X+F}=\e^X\exp[\frac{1-\e^{-D}}{D}F]$.
Comparing with
$\e^{X/2}\e^Y\e^{X/2}=\e^X\exp(\e^{-D/2}Y)$
gives $F=\frac{D}{2\sinh(D/2)}Y$.
The quotients are understood as regular formal series at $D=0$.}
\begin{equation}
 \log(\e^{X/2}\e^Ye^{X/2})
 =X+\frac{\operatorname{ad}_X}
             {2\sinh(\operatorname{ad}_X/2)}Y\,,\qquad
 \operatorname{ad}_X=\ii\hbar m\partial_p \,.
 \label{q111:corner-BCH}
\end{equation}
Its formal Weyl Hamiltonian is $\mathsf H_W=mx+F_\hbar(p)$,
where
$F_\hbar=y+\hbar^2m^2y''/24+
7\hbar^4m^4y^{(4)}/5760+\cdots$.
Since $\mathsf H_W$ is linear in $x$, the fixed-energy
boundary shifts by $\delta x(p)=-(F_\hbar(p)-y(p))/m$.
Integrating this displacement termwise in the formal series gives
\begin{equation}
 \begin{aligned}
 \delta V_{\mathrm q}\big|_{\mathrm{corner}}
 &=-\frac1m\int_{\mathbb R}(F_\hbar-y)\,\rd p\\
 &=-\frac{\hbar^2m}{24}[y']_{-\infty}^{+\infty}
   -\frac{7\hbar^4m^3}{5760}[y^{(3)}]_{-\infty}^{+\infty}
   -\cdots\,.
 \end{aligned}
 \label{q111:corner-quantum-area-integral}
\end{equation}
Here $y'(\pm\infty)=\pm\mathfrak n n/2$, whereas every
$y^{(2j-1)}$, $j\ge2$, decays at both ends. Thus all higher
formal coefficients integrate to zero, and the polynomial
corner area receives only the order-$\hbar^2$ contribution
\begin{equation}
 \delta V_{\mathrm q}\big|_{\mathrm{corner}}
                         =-\frac{\kappa\hbar^2}{24}\,.
 \label{q111:corner-quantum}
\end{equation}
The order-$\hbar^2$ term agrees with the general-flavor
corner calculation in \cite[footnote~21]{Hristov:2026zjh}.
The boundary argument above also controls the higher formal
orders for the source-dependent corners in
\eqref{q111:corner-symbol}.

The Wigner functional-calculus terms in the spectral projector
give no further polynomial contribution to the state count.
Locally the Hamiltonian is $\mathsf H_W=mx+F_\hbar(p)$,
so their coefficients depend only on $p$ and the accompanying
delta derivatives integrate to zero over $x$.
The corner-cut boundary terms are exponentially small because
the curvature derivatives of $F_\hbar$ decay at cuts where
$|p|$ grows linearly with $E$
\cite[Eqs.~(5.59)--(5.63)]{Marino:2011eh}.

Summing the six corners gives
\begin{equation}
 \delta V_{\mathrm{cl}}=-\pi^2
 \left[\frac2{3f(1-d^2)}+\frac f{3(1-4d^2)}\right]\,,
 \qquad
 \delta V_{\mathrm q}=-\frac{f\hbar^2}{4}\,.
 \label{q111:corner-sum}
\end{equation}
At $\hbar=2\pi$ the quantum term cancels the constant in
\eqref{q111:polygon-area}. If the resulting perturbative
volume is $v_2E^2+v_0$, division by the phase-space cell
$2\pi\hbar=4\pi^2$ gives the smooth state-counting
polynomial $(v_2E^2+v_0)/(4\pi^2)$.
The Sommerfeld relation \eqref{fg:Sommerfeld} therefore yields
\begin{equation}
 \cC_Q=\frac{v_2}{4\pi^2}\,,\qquad
 \cB_Q=\frac{v_0}{4\pi^2}+\frac{v_2}{12}\,,
 \label{q111:Sommerfeld}
\end{equation}
which gives \eqref{q111:deformed-CB}. The step from the
complex Weyl symbol to the spectral counting function uses
the continuation assumed in
\cite[Eq.~(2.50) and footnote~10]{Hristov:2026zjh}.
It is additional to the exact operator reduction and the
integrated formal corner identity.

\subsection{The exact localized source series}
\label{q111:source-series}

On the round family \eqref{q111:round-family}, the character
\eqref{q111:Hloc} and its Barnes determinant are
\begin{equation}
 \begin{aligned}
 H_{\mathrm{loc}}(t;d)
 &=\sum_{\epsilon=\pm1}
 \frac{\e^{-(2+2\epsilon d)t}-\e^{-2t}}
      {(1-\e^{-t})^3(1-\e^{-(1+2\epsilon d)t})}\,,\\
 \cA_{\mathrm{loc}}(d)
 &=-\sum_{\epsilon=\pm1}
 \log S_4(2+2\epsilon d\mid1,1,1,1+2\epsilon d)\,.
 \end{aligned}
 \label{q111:source-sine}
\end{equation}
Combining the two surface contributions gives
\begin{equation}
 H_{\mathrm{loc}}(t;d)=
 \frac{\sinh(dt)}{8\sinh^3(t/2)}
 \left[\frac1{\sinh((1-2d)t/2)}
             -\frac1{\sinh((1+2d)t/2)}\right]\,.
 \label{q111:source-hyperbolic}
\end{equation}
The two factors odd in $d$ give a quadratic zero. At this order
the Mellin transform takes the form
\begin{equation}
 \begin{aligned}
 [d^2]H_{\mathrm{loc}}(t;d)
 &=\frac{t^2\cosh(t/2)}{4\sinh^5(t/2)}
   =\frac{t^2}{3}\sum_{n\geq1}(n^4-n^2)\e^{-nt}\,,\\
 [d^2]\zeta_{H_{\mathrm{loc}}}(s)
 &=\frac{s(s+1)}3\,[\zeta(s-2)-\zeta(s)]\,.
 \end{aligned}
 \label{q111:source-quadratic-zeta}
\end{equation}
Its derivative at $s=0$ is $1/6$, as used in
\eqref{q111:source-susceptibility}. At general order the
geometric series gives, for $\ell\geq1$,
\begin{equation}
 [d^{2\ell}]H_{\mathrm{loc}}(t;d)=
 \frac{2^{2\ell+1}t^{2\ell}}{(2\ell)!}
        \sum_{n\geq1}S_\ell(n)\e^{-nt}\,,\qquad
 S_\ell(n)=\sum_{a=1}^{n-1}(n-a)a^{2\ell}\,.
 \label{q111:source-polynomial}
\end{equation}
The multiplicity initially appears as
$\sum_{m=0}^{n-2}\binom{n-m}{2}
[(m+1)^{2\ell}-m^{2\ell}]$, which reduces to $S_\ell(n)$
after shifting the first summand. This polynomial is even
because $S_\ell(n+1)-2S_\ell(n)+S_\ell(n-1)=n^{2\ell}$ and reflection
preserves the initial values $S_\ell(0)=S_\ell(1)=
S_\ell(-1)=0$. Writing $S_\ell(n)=\sum_jc_{\ell j}n^j$,
one obtains the finite formula
\begin{equation}
 [d^{2\ell}]\cA_{\mathrm{loc}}
 =\frac{2^{2\ell}}{\ell}
       \sum_jc_{\ell j}\zeta(2\ell-j)\,.
 \label{q111:source-all-orders}
\end{equation}
Indeed the Mellin transform contains
$\Gamma(s+2\ell)/\Gamma(s)$, whose derivative at zero is
$(2\ell-1)!$, and the even polynomial gives no zeta pole.
The first terms are
\begin{equation}
 \cA_{\mathrm{loc}}=
 \frac{d^2}{6}
 +\left(\frac13+\frac{\pi^2}{15}\right)d^4
 +\left(\frac89+\frac{4\pi^2}{9}
                   -\frac{8\pi^4}{567}\right)d^6+O(d^8)\,.
 \label{q111:source-expansion}
\end{equation}
The Mellin integral starts in $\Re s>3$. On compact
subdomains of $|d|<1/2$, source derivatives decay
uniformly at large $t$. Subtracting the $t^{-3}$ and
$t^{-1}$ terms near zero gives uniform meromorphic
continuation at $s=0$, justifying the source
differentiation.

\subsection{Source-sensitive numerical evidence}
\label{q111:source-numerics}

The test of gauge enhancement in Section~\ref{q111:tests}
compares the invariant, resolved and enhanced constants with
the normalized Fredholm determinant. At $f=3,d=1/6$ on
\eqref{q111:round-family}, the resolved weights
\eqref{q111:resolved-weights}, including the external pair
$(b,b^{-1})=(1,1)$, are
\begin{equation}
 \begin{gathered}
 \alpha=-s/3\,,\qquad \lambda=-1+(s-\tau)/6\,,\qquad
 \epsilon_+=\tau/6\,,\quad\epsilon_-=-1+s/6\,,\\
 \boldsymbol w_{s\tau j}=
 (1,1,\alpha,\lambda,
       (3-j)\epsilon_+-j\epsilon_-,
       -(2-j)\epsilon_++(j+1)\epsilon_-)\,,
 \quad j=0,1,2 \,.
 \end{gathered}
 \label{q111:source-chart-weights}
\end{equation}
Summing the smooth character \eqref{eq:smooth-character}
over these charts and specializing the supported character
\eqref{q111:Hloc} gives the Laurent expansions
\begin{equation}
 \begin{aligned}
 H_{\mathrm{res}}(t)&=
 \frac{297}{140t^3}+\frac{461}{560t}
                           -\frac{24169}{100800}t+O(t^3)\,,\\
 H_{\mathrm{loc}}(t)&=
 \frac1{4t^3}-\frac1{48t}+\frac{t}{8640}+O(t^3)\,.
 \end{aligned}
 \label{q111:source-laurent}
\end{equation}
The subtracted Mellin integral \eqref{eq:subtracted-determinant}
fixes the finite parts, with the three prescriptions related by
\eqref{q111:enhanced-character}.\footnote{
The equivalent positive-period Barnes representation
\eqref{sine:q111-constant} provides an internal consistency check.
Increasing arithmetic precision from 65 to 85 digits, raising the
local series order from 18 to 24 in $t^2$, and moving the integration
junction from $0.15$ to $0.10$ changed
$\cA_{\mathrm{res}}$ by less than $1.4\times10^{-40}$.
The Barnes result agrees to $7.8\times10^{-45}$.}
The absolute constants are
\begin{equation}
 \begin{aligned}
 \cA_{\mathrm{inv}}&=-0.759843293476\ldots\,,\\
 \cA_{\mathrm{res}}&=-0.748866136465\ldots\,,\\
 \cA_Q&=-0.715934665433\ldots\,,
 &\cA_{\mathrm{loc}}&=0.005488578505\ldots\,.
 \end{aligned}
 \label{q111:source-candidates}
\end{equation}

Following the numerical procedure in
Appendix~\ref{app:numerical-extraction}, the independent
microscopic calculation discretizes \eqref{q111:Fredholm-exact}
before composing its two integral operators. On the round family \eqref{q111:round-family},
$C_b^{\mathsf T}=C_a$. The unitary change to $t=\pi\sigma$
turns both into convolution by
$K_{\pi d}(t)=[2\pi\cosh(t+\ii\pi d)]^{-1}$, with the
factor $1/\pi$ supplied by the integration measure.
The principal grid has spacing $h=0.075$, 935 nodes and cutoff $35.025$.
At $\mu=72$, changing to $(h,L)=(0.0625,35)$ and
separately to $(0.075,42)$ changes $J$ by
$-3.22\times10^{-12}$ and $-1.08\times10^{-18}$.
The finite-matrix arithmetic radii are below
$6\times10^{-42}$. The continuum variations and the
finite-$\mu$ drift are assessed separately.

The microscopic quantum curve gives
$\cC_Q=81/(280\pi^2)$ and $\cB_Q=-271/1120$ in
\eqref{q111:deformed-CB}. Subtracting the corresponding
cubic and linear terms gives
\begin{equation}
\begin{array}{c|rr}
\mu & J-\cC_Q\mu^3/3-\cB_Q\mu
    & \text{difference from }\cA_Q\\[0.5ex] \hline
\rule{0pt}{2.8ex}
56 & -0.715917816033421709 & 1.68494\times10^{-5}\\
64 & -0.715931645070785045 & 3.02036\times10^{-6}\\
72 & -0.715934122908606986 & 5.42525\times10^{-7}
\end{array}
\label{q111:source-effective-values}
\end{equation}
The drift dominates the observed continuum changes.
Free centered-cubic fits give the complementary test
\begin{equation}
 \begin{array}{c|rrr}
 \mu\text{ window}&\delta\cC_Q&\delta\cB_Q&\delta\cA_Q\\[0.5ex] \hline
\rule{0pt}{2.8ex}
 32,40,48&4.02096\times10^{-7}&-8.35251\times10^{-4}&2.53635\times10^{-2}\\
 40,48,56&5.85453\times10^{-8}&-1.68304\times10^{-4}&6.01474\times10^{-3}\\
 48,56,64&8.88079\times10^{-9}&-3.37468\times10^{-5}&1.38680\times10^{-3}\\
 56,64,72&1.38564\times10^{-9}&-6.72434\times10^{-6}&3.12299\times10^{-4}
 \end{array}
 \label{q111:source-free-fits}
\end{equation}
Each row interpolates three points and has no residual
degrees of freedom. Earlier points use $h=0.1,L=35$,
while the final row lies entirely on the finer grid. Its
intercept shift is much smaller than either separation
between the three prescriptions in
\eqref{q111:source-candidates}.

\subsection{Other sphere loci and asymptotic control}
\label{q111:app-numerics}

The round $f=1$ profile distinguishes $\cB_Q=0$ in
\eqref{q111:SC-CB} from the earlier $\cB_Q=1/6$ conjecture
\cite[Eq.~(5.11)]{Geukens:2024zmt}, while also testing the
constant \eqref{q111:round-A}.
At $f=1,b=1,r_i=0$,\footnote{
\interlinepenalty=10000 \postdisplaypenalty=10000
The equal homogeneous charges $1/3$ in \eqref{q111:segre},
with equal flavor charges, give the divisor assignment
$(\Delta_a,\Delta_b,\Delta_p,\Delta_q)=(2/3,1/3,2/3,2/3)$.
Displacing the first-node contours by $-\ii Q/24$ and the
second-node contours by $+\ii Q/24$ gives the symmetric
charges $(1/2,1/2,3/4,3/4)$ in \eqref{q111:dictionary}.
The chiral centers remain in the pole-free strip $[Q/8,Q/3]$.
For the real parts $x_i,y_i$ of the integration variables,
\begin{equation*}
 E_N(x,y)=\sum_{i,j}|x_i-y_j|
 -\sum_{i<j}\bigl(|x_i-x_j|+|y_i-y_j|\bigr)
 =\int_{\mathbb R}(n_x(v)-n_y(v))^2\,\rd v\geq0\,,
\end{equation*}
where $n_x(v)=\#\{i:x_i<v\}$.
Throughout the deformation the integrand is bounded, up to a
constant, by
$\exp[-\pi Q E_N(x,y)-\pi Qf\sum_i(|x_i|+|y_i|)/4]$.
The flavor term controls the common translation direction,
so all contour boundary terms vanish. The shifts have unit
Jacobian and leave the zero-FI, zero-level classical factor
unchanged, establishing equality of the normalized finite-rank
integrals. This contour equivalence holds for every $b>0$
and positive integer $f$, although symmetric sources lie on
\eqref{q111:cauchy-locus} only at $b=1$.
}
five grand-potential values at
$\mu=24,28,32,36,40$ were evaluated with
$h=0.125,L=60$ and 70 working digits. Fitting
$\cC\mu^3/3+\cB\mu+\cA$ on the last window
$(32,36,40)$ gives coefficient differences
$(4.04\times10^{-15},-5.64\times10^{-12},
1.41\times10^{-10})$ from
$(3/(4\pi^2),0,-\zeta(3)/(2\pi^2))$.
At $\mu=40$, changing $h$ to $0.1$ shifts $J$
by $-5.77\times10^{-13}$, while increasing only $L$ to 70
shifts it by $-8.51\times10^{-13}$.
For a held-out check, we fit the same three-parameter polynomial
by unweighted least squares to $\mu=24,28,32,36$, using the
centered variable $u=\mu-30$. The prediction at the withheld
point $\mu=40$ has absolute error $5.50\times10^{-9}$.

To test $\cB$ independently of all other polynomial coefficients,
we allow a general cubic
$P(\mu)=a_3\mu^3+a_2\mu^2+\cB\mu+a_0$ and use the four nodes
$(\mu_1,\ldots,\mu_4)=(28,32,36,40)$. Lagrange interpolation gives
\begin{equation}
 \ell_i(\mu)=\prod_{j\ne i}
       \frac{\mu-\mu_j}{\mu_i-\mu_j}\,,\qquad
 P(\mu)=\sum_{i=1}^4 P(\mu_i)\ell_i(\mu)\,.
 \label{q111:interpolation-basis}
\end{equation}
Differentiating at zero isolates its linear coefficient:
$\sum_i w_iP(\mu_i)=P'(0)=\cB$, where $w_i=\ell_i'(0)$ and
\begin{equation}
 (w_1,w_2,w_3,w_4)=
 \left(-\frac{121}{12},\frac{223}{8},
       -\frac{103}{4},\frac{191}{24}\right)\,,\qquad
 \sum_i|w_i|=\frac{215}{3}\,.
 \label{q111:interpolation-weights}
\end{equation}
Writing $R_i=J(\mu_i)-P(\mu_i)$, the triangle inequality gives
\begin{equation}
 \max_i|R_i|\geq
 \frac{\left|\sum_iw_iJ(\mu_i)-\cB\right|}
      {\sum_i|w_i|}\,.
 \label{q111:interpolation-remainder-bound}
\end{equation}
The evaluated data give $\sum_iw_iJ(\mu_i)\simeq -1.58\times10^{-9}$.
For $\cB=1/6$, the right-hand side is
$2.32558\ldots\times10^{-3}\simeq2.33\times10^{-3}$.

At finite squashing we test the same three spectra on the
balanced locus $r_1=d=(b^2-1)/(2(b^2+1))$, $e=0$, of
\eqref{q111:cauchy-locus}.
The independently evaluated candidates and the fitted
asymptotic ranges are
\begin{equation}
 \begin{array}{cc|rrrr}
 f&b^2&\cA_{\mathrm{inv}}&\cA_{\mathrm{res}}&\cA_Q
          &\text{fitted range}\\[0.5ex] \hline
\rule{0pt}{2.8ex}
 2&2&-0.416738&-0.408829&-0.393012&[-0.394170,-0.391760]\\
 2&3&-0.477801&-0.444540&-0.378017&[-0.383586,-0.372799]\\
 3&2&-0.842269&-0.826451&-0.778998&[-0.781469,-0.776316]
 \end{array}
 \label{q111:enhancement-numerics}
\end{equation}
These ranges are the spread over the five remainder
ansatzes
\begin{equation}
 J(\mu)=\cC\mu^3/3+D_\mu\mu^2+\cB\mu+\cA+
 E_\mu(\mu/\mu_0)^p \e^{-\beta_\mu(\mu-\mu_0)}\,,
 \qquad p=-2,-1,0,1,2\,.
 \label{q111:fit-model}
\end{equation}
For each $p$, the six continuous parameters are free,
and $\mu_0$ is the first point of the window. The
seven-point windows are
$(20,24,28,40,48,56,64)$,
$(28,32,36,40,48,56,64)$, and
$(40,44,48,52,56,60,64)$, respectively.
They have one residual degree of freedom, so the ranges
are sensitivity estimates, not confidence intervals.
For the $f=3$ profile, withholding $\mu=64$ gives
prediction errors between $-3.22\times10^{-6}$ and
$2.23\times10^{-6}$. Refining only that endpoint shifts
the intercept by at most $6.3\times10^{-6}$.
In the basis
$\cA=\cA_{\mathrm{inv}}+m_{\mathrm{loc}}\cA_{\mathrm{loc}}$,
the fitted range is $m_{\mathrm{loc}}\in[7.69,8.34]$,
separating the adjoint value $8$ from the Cartan value $2$.

\subsection{Finite refinement at coincident sources}
\label{q111:IIAcoalescence}

At coincident sources $r=r_1=0$, the apparent $1/r$ poles
in \eqref{q111:IIArefinement} cancel between the two
$A$-fixed points. Put $D_d=1-d^2$,
$\mathscr N_0=\mathscr N_{g,n}(0,d)$ and
$\mathscr N_1=\partial_z\mathscr N_{g,n}(0,d)$, with
$\mathscr N_{g,n}$ defined in \eqref{q111:IIAnumerator}.
Expansion of the paired rational functions gives
\begin{equation}
 \mathcal I_{g,n}(0,d,e)=
 -8\sum_{\tau=\pm1}\left[
 \frac{\mathscr N_1/D_d-2\mathscr N_0/D_d^2}{(1+\tau e)^{2g-2}}
 -\frac{(2g-2)\mathscr N_0/D_d}{(1+\tau e)^{2g-1}}\right]\,.
 \label{q111:IIAIwall}
\end{equation}
\begin{samepage}
This is also the fixed-curve integral \eqref{iia:fixedcurve},
with $\eta_A^2=0$.
To evaluate $\mathscr N_0$ and $\mathscr N_1$, use the generating
functions $R(y;\boldsymbol x)$ and $J(y;\boldsymbol x)$ in
\eqref{iia:generators}, whose coefficients are the finite
polynomials \eqref{iia:finiteRJ}, along the normalized-root path
\eqref{q111:IIAnormalized}. A bar denotes evaluation at $z=0$,
and a dot the $z$-derivative there, with $d,y$ fixed.
With $x_\pm=(1\pm d)/2$, their defining products reduce to
\begin{equation}
 \overline R(y)=S(y)\,,\qquad
 \overline J(y)=\frac{S(y)}{S(x_+y)S(x_-y)}\,.
 \label{q111:IIAgeneratorswall}
\end{equation}
Logarithmic differentiation uses
$\partial_z\boldsymbol x=(-1,1/2,1/2)$.
Expanding $\log S$ in its Bernoulli series and extracting
coefficients from
$\dot R=\overline R\,\partial_z\log R|_{z=0}$ gives
\begin{equation}
 \overline R_\ell=\frac1{4^\ell(2\ell+1)!}\,,\qquad
 \dot R_\ell=\sum_{j=1}^{\ell}
 \frac{B_{2j}(1-x_+^{2j-1}-x_-^{2j-1})}{(2j)!}
                                      \overline R_{\ell-j}\,.
 \label{q111:IIARwall}
\end{equation}
\end{samepage}
The partition sum for $J_\ell$ in \eqref{iia:finiteRJ}, evaluated with
$\gamma_j=B_{2j}(1-x_+^{2j}-x_-^{2j})/[2j(2j)!]$,
gives $\overline J_\ell$. The same coefficient extraction from
$\dot J=\overline J\,\partial_z\log J|_{z=0}$ gives
\begin{equation}
 \dot J_g=-\sum_{j=1}^{g}
 \frac{B_{2j}(x_+^{2j-1}+x_-^{2j-1})}{2(2j)!}
                                      \overline J_{g-j}\,.
 \label{q111:IIAJwall}
\end{equation}
With $E_{r,n}$ from \eqref{iia:external}, set
$\Sigma_0=\sum_{\ell=0}^{n}\overline R_\ell
E_{g-\ell,n-\ell}$ and
$\Sigma_1=\sum_{\ell=0}^{n}\dot R_\ell
E_{g-\ell,n-\ell}$. Differentiating
\eqref{q111:IIAnumerator} then yields
\begin{equation}
 \begin{aligned}
 \mathscr N_0&=\frac{D_d}{4}\Sigma_0
                   -\mathbf1_{n=g-1}\overline J_g\,,\\
 \mathscr N_1&=\frac{D_d-2}{4}\Sigma_0+\frac{D_d}{4}\Sigma_1
                   -\mathbf1_{n=g-1}\dot J_g \,.
 \end{aligned}
 \label{q111:IIANwall}
\end{equation}
These expressions evaluate all grades at arbitrary $d,e$.

At $d=0$ the path \eqref{q111:IIAnormalized} coincides with the
ABJM fixed-curve path in Appendix~\ref{flat:IIA-fixedcurves}.
The derivative identities \eqref{flat:app-pair-derivatives} give
$\dot R_0=0$ and
$\dot R_\ell=(2-2\ell)\overline R_\ell$ for $\ell\ge1$,
together with $\overline J_g=B_{2g}/[4^g(2g)!]$ and
$\dot J_g=4g\overline J_g$ for $g\ge2$.
Setting also $e=0$ and substituting \eqref{q111:IIANwall}
into \eqref{q111:IIAIwall} therefore gives, for $g\ge2$,
\begin{equation}
 \boxed{\begin{aligned}
 \mathcal I_{g,n}(0,0,0)
 ={}4\left[(2g+1)E_{g,n}
       +\sum_{\ell=1}^{n}
        \frac{(2g+2\ell-1)E_{g-\ell,n-\ell}}
             {4^\ell(2\ell+1)!}\right]
 +\mathbf1_{n=g-1}
                 \frac{32gB_{2g}}{4^g(2g)!}\,.
 \end{aligned}}
 \label{q111:IIAsymmetricgrades}
\end{equation}

\begin{samepage}
For the finite coefficient $\alpha_1$ in \eqref{q111:IIAalpha},
return to general $d,e$ and combine the two signed charts before
taking $r\to0$. Writing $\delta=-2a_0r$, the data in
\eqref{q111:IIAtowers} match the coalescing pair of
\eqref{iia:coincident-character}, with
$\vartheta=1/2$, $\mathfrak k=f$ and
\begin{equation}
 U=a_0(1+d)\,,\qquad V=a_0(1-d)\,,\qquad
 h_\tau=a_0(1+\tau e)\,,\qquad a_0=Q/2\,.
 \label{q111:IIAcoalescence-data}
\end{equation}
Their spacings are $h_{s\tau}=h_\tau-s\delta/2$, so the
paired limit retains the circle-spacing variation.
The finite-term formula \eqref{iia:coincident-alpha} gives
\begin{equation}
 \alpha_1=2D_{\mathcal U}
 -\frac1{12}\sum_{\tau=\pm1}\log\frac{h_\tau}{2\pi}\,,
 \qquad D_{\mathcal U}=\mathscr D[\mathcal U_{1/2}]\,,
 \label{q111:IIAalpha1wall}
\end{equation}
with $D_{\mathcal U}$ evaluated by \eqref{iia:coincident-Barnes}.
\end{samepage}

The same coalesced character proves an exact round-sphere identity
at $b=1,d=0$, with $|e|<1$ still arbitrary. Now $a_0=U=V=1$,
so $N_0=0$ in \eqref{iia:coincident-kernels}, giving
$\mathcal R=0$ and $\mathcal U_{1/2}(t)=1/[4\sinh^2(t/2)]$.
The supported character \eqref{q111:Hloc} also vanishes.
Thus the complete character \eqref{q111:IIAcircle} becomes
\begin{equation}
 \begin{aligned}
 H_{\mathrm{enh},f}(t)
 &=\frac1{4\sinh^2(t/2)}
       \sum_{\tau=\pm1}\coth\frac{f(1+\tau e)t}{2}\\
 &=\frac12\sum_{\tau=\pm1}
                   H^{\mathrm B}_{2f(1+\tau e)}(t)\,,
 \end{aligned}
 \label{q111:IIAcharacter-round}
\end{equation}
where $H^{\mathrm B}_q$ is the ABJM character
\eqref{flat:constant-map-character}.
Since $r=d=0$ gives $r_2=r_3=e/2$ in \eqref{q111:chamber},
linearity of the normalized Mellin functional
\eqref{eq:determinant-functional} proves \eqref{q111:IIApureFI},
including its finite normalization.

\section{Conifold geometry and normalized determinants}
\label{con:app}

\subsection{The intrinsic and resolved index identity}
\label{con:app-character}

We derive the exceptional character \eqref{con:exceptional-character}
by comparing the resolved and intrinsic indices.
The two internal charts have multiplicative variables
\begin{equation}
 (\xi,X,Y,Z)\,,\qquad(\xi^{-1},\xi X,\xi Y,Z)\,,
 \label{con:chart-characters}
\end{equation}
with external characters $q_1,q_2$.
The four ambient conifold
coordinates have weights $X,Y,\xi X,\xi Y$,
and the relation has weight $\chi_F=\xi XY$.
The structure-sheaf identity is
\begin{equation}
 \frac1{(1-\xi)(1-X)(1-Y)}
 +\frac1{(1-\xi^{-1})(1-\xi X)(1-\xi Y)}
 =\frac{1-\chi_F}
 {(1-X)(1-Y)(1-\xi X)(1-\xi Y)}\,.
 \label{con:structure-identity}
\end{equation}
Multiplication by the common denominator reduces
it to
$(1-\xi X)(1-\xi Y)-\xi(1-X)(1-Y)
=(1-\xi)(1-\chi_F)$.
The intrinsic tangent--cotangent complex \eqref{eq:LCI}
multiplies the right-hand side by
\begin{equation}
 \frac{
 \sum_{\eta\in\{q_1,q_2,Z,X,Y,\xi X,\xi Y\}}
                    (\eta^{-1}-\eta)
                 -(\chi_F^{-1}-\chi_F)}
 {(1-q_1)(1-q_2)(1-Z)}\,.
 \label{con:intrinsic-character}
\end{equation}
The normal subtraction is essential here.
In the difference from the two smooth-chart characters
\eqref{eq:smooth-character}, \eqref{con:structure-identity}
cancels all external and $Z$-tangent terms.
The remaining numerator, over the common
conifold denominator, is
$(1+\chi_F^{-1})(1-X)(1-Y)(1-\xi X)(1-\xi Y)$.
Therefore
\begin{equation}
 H_{\mathrm{res}}-H_{\mathrm{vir}}
 =\frac{1+\chi_F^{-1}}
       {(1-q_1)(1-q_2)(1-Z)}\,.
 \label{con:raw-character-difference}
\end{equation}
The Calabi--Yau character condition is
$q_1q_2Z\chi_F=1$. Thus
$\chi_F^{-1}$ is the canonical character
on $\mathbb C^2_{\mathrm{ext}}\times\mathbb C_z$.
At the sphere specialization $Z=\e^{vt}$,
$\chi_F=\e^{w_Ft}$, polarization of $Z$
gives \eqref{con:exceptional-character}.
The expression is symmetric under exchanging
the conifold doublets, proving equality of the
two small-resolution tangent characters.

For completeness the positive-period reduction
can be established without chart regulators.
Using the positive weights \eqref{con:positive-weights}, set
$(a_1,a_2,a_3,a_4)=(a_{++},a_{+-},a_{-+},a_{--})$. Since
$a_1+a_4=w_F$,
\begin{equation}
 \frac{1-\e^{-w_Ft}}{\prod_{i=1}^{4}(1-\e^{-a_it})}
 =
 \frac1{(1-\e^{-a_1t})(1-\e^{-a_2t})(1-\e^{-a_3t})}
 +\frac{\e^{-a_4t}}
 {(1-\e^{-a_2t})(1-\e^{-a_3t})(1-\e^{-a_4t})}\,.
 \label{con:positive-partial-fraction}
\end{equation}
Together with the polarized numerator in
\eqref{con:intrinsic-positive}, this expresses the
intrinsic determinant as a finite sum of
six-period Barnes derivatives. Combining their
reflected terms gives \eqref{con:finite-sine-reduction}.
All arguments and their reflections
are positive in \eqref{con:charges}. In particular,
$a_{s\tau}<w_F<Q$. This makes the normalized
constant directly regular at coincident Cartan
sources.

\subsection{The singular-circle cap}
\label{con:app-cap}

To identify the spinorial shift in the wrapped determinant
\eqref{con:hyper}, keep the radius ratio $n>0$ arbitrary.
The worldvolume metric then reads
\begin{equation}
 \rd s^2_{\mathbb H^4_L\times S^1_{nL}}
 =L^2(\rd\eta^2+\sinh^2\eta\,\rd\Omega_3^2
                                      +n^2\rd\varphi^2)\,.
 \label{con:worldvolume-metric}
\end{equation}
The change $\sinh\eta=\tan\alpha$ gives
\begin{equation}
 \rd s^2=
 \frac{L^2}{\cos^2\alpha}
 \left(\rd\alpha^2+\sin^2\alpha\,\rd\Omega_3^2
                       +n^2\cos^2\alpha\,\rd\varphi^2\right)\,,
 \qquad 0\leq\alpha<\pi/2 \,.
 \label{con:cap-map}
\end{equation}
For integer $n$, the bracket is the $n$-branched five-sphere
metric. Its supersymmetric resolution extends to real $n>0$.
Put $\vartheta=\pi/2-\alpha$, so that the circle collapses
at $\vartheta=0$, and replace $\rd\vartheta^2$ in the
compactified metric by
$\rd\vartheta^2/\mathfrak f_\varepsilon(\vartheta)$.
The profile is smooth in $\vartheta^2$ near zero, satisfies
$\mathfrak f_\varepsilon(\vartheta)=n^{-2}+O(\vartheta^2)$
and equals one for $\vartheta>\varepsilon$
\cite[eqs.~(2.27)--(2.28)]{Hama:2014iea}.
The normal metric is then
$n^2(\rd\vartheta^2+\vartheta^2\rd\varphi^2)$
to leading order, with the prescribed $2\pi$ angular period.

Choose the component of the supersymmetry doublet whose
regular polar-frame phase is $\e^{-\ii\varphi/2}$.
In the convention of \cite[eqs.~(1.18)--(1.23)]{Alday:2014fsa},
the R-symmetry connection on the resolved cap is
\begin{equation}
 A_R=\bigl(1-n\sqrt{\mathfrak f_\varepsilon(\vartheta)}\bigr)
                  \rd\varphi\,,\qquad
 D\epsilon=\nabla\epsilon+\frac{\ii}{2}A_R\epsilon\,,
 \label{con:cap-R-connection}
\end{equation}
obtained from the lower-sign background in
\cite[eq.~(2.48)]{Hama:2014iea} by the local spin and
R-symmetry frame change
$\epsilon=\e^{-\ii\varphi/2}\xi^1$, with $\xi^1$
denoting the spinor in that reference. Its coefficient is
$O(\vartheta^2)$, so the one-form extends smoothly over
the collapsing circle. Outside the cap it reduces to
$A_R=-(n-1)\rd\varphi$, the flat exterior connection
of \cite{Alday:2014fsa}. Its holonomy is supported by
curvature in the smoothing region. The polar-frame
spinor phase expresses regularity on the normal disk
and introduces no additional flavor Wilson line.
The auxiliary fields in
\cite[eqs.~(2.48) and (2.52)]{Hama:2014iea}
are also part of this rigid supersymmetric background.

Localization on the resolved compact background gives
the periods $(1,1,1/n)$ and the massless midpoint
$1+1/(2n)$ \cite[Section~3.3 and Appendix~B]{Hama:2014iea}.
The actual radius ratio from \eqref{con:join} is $n=2$, giving
\begin{equation}
 Z_{\mathrm{hyp}}^{\mathrm{cap}}
 =S_3(5/4\mid1,1,1/2)^{-1}\,.
 \label{con:cap-determinant}
\end{equation}
This half-period shift comes from the spinorial matter
complex and its R-symmetry coupling, even when the
wrapped-particle central charge vanishes.
The free-circle action has weight one on
$\Omega_X=\rd z\wedge\Omega_{\mathfrak C}$, so
the parallel-spinor square root has weight
$\pm1/2$, consistent with this cap phase.
For the positive periods in \eqref{con:hyper}, the midpoint
is strictly positive and the matter factor has no zero mode.
Its paired character is odd, so $\zeta_{\mathrm{hyp}}(0)=0$.
Equation~\eqref{geom:scale-invariance} therefore removes
any common scale from the Barnes determinant without
an additional logarithm.

The conformal factor in \eqref{con:cap-map} diverges at
the AdS boundary. The compact calculation consequently
does not establish equality with a normalized relative
determinant on $\mathbb H^4\times S^1$. Our prescription
retains the cap's regular unpaired modes and spinorial
lift, continues the periods to $(b,b^{-1},Qc/2)$, and
uses the same Barnes normalization without a separate
finite boundary factor. This boundary identification
is an assumption already at $n=2$. Its derivation from
the eleven-dimensional theory must also fix the
curved-space couplings and possible finite boundary
counterterms. The absence of a scale logarithm does
not determine those finite terms.

\subsection{Evaluation at the round superconformal point}
\label{con:app-round}

We evaluate the resolved and wrapped contributions to
\eqref{con:round-A} from their spectral multiplicities.
For $\rho=3/4$, $x=y=0$, $b=1$, set
$X=\e^{-t/4}$. Summing \eqref{eq:smooth-character} over
\eqref{con:chart-weights} before taking this coincident-source
limit gives
\begin{equation}
 H_{\mathrm{res},*}(t)=
 -\frac{X^4(2X^8+6X^7+11X^6+19X^5+22X^4
                          +19X^3+11X^2+6X+2)}
 {(X-1)^3(X+1)^3(X^2+1)^2(X^2+X+1)^3}\,.
 \label{con:round-heat}
\end{equation}
The coefficient prescription
\eqref{v52:round-polynomial}--\eqref{v52:round-coefficients}
applies with $L=12$, using $X$ for the fugacity.
The poles lie at twelfth roots of unity and have order at most
three, so $(1-X^{12})^3H_{\mathrm{res},*}$ is the finite
polynomial with coefficients $P_{\mathsf{N}}$.
For $\mathsf{N}\equiv r\pmod{12}$, the polynomial argument in
\eqref{v52:round-coefficients} is $\mathsf{N}/12$, giving
$a_r=\beta_{2,r}/144$, $b_r=\beta_{1,r}/12$ and
$c_r=\beta_{0,r}$ in the expansion
$\sum_{\mathsf{N}\geq1}(a_{\mathsf{N}}\mathsf{N}^2+b_{\mathsf{N}}\mathsf{N}+c_{\mathsf{N}})\e^{-\mathsf{N}t/4}$.
The periodic coefficients are listed in
\eqref{con:round-multiplicities}, with $r=12$ represented by $0$.
\begin{equation}
 \vcenter{\hbox{%
 \small
 \begin{tabular}{c|rrr@{\hspace{9mm}}c|rrr}
 \toprule
 $\mathsf{N}$&$a_{\mathsf{N}}$&$b_{\mathsf{N}}$&$c_{\mathsf{N}}$&
 $\mathsf{N}$&$a_{\mathsf{N}}$&$b_{\mathsf{N}}$&$c_{\mathsf{N}}$\\ \midrule
 1&$1/8$&$11/12$&$-25/24$&7&$1/8$&$5/12$&$-25/24$\\
 2&$1/16$&$-2/3$&$13/12$&8&$1/16$&$-2/3$&$-5/3$\\
 3&$1/72$&$-1/4$&$5/8$&9&$1/72$&$1/4$&$5/8$\\
 4&$1/16$&$2/3$&$-5/3$&10&$1/16$&$2/3$&$13/12$\\
 5&$1/8$&$-5/12$&$-25/24$&11&$1/8$&$-11/12$&$-25/24$\\
 6&$-7/144$&$0$&$11/4$&0&$-7/144$&$0$&$0$\\
 \bottomrule
 \end{tabular}
 }}
 \label{con:round-multiplicities}
\end{equation}
Summing the quadratic, linear and constant geometric series
reconstructs \eqref{con:round-heat}.
The spectral levels are $\mathsf{N}/4$, as fixed by $X=\e^{-t/4}$.

The quadratic sequence equals
$3/32-(-1)^\mathsf{N}/32-\mathbf1_{3\mid \mathsf{N}}/9$.
Its spectral zeta contribution is
\begin{equation*}
 4^s\left(\frac18-\frac14\,2^{-s}-3^{-s}\right)\zeta(s-2)\,,
\end{equation*}
whose derivative gives $9\zeta(3)/(32\pi^2)$.
The remaining sequences are odd and even under
$\mathsf{N}\mapsto12-\mathsf{N}$, respectively. The last two reflection
identities in \eqref{v52:Hurwitz-reflection} then give
\begin{align*}
 \frac6\pi\sum_{r=1}^{5}b_r\operatorname{Cl}_2(\pi r/6)
       &=\frac G{2\pi}
                  +\frac{2\operatorname{Cl}_2(\pi/3)}{3\pi}\,,\\
 -\sum_{r=1}^{5}c_r\log(2\sin(\pi r/12))
                  -\frac{c_6}{2}\log2
       &=\frac56\log3-\frac{27}{16}\log2 \,.
\end{align*}
In the first reduction,
$\operatorname{Cl}_2(2\pi/3)=
2\operatorname{Cl}_2(\pi/3)/3$ and
$\operatorname{Cl}_2(\pi/6),\operatorname{Cl}_2(5\pi/6)
=2G/3\pm\operatorname{Cl}_2(\pi/3)/4$.
In the second,
$4\sin(\pi/12)\sin(5\pi/12)=1$
cancels the first and fifth logarithms.
The total zeta value at zero vanishes, so the
rescaling by four leaves no further logarithm, giving
\begin{equation}
 \cA_{\mathrm{res},*}=
 \frac{9\zeta(3)}{32\pi^2}+\frac G{2\pi}
 +\frac{2\operatorname{Cl}_2(\pi/3)}{3\pi}
 +\frac56\log3-\frac{27}{16}\log2\,.
 \label{con:round-resolved}
\end{equation}

The hypermultiplet kernel \eqref{con:hyper} is
$H_{\mathrm{hyp},*}(t)=2X^5/[(1-X^4)^2(1-X^2)]$.
The same prescription now applies with $L=4$:
$(1-X^4)^3H_{\mathrm{hyp},*}=2X^5(1+X^2)$,
so only $P_5=P_7=2$ are nonzero in
\eqref{v52:round-polynomial}.
Equation~\eqref{v52:round-coefficients}, evaluated at
$\mathsf{N}/4$, gives
$H_{\mathrm{hyp},*}(t)=\sum_{\mathsf{N}\ge1}
 m_{\mathsf{N}}X^{\mathsf{N}}$ with
\begin{equation}
 m_{\mathsf{N}}=
 \begin{cases}
 \displaystyle\frac{\mathsf{N}^2-3
       +2\mathsf{N}(-1)^{(\mathsf{N}-1)/2}}{16}\,,
       &\mathsf{N}\text{ odd}\,,\\[1ex]
 0\,, &\mathsf{N}\text{ even}\,.
 \end{cases}
 \label{con:hyper-multiplicities}
\end{equation}
The spectral levels are $\mathsf{N}/4$, so for $\Re s>3$
the zeta function is
$4^s\sum_{\mathsf{N}\ge1}m_{\mathsf{N}}\mathsf{N}^{-s}$.
The quadratic and constant terms are summed using
$\sum_{n\ge0}(2n+1)^{-u}=(1-2^{-u})\zeta(u)$,
while the alternating linear term supplies the Dirichlet
beta contribution. Meromorphic continuation gives
\begin{equation}
 \zeta_{\mathrm{hyp},*}(s)=\frac{4^s}{16}
 \left[(1-2^{2-s})\zeta(s-2)
       -3(1-2^{-s})\zeta(s)+2\beta_D(s-1)\right]\,,
 \label{con:hyper-zeta}
\end{equation}
where $\beta_D(s)=\sum_{n\ge0}(-1)^n(2n+1)^{-s}$
is the continued Dirichlet beta function.
Using $\beta_D'(-1)=2G/\pi$ and
$\zeta'(-2)=-\zeta(3)/(4\pi^2)$ gives
\begin{equation}
 \cA_{\mathrm{hyp},*}
 =\frac{3\zeta(3)}{64\pi^2}+\frac G{4\pi}
                                      +\frac3{32}\log2 \,.
 \label{con:round-hyper}
\end{equation}
Adding \eqref{con:round-resolved} proves
\eqref{con:round-A}. The exceptional geometric
term separately gives
$\cA_{\mathrm{res},*}-\cA_{\mathrm{vir},*}
=\zeta(3)/(16\pi^2)+3\log2/8$, in agreement
with \eqref{con:A-difference}.

\subsection{The source transformation and parity scheme}
\label{con:app-sources}

We track the contact factor associated with changing
$\gamma$ in \eqref{con:dictionary}, so that different
microscopic representatives of the same geometric sources
can be compared in the fixed parity scheme.
Set $\lambda_i=2\pi\sigma_i$,
$\widetilde\lambda_i=2\pi\widetilde\sigma_i$, and define
\begin{equation}
 S_b(\Delta;X)=s_b\!\left(\frac{\ii Q}{2}(1-\Delta)
                                           -\frac X{2\pi}\right)\,,
 \qquad
 V_b(\lambda)=\prod_{i<j}
 4\sinh\frac{b\lambda_{ij}}2\sinh\frac{\lambda_{ij}}{2b}\,.
 \label{con:matrix-integral-factors}
\end{equation}
With the conifold matter assignment \eqref{con:superpotential}
and the conventions of Section~\ref{sec:conventions}, the
microscopic sphere integral is
\begin{equation}
 \begin{aligned}
 Z_N={}&\frac1{(N!)^2}
 \int\prod_i\frac{\rd\lambda_i\rd\widetilde\lambda_i}{(2\pi)^2}
 \exp\!\left[
 \frac{\ii}{8\pi}\sum_i(\lambda_i^2-\widetilde\lambda_i^2)
 +\ii\sum_i(\zeta_1\lambda_i+\zeta_2\widetilde\lambda_i)\right]
 V_b(\lambda)V_b(\widetilde\lambda)\\
 &\quad\times\prod_{a=1}^{2}\prod_{i,j}
 S_b(\Delta_{A_a};\lambda_i-\widetilde\lambda_j)
 S_b(\Delta_{B_a};\widetilde\lambda_j-\lambda_i)
 \prod_i S_b(\Delta_q;-\lambda_i)S_b(\Delta_p;\widetilde\lambda_i)\,.
 \end{aligned}
 \label{con:matrix-integral}
\end{equation}
For constants $\delta_v$, the transformation
\begin{equation}
 \Delta_\chi'=\Delta_\chi+\rho_\chi(\delta)\,,\qquad
 \sigma_v'=\sigma_v-\frac{\ii Q}{2}\delta_v\,,\qquad
 \zeta_v'=\zeta_v+\frac{\ii Qk_v}{2}\delta_v
 \label{con:source-transformation}
\end{equation}
preserves the chiral arguments and vector differences.
Here $\rho_\chi$ is the gauge weight of the chiral.
Expanding the Gaussian and FI terms, including their
constant parts, yields
\begin{equation}
 Z_N'=
 \exp\!\left[
 N\pi Q\sum_v\zeta_v\delta_v
 +\frac{\ii N\pi Q^2}{4}\sum_vk_v\delta_v^2
 \right]Z_N \,.
 \label{con:contact-phase}
\end{equation}
The contour continues with the sources without
crossing chiral poles.

For $\zeta_v=\ii Q\Delta_{T,v}/2$ this shifts
$\Delta_{T,v}$ by $k_v\delta_v$.
Writing $\delta_1=t+\epsilon/2$,
$\delta_2=t-\epsilon/2$, the relative topological
source and $(\Delta_p-\Delta_q)/2$ both shift
by $t$, proving the invariance of
$h_{\mathrm{rel}}$ in \eqref{con:relative-source}. The common source shifts
by $\epsilon/2$, while
$\Delta_A\mapsto\Delta_A+\epsilon$,
$\Delta_B\mapsto\Delta_B-\epsilon$.
At equal node sources and equal flavor charges,
the relative transformation $t=0$ has unit
contact factor. Thus the two superconformal
representatives
\begin{equation}
 \begin{aligned}
 &(1,1/2,1/4,1/4;1/2,1/2;\Delta_T=0)\\
 &\hspace{10mm}\longleftrightarrow
 (7/8,3/8,3/8,3/8;9/16,9/16;\Delta_T=-1/16)
 \end{aligned}
 \label{con:SC-representatives}
\end{equation}
define the same normalized integral. The latter
is the mesonic representative of
Refs.~\cite{Jafferis:2011zi,Hosseini:2019ddy}.

\subsection{The finite-squashing Fredholm operator}
\label{con:app-Fredholm}

If $\omega=b$ or $b^{-1}$, the paired-chiral
identity reads
\begin{equation}
 S_b(\Delta_A;\lambda)S_b(\Delta_B;-\lambda)
 =\frac1{2\cosh(\omega\lambda/2+\ii\eta)}\,,\qquad
 \Delta_A+\Delta_B=2-\frac{2\omega}{Q}\,,\qquad
 \eta=\frac{\pi\omega Q}{4}(\Delta_A-\Delta_B)\,.
 \label{con:paired-chirals}
\end{equation}
On \eqref{con:Cauchy-family}, the kernels and multiplier for the
measure $\rd\lambda/(2\pi)$ are
\begin{equation}
 \begin{aligned}
 K_\omega(\lambda;\eta)&=
        [2\cosh(\omega\lambda/2+\ii\eta)]^{-1}\,,\\
 P_{\Delta_T}(\lambda)&=
 \exp\!\left(\frac{\ii\lambda^2}{8\pi}
                      -\frac{Q\Delta_T\lambda}{4}\right)
 s_b\!\left(\frac{\lambda}{2\pi}
                            +\frac{\ii Q\Delta_{A_1}}4\right)\,,\\
 \eta_1&=\frac{\pi Q\delta}{2b}\,,\qquad
 \eta_2=\frac{\pi bQ\varepsilon}{2}\,.
 \end{aligned}
 \label{con:Fredholm-factors}
\end{equation}
The second node carries $\overline{P_{\Delta_T}}$.
Applying \eqref{fg:Cauchy} at frequencies $b^{-1}$ and $b$
cancels the Vandermondes in \eqref{con:matrix-integral}.
The composition identity \eqref{fg:composition} then gives
\begin{equation}
 \begin{aligned}
 \widehat\rho&=
 M_{P_{\Delta_T}}K_{1/b,\eta_1}
 M_{P_{\Delta_T}}^*K_{b,-\eta_2}\,,\\
 Z_N&=\frac1{N!}\int\prod_i\frac{\rd\lambda_i}{2\pi}
               \det[\widehat\rho(\lambda_i,\lambda_j)]\,,
 \qquad \Xi(\e^\mu)=\det(1+\e^\mu\widehat\rho)\,.
 \end{aligned}
 \label{con:Fredholm-operator}
\end{equation}
The node measures, Weyl factors and half-level Gaussian
are all retained in this identity.
For Fourier modes $\e^{\ii\lambda p/(2\pi)}$,
\begin{equation}
 \widehat K_\omega(p;\eta)=
 \frac{\e^{-\eta p/(\pi\omega)}}
      {2\omega\cosh[p/(2\omega)]}>0\,,\qquad |\eta|<\pi/2\,.
 \label{con:Fourier}
\end{equation}
A sufficient real source chamber for positivity is
\begin{equation}
 b>0\,,\qquad |\delta|<\frac bQ\,,\qquad
 |\varepsilon|<\frac1{bQ}\,,\qquad
 2|\Delta_T|<\Delta_{A_1}\,.
 \label{con:positive-chamber}
\end{equation}
The first two source bounds make both convolution operators
positive and bounded. The multiplier satisfies
$|P_{\Delta_T}(\lambda)|^2\sim
\exp[-Q\Delta_{A_1}|\lambda|/4-Q\Delta_T\lambda/2]$,
so the last bound makes it square integrable.
Consequently
$T=K_{b,-\eta_2}^{1/2}M_{P_{\Delta_T}}
K_{1/b,\eta_1}^{1/2}$ is Hilbert--Schmidt, since
\begin{equation*}
 \|T\|_{\mathrm{HS}}^2\le
 \|K_{b,-\eta_2}\|\,K_{1/b}(0;\eta_1)
       \int\frac{\rd\lambda}{2\pi}
                     |P_{\Delta_T}(\lambda)|^2<\infty\,.
\end{equation*}
Cyclicity gives the positive trace-class representative
$\det(1+zTT^*)$ and hence a real grand potential at positive
fugacity, with the complex flavor phases retained.

At rank one, set $x=\sigma-\widetilde\sigma$ and
$u=(\sigma+\widetilde\sigma)/2$ in
\eqref{con:matrix-integral}. The Jacobian is one, and the
half-level Gaussian and common FI factor combine into
$\exp(\ii\pi ux-\pi Q\Delta_Tu)$.
With $D_\Delta(x)=s_b(\ii Q(1-\Delta)/2-x)$, the normalized
Fourier identity \cite[Eq.~(3.21)]{Hosomichi:2010vh} gives
\begin{equation}
 \begin{aligned}
 &\int_{\mathbb R}\rd u\,
  \e^{\ii\pi ux-\pi Q\Delta_Tu}
  s_b\!\left(u+\frac x2+\frac{\ii Q\Delta_{A_1}}4\right)
  s_b\!\left(-u+\frac x2+\frac{\ii Q\Delta_{A_1}}4\right)\\
 &\hspace{20mm}=
 \frac{D_{\Delta_{A_1}/2-\Delta_T}(0)
       D_{\Delta_{A_1}/2+\Delta_T}(x)}
      {D_{\Delta_{A_1}}(x)}\,.
 \label{con:rank-one-transform}
 \end{aligned}
\end{equation}
This is the identity at
$m=x+\ii Q(\Delta_{A_1}-1)/2$ and
$p=-x/2-\ii Q\Delta_T/2$, continued with the source contour.
Its denominator cancels the $A_1$ meson factor, leaving
\begin{equation}
 \begin{aligned}
 Z_{1,b}={}&D_{\Delta_{A_1}/2-\Delta_T}(0)
 \int_{\mathbb R}\rd x\,
 D_{\Delta_{A_2}}(x)D_{\Delta_{B_1}}(-x)
 D_{\Delta_{B_2}}(-x)
 D_{\Delta_{A_1}/2+\Delta_T}(x)\,.
 \end{aligned}
 \label{con:rank-one}
\end{equation}
At the superconformal representative and $b^2=5/3$,
the remaining integrand is
$[2\cosh(\pi bx+\ii\pi/6)]^{-2}$. Its integral
is $1/(2\pi b)$, so
$Z_{1,b}=s_b(\ii Q/4)/(2\pi b)$.
Direct quadrature and the trace of
\eqref{con:Fredholm-operator} agree, fixing the
normalization independently of its asymptotic constant.

\subsection{The three round quantum-curve dictionaries}
\label{con:app-quantum}

The three round quantum curves in
\cite[Eq.~(3.30)]{Hristov:2026zjh} are obtained from a
two-node quiver and two single-node flavored
super-Yang--Mills theories. Their charge restrictions
define subfamilies of the geometric sources \eqref{con:charges} on which
the resulting $\cC,\cB$ can be compared with
the resolved coefficients \eqref{con:CB}.

Configuration (a) is the flavored $\widetilde L^{020}$
quiver, with the bifundamentals and single $A_1$ flavor
pair of Section~\ref{con:sources} and an adjoint $\phi_i$
at each node. At $\Delta_{\phi_i}=1$, the cubic
superpotential couplings impose
$\Delta_{A_i}+\Delta_{B_i}=1$ for $i=1,2$, while the
adjoint determinants cancel by $s_1(u)s_1(-u)=1$
\cite[Eqs.~(2.9), (2.12), (A.5)]{Hristov:2026zjh}.
As explained in \cite[Eq.~(2.99)]{Hristov:2026zjh}, the
resulting sphere partition function is obtained directly
from flavored ABJM by imposing these pairwise constraints.
In the representative with equal flavor charges and
vanishing FI sources used below, it is the round matrix integral
\eqref{con:matrix-integral}, so the quantum curve of
configuration (a) applies to our chirally flavored ABJM
theory on this charge family.\footnote{With
$\Delta_p=\Delta_q=1-\Delta_{A_1}/2$ and the identification
$(\nu,\mu)=(\lambda,\widetilde\lambda)$, the factors in
\cite[Eq.~(2.20) and Eqs.~(A.8)--(A.9)]{Hristov:2026zjh}
give the same flavor determinants and the Gaussian
$\exp[\ii\sum_i(\lambda_i^2-\widetilde\lambda_i^2)/(8\pi)]$
as \eqref{con:matrix-integral}.}

Configurations (b) and (c) have one $\U(N)$ node at zero
Chern--Simons level, three adjoints and the superpotential term
$\Tr\phi_1[\phi_2,\phi_3]$
\cite[Eqs.~(2.8), (2.19)]{Hristov:2026zjh}. Each also has two
fundamental--antifundamental pairs, coupled through
$p_i\phi_iq_i$ to $\phi_1,\phi_3$ in (b) and to
$\phi_1,\phi_2$ in (c). Their sources obey
\begin{equation}
 (\Delta_{\phi_1},\Delta_{\phi_2},\Delta_{\phi_3})
 =\left(\frac12+D_f,\frac12-D_f,1\right),\qquad
 D_m=\frac{\Delta(T)-\Delta(\widetilde T)}2\,.
 \label{con:curve-SYM-sources}
\end{equation}
Here $D_f$ denotes the reference's $D$, and $T,\widetilde T$
are the two monopole operators. Each flavor pair has equal
charges $1-\Delta_{\phi_i}/2$
\cite[Eqs.~(2.11), (2.13), (2.15)]{Hristov:2026zjh}.

The five homogeneous coordinates have GLSM charge vector
$(1,1,-1,-1,0)$ \cite[Eq.~(3.48)]{Hristov:2026zjh}.
Identifying them with the factorization coordinates
$(a_+,a_-,b_+,b_-,z)$ of Section~\ref{con:sources}
gives the weights
\begin{equation}
 (\epsilon_1,\epsilon_2,\epsilon_3,\epsilon_4,\epsilon_5)
 =(\gamma+x,\gamma-x,\rho-\gamma+y,\rho-\gamma-y,c)\,.
 \label{con:curve-homogeneous-weights}
\end{equation}
The invariant conifold charges are sums of homogeneous
weights, and $c=\epsilon_5$ is the charge of the independent
complex line. The matter and monopole assignments in
Table~\ref{con:curve-coordinate-table} are those of
\cite[Eqs.~(3.51), (3.54), (3.57)]{Hristov:2026zjh}.
For (a), the authors specialize their flavored ABJM dictionary
(2.101) to a single flavor pair coupled to $A_1$, with
the charge constraints imposed by their Eq.~(3.52).
The assignments for configurations (b) and (c) follow
from their Eq.~(2.100). On the abelian geometric
branches, the monopole relations are
$T\widetilde T=A_1$, $T\widetilde T=\phi_1\phi_3$ and
$T\widetilde T=\phi_1\phi_2$, respectively. Each row
therefore obeys the conifold relation \eqref{con:cone},
with the last coordinate independent.
Changing $\gamma$ shifts the homogeneous weights along
the GLSM charge vector, preserving all invariant charges
and $c$. In the two-node conifold description this is the
gauge--R regrading of Appendix~\ref{con:app-sources}.

\begin{table}[!htbp]
 \centering\small
 \setlength{\tabcolsep}{7pt}
 \renewcommand{\arraystretch}{1.2}
 \begin{tabular}{cccccc}
 \toprule
 & $X_{++}$ & $X_{+-}$ & $X_{-+}$ & $X_{--}$ & $z$\\
 \midrule
 Charge & $\epsilon_1+\epsilon_3$ & $\epsilon_1+\epsilon_4$
        & $\epsilon_2+\epsilon_3$ & $\epsilon_2+\epsilon_4$
        & $\epsilon_5$\\
 (a) & $TB_1$ & $TB_2$ & $A_2B_1$ & $A_2B_2$ & $\widetilde T$\\
 (b) & $T$ & $\phi_1$ & $\phi_3$ & $\widetilde T$ & $\phi_2$\\
 (c) & $\phi_1$ & $T$ & $\widetilde T$ & $\phi_2$ & $\phi_3$\\
 \bottomrule
 \end{tabular}
 \caption{The three round quantum-curve dictionaries
 identify geometric coordinates with microscopic operators.
 The independent
 $\mathbb C_z$ factor has a different microscopic origin
 in each description.}
 \label{con:curve-coordinate-table}
\end{table}

For (a), write $D_1=\Delta_{A_1}-1/2$ and
$D_2=\Delta_{B_2}-1/2$ as in
\cite[Eq.~(2.14)]{Hristov:2026zjh}. Its monopoles
$(T,\widetilde T)$ are $(T_1,T_2)$ in
\eqref{con:dictionary}, and
$D_m=(\epsilon_1-\epsilon_5)/2$ is our common topological
mixing $\Delta_T$. The quantum curve uses the representative
$D_m=0$ obtained by this regrading, which preserves the
invariant charges.
Writing $D_1,D_2$ for the sources in this representative,
we have $\epsilon_1=\epsilon_5=(1/2+D_1)/2$.
Together with the pairwise bifundamental constraints,
\eqref{con:curve-homogeneous-weights} then gives
\begin{equation}
 \rho=\frac{7-2D_1}{8}\,,\quad
 c=\frac{1+2D_1}{4}\,,\quad
 x=\frac{-1+2D_1+4D_2}{8}\,,\quad
 y=-\frac{D_1+D_2}{2}\,.
 \label{con:curve-map-a}
\end{equation}
The ordered invariant charges
$(\Delta_{++},\Delta_{+-},\Delta_{-+},\Delta_{--})$ are
$((3-2D_1)/4,(3+2D_1+4D_2)/4,1-D_1-D_2,1)$.
For
$P_a=(3-2D_1)(1+2D_1)(1-D_1-D_2)(3+2D_1+4D_2)$,
\eqref{con:CB} at $Q=2$ gives the coefficients of
\cite[Eq.~(3.36)]{Hristov:2026zjh},
\begin{equation}
 \cC_a=\frac{2(7-2D_1)}{\pi^2P_a}\,,\qquad
 \cB_a=\frac{(7-2D_1)
 [1+12D_1^2+24D_1D_2-4D_2(1-4D_2)]}{24P_a}\,.
 \label{con:curve-a}
\end{equation}
For (b), $\phi_3=X_{-+}$ and $\phi_2=z$, so
\eqref{con:curve-SYM-sources} fixes $\Delta_{-+}=1$ and
$c=1/2-D_f$. The remaining assignments give
$\Delta_{+-}=1/2+D_f$ and $x+y=D_m$.
Solving \eqref{con:charges} yields
\begin{equation}
 \rho=\frac{3+2D_f}{4}\,,\quad c=\frac{1-2D_f}{2}\,,\quad
 x=\frac{D_m}{2}+\frac{D_f}{4}-\frac18\,,\quad
 y=\frac{D_m}{2}-\frac{D_f}{4}+\frac18 \,.
 \label{con:curve-map-b}
\end{equation}
The invariant charges are
$(\rho+D_m,1/2+D_f,1,\rho-D_m)$.
Writing $P_b=(1-4D_f^2)[(3+2D_f)^2-16D_m^2]$,
the result is
\begin{equation}
 \cC_b=\frac{4(3+2D_f)}{\pi^2P_b}\,,\qquad
 \cB_b=\frac{(3+2D_f)
 [3-12(1-D_f)D_f+16D_m^2]}{12P_b}\,,
 \label{con:curve-b}
\end{equation}
in agreement with \cite[Eq.~(3.41)]{Hristov:2026zjh}.

For (c), the charge-one field is instead $\phi_3=z$,
so $c=1$ and $\rho=1/2$. Since $\phi_1=X_{++}$
and $(T,\widetilde T)=(X_{+-},X_{-+})$, the two
independent differences are $x+y=D_f$ and $x-y=D_m$.
The map is
\begin{equation}
 \rho=\frac12\,,\quad c=1\,,\quad
 x=\frac{D_f+D_m}{2}\,,\quad y=\frac{D_f-D_m}{2}\,.
 \label{con:curve-map-c}
\end{equation}
The invariant charges are
$(1/2+D_f,1/2+D_m,1/2-D_m,1/2-D_f)$.
Substitution in \eqref{con:CB} gives the result of
\cite[Eq.~(3.46)]{Hristov:2026zjh},
\begin{equation}
 \cC_c=\frac2{\pi^2(1-4D_f^2)(1-4D_m^2)}\,,\qquad
 \cB_c=\frac{3+12D_f^2+12D_m^2-16D_f^2D_m^2}
                   {12(1-4D_f^2)(1-4D_m^2)} \,.
 \label{con:curve-c}
\end{equation}
The three matches are exact rational identities on the
positive geometric chambers $c,\Delta_{s\tau}>0$.
The source sections in (a) and (b), with
$\Delta_{--}=1$ and $\Delta_{-+}=1$, are related by the
conifold symmetry $y\mapsto-y$, while (c) fixes $c=1$.
None contains the superconformal geometric point,
where all four conifold charges are $3/4$ and $c=1/2$,
as in \eqref{con:SC-CB}. These comparisons select the
resolved curvature through the nonzero difference
\eqref{con:B-difference}. The state counts for (a) and (b)
use the continuation of the phase-volume formula to
complex Weyl coefficients
\cite[Eq.~(2.50) and footnote~10]{Hristov:2026zjh}, which
is not established by the Hermitian counting argument.
Configuration (c) has real
positive Weyl coefficients at real sources
\cite[Eq.~(3.42)]{Hristov:2026zjh}.

The polynomial state counts determine $\cC$ and $\cB$
through \eqref{fg:Sommerfeld}, while leaving $\cA$
undetermined. They are therefore insensitive to the
wrapped contribution, which changes only this constant
as explained after \eqref{con:supported-square}.

\subsection{Fredholm tests of the wrapped hypermultiplet}
\label{con:app-numerics}

For the source family \eqref{con:Cauchy-family} with
$\Delta_T=h_{\mathrm{rel}}=0$ and equal flavor charges,
the grand potential
$J(\mu)=\log\det(1+\e^\mu\widehat\rho)$ is evaluated
from \eqref{con:Fredholm-operator} by the Nystr\"om
method of Appendix~\ref{app:numerical-extraction}.
Both node measures and the complex multipliers retain
the microscopic normalization checked by \eqref{con:rank-one}.
With $\cC,\cB$ fixed analytically by \eqref{con:CB},
we compare
\begin{equation}
 \cA_{\mathrm{eff}}(\mu)=J(\mu)-\cC_{\mathrm{con}}\mu^3/3
                                      -\cB_{\mathrm{con}}\mu
 \label{con:effective-constant}
\end{equation}
with the independently evaluated constant
$\cA_{\mathrm{con}}=\cA_{\mathrm{res}}+\cA_{\mathrm{hyp}}$
of \eqref{sine:conifold-constant}.
Table~\ref{con:numerical-table} records the results for
source choices in the positive-operator chamber
\eqref{con:positive-chamber}.
\begin{table}[!htbp]
 \centering\small
 \setlength{\tabcolsep}{4pt}
 \renewcommand{\arraystretch}{1.15}
 \begin{tabular}{cccrrrr}
 \toprule
 $b^2$&$\delta$&$\varepsilon$&$\cA_{\mathrm{res}}$&
 $\cA_{\mathrm{hyp}}$&$\mu_{\max}$&
 $\cA_{\mathrm{eff}}-\cA_{\mathrm{con}}$\\ \midrule
 $5/3$&$3/8$&$1/8$&$0.13752229$&$0.16797075$&16&$-2.73\times10^{-11}$\\
 $1$&$0$&$0$&$0.23776232$&$0.25412771$&16&$-5.89\times10^{-8}$\\
 $2$&$0$&$0$&$0.18302245$&$0.26256580$&20&$-6.37\times10^{-9}$\\
 $3$&$0$&$0$&$0.18521604$&$0.33775507$&20&$-4.68\times10^{-7}$\\
 $3$&$1/12$&$0$&$0.17382577$&$0.30907350$&20&$-7.48\times10^{-8}$\\
 $3$&$0$&$1/12$&$0.18419013$&$0.33775507$&24&$-1.12\times10^{-7}$\\
 $4$&$0$&$0$&$0.21791823$&$0.42560487$&28&$-9.93\times10^{-8}$\\
 $2$&$1/12$&$1/10$&$0.16737935$&$0.23742144$&20&$-3.76\times10^{-9}$\\
 \bottomrule
 \end{tabular}
 \caption{The microscopic Fredholm constants are compared
 with the completed prediction.
 The first row has superconformal geometric charges.
 The analytical columns are displayed to eight
 decimal places, while the last column uses the unrounded
 prediction at the listed $\mu_{\max}$.}
 \label{con:numerical-table}
\end{table}

The wrapped contributions range from approximately
$0.17$ to $0.43$, whereas every displayed difference
from the completed prediction has magnitude below
$5\times10^{-7}$.

At $\Delta_T=0$, \eqref{con:dictionary} gives
$c=(b/Q+\delta)/2$, independently of $\varepsilon$.
The two profiles with $b^2=3$, $\delta=0$ and
$\varepsilon=0,1/12$ have the same
$c=3/8$ and the same wrapped contribution
$\cA_{\mathrm{hyp}}=0.33775507\ldots$.
Their resolved contributions differ by approximately
$1.03\times10^{-3}$, and each microscopic profile
approaches its corresponding completed prediction.
Changing $\delta$ at fixed $b$ varies the independent
complex-line charge and hence the wrapped determinant
\eqref{con:hyper}.

The finite-matrix determinants are evaluated at
65--90 working digits, with mesh spacing and spatial
cutoff varied independently at fixed $\mu$.
For the source point \eqref{con:new-profile}, separate
mesh and cutoff refinements at $\mu=20$ shift $J$
at orders $10^{-9}$ and $10^{-10}$,
respectively.\footnote{In $t=\lambda/2$ coordinates, with
measure $\rd t/\pi$, the reference grid on $[-L,L]$ has
spacing $h=0.10$ and cutoff $L=50.1$. At $\mu=20$ it gives
$\cA_{\mathrm{eff}}-\cA_{\mathrm{con}}=-3.7557\times10^{-9}$,
using $\cA_{\mathrm{con}}=0.4048007940827856\ldots$.
At $L=50.1$, changing $h$ from $0.15$ to $0.10$ shifts
$J$ by $-1.3091\times10^{-9}$. At $h=0.15$, increasing
$L$ from $50.1$ to $60$ shifts it by
$1.6963\times10^{-10}$.}
The numerical and finite-$\mu$ contributions to the
residual are not separately resolved.

\section{Microscopic spectral methods}
\label{app:numerics}

The microscopic tests compare the Airy coefficients extracted
from normalized sphere integrals with the geometric predictions.
Their spectral formulation uses the measures and contact phases
fixed in Section~\ref{sec:conventions}.

\subsection{Fredholm normalization}
\label{sec:fermi-gas}

For chirals with opposite gauge weights, the double-sine shift
relation \eqref{eq:double-sine-shift} reduces their paired determinants to shifted reciprocal
hyperbolic cosines when $\Delta_A+\Delta_B=2-2\omega/Q$, with
$Q=b+b^{-1}$ and $\omega=b$ or $b^{-1}$.
For equal-rank nodes and matching scales in the vector
Vandermondes, the hyperbolic Cauchy identity
\cite[Eq.~(3.1)]{Marino:2011eh} gives
\begin{equation}
 \frac{\prod_{i<j}2\sinh\frac{u_i-u_j}{2}\,
                        2\sinh\frac{v_i-v_j}{2}}
      {\prod_{i,j}2\cosh\frac{u_i-v_j}{2}}
 =\det_{i,j}\frac1{2\cosh\frac{u_i-v_j}{2}}\,.
 \label{fg:Cauchy}
\end{equation}
Uniform shifts of $u_i-v_j$ leave the numerator unchanged.
Two applications, possibly at different scales, put the
two-node integral in the form
\begin{equation}
 \begin{aligned}
 Z_N={}&\frac1{(N!)^2}\int\prod_{i=1}^N
       \rd\nu_1(x_i)\,\rd\nu_2(y_i)\,P_1(x_i)P_2(y_i)\\
 &\qquad\times
       \det_{i,j}[K_1(x_i,y_j)]\det_{i,j}[K_2(y_i,x_j)]\,.
 \end{aligned}
 \label{fg:two-node}
\end{equation}
Here $K_1,K_2$ are the shifted Cauchy kernels. On the initial
real contours, the positive node measures include normalization
factors and Jacobians,
while $P_1,P_2$ contain the one-body determinants and classical
phases. The integral identities are applied in a convergent
chamber or with a common regulator before the prescribed
contour continuation.

The intermediate eigenvalues are integrated by Andreief's
identity \cite[Eq.~(2.6)]{Nosaka:2015iiw},
\begin{equation}
 \frac1{N!}\int\prod_j\rd\nu_2(y_j)\,
 \det[a(x_i,y_j)]\det[b(y_i,z_j)]
 =\det[(a\circ b)(x_i,z_j)]\,,
 \label{fg:composition}
\end{equation}
where $(a\circ b)(x,z)=\int a(x,y)b(y,z)\,\rd\nu_2(y)$.
With $P_2$ absorbed into the first determinant, this cancels
one of the two Weyl factors and gives the one-particle kernel
\begin{equation}
 \rho(x,x')=P_1(x)\int\rd\nu_2(y)\,
                   K_1(x,y)P_2(y)K_2(y,x')\,,
 \label{fg:density-kernel}
\end{equation}
and hence
\begin{equation}
 Z_N=\frac1{N!}\int\prod_{i=1}^N\rd\nu(x_i)\,
                  \det_{i,j}[\rho(x_i,x_j)]\,,
 \label{fg:canonical}
\end{equation}
with $\rd\nu=\rd\nu_1$ and $\widehat\rho$ acting on
$L^2(\mathbb R,\rd\nu)$. Single-node reductions reach the
same form directly from one Cauchy determinant. For the
continuous trace-class kernels considered here, the Fredholm
expansion is
\begin{equation}
 \Xi(z)=\det(1+z\widehat\rho)=\sum_{N\ge0}z^NZ_N\,,\qquad
 z=\e^\mu\,,\qquad Z_0=1\,,\qquad
 J(\mu)=\log\Xi(\e^\mu)\,.
 \label{fg:grand}
\end{equation}
The logarithm is continued from $\Xi(0)=1$.

The node measures, neutral multiplets and contact phases determine
the normalization of $\rho$. Multiplying it by $\e^a$ would multiply every $Z_N$ by
$\e^{aN}$ and shift the chemical potential by $a$, as in
\eqref{eq:normalization-change}. The condition $Z_0=1$ alone
leaves this freedom intact. The expansion at $z=0$ gives direct
checks against the canonical integral at finite rank
\begin{equation}
 Z_1=\Tr\rho\,,\qquad
 Z_2=\frac12[(\Tr\rho)^2-\Tr\rho^2]\,.
 \label{num:trace-identities}
\end{equation}
Here $J$ is the exact Fredholm logarithm, while $J^{\rm pert}$
is its cubic part at large real $\mu$. Exact coefficient extraction uses a contour
around $z=0$, equivalently one imaginary period of $\mu$.
Its perturbative saddle expansion gives the Airy integral
\eqref{eq:fixed-charge}
\cite[Section~5.2]{Marino:2011eh}.

\subsection{Spectral counting and Airy coefficients}
\label{app:spectral-asymptotics}

For a positive trace-class representative of the Fredholm
determinant, write its nonzero eigenvalues as $\e^{-E_j}$ and let
$\widehat{\mathsf H}=-\log\widehat\rho$ on its support.
The counting function $n(E)=\sum_j\Theta(E-E_j)$ enters the
grand potential through the exact identity
\begin{equation}
 J(\mu)=\int_{\mathbb R}
               \frac{n(E)\,\rd E}{1+\e^{E-\mu}}\,.
 \label{fg:counting}
\end{equation}
It follows by integrating the Stieltjes sum
$\int\log(1+\e^{\mu-E})\,\rd n(E)$ by parts
\cite[Section~4.1]{Marino:2011eh}.
The exact $n(E)$ is a staircase. Its smooth semiclassical
expansion begins with the phase-space volume
\begin{equation}
 n_{\rm cl}(E)=\frac1{2\pi\hbar}
        \int_{\mathsf H_{\rm cl}(x,p)\le E}\rd x\,\rd p\,,
 \qquad [\widehat x,\widehat p]=\ii\hbar\,.
 \label{fg:phase-space}
\end{equation}
For the asymptotically linear potentials considered here, the
large-energy region approaches a polygon of area proportional
to $E^2$. Smoothing its corners changes the constant term.
Quantum corrections enter through both the Wigner Hamiltonian
and the Wigner transform of the spectral projector
\cite[Eqs.~(5.7)--(5.8)]{Marino:2011eh},
and must be included in the constant $n_0$ of the smooth count.

For a smooth counting polynomial $\cC E^2+n_0$, the
Sommerfeld correction follows by differentiating
\eqref{fg:counting},
\begin{equation}
 J'(\mu)=\int_{\mathbb R}n(E)K(E-\mu)\,\rd E\,,\qquad
 K(u)=\frac1{4\cosh^2(u/2)}\,.
 \label{fg:thermal-average}
\end{equation}
The even kernel has unit integral and second moment $\pi^2/3$.
When the remaining smooth terms and staircase oscillations
are exponentially suppressed after this averaging,
$J'_{\rm pert}(\mu)=\cC\mu^2+n_0+\pi^2\cC/3$.
Integration gives
\begin{equation}
 J^{\rm pert}(\mu)=\frac{\cC}{3}\mu^3+
            \left(n_0+\frac{\pi^2\cC}{3}\right)\mu+\cA\,.
 \label{fg:Sommerfeld}
\end{equation}
With the projector corrections included, a phase volume
$v_2E^2+v_0$ determines
$\cC=v_2/(2\pi\hbar)$ and
$\cB=v_0/(2\pi\hbar)+\pi^2\cC/3$, while $\cA$ depends
on spectral information omitted from the polynomial count
\cite[Eqs.~(5.25)--(5.35)]{Marino:2011eh}.

That dependence can be expressed through the exact quantum
trace, whose Stieltjes and Laplace representations are
\begin{equation}
 \mathcal Z_\rho(s)=\Tr\widehat\rho^{\,s}
   =\int_{\mathbb R}\e^{-sE}\,\rd n(E)
   =s\int_{\mathbb R}\e^{-sE}n(E)\,\rd E
 \label{fg:spectral-trace}
\end{equation}
in its convergence half-plane. If $\mathcal Z_\rho(c)<\infty$ for some $0<c<1$, the
scalar Mellin--Barnes identity gives, for real $\mu$,
\cite[Eq.~(1.7)]{Hatsuda:2015oaa}
\begin{equation}
 J(\mu)=-\int_{c-\ii\infty}^{c+\ii\infty}
       \frac{\rd s}{2\pi\ii}\,
       \Gamma(s)\Gamma(-s)\mathcal Z_\rho(s)\e^{s\mu}\,.
 \label{fg:Mellin}
\end{equation}
The contour is oriented upwards. Closing it to the right for
$0<z<\|\widehat\rho\|^{-1}$ recovers
$\sum_{\ell\ge1}(-1)^{\ell+1}z^\ell\Tr\widehat\rho^{\,\ell}/\ell$.
If meromorphic continuation permits a shift to
$\Re s=-\delta<0$ crossing only the origin, its residue gives
the polynomial part and the shifted integral is
$O(\e^{-\delta\mu})$.\footnote{On the initial line,
$|\mathcal Z_\rho(c+\ii t)|\le\mathcal Z_\rho(c)$ justifies
spectral summation under the integral. The shift requires
vanishing horizontal contributions and absolute integrability
on the new vertical line.}

For a microscopically normalized trace with a double pole
and no simple pole at the origin, the coefficient relations are
\begin{equation}
 \mathcal Z_\rho(s)=\frac{2\cC}{s^2}+z_0+z_1s+O(s^2)\,,
 \qquad
 \cB=z_0+\frac{\pi^2\cC}{3}\,,\qquad \cA=z_1\,.
 \label{fg:Laurent}
\end{equation}
These follow from
$-\Gamma(s)\Gamma(-s)=s^{-2}+\pi^2/6+O(s^2)$ and
identify $z_0=n_0$ in \eqref{fg:Sommerfeld}.
Under $\rho\mapsto\e^a\rho$, the trace acquires a factor
$\e^{as}$, and any resulting simple pole produces a quadratic
term in $\mu$.

The phase-space trace
$\mathcal Z_{\rm cl}(s)=\int\rd x\,\rd p\,
\e^{-s\mathsf H_{\rm cl}}/(2\pi\hbar)$ is the leading
Wigner approximation to $\mathcal Z_\rho(s)$
\cite[Eqs.~(4.3)--(4.4)]{Nosaka:2015iiw}.
Higher Wigner orders can change $z_1$ even when their
contributions to $\cC$ and $\cB$ vanish. The resulting formal
expansion still requires justification at the physical value
of $\hbar$.
The microscopic traces $\mathcal Z_\rho$ and $\mathcal Z_{\rm cl}$
differ from the bulk zeta function $\zeta_H$ in
\eqref{eq:determinant-functional}, which is defined by the
relative character $H(t)$.

\subsection{Numerical extraction and error control}
\label{app:numerical-extraction}

For a continuous kernel of a trace-class operator, apply a
positive quadrature rule for the node measure $\rd\nu$ on
$[-L_{\rm cut},L_{\rm cut}]$. With nodes $x_i$ and weights
$w_i$, product quadrature in \eqref{fg:canonical} and
summation over $N$ give the Nystr\"om approximation
\begin{equation}
 R_{ij}=\sqrt{w_iw_j}\rho(x_i,x_j)\,,\qquad
 J_R(\mu)=\log\det(1+\e^\mu R)\,.
 \label{num:Nystrom}
\end{equation}
The weights include the normalization of $\rd\nu$.
At fixed cutoff and fugacity, the determinant converges
when the quadrature rule converges on continuous functions
\cite[Section~6]{Bornemann:2010fredholm}.
Complex phases and the complete finite-matrix spectrum are
retained, with the logarithm continued from zero fugacity.

Arithmetic precision, quadrature resolution and spatial
cutoff are varied independently at fixed $\mu$.
Ball-arithmetic enclosures, where used, bound the
finite-matrix evaluation. For a positive kernel, $R\ge0$
in exact arithmetic, so computed negative modes are checked
by increasing the precision. Quadrature and cutoff refinements
measure continuum sensitivity, while a bound on the remaining
error requires a separate estimate.

For a positive representative $\rho$, let $P$ project onto
$[-L_{\rm cut},L_{\rm cut}]$ and write
$\rho=\left(\begin{smallmatrix}A&B\\B^*&D\end{smallmatrix}\right)$
in the corresponding orthogonal decomposition.
With $z=\e^\mu>0$ and
$J_{L_{\rm cut}}(\mu)=\log\det(1+zA)$, the Schur identity gives
\begin{equation}
 \frac{\det(1+z\rho)}{\det(1+zA)}
  =\det[1+zS]\,,\qquad
 S=D-zB^*(1+zA)^{-1}B\,.
 \label{num:Schur}
\end{equation}
Positivity of $\rho+\operatorname{diag}(z^{-1},0)$ and
of $(1+zA)^{-1}$ gives $0\le S\le D$.
Monotonicity of the determinant and $\log(1+x)\le x$ imply
\begin{equation}
 0\le J(\mu)-J_{L_{\rm cut}}(\mu)
       \le z\Tr D
       =z\int_{|x|>L_{\rm cut}}\rho(x,x)\,\rd\nu(x)\,.
 \label{num:positive-tail}
\end{equation}
For the ABJM kernel \eqref{flat:ABJM-kernel}, the diagonal is
$[8\pi k\cosh(x/2)]^{-1}$ with measure $\rd x$, hence
\begin{equation}
 J-J_{L_{\rm cut}}
       \le\frac{\e^\mu}{\pi k}
                         \arctan(\e^{-L_{\rm cut}/2})\,.
 \label{num:ABJM-tail}
\end{equation}
The factor $\e^\mu$ makes the cutoff control depend on the
largest fugacity in the fitting window.

Free fits to $\cC\mu^3/3+\cB\mu+\cA$ determine all three
coefficients. Three distinct positive values of $\mu$
interpolate this restricted cubic exactly, so asymptotic
accuracy is assessed through additional points and shifts
of the fitting window. Allowing a quadratic term tests
finite-$\mu$ bias and the chemical-potential normalization.
With analytically fixed $\cC,\cB$, subtracting
$\cC\mu^3/3+\cB\mu$ tests the approach to a constant.
At finite $\mu$, a difference from a proposed constant
combines any mismatch in that constant, the asymptotic
remainder and numerical errors, and is therefore not an
error bar on the limiting constant. When a remainder is fitted,
variation of its assumed form measures extrapolation sensitivity.

\section*{Declarations}

\paragraph{Conflict of interest.}
The author declares no competing financial or non-financial
interests.

\paragraph{Ethics approval.}
This theoretical study involved no human participants or
animals. Ethical approval was therefore not required.

\paragraph{Informed consent.}
Not applicable.

\paragraph{Data and code availability.}
The numerical data and computational codes underlying this
study are available from the author upon reasonable request.

\paragraph{Funding.}
This work was supported by UK Research and Innovation
(UKRI) through the UK government's Horizon Europe funding
guarantee (Grant No.~EP/Y027604/1).

\paragraph{AI use declaration.}
The author used an OpenAI model to assist with code
development, computational checks, and copy editing.
The scientific ideas and arguments are the author's own.
The author takes full responsibility for the content
of this manuscript.

\phantomsection
\addcontentsline{toc}{section}{References}
\bibliographystyle{ytamsalpha}
\bibliography{m_theory_part_i}
\end{document}